\documentclass[12pt,a4paper]{article}

\usepackage[T1]{fontenc}
\usepackage[dvipsnames]{xcolor}
\usepackage{jheppub}

\usepackage{amsmath}
\usepackage{amssymb}
\usepackage{amsfonts}
\usepackage{amsthm}
\usepackage{mathtools}
\usepackage{mathrsfs}
\usepackage{dsfont}
\usepackage{braket}
\usepackage{array}
\usepackage{subcaption}
\usepackage{tikz}
\usepackage{orcidlink}
\usetikzlibrary{decorations.pathreplacing, decorations.markings, calc, shapes.misc, decorations.pathmorphing, patterns.meta, math, shapes.geometric}
\tikzset{snake it/.style={decorate, decoration=snake}}
\tikzset{cross/.style={cross out, draw=black, minimum size=2*(#1-\pgflinewidth), inner sep=0pt, outer sep=0pt},
cross/.default={1pt}}
\tikzset{
    partial ellipse/.style args={#1:#2:#3}{
        insert path={+ (#1:#3) arc (#1:#2:#3)}
    }
}
\tikzset{
    bcft surface/.style={color=black, fill=black!30, thick},
    bcft propagator/.style={color=black, thick, decorate, decoration={snake, amplitude=1.1pt, segment length=4.5pt}},
    bcft arrow/.style={->, color=black, thick},
    bcft label/.style={color=black, font=\scriptsize},
    bcft insert/.style={cross=3pt, very thick},
    bcft hole/.style={color=black, fill=white, thick}
}

\hypersetup{
    pdfencoding=unicode,
    colorlinks=true,
    urlcolor=Maroon,
    linkcolor=RoyalBlue,
    citecolor=Maroon,
    pdftitle={Liouville theory on arbitrary surfaces and Virasoro crossing kernels},
    pdfauthor={Scott Collier, Lorenz Eberhardt, Victor A. Rodriguez},
    pdfdisplaydoctitle=true,
    pdfstartview=FitH,
    linktocpage=true
}

\newcommand{\ba}{\begin{align}}

\newcommand{\be}{\begin{equation}}
\newcommand{\ee}{\end{equation}}
\def\bd{\begin{tikzpicture}}
\def\ed{\end{tikzpicture}}
\def\ie{\begin{equation}\begin{aligned}}
\def\fe{\end{aligned}\end{equation}}

\DeclareMathOperator\tr{tr}

\newcommand\ex{{\mathrm e}}

\renewcommand\Im{\mathop{\text{Im}}}

\renewcommand\Re{\mathop{\text{Re}}}
\newcommand\Res{\mathop{\text{Res}}}

\renewcommand\d{\text{d}}
\newcommand\half{\frac{1}{2}}

\allowdisplaybreaks[1]

\newcommand\ZZ{\mathbb{Z}}
\newcommand\RR{\mathbb{R}}
\newcommand\NN{\mathbb{N}}

\newcommand{\id}{\mathds{1}}

\usepackage[most]{tcolorbox}
\definecolor{bleudefrance}{rgb}{0.19, 0.55, 0.91}
\definecolor{candyapplered}{rgb}{1.0, 0.03, 0.0}
\definecolor{vert}{rgb}{0.1367 0.543 0.1367}
\definecolor{WilsonRed}{RGB}{255,4,34}

\newcommand{\Vop}[1]{V_{#1}}
\newcommand{\Uop}[1]{U_{#1}}
\newcommand{\Cbulk}[1]{C(#1)}

\newcommand{\psidisk}[2]{\psi_{#1}(#2)}
\newcommand{\Cbdry}[2]{C^{#1}(#2)}
\newcommand{\Bbulkbdy}[3]{B^{#1}(#2;#3)}

\newcommand\mscript[1]{\mbox{\scriptsize\ensuremath{#1}}}
\newcommand{\sbmatrix}[1]{
{\mscript{\arraycolsep=0.3\arraycolsep\ensuremath{\begin{bmatrix}#1\end{bmatrix}}}}}
\newcommand{\Fkernel}[6]{
\mathbb{F}_{#1 #2}\sbmatrix{#4 & #3 \\ #5 & #6}}
\newcommand{\Fkernelnorm}[6]{
\mathsf{F}_{#1 #2}\sbmatrix{#4 & #3 \\ #5 & #6}}
\newcommand{\Skernel}[3]{\mathbb{S}_{#1 #2}[#3]}

\tikzset{
  pics/diske/.style n args={1}{
    code = { %
        \filldraw[color=black, fill=black!30, thick] circle (0.3);
        \node[color=black] at (0,0.5) {\scriptsize ${#1}$};
    }
  }
}
\tikzset{
  pics/disk1/.style n args={1}{
    code = { %
        \filldraw[color=black, fill=black!30, thick] circle (0.3);
        \node[color=black] at (0,0.5) {\scriptsize ${#1}$};
        \draw node[cross=3pt, very thick] {};
    }
  }
}   
\tikzset{
  pics/disk2/.style n args={1}{
    code = { %
        \filldraw[color=black, fill=black!30, thick] circle (0.3);
        \node[color=black] at (0,0.5) {\scriptsize ${#1}$};
        \node[cross=3pt, very thick] at (0.125,0) {};
        \node[cross=3pt, very thick] at (-0.125,0) {};
    }
  }
}
\tikzset{
  pics/cylnn0/.style n args={2}{
    code = { %
        \filldraw[color=black,fill=black!30, thick] circle (0.35);
        \filldraw[color=black, fill=white, thick]  circle (0.17);
        \node[color=black] at (0,0.51) {\scriptsize ${#1}$};
        \node[color=black] at (0,0) {\scriptsize ${#2}$};
    }
  }
}
\tikzset{
  pics/cylnn1/.style n args={2}{
    code = { %
        \filldraw[color=black,fill=black!30, thick] circle (0.35);
        \filldraw[color=black, fill=white, thick] (0.075,0) circle (0.15);
        \node[color=black] at (0,0.51) {\scriptsize ${#1}$};
        \node[color=black] at (0,0) {\scriptsize ${#2}$};
        \node[cross=3pt, very thick] at (-0.225,0) {};
    }
  }
}

\title{Liouville theory on arbitrary surfaces and Virasoro crossing kernels}

\author[1,2]{Scott Collier\,\orcidlink{0000-0002-8647-6653}}\emailAdd{scolli32@syr.edu}
\author[3]{\!\!, Lorenz Eberhardt\,\orcidlink{0000-0003-1912-2211}}\emailAdd{l.eberhardt@uva.nl}
\author[4]{\!\!, Victor A. Rodriguez\,\orcidlink{0000-0002-2980-0621}}\emailAdd{varodriguez@ucsb.edu}

\affiliation[1]{Department of Physics, Syracuse University, Syracuse, NY, 13244, USA}
\affiliation[2]{Institute for Quantum \& Information Sciences, Syracuse University, Syracuse, NY, 13244, USA}
\affiliation[3]{Institute for Theoretical Physics, University of Amsterdam, Amsterdam, 1098XH, NL}
\affiliation[4]{Department of Physics, University of California, Santa Barbara, CA 93106, USA}

\abstract{
We give a systematic treatment of Liouville CFT on arbitrary surfaces, possibly with conformal boundaries or non-orientable, and elucidate the connection between its boundary conformal field theory (BCFT) data and the crossing kernels of Virasoro conformal blocks. 
Expanding correlation functions in conformal blocks associated with the orientation double cover, we explain how a subset of the sewing constraints determines the BCFT data in terms of the bulk data and the disk one-point functions. 
For the FZZT family of conformal boundaries, we show that each elementary piece of BCFT data is then given in terms of a Virasoro crossing kernel. 
This formulation allows us to prove the crossing symmetry of Liouville theory on orientable surfaces with FZZT boundaries, by showing that the remaining sewing constraints are consequences of the Moore--Seiberg consistency conditions obeyed by the kernels. 
We extract the BCFT data for ZZ boundaries from the FZZT crossing equations by taking careful limits of both the crossing kernels and the conformal blocks, obtaining expressions in terms of crossing kernels of degenerate representations. 
Finally, we show that Liouville correlators on surfaces with boundaries and/or crosscaps are naturally computed by Virasoro TQFT partition functions of Wilson line networks in a three-manifold whose boundary is the orientation double cover. 
}

\begin{document}

\maketitle

\makeatletter
\g@addto@macro\bfseries{\boldmath}
\makeatother

\section{Introduction}

Liouville conformal field theory is a central landmark in the space of possible two-dimensional conformal field theories. Our knowledge of the space of 2d CFTs with central charge $c>1$ is remarkably limited, with vanishingly few concrete examples without symmetry enhancements beyond Virasoro.\footnote{As characterized for example by a non-zero gap in the spectrum of twists of Virasoro primary operators above the identity (strictly speaking this is not necessary due to the possibility of accumulation points at zero twist, but it is a useful proxy). See however \cite{Antunes:2022vtb,Antunes:2024mfb,Antunes:2025huk,Antunes:2025erb} for recent work on promising candidate constructions.} For this reason Liouville CFT is perhaps the prototypical example of a conformal field theory with only Virasoro symmetry and central charge $c>1$.\footnote{A new perspective on the space of unitary 2d CFTs with $c>1$ was recently proposed in \cite{Mazac:2026fxu}, which describes such theories as noncommutative spaces with quantum group symmetry. In the Liouville case, the underlying space is the quantum group $\mathrm{SL}^{+}_b(2,\mathbb{R})$ itself, whose harmonic analysis reproduces the spectrum and DOZZ structure constants.} The theory is nevertheless exactly solvable, with structure constants governed by the famous DOZZ formula \cite{Dorn:1994xn,Zamolodchikov:1995aa}, while crossing symmetry of its correlation functions on closed orientable surfaces can be understood entirely in terms of representation theory of the Virasoro algebra through the Virasoro crossing kernels \cite{Ponsot:1999uf,Ponsot:2000mt,Teschner:2001rv,Hadasz:2009sw}.\footnote{The status of Liouville CFT as a two-dimensional quantum field theory has also recently been put on more rigorous mathematical footing. Its path integral has been given a probabilistic construction using Gaussian multiplicative chaos \cite{David:2014aha}, and the resulting correlation functions have been shown to reproduce results obtained from the DOZZ formula \cite{Kupiainen:2017eaw,Guillarmou:2020wbo} and to satisfy Segal's axioms \cite{Guillarmou:2021frk}. Similar results have been extended to Liouville CFT with conformal boundaries \cite{Huang:2018ncv,Remy:2017phd,Remy:2020suk,Ang:2021ird,Ang:2023fky,Guillarmou:2024mwf,Guillarmou:2026pqt}.} Liouville CFT is distinguished by the fact that its spectrum consists exclusively of (a continuum of) scalar Virasoro primary operators; in fact under some assumptions it is believed to be the unique unitary CFT with $c>1$ and primaries of bounded spin \cite{Collier:2017shs}. Similarly to the case of the A-series Virasoro minimal models with $c<1$, this implies that its OPE data are fixed by fundamental objects in Virasoro representation theory \cite{Ribault:2014hia}. Indeed the DOZZ structure constant is, up to operator normalization, given by the vacuum component of the Virasoro fusion kernel \cite{Collier:2019weq,Eberhardt:2023mrq}. For this reason, despite the somewhat privileged status of Liouville theory as a 2d CFT, the DOZZ formula also governs the asymptotics of the OPE data of \emph{generic} compact irrational 2d CFTs with $c>1$ \cite{Collier:2018exn,Collier:2019weq,Kusuki:2018wpa}, a fact that underlies the description of semiclassical AdS$_3$ gravity in terms of an ensemble of CFT data \cite{Chandra:2022bqq}. Moreover Liouville theory is intimately related to Virasoro TQFT \cite{Collier:2023fwi,Collier:2024mgv}, which provides an exact reformulation of AdS$_3$ quantum gravity beyond the semiclassical limit. Liouville theory also furnishes the gravitational sector of the worldsheet construction of solvable models of low-dimensional string theory with matrix integral duals \cite{Ginsparg:1993is,Seiberg:2003nm,Seiberg:2004at,Collier:2023cyw,Collier:2024kmo}, where the analytic control over the worldsheet CFT data facilitates the solubility of the theory.

In many of these applications one is naturally led to consider Liouville theory on more general surfaces, including surfaces with boundaries and non-orientable surfaces. Liouville CFT admits a rich set of conformal boundary conditions. The FZZT boundary conditions \cite{Fateev:2000ik,Teschner:2000md} carry a real parameter $s$ that labels a non-degenerate representation of the Virasoro algebra in the bulk spectrum of the theory, while the ZZ boundary conditions \cite{Zamolodchikov:2001ah} are labeled by degenerate representations $\langle m,n\rangle$ of the Virasoro algebra. In non-critical string theory they represent extended and localized D-branes, respectively \cite{McGreevy:2003kb,Martinec:2003ka,Klebanov:2003km,Seiberg:2003nm}. In these theories, ZZ boundary conditions also underlie the worldsheet description of D-instanton effects \cite{Martinec:2003ka,Alexandrov:2003nn,Kutasov:2004fg,Balthazar:2019rnh,Sen:2020eck,Sen:2021qdk,Eniceicu:2022nay}. Liouville CFT can likewise be formulated on non-orientable surfaces \cite{Hikida:2002bt,Nakayama:2003ep,Gomis:2003vi}. Much of the corresponding BCFT data was determined in the early 2000s \cite{Fateev:2000ik,Teschner:2000md,Zamolodchikov:2001ah,Hosomichi:2001xc,Ponsot:2001ng,Hikida:2002bt,Ponsot:2003ss} (see \cite{Nakayama:2004vk} for a review) through a patchwork of techniques in a variety of conventions, primarily by generalizing Teschner's derivation of the DOZZ formula \cite{Teschner:1995yf}, where crossing symmetry of auxiliary correlators containing a degenerate operator implies difference equations that fix the data up to normalization. The structure constants were obtained one at a time. While the disk one-point function and the boundary three-point function were identified as crossing kernels at the time (in analogy with rational CFT \cite{Runkel:1998he}), the analogous identification of the bulk-to-boundary structure constant occurred much later \cite{Numasawa:2022cni}. Moreover a number of basic results, such as the crossing symmetry of general correlators, as well as the ZZ BCFT data and its relation to the FZZT data, are understood at the level of folklore but to our knowledge have not been systematically derived.

The main purpose of this paper is to give a systematic treatment of Liouville CFT on arbitrary surfaces, possibly with boundaries and possibly non-orientable, and to elucidate the connection between its BCFT data and the crossing kernels of Virasoro conformal blocks. This connection has a number of concrete consequences. It allows us to prove the crossing symmetry of Liouville BCFT with FZZT boundary conditions from the Moore--Seiberg consistency conditions obeyed by the crossing kernels, to extract the ZZ BCFT data from the FZZT crossing equations, and to embed Liouville BCFT (as well as Liouville theory on non-orientable surfaces) in Virasoro TQFT. We now describe these results in turn.

\paragraph{Systematics of 2d CFT on arbitrary surfaces.}
Our analysis builds on a uniform description of two-dimensional CFT on general surfaces (possibly with boundaries and/or non-orientable) in terms of conformal blocks on the orientation double cover. To a surface $\Sigma$ we associate its double cover $\widehat{\Sigma}$, a closed oriented surface equipped with an orientation-reversing involution $\Phi$ such that $\Sigma = \widehat{\Sigma}/\Phi$. Correlation functions on $\Sigma$ then correspond to linear combinations of holomorphic Virasoro conformal blocks on the double cover $\widehat{\Sigma}$, which is the familiar doubling trick that accounts for the fact that in the presence of boundaries and/or crosscaps, the holomorphic and anti-holomorphic components of the stress tensor are no longer independent. Different choices of channel amount to $\Phi$-invariant pair-of-pants decompositions of $\widehat{\Sigma}$, and the coefficients of the conformal blocks correspond to products of BCFT data associated with each fundamental building block of the decomposition: bulk structure constants for pairs of pants exchanged by $\Phi$, disk one-point functions and crosscap normalizations for cuffs mapped to themselves under $\Phi$, and bulk-to-boundary and boundary structure constants for pairs of pants mapped to themselves. Crossing symmetry is the statement that arbitrary correlation functions are independent of the choice of channel, and it is believed to follow from crossing symmetry of a finite list of basic correlators (``sewing constraints'') \cite{Sonoda:1988mf,Sonoda:1988fq,Moore:1988qv,Moore:1988uz,LegoTeichmuller,Cardy:1991tv,Lewellen:1991tb,Fioravanti:1993hf}, as has been proven for RCFT on orientable surfaces \cite{Kong:2009inh,Kong:2013gca}. Since $\Phi$ reverses orientation, it acts anti-linearly on the space of conformal blocks, and the reality of the BCFT data is the statement that the correlation function is invariant under this action. We will see that keeping track of this requires some care with the phases of the conformal blocks.

\paragraph{Liouville CFT on arbitrary surfaces and Virasoro crossing kernels.}
Our starting point is the observation that, given the bulk CFT data, the complete BCFT data are determined entirely by the disk bulk one-point functions by successively solving the sewing constraints. Each step amounts to using crossing kernels to expand both sides of a crossing equation in the same channel and comparing the coefficients of the conformal blocks (using linear independence of the conformal blocks), in the spirit of \cite{Cardy:1989ir,Cardy:1991tv,Runkel:1998he}. In Liouville theory the decomposition in each channel is continuous, and each step can be solved in closed form in terms of the Virasoro fusion and modular kernels. A further helpful simplification is that the FZZT boundary condition is itself labeled by a non-degenerate Virasoro representation: the FZZT parameter $s$ enters the wavefunction exactly as a Liouville momentum labeling a boundary primary, $\psi_s(P)=\mathbb{S}_{sP}[\id]/\mathbb{S}_{\id P}[\id]$, so that the FZZT boundary states are of Cardy type. Recall that the Liouville momenta $P$ label the conformal weights of primary operators via $h = \frac{c-1}{24}+P^2$.\footnote{In the following we will frequently abbreviate $h_i\equiv h_{P_i}$.} This strategy yields the following uniform description of the FZZT BCFT data in terms of Virasoro crossing kernels\footnote{The recent work \cite{Betzios:2026zxj} also expresses the FZZT BCFT data at $c\geq25$ in terms of Virasoro crossing kernels in the same normalization convention as ours, in addition to studying FZZT-type boundary conditions at $c\leq1$.}
\begin{subequations}\label{eq:intro FZZT data}
\begin{align}
    \psidisk{s}{P} &= \frac{\mathbb{S}_{sP}[\id]}{\rho(P)}\,,\\
    \Bbulkbdy{s}{P}{P_0} &= \frac{\ex^{-\frac{\pi i}{2}h_0}\mathbb{S}_{sP}[P_0]}{\rho(P)}\,,\\
    \Cbdry{s_1 s_2 s_3}{P_1,P_2,P_3} &= \frac{1}{\rho(P_3)C(s_1,s_2,P_3)}\Fkernel{s_3}{P_3}{P_2}{P_1}{s_2}{s_1}\,,
\end{align}
\end{subequations}
for the disk one-point function, the bulk-to-boundary two-point function and the boundary three-point function respectively. Above, all Liouville momenta refer to boundary primaries except for the undecorated $P$ which labels a bulk primary and the $s_i$ which label FZZT boundary conditions. The boundary operators are normalized such that the integration measure on the strip with FZZT boundary conditions $s$ and $s'$ is $\mu_{ss'}(P)=\rho(P)C(P,s,s')$. Here $\rho(P)=\mathbb{S}_{\id P}[\mathds{1}]$ and $C(P_1,P_2,P_3)$ are respectively the bulk integration measure (inverse two-point function) and the (suitably normalized) DOZZ structure constant. Each elementary piece of BCFT data is expressed in terms of Virasoro crossing kernels: $\mathbb{S}$ is the modular S-matrix that describes the behavior of one-point blocks on the torus under the modular S-transformation, and $\mathbb{F}$ is the fusion kernel that expresses sphere four-point blocks in a complete basis of blocks in the dual channel under crossing. Analogous statements are well-known for rational conformal field theories \cite{Cardy:1989ir,Cardy:1991tv,Runkel:1998he,Behrend:1999bn,Felder:1999mq,Fuchs:2004xi}, and versions of the formulas in \eqref{eq:intro FZZT data} have appeared in the Liouville literature (in perhaps less transparent conventions). We emphasize that here they are derived uniformly from the wavefunction and the sewing constraints.

\paragraph{Crossing symmetry from Moore--Seiberg consistency conditions.}
Once the BCFT data are written in terms of crossing kernels as in \eqref{eq:intro FZZT data}, the remaining sewing constraints \cite{Lewellen:1991tb,Fioravanti:1993hf} become identities among the kernels.
For orientable surfaces with FZZT boundaries, the elementary boundary sewing conditions involve four correlators: the disk correlator with four boundary punctures, the disk correlator with one bulk and two boundary punctures, the disk correlator with two bulk punctures and one boundary puncture, and the annulus correlator with one boundary puncture on each boundary.
In section \ref{sec:FZZT bootstrap}, we show that their crossing conditions reduce to the known Moore--Seiberg consistency conditions for the non-degenerate Virasoro fusion and modular kernels.
Assuming completeness of these sewing conditions, these checks together with the bulk consistency conditions establish consistency on arbitrary orientable surfaces with FZZT boundaries.

For non-orientable surfaces there are three additional elementary sewing constraints \cite{Fioravanti:1993hf}: the Klein bottle with one bulk puncture, the M\"obius strip with one boundary puncture, and the two-point function on $\mathbb{RP}^2$. The M\"obius strip partition function (a special case of the second constraint with the identity operator on the boundary) fixes the crosscap wavefunction (the $\mathbb{RP}^2$ one-point function) to be $\Gamma(P)/\rho(P)$, where $\Gamma$ is the following modular crossing kernel \cite{Bianchi:1990yu,Pradisi:1995qy,Hikida:2002bt}
\begin{equation}\label{eq:Gamma definition}
    \Gamma(P)=(\mathbb{T}^{\frac{1}{2}}\mathbb{S}\mathbb{T}^2\mathbb{S}\mathbb{T}^{\frac{1}{2}})_{\id P}\,.
\end{equation}
The $\mathbb{RP}^2$ two-point function involves only $\Gamma$ and the DOZZ structure constants, and its crossing symmetry amounts to a single integral identity \eqref{eq:crosscap crossing identity} obeyed by the fusion kernel. We prove this identity in appendix \ref{app:crosscap crossing} directly from the Moore--Seiberg consistency conditions. To our knowledge the literature was previously missing such a direct proof. This identity was discussed at the RCFT level in \cite{Fioravanti:1993hf}, and for generic CFTs with $c>1$ in terms of the Ponsot-Teschner kernel in \cite{Tsiares:2020ewp}. The remaining two constraints, the M\"obius strip with one boundary puncture and the Klein bottle with one bulk puncture, are discussed in section~\ref{subsec:VTQFT nonorientable}, where we use Virasoro TQFT to rephrase them as integral identities among crossing kernels, \eqref{eq:Moebius crossing identity} and \eqref{eq:Klein crossing identity}. Both follow from the Moore--Seiberg consistency conditions, although we do not spell out the details of the derivations.

\paragraph{ZZ boundary conditions from FZZT.}
The ZZ boundary conditions are labeled by degenerate Virasoro representations, and their BCFT data can be obtained by taking suitable degenerate limits of the FZZT data.
The simplest example is the relation between their boundary states, or equivalently their disk bulk one-point functions \cite{Martinec:2003ka}:
\begin{equation}\label{eq:intro ZZ wavefunction}
\psi_{\langle m,n\rangle}(P) = \psi_{s=\frac{i}{2}(mb+nb^{-1})}(P) - \psi_{s=\frac{i}{2}(mb-nb^{-1})}(P) \,,
\end{equation}
where $m,n\in\mathbb{Z}_{\geq 1}$.
This difference implements the subtraction of null descendants in the corresponding degenerate Virasoro representation. 

For the remaining structure constants, the continuation is more subtle and cannot be implemented by the same simple kind of subtraction.
We instead take careful degenerate limits of the FZZT crossing equations.
As the FZZT parameters are continued to degenerate values, poles in the structure constants and OPE measures entering the conformal block decomposition cross the contours of integration over intermediate boundary momenta.
The residues picked up in this continuation give rise to the finite ZZ boundary spectrum, while the remaining contributions from the continuum integrals cancel.
In the corresponding degenerate limits of the conformal blocks, the null descendants decouple. 

Despite these subtle limiting procedures, the resulting ZZ structure constants take the same form as their FZZT counterparts, but with the corresponding \emph{degenerate} crossing kernels. 
For convenience we use lower-case variables $p=-iP$ and $u=-is$ for momenta and boundary labels. 
Denoting degenerate boundary momenta by $\mathfrak{p}$ and ZZ boundary parameters by $\mathfrak{u}$, both taking values $(mb + nb^{-1})/2$, we obtain%
\begin{subequations}\label{eq:intro ZZ data}
\begin{align}
\psi_{\mathfrak{u}}(p)
&=\frac{\mathbb{S}_{\mathfrak{u}p}[\id]}{\rho(p)} \,,
\\
B^{\mathfrak{u}}(p;\mathfrak{p}')
&=\frac{\ex^{-\frac{\pi i}{2} h_{\mathfrak{p}'}}\,\mathbb{S}_{\mathfrak{u}p}[\mathfrak{p}']}{\rho(p)} \,,
\\
C^{\mathfrak{u}_1\mathfrak{u}_2\mathfrak{u}_3}(\mathfrak{p}_1,\mathfrak{p}_2,\mathfrak{p}_3)
&=
\frac{1}{\rho(\mathfrak{p}_3)C(\mathfrak{u}_1,\mathfrak{u}_2,\mathfrak{p}_3)}\Fkernel{\mathfrak{u}_3}{\mathfrak{p}_3}{\mathfrak{p}_2}{\mathfrak{p}_1}{\mathfrak{u}_2}{\mathfrak{u}_1}\,.
\end{align}
\end{subequations}
The boundary operators are normalized such that the discrete OPE measure is $\mu_{\mathfrak{u}\mathfrak{u}'}(\mathfrak{p})=\rho(\mathfrak{p})C(\mathfrak{u},\mathfrak{u}',\mathfrak{p})$, with sums (instead of integrals) over the representations allowed by the degenerate fusion rules.
Here $\rho(\mathfrak{p})$ is the bulk measure at degenerate momenta, and $C(\mathfrak{p}_1,\mathfrak{p}_2,\mathfrak{p}_3)$ with degenerate arguments is the degenerate structure constant obtained from residues of the DOZZ formula (defined in \eqref{eq:degenerate structure constant}).
The degenerate labels of the kernels $\mathbb{S}$ and $\mathbb{F}$ refer to irreducible degenerate Virasoro representations with null descendants removed, while the bulk momentum $p$ is still non-degenerate.
Furthermore, these structure constants can be reduced to expressions in terms of ordinary gamma and trigonometric functions. 

Consistency of the ZZ data on arbitrary surfaces then reduces to the extension of crossing symmetry of conformal blocks with continuum and/or degenerate labels. We expect this to follow from particular degenerations of the usual statement of crossing symmetry, together with a number of `continuum cancellation identities' that we shall discuss.

\paragraph{Liouville BCFT from Virasoro TQFT.}
Finally, we show that correlation functions of Liouville theory on arbitrary surfaces with FZZT boundaries and crosscaps can be very naturally embedded in Virasoro TQFT as partition functions of networks of Wilson lines. 
The relevant three-manifold $M_\Sigma$ is a quotient of the Euclidean wormhole of the double cover, $\widehat{\Sigma}\times[0,1]$, by an orientation-preserving involution. This is the Virasoro analogue of the ``connecting three-manifold'' that underlies the TQFT construction of correlators in rational CFT \cite{Horava:1990ee,Felder:1999cv,Felder:1999mq,Fuchs:2002cm,Fuchs:2003id,Fuchs:2004xi,Fjelstad:2005ua}. The BCFT surface $\Sigma$ is embedded in the bulk of the three-manifold $M_\Sigma$ whose boundary is the double cover $\widehat{\Sigma}$, and so its VTQFT partition function is automatically a state in the conformal block Hilbert space associated with the double cover $\widehat{\Sigma}$ (and thus the doubling trick is implemented by construction). FZZT boundaries become Wilson loops along $\partial\Sigma$ carrying the FZZT parameter as their Liouville momentum, bulk operators become Wilson lines that pierce $\Sigma$, and boundary operators become Wilson lines that end on trivalent junctions on the FZZT loops. The basic BCFT data \eqref{eq:intro FZZT data} are computed by elementary Wilson line networks. This language makes the crossing kernel nature of the BCFT data most transparent. Crossing symmetry of the resulting correlators then follows automatically from topological invariance of the VTQFT partition function, and reality of the BCFT data follows from amphichirality of the three-manifold once the framing of the Wilson lines is chosen appropriately. For non-orientable surfaces $M_\Sigma$ is a ``twisted $I$-bundle'' (see \cite{Yin:2007at,Collier:2024mgv,Belin:2026pko} for previous discussions of twisted $I$-bundles in the 3d gravity literature), and each crosscap is implemented by a Dehn filling on the curve that would otherwise host an FZZT loop, which reproduces the crosscap wavefunction \cite{Hikida:2002bt}.

\paragraph{Outline.}
The rest of this paper is organized as follows. In section \ref{sec:general surfaces} we review the formulation of 2d CFT on arbitrary surfaces, emphasizing the uniform description of correlation functions in terms of conformal blocks on the orientation double cover. We also recall the finite list of sewing constraints that is expected to guarantee crossing symmetry of correlators on arbitrary surfaces. In section \ref{sec:Liouville BCFT bootstrap} we explain how the disk one-point functions together with the bulk data determine the complete BCFT data through a subset of the sewing constraints. We then implement this procedure for the FZZT boundary conditions, which yields the crossing kernel expressions \eqref{eq:intro FZZT data}. We then verify the remaining sewing constraints for orientable surfaces using the Moore--Seiberg consistency conditions and determine the crosscap wavefunction. In section \ref{sec:ZZ from FZZT BCFT} we extract the BCFT data of the ZZ boundary conditions by degenerating various FZZT crossing equations. In section \ref{sec:VTQFT} we show that Liouville correlators on arbitrary surfaces are computed by Virasoro TQFT partition functions of Wilson line networks, starting with disk correlators and then constructing the connecting three-manifold for more general surfaces with boundaries. We then extend the construction to non-orientable surfaces by showing that crosscaps are implemented by Dehn fillings of the Wilson line network. Several appendices collect more technical material and various derivations.

\section{2d CFT on general surfaces}\label{sec:general surfaces}
We will start by giving a general overview of formulating 2d CFTs on arbitrary 2d surfaces, possibly with boundary and possibly unoriented, see \cite{Cardy:1991tv,Lewellen:1991tb,Fioravanti:1993hf, Witten:2013pra,Fuchs:2002cm, Fuchs:2003id, Stanev:2001na,Angelantonj:2002ct,Blumenhagen:2009zz,Recknagel:2013uja} for related treatments. Our presentation emphasizes the uniform description in terms of conformal blocks on the double cover and we hope that this section can be useful independently of the main purpose of this paper.

\subsection{Conformal blocks and the double cover}
\label{subsec:conformal blocks and the double cover}
2d CFT correlation functions can be expanded in terms of conformal blocks. Conformal blocks are the basic solutions of the Virasoro Ward identities of the stress tensor $T$ and $\bar{T}$.

\paragraph{Closed surfaces.} This statement is most familiar for closed and orientable surfaces $\Sigma$ for which the two components $T$ and $\bar{T}$ do not mix and the Virasoro Ward identities for left- and right-movers are independent. Factorization of CFT correlation functions implies that we can express a general correlation function via conformal block expansion as follows. First choose a pair-of-pants decomposition of the surface. For each internal cuff, sum over the full set of primary operators in the CFT and for each pair of pants, include a three-point function $C_{ijk}$. We have the general formula for correlators of primary operators
\be 
\langle \mathcal{O}_1 \cdots \mathcal{O}_n \rangle= \sum_{\mathcal{O}_{1'},\dots,\mathcal{O}_{(3g-3+n)'}} \prod_{\text{pair of pants }(i,j,k)} C_{ijk} \ \times \ |\mathcal{F}|^2\,. \label{eq:closed surface conformal block expansion}
\ee
Here $i,j,k,\dots \in \{1,\dots,n,1',\dots,(3g-3+n)'\}$. We denoted internal operators by a prime. We assumed the operators to be unit normalized, otherwise every internal cuff also includes the inverse of the two-point function normalization. We also assumed a discrete spectrum. For a continuous spectrum, the sum over primary operators is replaced by an integral.
$\mathcal{F}$ and $\bar{\mathcal{F}}$ are the left- and right-moving conformal blocks. They depend on the chosen pair-of-pants decomposition, the external and internal conformal weights, the central charge as well as the moduli. To keep track of this data, it is useful to introduce a graphical notation as was also done e.g.\ in \cite{Eberhardt:2023mrq,Collier:2023fwi}. For example, we denote a conformal block at genus 1 with two external operators as
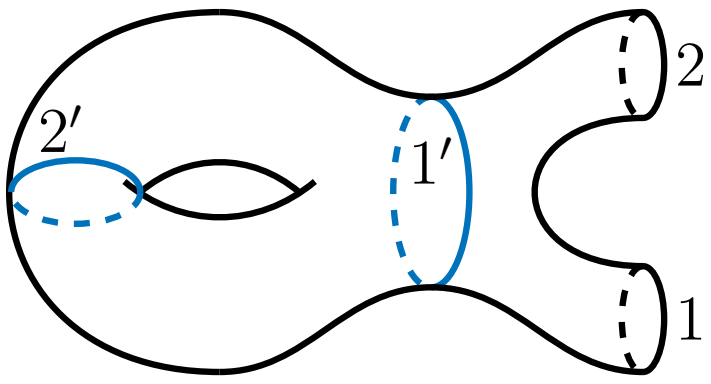
\be 
\begin{tikzpicture}[baseline={([yshift=-.5ex]current bounding box.center)}]
        \begin{scope}[xscale=.7, yscale=.7]
                    \draw[very thick, out=180, in=180, looseness=2] (-2,1.7) to (-2,-1.7);
                    \draw[very thick, bend right=40] (-2.9,0.1) to (-1.1,.1);
        		    \draw[very thick, bend left=40] (-2.75,0) to (-1.25,0);
        			\begin{scope}[shift={(2,1.2)}, xscale=.4]
            			\draw[very thick] (0,-.5) arc (-90:90:.5);
            			\draw[very thick, dashed] (0,.5) arc (90:270:.5);
        			\end{scope}
        			\begin{scope}[shift={(2,-1.2)}, xscale=.4]
            			\draw[very thick] (0,-.5) arc (-90:90:.5);
            			\draw[very thick, dashed] (0,.5) arc (90:270:.5);
        			\end{scope}
        			\begin{scope}[xscale=.4]
            			\draw[very thick, RoyalBlue] (0,-.9) arc (-90:90:.9);
            			\draw[very thick, dashed, RoyalBlue] (0,.9) arc (90:270:.9);
        			\end{scope}
                    \draw[very thick, RoyalBlue] (-2.75,0) arc (0:180:.61 and .3);
                    \draw[very thick, dashed, RoyalBlue] (-2.75,0) arc (0:-180:.61 and .3);
        			\draw[very thick, out=0, in=180] (-2,1.7) to (0,.9) to (2,1.7);
        			\draw[very thick, out=0, in=180] (-2,-1.7) to (0,-.9) to (2,-1.7);
        			\draw[very thick, out=180, in=180, looseness=2.5] (2,-.7) to (2,.7);
           \node at (2.45,-1.2) {$1$};
           \node at (2.45,1.2) {$2$};
           \node at (0,.3) {$1'$};
           \node at (-3.5,.6) {$2'$};
		\end{scope}
   \end{tikzpicture}\ .
\ee
Here, the blue lines cut the surface into pairs of pants.\footnote{To fully specify the braiding phases of the block, one also has to specify a dual network. This will not be necessary for our purposes as these phases cancel as long as spins are integer-valued in \eqref{eq:closed surface conformal block expansion}.} Therefore, the genus 1 two-point function can be expressed as
\be 
 \langle \mathcal{O}_1 \mathcal{O}_2 \rangle_{\Sigma_1} = \sum_{\mathcal{O}_{1'},\mathcal{O}_{2'}} C_{121'}C_{1'2'2'}\left|
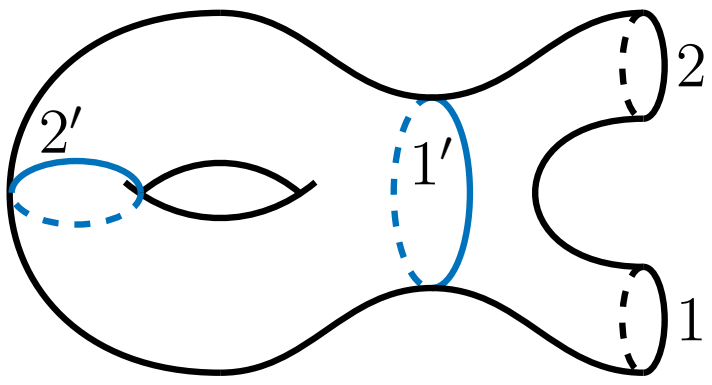
\begin{tikzpicture}[baseline={([yshift=-.5ex]current bounding box.center)}]
        \begin{scope}[xscale=.7, yscale=.7]
                    \draw[very thick, out=180, in=180, looseness=2] (-2,1.7) to (-2,-1.7);
                    \draw[very thick, bend right=40] (-2.9,0.1) to (-1.1,.1);
        		    \draw[very thick, bend left=40] (-2.75,0) to (-1.25,0);
        			\begin{scope}[shift={(2,1.2)}, xscale=.4]
            			\draw[very thick] (0,-.5) arc (-90:90:.5);
            			\draw[very thick, dashed] (0,.5) arc (90:270:.5);
        			\end{scope}
        			\begin{scope}[shift={(2,-1.2)}, xscale=.4]
            			\draw[very thick] (0,-.5) arc (-90:90:.5);
            			\draw[very thick, dashed] (0,.5) arc (90:270:.5);
        			\end{scope}
        			\begin{scope}[xscale=.4]
            			\draw[very thick, RoyalBlue] (0,-.9) arc (-90:90:.9);
            			\draw[very thick, dashed, RoyalBlue] (0,.9) arc (90:270:.9);
        			\end{scope}
                    \draw[very thick, RoyalBlue] (-2.75,0) arc (0:180:.61 and .3);
                    \draw[very thick, dashed, RoyalBlue] (-2.75,0) arc (0:-180:.61 and .3);
        			\draw[very thick, out=0, in=180] (-2,1.7) to (0,.9) to (2,1.7);
        			\draw[very thick, out=0, in=180] (-2,-1.7) to (0,-.9) to (2,-1.7);
        			\draw[very thick, out=180, in=180, looseness=2.5] (2,-.7) to (2,.7);
           \node at (2.45,-1.2) {$1$};
           \node at (2.45,1.2) {$2$};
           \node at (0,.3) {$1'$};
           \node at (-3.5,.6) {$2'$};
		\end{scope}
   \end{tikzpicture} \right|^2\,. \label{eq:g=1, n=2 conformal block expansion}
\ee
\paragraph{Conformal blocks on the double cover.} When the surface under consideration is not closed and orientable, $T$ and $\bar{T}$ mix. For a surface with boundary, this is because conformal boundary conditions require $T_{nt}=0$ at the boundary, with $n$ and $t$ the normal and tangential directions. In local coordinates in which the boundary is the real axis, this reads $T(z)=\bar{T}(\bar{z})$ for $z \in \RR$, i.e.\ it glues $T$ and $\bar{T}$ together at the boundary \cite{Cardy:1984bb}. A non-orientable surface does not admit a complex structure and the distinction between $T$ and $\bar{T}$ is only locally defined. There is a simple trick based on the `mirror charge' to think about the Ward identities in both these cases.

To any surface $\Sigma$ we can always associate the orientation double cover $\widehat{\Sigma}$. In the presence of boundaries, we additionally glue the two sheets along $\partial\Sigma$ (this is also known as the Schottky double  \cite{Schiffer:1954,Alling:1971}). $\widehat{\Sigma}$ is an orientable closed surface with a map $\pi:\widehat{\Sigma} \to \Sigma$ that is 2-to-1 away from $\partial \Sigma$. If $\Sigma$ was already closed and orientable, $\widehat{\Sigma}$ is disconnected and equals $\Sigma \sqcup \overline{\Sigma}$ with the bar denoting orientation reversal corresponding to the two possible orientations on $\Sigma$. Otherwise $\widehat{\Sigma}$ is connected. Switching the roles of the two orientations implies that there is an orientation-reversing involution $\Phi: \widehat{\Sigma} \to \widehat{\Sigma}$ (the deck transformation of the covering map, extended to fix $\partial \Sigma$ pointwise) such that $\Sigma=\widehat{\Sigma}/\{z \sim \Phi(z)\}$. The conformal structure of $\Sigma$ lifts to a complex structure on $\widehat{\Sigma}$ for which $\Phi$ is antiholomorphic.

The construction of $\widehat{\Sigma}$ is a version of the `mirror charge' that is commonly employed e.g.\ in electrostatics.
To develop some intuition, let us see what $\widehat{\Sigma}$ looks like in the presence of a boundary or a crosscap.\footnote{A crosscap is a way to construct a non-orientable surface. It can be constructed by carving a hole into the surface and identifying antipodal points on the resulting boundary. We will follow the standard practice of denoting such a crosscap as a circle with a cross inside.}
For a boundary, the surfaces $\Sigma$ and $\widehat{\Sigma}$ can be taken to locally look like
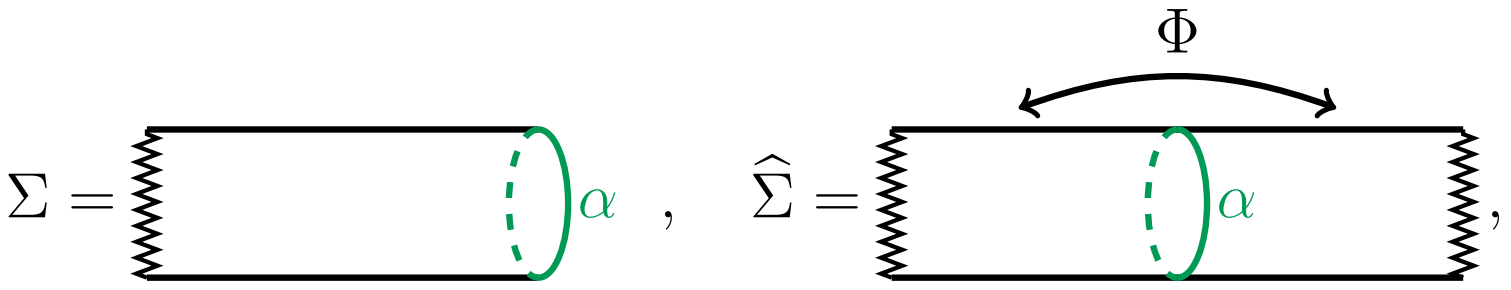
\be 
\Sigma=\begin{tikzpicture}[baseline={([yshift=-.5ex]0,0)}]
    \begin{scope}[xscale=.7, yscale=.7]
        \draw[very thick] (-2,.7) -- (1.7,.7);
        \draw[very thick] (-2,-.7) -- (1.7,-.7);
        \begin{scope}[shift={(1.7,0)}, xscale=.4]
            \draw[very thick, ForestGreen] (0,-.7) arc (-90:90:.7);
            \draw[very thick, dashed, ForestGreen] (0,.7) arc (90:270:.7);
            \node[ForestGreen] at (1.4,0) {$\alpha$};
        \end{scope}
        \draw[thick, decorate, decoration={zigzag, segment length=3pt, amplitude=2pt}]
            (-2,-.7) -- (-2,.7);
    \end{scope}
\end{tikzpicture}\ , \quad 
\widehat{\Sigma}=
\begin{tikzpicture}[baseline={([yshift=-.5ex]0,0)}]
    \begin{scope}[xscale=.7, yscale=.7]
        \draw[very thick] (-2.7,.7) -- (2.7,.7);
        \draw[very thick] (-2.7,-.7) -- (2.7,-.7);
        \begin{scope}[xscale=.4]
            \draw[very thick, ForestGreen] (0,-.7) arc (-90:90:.7);
            \draw[very thick, dashed, ForestGreen] (0,.7) arc (90:270:.7);
            \node[ForestGreen] at (1.4,0) {$\alpha$};
        \end{scope}
        \draw[thick, decorate, decoration={zigzag, segment length=3pt, amplitude=2pt}]
            (-2.7,-.7) -- (-2.7,.7);
        \draw[thick, decorate, decoration={zigzag, segment length=3pt, amplitude=2pt}]
            (2.7,-.7) -- (2.7,.7);
        \draw[very thick, <->, bend left=20] (-1.5,.9) to node[above] {$\Phi$} (1.5,.9);
    \end{scope}
\end{tikzpicture}\,, \label{eq:boundary Sigma widehat Sigma uplift}
\ee
i.e.\ $\Phi$ reflects along the cylinder and has the boundary as its fixed-point set. Here, the jagged line represents the remainder of the surface. We draw a boundary as a green curve to distinguish it from a puncture of a local vertex operator. The label $\alpha$ is not geometric and labels the boundary condition and will be discussed further. 

For a crosscap, it locally looks like
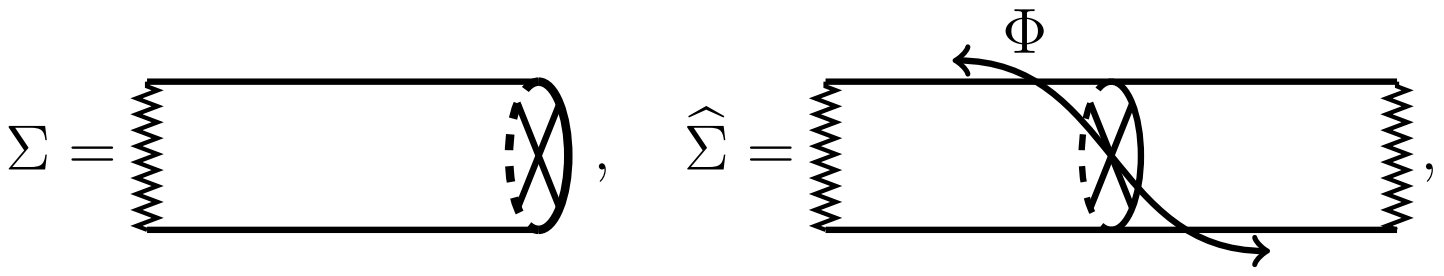
\be 
\Sigma=\begin{tikzpicture}[baseline={([yshift=-.5ex]0,0)}]
    \begin{scope}[xscale=.7, yscale=.7]
        \draw[very thick] (-2,.7) -- (1.7,.7);
        \draw[very thick] (-2,-.7) -- (1.7,-.7);
        \begin{scope}[shift={(1.7,0)}, xscale=.4]
            \draw[ultra thick] (0,-.7) arc (-90:90:.7);
            \draw[ultra thick, dashed] (0,.7) arc (90:270:.7);
            \draw[very thick] (-.5,-.5) -- (.5,.5);
            \draw[very thick] (-.5,.5) -- (.5,-.5);
        \end{scope}
        \draw[thick, decorate, decoration={zigzag, segment length=3pt, amplitude=2pt}]
            (-2,-.7) -- (-2,.7);
    \end{scope}
\end{tikzpicture}\ , \quad 
\widehat{\Sigma}=
\begin{tikzpicture}[baseline={([yshift=-.5ex]0,0)}]
    \begin{scope}[xscale=.7, yscale=.7]
        \draw[very thick] (-2.7,.7) -- (2.7,.7);
        \draw[very thick] (-2.7,-.7) -- (2.7,-.7);
        \begin{scope}[xscale=.4]
            \draw[very thick] (0,-.7) arc (-90:90:.7);
            \draw[very thick, dashed] (0,.7) arc (90:270:.7);
            \draw[very thick] (-.5,-.5) -- (.5,.5);
            \draw[very thick] (-.5,.5) -- (.5,-.5);
        \end{scope}
        \draw[thick, decorate, decoration={zigzag, segment length=3pt, amplitude=2pt}]
            (-2.7,-.7) -- (-2.7,.7);
        \draw[thick, decorate, decoration={zigzag, segment length=3pt, amplitude=2pt}]
            (2.7,-.7) -- (2.7,.7);
        \draw[very thick, <->] (-1.5,.9) .. controls (0,.9) and (0,-.9) .. (1.5,-.9)
            node[pos=0.18, above] {$\Phi$};
    \end{scope}
\end{tikzpicture}\,, \label{eq:crosscap Sigma widehat Sigma uplift}
\ee
i.e.\ $\Phi$ reflects along the cylinder and rotates by 180 degrees and has no fixed points. We continue to put the cross in the doubled surface to remind ourselves that the cuff originates from a crosscap. This shows how to construct $\widehat{\Sigma}$ from $\Sigma$ given as a surface with a number of handles, boundaries and crosscaps. First remove the crosscaps so that the surface becomes orientable. Then take two copies of the resulting surface with opposite orientations. Glue them together along the boundaries, and along the boundaries of the removed crosscaps with a half twist (i.e.\ via the antipodal map). For example, for a genus 1 surface with one puncture, one boundary and one crosscap,
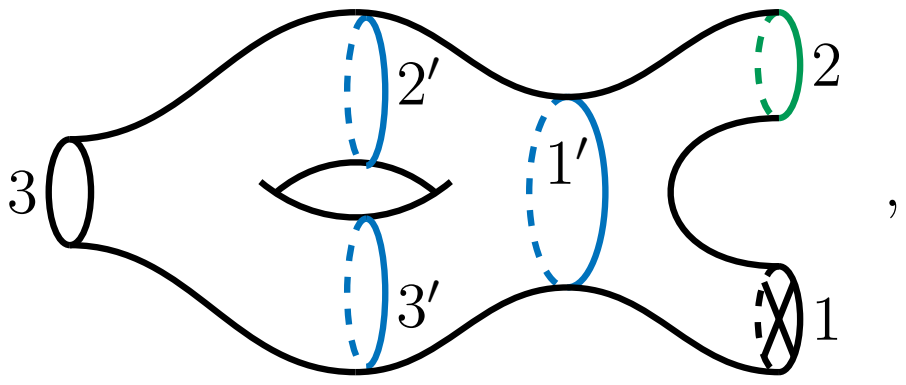
\be 
\begin{tikzpicture}[baseline={([yshift=-.5ex]current bounding box.center)}]
    \begin{scope}[xscale=.7, yscale=.7]
        \draw[very thick, out=180, in=0] (-2,1.7) to (-4.7,0.5);
        \draw[very thick, out=180, in=0] (-2,-1.7) to (-4.7,-0.5);

        \draw[very thick, bend right=40] (-2.9,0.1) to (-1.1,.1);
        \draw[very thick, bend left=40] (-2.75,0) to (-1.25,0);

        \begin{scope}[shift={(-4.7,0)}, xscale=.4]
            \draw[very thick] (0,0.5) arc (90:270:.5);
            \draw[very thick] (0,-0.5) arc (-90:90:.5);
        \end{scope}

        \draw[very thick, RoyalBlue, dashed] (-1.9,1.65) arc (90:270:.18 and .7);
        \draw[very thick, RoyalBlue] (-1.9,.25) arc (-90:90:.18 and .7);

        \draw[very thick, RoyalBlue, dashed] (-1.9,-.25) arc (90:270:.18 and .7);
        \draw[very thick, RoyalBlue] (-1.9,-1.65) arc (-90:90:.18 and .7);

        \begin{scope}[shift={(2,-1.2)}, xscale=.4]
            \draw[very thick] (0,-.5) arc (-90:90:.5);
            \draw[very thick, dashed] (0,.5) arc (90:270:.5);
            \draw[very thick] (-.35,-.35) -- (.35,.35);
            \draw[very thick] (-.35,.35) -- (.35,-.35);
        \end{scope}

        \begin{scope}[shift={(2,1.2)}, xscale=.4]
            \draw[very thick, ForestGreen] (0,-.5) arc (-90:90:.5);
            \draw[very thick, dashed, ForestGreen] (0,.5) arc (90:270:.5);
        \end{scope}

        \begin{scope}[xscale=.4]
            \draw[very thick, RoyalBlue] (0,-.9) arc (-90:90:.9);
            \draw[very thick, dashed, RoyalBlue] (0,.9) arc (90:270:.9);
        \end{scope}

        \draw[very thick, out=0, in=180] (-2,1.7) to (0,.9) to (2,1.7);
        \draw[very thick, out=0, in=180] (-2,-1.7) to (0,-.9) to (2,-1.7);
        \draw[very thick, out=180, in=180, looseness=2.5] (2,-.7) to (2,.7);

        \node at (2.45,-1.2) {$1$};
        \node at (2.45,1.2) {$2$};
        \node at (-5.15,0) {$3$};
        \node at (0,.3) {$1'$};
        \node at (-1.4,1.05) {$2'$};
        \node at (-1.4,-1.05) {$3'$};
    \end{scope}
\end{tikzpicture}\ , \label{eq:g=1, n=1, b=1, c=1}
\ee
its double cover is depicted as
\be 
\widehat{\Sigma}=
\begin{tikzpicture}[baseline={([yshift=-3.75ex]current bounding box.center)}]
    \begin{scope}[xscale=.7, yscale=.7]
        \draw[very thick, out=180, in=0] (-2,1.7) to (-4.7,0.5);
        \draw[very thick, out=180, in=0] (-2,-1.7) to (-4.7,-0.5);
        \draw[very thick, bend right=40] (-2.9,0.1) to (-1.1,.1);
        \draw[very thick, bend left=40] (-2.75,0) to (-1.25,0);
        \begin{scope}[shift={(-4.7,0)}, xscale=.4]
            \draw[very thick] (0,0.5) arc (90:270:.5);
            \draw[very thick] (0,-0.5) arc (-90:90:.5);
        \end{scope}
        \draw[very thick, RoyalBlue, dashed] (-1.9,1.65) arc (90:270:.18 and .7);
        \draw[very thick, RoyalBlue] (-1.9,.25) arc (-90:90:.18 and .7);
        \draw[very thick, RoyalBlue, dashed] (-1.9,-.25) arc (90:270:.18 and .7);
        \draw[very thick, RoyalBlue] (-1.9,-1.65) arc (-90:90:.18 and .7);
        \draw[very thick, ForestGreen] (2,.25) arc (-90:90:.18 and .7);
        \draw[very thick, dashed, ForestGreen] (2,1.65) arc (90:270:.18 and .7);

        \draw[very thick] (2,-1.65) arc (-90:90:.18 and .7);
        \draw[very thick, dashed] (2,-.25) arc (90:270:.18 and .7);
        \draw[very thick] (1.9,-.4) to (2.1,-1.5);
        \draw[very thick] (2.1,-.4) to (1.9,-1.5);
        \begin{scope}[xscale=.4]
            \draw[very thick, RoyalBlue] (0,-.9) arc (-90:90:.9);
            \draw[very thick, dashed, RoyalBlue] (0,.9) arc (90:270:.9);
        \end{scope}
        \draw[very thick, out=0, in=180] (-2,1.7) to (0,.9) to (2,1.7);
        \draw[very thick, out=0, in=180] (-2,-1.7) to (0,-.9) to (2,-1.7);

        \begin{scope}[shift={(-6,0)}]
        \draw[very thick, out=0, in=180]   (12,1.7) to (14.7,0.5);
        \draw[very thick, out=0, in=180]   (12,-1.7) to (14.7,-0.5);
        \draw[very thick, bend right=40] (11.1,0.1) to (12.9,.1);
        \draw[very thick, bend left=40]  (11.25,0) to (12.75,0);
        \begin{scope}[shift={(14.7,0)}, xscale=.4]
            \draw[very thick] (0,-0.5) arc (-90:90:.5);
            \draw[very thick, dashed] (0,0.5) arc (90:270:.5);
        \end{scope}
        \draw[very thick, RoyalBlue, dashed] (11.9,1.65) arc (90:270:.18 and .7);
        \draw[very thick, RoyalBlue]         (11.9,.25)  arc (-90:90:.18 and .7);
        \draw[very thick, RoyalBlue, dashed] (11.9,-.25)  arc (90:270:.18 and .7);
        \draw[very thick, RoyalBlue]         (11.9,-1.65) arc (-90:90:.18 and .7);
        \begin{scope}[shift={(10,0)}, xscale=.4]
            \draw[very thick, RoyalBlue] (0,-.9) arc (-90:90:.9);
            \draw[very thick, dashed, RoyalBlue] (0,.9) arc (90:270:.9);
        \end{scope}
        \draw[very thick, out=180, in=0] (12,1.7)  to (10,.9)  to (8,1.7);
        \draw[very thick, out=180, in=0] (12,-1.7) to (10,-.9) to (8,-1.7);
        \node at (15.15,0)   {$\widetilde 3$};
        \node at (10,.3)     {$\widetilde{1'}$};
        \node at (11.4,1.05) {$\widetilde{2'}$};
        \node at (11.4,-1.05){$\widetilde{3'}$};
        \end{scope}
        \draw[very thick, bend right=40] (1.1,0.1) to (2.9,.1);
        \draw[very thick, bend left=40]  (1.25,0) to (2.75,0);
        \draw[very thick, <->, bend left=20] (-1,2) to node[above] {$\Phi$} (5,2);
        \node at (2.45,1.2) {$2$};
        \node at (2.45,-1.2) {$1$};
        \node at (-5.15,0)  {$3$};
        \node at (0,.3)     {$1'$};
        \node at (-1.4,1.05){$2'$};
        \node at (-1.4,-1.05){$3'$};
    \end{scope}
\end{tikzpicture}\,.
\ee
For a surface $\Sigma$ with $g$ handles, $n_\text{c}$ bulk punctures, $b$ boundaries, $c$ crosscaps and $n_\text{b}$ boundary punctures, $\widehat{\Sigma}$ has genus $2g+b+c-1$ (assuming $b+c \ge 1$) and $2n_\text{c}+n_\text{b}$ punctures.

Let us get back to conformal blocks. The two components $(T,\bar{T})$ of the stress tensor on $\Sigma$ are exchanged under orientation reversal. $T$ is locally holomorphic while $\bar{T}$ is locally antiholomorphic. We can naturally think of them as a single object $\widehat{T}(z)$ that lives on $\widehat{\Sigma}$ and is globally holomorphic: it is given by $T$ on one sheet and by the pullback of $\bar{T}$ under $\Phi$ on the other, and the gluing condition $T=\bar{T}$ ensures that it is continuous across $\partial \Sigma$. Considering Ward identities for $T$ and $\bar{T}$ separately  doesn't make sense in the presence of boundaries or crosscaps. Instead, we should consider the Ward identities of the lifted stress tensor $\widehat{T}(z)$. Solutions of such Ward identities are precisely conformal blocks on $\widehat{\Sigma}$. For instance, in the more familiar case of a closed oriented surface the conformal block squared in \eqref{eq:g=1, n=2 conformal block expansion} should be viewed as a single conformal block on the disconnected surface $\widehat{\Sigma}$. We should choose a pair-of-pants decomposition that is preserved by the action of $\Phi$.

\paragraph{General correlators.} General correlators on the surface $\Sigma$ can be expressed in terms of conformal blocks on $\widehat{\Sigma}$. We only have to determine the CFT data by which they are multiplied as in \eqref{eq:closed surface conformal block expansion}.

A cuff can be one of four kinds:
\begin{enumerate}
    \item The cuff is mapped to another cuff by the action of $\Phi$. The pair of cuffs descends to a single cuff in the interior of $\Sigma$ and we sum over bulk primaries as in \eqref{eq:closed surface conformal block expansion}.
    \item The cuff is mapped to itself by the action of $\Phi$ as in \eqref{eq:boundary Sigma widehat Sigma uplift}. In this case, the quotient surface is locally a disk with a bulk puncture. The disk one-point function is by definition the wavefunction $\psi_i^\alpha$ where $\alpha$ labels different boundary conditions. Up to normalization, it is the coefficient of the Ishibashi state of $i$ in the boundary state \cite{Ishibashi:1988kg,Cardy:1989ir}. Therefore, we should include a factor $\psi_i^\alpha$ for each such cuff.
    \item The cuff is mapped to itself as follows,
    \be 
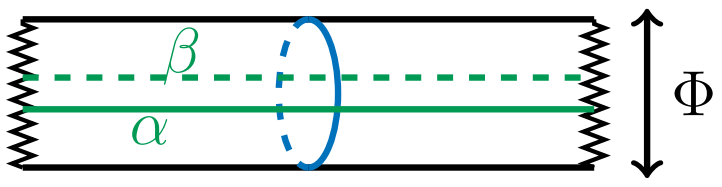
        \begin{tikzpicture}[baseline={([yshift=-.5ex]0,0)}]
    \begin{scope}[xscale=.7, yscale=.7]
        \draw[very thick] (-2.7,.7) -- (2.7,.7);
        \draw[very thick] (-2.7,-.7) -- (2.7,-.7);
        \begin{scope}[xscale=.4]
            \draw[very thick, RoyalBlue] (0,-.7) arc (-90:90:.7);
            \draw[very thick, dashed, RoyalBlue] (0,.7) arc (90:270:.7);
        \end{scope}
        \draw[thick, decorate, decoration={zigzag, segment length=3pt, amplitude=2pt}]
            (-2.7,-.7) -- (-2.7,.7);
        \draw[thick, decorate, decoration={zigzag, segment length=3pt, amplitude=2pt}]
            (2.7,-.7) -- (2.7,.7);
        \draw[very thick, <->,] (3.2,-.8) to node[right] {$\Phi$} (3.2,.8);
        \draw[very thick, ForestGreen] (-2.7,-.15) to (2.7,-.15);
        \draw[very thick, ForestGreen, dashed] (-2.7,.15) to (2.7,.15);
        \node[ForestGreen] at (-1.5,-.35) {$\alpha$};
        \node[ForestGreen] at (-1.2,.35) {$\beta$};
    \end{scope}
\end{tikzpicture}\ ,
    \ee
    i.e.\ $\Phi$ reflects the cylinder vertically with the green lines indicating the fixed-point set. The quotient surface $\Sigma$ is then an open strip with two boundaries labeled by the boundary conditions $\alpha$ and $\beta$. For such a cuff, we should sum over all primary vertex operators in the open string Hilbert space $\mathcal{H}^{\alpha\beta}$. We can choose these boundary vertex operators to be unit normalized, although other choices can be useful. In the latter case we should include the inverse of the open string two-point function for such a cuff.
    \item The cuff is mapped to itself by the action of $\Phi$ as in \eqref{eq:crosscap Sigma widehat Sigma uplift}. In this case, the quotient surface is locally a crosscap and we should therefore include a crosscap normalization $\Gamma_i$  (one-point function on $\mathbb{RP}^2$) for such a cuff. Up to normalization, it is the coefficient of the crosscap Ishibashi state of $i$ in the crosscap state \cite{Polchinski:1987tu,Ishibashi:1988kg}.
    
\end{enumerate}

$\Phi$ naturally permutes the pairs of pants. A pair of pants can be of one of the following three forms
\begin{enumerate}
    \item $\Phi$ maps the pair of pants to another pair of pants. Then this pair of pants becomes also a pair of pants in the quotient surface $\Sigma$ and we associate the structure constant $C_{ijk}$ to it.
    \item $\Phi$ maps the pair of pants to itself as follows
    \be 
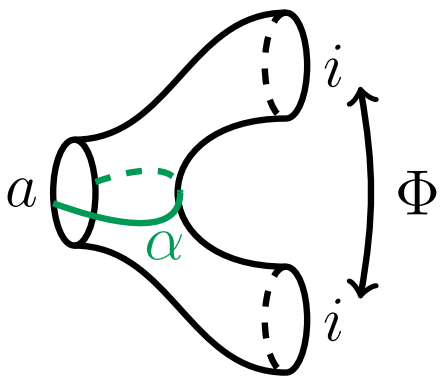
        \begin{tikzpicture}[baseline={([yshift=-.5ex]current bounding box.center)}]
        \begin{scope}[xscale=.7, yscale=.7]
        			\begin{scope}[shift={(2,1.2)}, xscale=.4]
            			\draw[very thick] (0,-.5) arc (-90:90:.5);
            			\draw[very thick, dashed] (0,.5) arc (90:270:.5);
        			\end{scope}
        			\begin{scope}[shift={(2,-1.2)}, xscale=.4]
            			\draw[very thick] (0,-.5) arc (-90:90:.5);
            			\draw[very thick, dashed] (0,.5) arc (90:270:.5);
        			\end{scope}
        			\draw[very thick, out=0, in=180] (0,.5) to (2,1.7);
        			\draw[very thick, out=0, in=180] (0,-.5) to (2,-1.7);
        			\draw[very thick, out=180, in=180, looseness=2.5] (2,-.7) to (2,.7);
           \draw[very thick] (0,0) circle (.2 and .5);
           \node at (2.45,-1.2) {$i$};
           \node at (2.45,1.2) {$i$};
           \node at (-.5,0) {$a$};
           \draw[very thick, ForestGreen, out=-20, in=-90] (-.2,-.1) to node[below, shift={(.2,.1)}] {$\alpha$} (1,0);
           \draw[very thick, ForestGreen, out=20, in=90, dashed] (.2,.1) to (1,0);
           \draw[very thick,<->, bend left=10] (2.7,1) to node[right] {$\Phi$}  (2.7,-1);
		\end{scope}
   \end{tikzpicture}\ ,
    \ee
    with the green line denoting the fixed-point set of the action of $\Phi$ that reflects the picture vertically. The quotient surface is a disk with a bulk puncture labeled by $i$ and a boundary puncture labeled by $a$. In general, we use the index set $a,b,\dots$ to label boundary punctures. Therefore, we should associate the bulk-to-boundary OPE coefficient $B_i^{\alpha,a}$ to it.
    \item $\Phi$ maps the pair of pants to itself as follows
    \be 
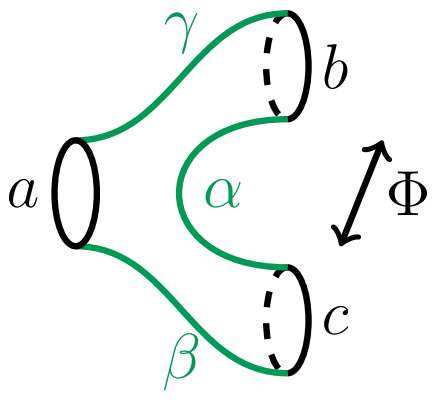
        \begin{tikzpicture}[baseline={([yshift=-.5ex]current bounding box.center)}]
        \begin{scope}[xscale=.7, yscale=.7]
        			\begin{scope}[shift={(2,1.2)}, xscale=.4]
            			\draw[very thick] (0,-.5) arc (-90:90:.5);
            			\draw[very thick, dashed] (0,.5) arc (90:270:.5);
        			\end{scope}
        			\begin{scope}[shift={(2,-1.2)}, xscale=.4]
            			\draw[very thick] (0,-.5) arc (-90:90:.5);
            			\draw[very thick, dashed] (0,.5) arc (90:270:.5);
        			\end{scope}
        			\draw[very thick, out=0, in=180, ForestGreen] (0,.5) to node[above] {$\gamma$} (2,1.7);
        			\draw[very thick, out=0, in=180, ForestGreen] (0,-.5) to node[below] {$\beta$} (2,-1.7);
        			\draw[very thick, out=180, in=180, looseness=2.5, ForestGreen] (2,-.7) to node[right] {$\alpha$} (2,.7);
           \draw[very thick] (0,0) circle (.2 and .5);
           \node at (2.45,-1.2) {$c$};
           \node at (2.45,1.2) {$b$};
           \node at (-.5,0) {$a$};
           \draw[very thick,<->] (2.5,-.5) to node[right] {$\Phi$}  (2.9,.5);
		\end{scope}
        \end{tikzpicture}\ .
   \ee
   The quotient surface is a disk with three boundary vertex operators. Therefore, the relevant OPE data to associate is the boundary three-point function $C^{\alpha\beta\gamma}_{abc}$.
\end{enumerate}
The conformal blocks on $\widehat{\Sigma}$ are not evaluated at generic values of the moduli. Since $\Phi$ is antiholomorphic, the moduli of $\Sigma$ correspond to a real locus in the moduli space of $\widehat{\Sigma}$.

\subsection{Crossing symmetry and consistency}
\label{subsec:crossing}
In principle, a general CFT is specified by the data of the spectrum in $\mathcal{H}_\text{bulk}$, the spectrum in $\mathcal{H}^{\alpha\beta}$ for all possible boundary conditions of interest as well as the closed string structure constants $C_{ijk}$, the disk one-point functions $\psi_i^\alpha$, the bulk-to-boundary OPE coefficients $B^{\alpha, a}_i$, the boundary three-point functions $C_{abc}^{\alpha\beta\gamma}$ and the crosscap normalization $\Gamma_i$. Crossing symmetry is the statement that the correlation function is independent of the chosen pair-of-pants decomposition of $\widehat{\Sigma}$ and in general relates all this data with each other. In fact, in CFT on closed orientable surfaces, there are only two independent consistency conditions obtained by requiring crossing symmetry of the sphere four-point function and the torus one-point function \cite{Sonoda:1988mf,Sonoda:1988fq,Moore:1988qv}. This implies crossing symmetry of all correlation functions. A similar statement holds in the presence of boundaries and/or crosscaps and was worked out in \cite{Cardy:1991tv,Lewellen:1991tb} for boundaries and in \cite{Fioravanti:1993hf} for crosscaps. For BCFT on oriented surfaces there are four additional conditions --- three on the disk (half-plane) and one on the annulus (cylinder) \cite{Lewellen:1991tb}, see also \cite{Pradisi:1996yd}:
\begin{enumerate}
    \item Crossing symmetry of the disk correlator with four boundary punctures (associativity of the boundary OPE).
    \item Crossing symmetry of the disk correlator with one bulk and two boundary punctures.
    \item Crossing symmetry of the disk correlator with two bulk punctures and one boundary puncture. 
    \item Crossing symmetry of the annulus correlator with one boundary puncture on each boundary.
\end{enumerate}
For CFT on non-orientable surfaces, there are three more conditions:
\begin{enumerate}
    \item Crossing symmetry of the Klein bottle with one bulk puncture.
    \item Crossing symmetry of the M\"obius strip with one boundary puncture.
    \item Crossing symmetry of the two-point function on $\mathbb{RP}^2$.
\end{enumerate}
This list is expected to be complete, i.e.\ crossing symmetry of these correlators, together with that of the sphere four-point function and the torus one-point function, implies crossing symmetry of all correlators on arbitrary (possibly unoriented) surfaces with boundaries, as was argued in \cite{Lewellen:1991tb,Fioravanti:1993hf} and proven for RCFTs on oriented surfaces in \cite{Kong:2009inh,Kong:2013gca}, see also \cite{Fjelstad:2005ua}. For non-rational CFTs such as Liouville theory, we will assume that the list is complete.

\section{Liouville BCFT bootstrap}\label{sec:Liouville BCFT bootstrap}

\subsection{BCFT is determined by the wavefunction}
\label{ssec:wavefunction}

In this section, we will briefly explain that the complete BCFT data is determined by the wavefunctions of bulk vertex operators in the presence of the given boundary state. 
The bulk-to-boundary two-point function and the boundary three-point function are then fully determined by the knowledge of these wavefunctions together with the bulk CFT data --- the bulk spectrum and the bulk three-point function.
In the following section, we will apply this approach to the case of Liouville BCFT, and we will show that the known wavefunctions of bulk vertex operators in the presence of FZZT and ZZ branes are sufficient to determine the complete BCFT data.

Let us denote a conformal boundary state by $\ket{\alpha}$. 
Suppose that we are given the correct disk one-point function of a bulk vertex operator $V_i$ in the presence of the boundary state $\ket{\alpha}$, which we denote by $\psi^\alpha_i$. 
In what follows, we assume that the boundary spectrum has no non-trivial multiplicities.
After expressing both sides of a crossing relation in the \emph{same} channel, we extract the BCFT data by equating the coefficients of the conformal blocks.
For a finite sum, this follows from linear independence of the blocks.
For a continuous spectrum, we use the analogous uniqueness property of the conformal block integral expansion: equality as functions of the moduli implies equality of the coefficient densities almost everywhere.%
\footnote{Neither argument requires an inner product on the space of conformal blocks.}

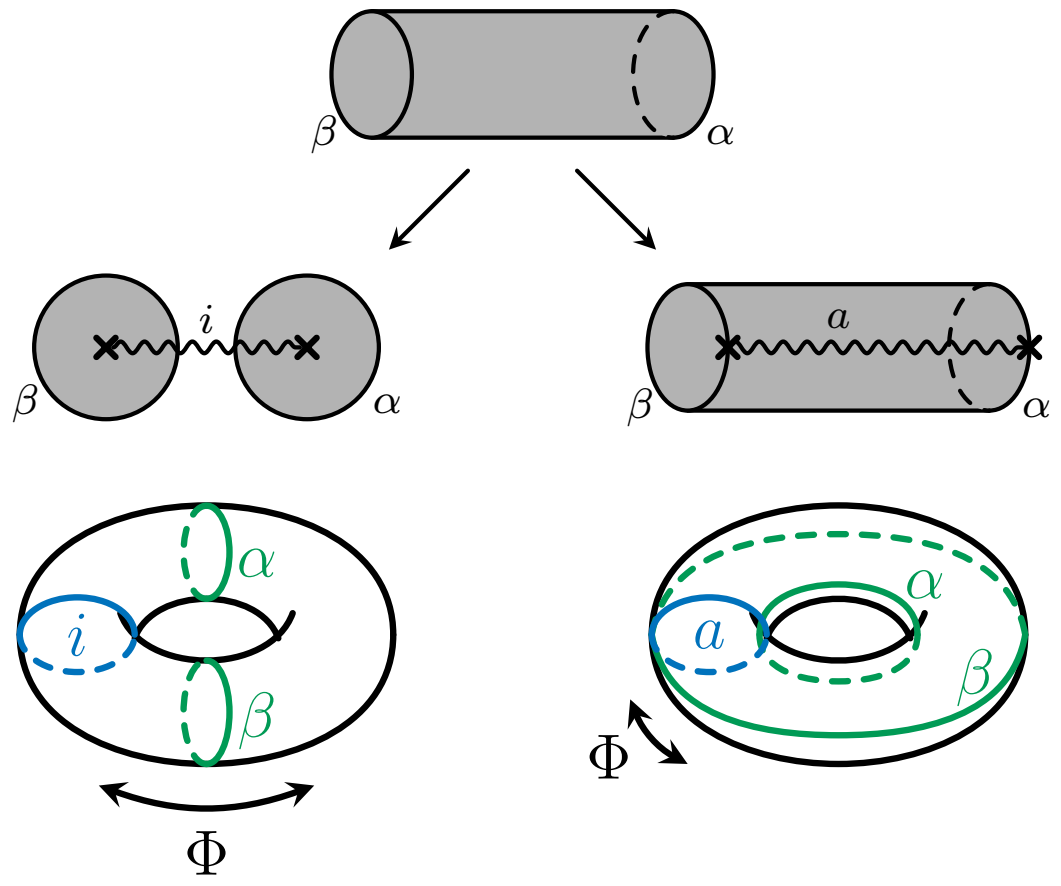
\begin{figure}[ht]
\centering
\begin{tikzpicture}[x=1cm,y=1cm, line cap=round, line join=round, >=stealth, scale=0.95]
    \begin{scope}[shift={(0,1.65)}]
        \filldraw[bcft surface] (-1.05,-0.44) -- (1.05,-0.44) -- (1.05,0.44) -- (-1.05,0.44) -- cycle;
        \filldraw[bcft surface] (-1.05,0) ellipse (0.28 and 0.44);
        \fill[black!30] (1.05,0) ellipse (0.28 and 0.44);
        \draw[black, thick] (1.05,0.44) arc[start angle=90,end angle=-90,x radius=0.28,y radius=0.44];
        \draw[black, thick, dashed] (1.05,0.44) arc[start angle=90,end angle=270,x radius=0.28,y radius=0.44];
        \node[bcft label] at (1.38,-0.42) {$\alpha$};
        \node[bcft label] at (-1.38,-0.42) {$\beta$};
    \end{scope}

    \draw[bcft arrow] (-0.38,0.98) -- (-0.93,0.43);
    \draw[bcft arrow] (0.38,0.98) -- (0.93,0.43);

    \begin{scope}[shift={(-2.2,-0.25)}]
        \filldraw[bcft surface] (-0.7,0) circle[radius=0.5];
        \filldraw[bcft surface] (0.7,0) circle[radius=0.5];
        \node[bcft insert] at (-0.7,0) {};
        \node[bcft insert] at (0.7,0) {};
        \draw[bcft propagator] (-0.65,0) -- (0.65,0);
        \node[bcft label] at (-1.26,-0.39) {$\beta$};
        \node[bcft label] at (1.26,-0.39) {$\alpha$};
        \node[bcft label] at (0,0.2) {$i$};
    \end{scope}

    \begin{scope}[shift={(-2.2,-2.25)}]
        \draw[very thick] (-1.3,0) to [out=90, in=180] (0,0.9) to [out=0, in=90] (1.3,0);
        \draw[very thick] (-1.3,0) to [out=-90, in=180] (0,-0.9) to [out=0, in=-90] (1.3,0);
        \draw[very thick, bend left=70] (-0.5,-.025) to (0.5,-.025);
        \draw[very thick, bend right=70] (-0.6,.15) to (0.6,.15);
        \begin{scope}[shift={(0,0.25)}, rotate=90,xscale=.81, yscale=.4]
            \draw[very thick, ForestGreen] (0,0) arc (180:360:.4);
            \draw[dashed, very thick, ForestGreen] (0,0) arc (180:0:.4);
        \end{scope}
        \begin{scope}[shift={(0,-0.9)}, rotate=90,xscale=.9, yscale=.4]
            \draw[very thick, ForestGreen] (0,0) arc (180:360:.4);
            \draw[dashed, very thick, ForestGreen] (0,0) arc (180:0:.4);
        \end{scope}
        \node[ForestGreen] at (0.35,-0.6) {$\beta$};
        \node[ForestGreen] at (0.35,0.5) {$\alpha$};
        \begin{scope}[shift={(-1.3,0)}, rotate=0,xscale=1, yscale=.65]
            \draw[dashed, very thick, RoyalBlue] (0,0) arc (180:360:.4);
            \draw[very thick, RoyalBlue] (0,0) arc (180:0:.4);
        \end{scope}
        \node[RoyalBlue] at (-0.9,0) {$i$};
        \draw[very thick, <->, bend right=20] (-0.75,-1.05) to node[below] {$\Phi$} (0.75,-1.05);
    \end{scope}

    \begin{scope}[shift={(2.2,-0.25)}]
        \filldraw[bcft surface] (-1.05,-0.44) -- (1.05,-0.44) -- (1.05,0.44) -- (-1.05,0.44) -- cycle;
        \filldraw[bcft surface] (-1.05,0) ellipse (0.28 and 0.44);
        \fill[black!30] (1.05,0) ellipse (0.28 and 0.44);
        \draw[black, thick] (1.05,0.44) arc[start angle=90,end angle=-90,x radius=0.28,y radius=0.44];
        \draw[black, thick, dashed] (1.05,0.44) arc[start angle=90,end angle=270,x radius=0.28,y radius=0.44];
        \node[bcft insert] at (-0.77,0) {};
        \node[bcft insert] at (1.33,0) {};
        \draw[bcft propagator] (-0.77,0) -- (1.33,0);
        \node[bcft label] at (1.38,-0.42) {$\alpha$};
        \node[bcft label] at (-1.38,-0.42) {$\beta$};
        \node[bcft label] at (0,0.2) {$a$};
    \end{scope}

    \begin{scope}[shift={(2.2,-2.25)}]
        \draw[very thick] (-1.3,0) to [out=90, in=180] (0,0.9) to [out=0, in=90] (1.3,0);
        \draw[very thick] (-1.3,0) to [out=-90, in=180] (0,-0.9) to [out=0, in=-90] (1.3,0);
        \draw[very thick, bend left=70] (-0.5,-.025) to (0.5,-.025);
        \draw[very thick, bend right=70] (-0.6,.15) to (0.6,.15);
        \draw[ForestGreen, very thick] (-1.3,0) to [out=-80, in=180] (0,-0.7) to [out=0, in=-100] (1.3,0);
        \draw[ForestGreen, dashed, very thick] (-1.3,0) to [out=80, in=180] (0,0.7) to [out=0, in=100] (1.3,0);
        \draw[ForestGreen, dashed, very thick] (-0.55,0) to [out=-90, in=180] (0,-0.325) to [out=0, in=-90] (0.55,0);
        \draw[ForestGreen, very thick] (-0.55,0) to [out=90, in=180] (0,0.35) to [out=0, in=90] (0.55,0);
        \node[ForestGreen] at (0.95,-0.3) {$\beta$};
        \node[ForestGreen] at (0.6,0.35) {$\alpha$};
        \begin{scope}[shift={(-1.3,0)}, rotate=0,xscale=1, yscale=.65]
            \draw[dashed, very thick, RoyalBlue] (0,0) arc (180:360:.4);
            \draw[very thick, RoyalBlue] (0,0) arc (180:0:.4);
        \end{scope}
        \node[RoyalBlue] at (-0.9,0) {$a$};
        \begin{scope}[shift={(-1.3,0.5)}]
            \draw[very thick, <->, bend right=20] (-.15,-0.95) to (0.25,-1.4);
        \node at (-.3,-1.35) {$\Phi$};
        \end{scope}
    \end{scope}
\end{tikzpicture}
\caption{Cylinder modular bootstrap in the bulk (left) and boundary (right) channels. 
Below, we depict the orientation double cover $\widehat{\Sigma}$, the orientation-reversing involution $\Phi$, and the associated channel decomposition in each case.}
\label{fig:cylinder modular bootstrap}
\end{figure}

\paragraph{The boundary spectrum.} 
The boundary spectrum is determined by the modular bootstrap of the annulus diagram. 
This is the standard Cardy condition, which states that the annulus diagram can be computed in two different channels with different interpretations: 1) as a transition amplitude between two boundary states exchanging a bulk state, and 2) as a partition function, or trace over the boundary Hilbert space $\mathcal{H}^{\alpha\beta}$ on the strip with boundary conditions $\alpha$ and $\beta$ on each side. 
This is depicted in figure~\ref{fig:cylinder modular bootstrap}. 
The bulk and boundary channels are shown on the left- and right-hand sides, respectively. 
Below them we show the orientation double cover $\widehat{\Sigma}$ together with the orientation-reversing involution $\Phi$, as well as the corresponding channel decomposition.\footnote{In this special case, the channel decomposition is not literally a pair-of-pants decomposition: cutting the double cover produces cylinders with two cuffs rather than three. Nevertheless, the same modular bootstrap logic still applies and leads to the Cardy condition.}
The former is given by the overlap of two boundary states, which can be computed from the knowledge of the wavefunctions $\psi^\alpha_i$, $\psi^\beta_i$ and the bulk spectrum. Thus, we have the condition,
\begin{align} \label{eq:cylinder modular bootstrap}
    \int_{i\in\mathcal{H}_{\text{bulk}}} \psi^\alpha_i \psi^\beta_i \chi_i(\tau) = \int_{a\in\mathcal{H}^{\alpha\beta}}  \chi_a(-1/\tau) \,,
\end{align}
where $\chi_i(\tau)$ is the Virasoro character of the bulk primary $\Vop{i}$, and $\chi_a(-1/\tau)$ is the Virasoro character of the boundary primary $\Uop{a}^{\alpha\beta}$ in the boundary spectrum. 
Therefore, since we know the wavefunctions $\psi^\alpha_i$ by assumption, we can read off the boundary spectrum from \eqref{eq:cylinder modular bootstrap}. 

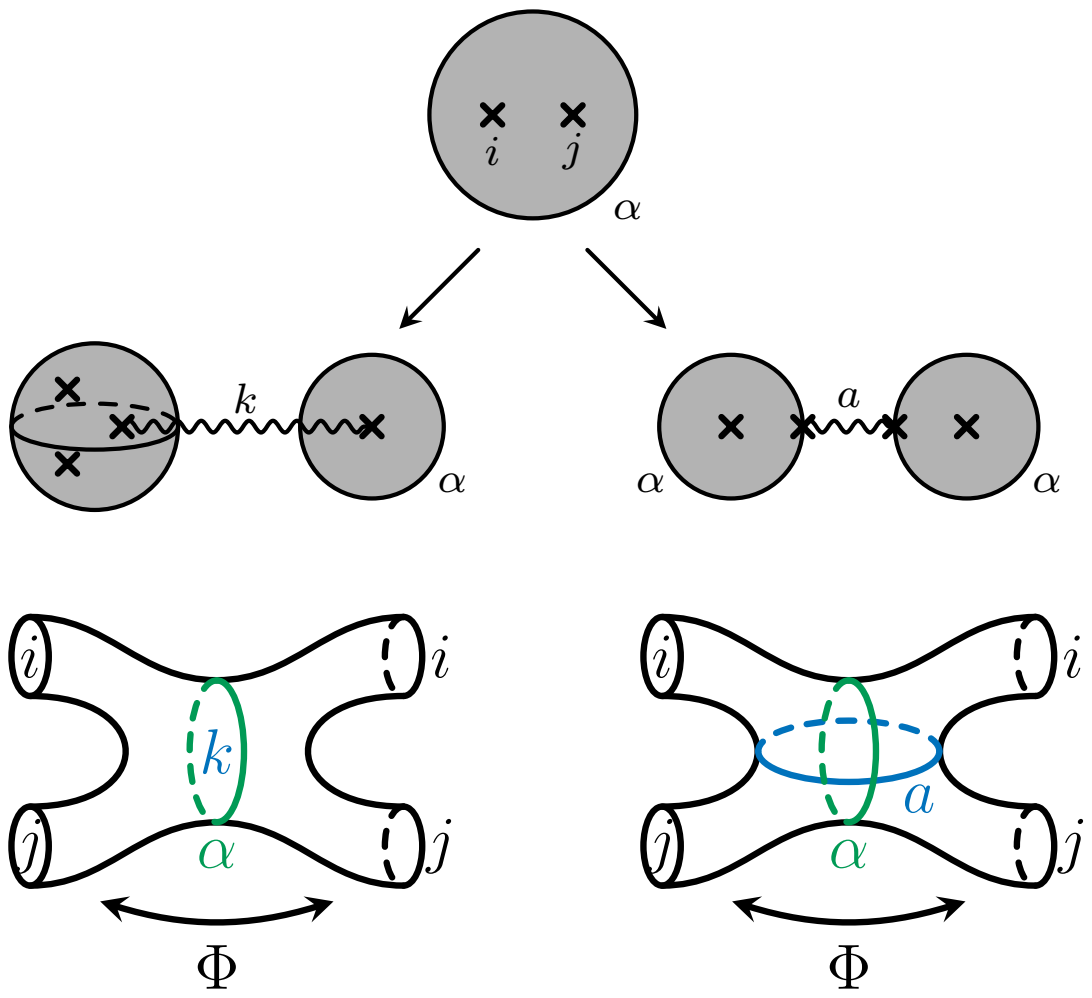
\begin{figure}[ht]
\centering
\begin{tikzpicture}[x=1cm,y=1cm, line cap=round, line join=round, >=stealth, scale=0.95]
    \begin{scope}[shift={(0,1.68)}]
        \filldraw[bcft surface] (0,0) circle[radius=0.72];
        \node[bcft insert] at (-0.28,0) {};
        \node[bcft insert] at (0.28,0) {};
        \node[bcft label] at (0.66,-0.66) {$\alpha$};
        \node[bcft label] at (0.28,-0.25) {$j$};
        \node[bcft label] at (-0.28,-0.25) {$i$};
    \end{scope}

    \draw[bcft arrow] (-0.38,0.74) -- (-0.93,0.19);
    \draw[bcft arrow] (0.38,0.74) -- (0.93,0.19);

    \begin{scope}[shift={(-2.2,-0.49)}]
        \filldraw[bcft surface] (-0.85,0) circle[radius=0.58];
        \draw[black, thick] (-1.43,0) arc[start angle=180,end angle=360,x radius=0.58,y radius=0.16];
        \draw[black, thick, dashed] (-1.43,0) arc[start angle=180,end angle=0,x radius=0.58,y radius=0.16];
        \filldraw[bcft surface] (1.08,0) circle[radius=0.5];
        \node[bcft insert] at (-0.66,0) {};
        \node[bcft insert] at (-1.04,0.26) {};
        \node[bcft insert] at (-1.04,-0.26) {};
        \node[bcft insert] at (1.08,0) {};
        \draw[bcft propagator] (-0.66,0) -- (1.08,0);
        \node[bcft label] at (1.64,-0.39) {$\alpha$};
        \node[bcft label] at (0.2,0.2) {$k$};
    \end{scope}

    \begin{scope}[shift={(-2.2,-2.75)}, xscale=.65, yscale=.55]
        \draw[very thick, out=0, in=180] (-2,1.7) to (0,.9) to (2,1.7);
        \draw[very thick, out=0, in=180] (-2,-1.7) to (0,-.9) to (2,-1.7);
        \draw[very thick, out=0, in=0, looseness=2.5] (-2,-.7) to (-2,.7);
        \draw[very thick, out=180, in=180, looseness=2.5] (2,-.7) to (2,.7);
        \draw[very thick] (-2,1.2) circle (.2 and .5);
        \draw[very thick] (-2,-1.2) circle (.2 and .5);
        \begin{scope}[shift={(2,1.2)}, xscale=.4]
            \draw[very thick] (0,-.5) arc (-90:90:.5);
            \draw[very thick, dashed] (0,.5) arc (90:270:.5);
        \end{scope}
        \begin{scope}[shift={(2,-1.2)}, xscale=.4]
            \draw[very thick] (0,-.5) arc (-90:90:.5);
            \draw[very thick, dashed] (0,.5) arc (90:270:.5);
        \end{scope}
        \begin{scope}[rotate=90, yscale=.3, xscale=.925]
            \draw[very thick, ForestGreen] (-.97,0) arc (-180:0:.97);
            \draw[very thick, dashed, ForestGreen] (.97,0) arc (0:180:.97);
        \end{scope}
        \node at (-2,1.2) {$i$};
        \node at (2.4,1.2) {$i$};            
        \node at (2.4,-1.2) {$j$};
        \node at (-2,-1.2) {$j$};   
        \node[ForestGreen] at (0,-1.3) {$\alpha$};
        \node[RoyalBlue] at (0,0) {$k$};
        \draw[very thick, <->, bend right=20] (-1.25,-1.9) to node[below] {$\Phi$} (1.25,-1.9);
    \end{scope}

    \begin{scope}[shift={(2.2,-0.49)}]
        \filldraw[bcft surface] (-0.82,0) circle[radius=0.5];
        \filldraw[bcft surface] (0.82,0) circle[radius=0.5];
        \node[bcft insert] at (-0.82,0) {};
        \node[bcft insert] at (0.82,0) {};
        \node[bcft insert] at (-0.32,0) {};
        \node[bcft insert] at (0.32,0) {};
        \draw[bcft propagator] (-0.32,0) -- (0.32,0);
        \node[bcft label] at (-1.38,-0.39) {$\alpha$};
        \node[bcft label] at (1.38,-0.39) {$\alpha$};
        \node[bcft label] at (0,0.2) {$a$};
    \end{scope}

    \begin{scope}[shift={(2.2,-2.75)}, xscale=.65, yscale=.55]
        \draw[very thick, out=0, in=180] (-2,1.7) to (0,.9) to (2,1.7);
        \draw[very thick, out=0, in=180] (-2,-1.7) to (0,-.9) to (2,-1.7);
        \draw[very thick, out=0, in=0, looseness=2.5] (-2,-.7) to (-2,.7);
        \draw[very thick, out=180, in=180, looseness=2.5] (2,-.7) to (2,.7);
        \draw[very thick] (-2,1.2) circle (.2 and .5);
        \draw[very thick] (-2,-1.2) circle (.2 and .5);
        \begin{scope}[shift={(2,1.2)}, xscale=.4]
            \draw[very thick] (0,-.5) arc (-90:90:.5);
            \draw[very thick, dashed] (0,.5) arc (90:270:.5);
        \end{scope}
        \begin{scope}[shift={(2,-1.2)}, xscale=.4]
            \draw[very thick] (0,-.5) arc (-90:90:.5);
            \draw[very thick, dashed] (0,.5) arc (90:270:.5);
        \end{scope}
        \begin{scope}[rotate=0, yscale=.4, xscale=1]
            \draw[very thick, RoyalBlue] (-.97,0) arc (-180:0:.97);
            \draw[very thick, dashed, RoyalBlue] (.97,0) arc (0:180:.97);
        \end{scope}
        \begin{scope}[rotate=90, yscale=.3, xscale=.925]
            \draw[very thick, ForestGreen] (-.97,0) arc (-180:0:.97);
            \draw[very thick, dashed, ForestGreen] (.97,0) arc (0:180:.97);
        \end{scope}
        \node at (-2,1.2) {$i$};
        \node at (2.4,1.2) {$i$};            
        \node at (2.4,-1.2) {$j$};
        \node at (-2,-1.2) {$j$};   
        \node[ForestGreen] at (0,-1.3) {$\alpha$};
        \node[RoyalBlue] at (0.75,-0.6) {$a$};
        \draw[very thick, <->, bend right=20] (-1.25,-1.9) to node[below] {$\Phi$} (1.25,-1.9);
    \end{scope}

\end{tikzpicture}
\caption{Disk two-point function in the bulk (left) and boundary (right) channels.
Below, we show the orientation double cover $\widehat{\Sigma}$ together with the corresponding pair-of-pants decomposition in each channel.}
\label{fig:crossing relation for bulk-boundary two-point function}
\end{figure}

\paragraph{The bulk-to-boundary two-point function.}
In order to obtain the bulk-to-boundary two-point function we may consider the `crossing relation' stemming from the disk two-point function of two bulk vertex operators $\Vop{i}$ and $\Vop{j}$. In one channel, we can take the two bulk operators close to each other, and expand them using the bulk OPE. This expansion is given in terms of the bulk three-point function $C_{ijk}$ and the disk one-point function $\psi^\alpha_k$. In the other channel, we can take each of the bulk operators close to the boundary, and expand each in terms of boundary operators with the bulk-to-boundary OPE. This expansion is given in terms of the bulk-to-boundary two-point function $B_i^{\alpha,a}$.
This is depicted in figure \ref{fig:crossing relation for bulk-boundary two-point function}.
Since we know the data entering the bulk channel, we can in principle deduce the bulk-to-boundary two-point function from this crossing relation.

\paragraph{The boundary three-point function.} 
The boundary three-point function $C^{\alpha\beta\gamma}_{abc}$ more generally depends on the boundary conditions $\alpha$, $\beta$, and $\gamma$ on the three segments of the boundary in between the three boundary operators $\Uop{a}$, $\Uop{b}$, and $\Uop{c}$. 

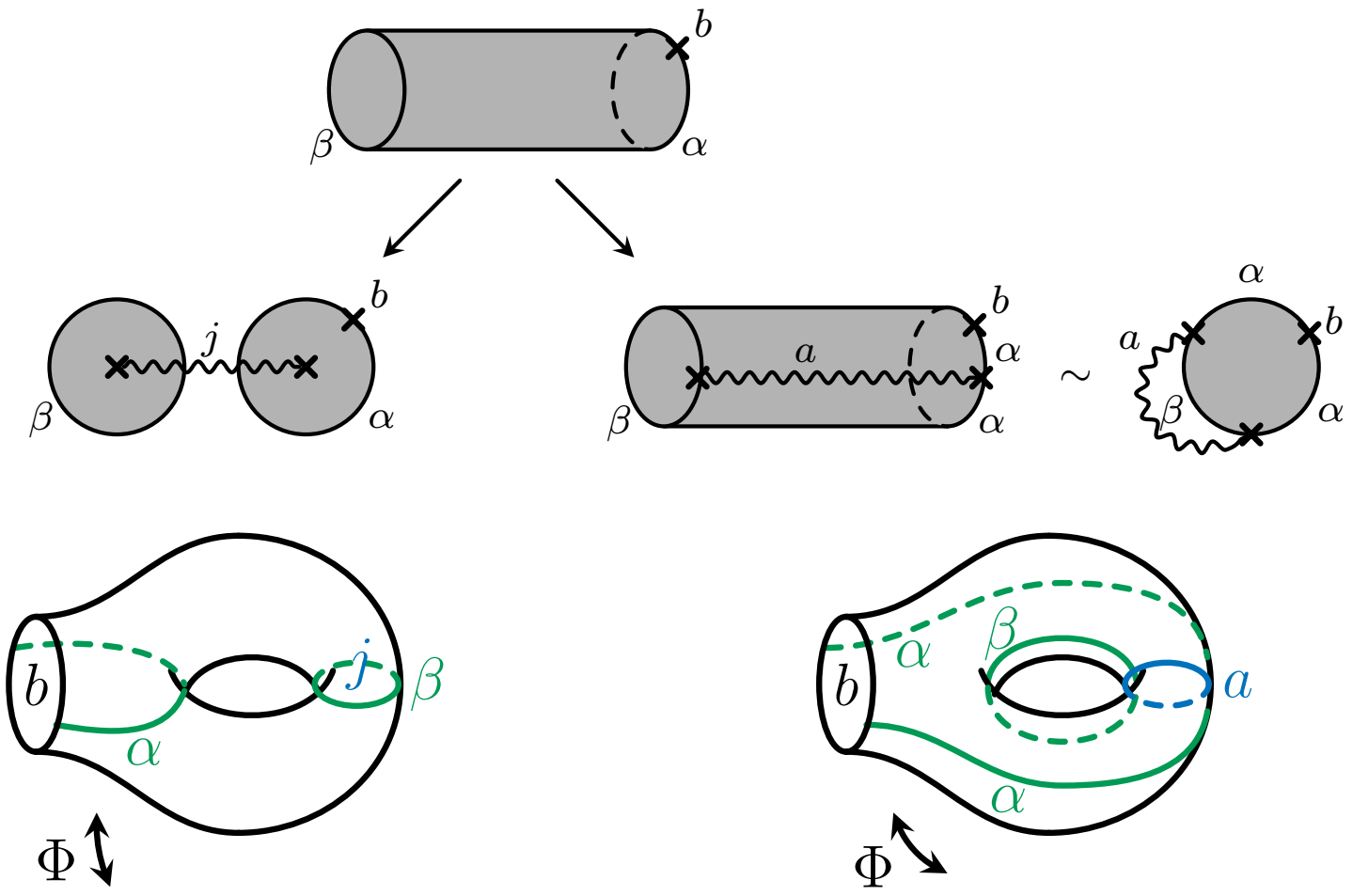
\begin{figure}[ht]
\centering
\begin{tikzpicture}[x=1cm,y=1cm, line cap=round, line join=round, >=stealth, scale=0.95]
    \begin{scope}[shift={(0,1.65)}]
        \filldraw[bcft surface] (-1.05,-0.44) -- (1.05,-0.44) -- (1.05,0.44) -- (-1.05,0.44) -- cycle;
        \filldraw[bcft surface] (-1.05,0) ellipse (0.28 and 0.44);
        \fill[black!30] (1.05,0) ellipse (0.28 and 0.44);
        \draw[black, thick] (1.05,0.44) arc[start angle=90,end angle=-90,x radius=0.28,y radius=0.44];
        \draw[black, thick, dashed] (1.05,0.44) arc[start angle=90,end angle=270,x radius=0.28,y radius=0.44];
        \node[bcft insert] at (1.25,0.31) {};
        \node[bcft label] at (1.44,0.50) {$b$};
        \node[bcft label] at (1.38,-0.42) {$\alpha$};
        \node[bcft label] at (-1.38,-0.42) {$\beta$};
    \end{scope}

    \draw[bcft arrow] (-0.36,0.98) -- (-0.93,0.41);
    \draw[bcft arrow] (0.36,0.98) -- (0.93,0.41);

    \begin{scope}[shift={(-2.2,-0.40)}]
        \filldraw[bcft surface] (-0.7,0) circle[radius=0.5];
        \filldraw[bcft surface] (0.7,0) circle[radius=0.5];
        \node[bcft insert] at (-0.7,0) {};
        \node[bcft insert] at (0.7,0) {};
        \node[bcft insert] at (1.05,0.35) {};
        \node[bcft label] at (1.24,0.54) {$b$};
        \draw[bcft propagator] (-0.65,0) -- (0.65,0);
        \node[bcft label] at (-1.26,-0.39) {$\beta$};
        \node[bcft label] at (1.26,-0.39) {$\alpha$};
        \node[bcft label] at (0,0.2) {$j$};
    \end{scope}

    \begin{scope}[shift={(-3,-2.75)}]
        \draw[very thick, out=180, in=0] (1,-1.1) to (-.5,-.5);
        \draw[very thick, out=180, in=0] (1,1.1) to (-.5,.5);
        \draw[very thick, out=0, in=90] (1,1.1) to (2.2,0);
        \draw[very thick, out=-90,in=0] (2.2,0) to (1,-1.1);
        \draw[very thick, bend left=70] (.6,-.075) to (1.6,-.075);
        \draw[very thick, bend right=70] (.5,.1) to (1.7,.1);
        \draw[ForestGreen, very thick, out=-10, in=-110, looseness=1] (-0.35,-0.3) to (0.6,-0.05);
        \draw[ForestGreen, dashed, very thick, out=10, in=110, looseness=0.7] (-0.65,0.27) to (0.6,0.0);
        \begin{scope}[shift={(-.5,0)}, xscale=.4]
            \draw[very thick] (0,.5) arc (90:270:.5);
            \draw[very thick] (0,.5) arc (90:-90:.5);
        \end{scope}
        \begin{scope}[shift={(1.875,0)}, xscale=.775, yscale=.4]
            \draw[very thick, ForestGreen] (-.4,0) arc (180:360:.4);
            \draw[dashed, very thick, ForestGreen] (-.4,0) arc (180:0:.4);
        \end{scope}
        \node at (-0.5,0) {$b$};
        \node[ForestGreen] at (2.4,0) {$\beta$};
        \node[ForestGreen] at (0.3,-0.5) {$\alpha$};
        \node[RoyalBlue] at (1.9,0.15) {$j$};
        \draw[very thick, <->, bend right=10] (-.05,-0.95) to (0.05,-1.5);
        \node at (-.35,-1.3) {$\Phi$};
    \end{scope}

    \begin{scope}[shift={(2.2,-0.40)}]
        \filldraw[bcft surface] (-1.05,-0.44) -- (1.05,-0.44) -- (1.05,0.44) -- (-1.05,0.44) -- cycle;
        \filldraw[bcft surface] (-1.05,0) ellipse (0.28 and 0.44);
        \fill[black!30] (1.05,0) ellipse (0.28 and 0.44);
        \draw[black, thick] (1.05,0.44) arc[start angle=90,end angle=-90,x radius=0.28,y radius=0.44];
        \draw[black, thick, dashed] (1.05,0.44) arc[start angle=90,end angle=270,x radius=0.28,y radius=0.44];
        \node[bcft insert] at (-0.80,-0.08) {};
        \node[bcft insert] at (1.30,-0.08) {};
        \node[bcft insert] at (1.25,0.31) {};
        \node[bcft label] at (1.44,0.50) {$b$};
        \draw[bcft propagator] (-0.80,-0.08) -- (1.30,-0.08);
        \node[bcft label] at (1.50,0.11) {$\alpha$};
        \node[bcft label] at (1.38,-0.42) {$\alpha$};
        \node[bcft label] at (-1.38,-0.42) {$\beta$};
        \node[bcft label] at (2,-0.08) {$\sim$};

        \filldraw[bcft surface] (3.30,0.00) circle[radius=0.5];
        \node[bcft insert] at (2.87,0.25) {};
        \node[bcft insert] at (3.73,0.25) {};
        \node[bcft insert] at (3.30,-0.50) {};
        \draw[bcft propagator] (2.87,0.25) .. controls (2.22,0.03) and (2.57,-0.86) .. (3.30,-0.50);
        \node[bcft label] at (3.91,0.35) {$b$};
        \node[bcft label] at (3.30,0.69) {$\alpha$};
        \node[bcft label] at (3.89,-0.34) {$\alpha$};
        \node[bcft label] at (2.71,-0.34) {$\beta$};
        \node[bcft label] at (0,0.1) {$a$};
        \node[bcft label] at (2.4,0.2) {$a$};
    \end{scope}

    \begin{scope}[shift={(3,-2.75)}]
        \draw[very thick, out=180, in=0] (1,-1.1) to (-.5,-.5);
        \draw[very thick, out=180, in=0] (1,1.1) to (-.5,.5);
        \draw[very thick, out=0, in=90] (1,1.1) to (2.2,0);
        \draw[very thick, out=-90,in=0] (2.2,0) to (1,-1.1);
        \draw[very thick, bend left=70] (.6,-.075) to (1.6,-.075);
        \draw[ForestGreen, very thick, bend left=80] (.55,0.025) to (1.65,0.025);
        \draw[very thick, bend right=70] (.5,.1) to (1.7,.1);
        \draw[ForestGreen, dashed, very thick] (.55,-.025) to [out=-90, in=180] (1.1,-.425) to [out=0, in=-90] (1.65,-.025);
        \draw[ForestGreen, very thick] (-0.35,-0.3) to [out=0, in=180] (1.1,-0.75) to [out=0, in=-100] (2.175,-0.2);
        \draw[ForestGreen, dashed, very thick] (-0.65,0.27) to [out=0, in=180] (1.1,0.75) to [out=0, in=100] (2.175,0.2);
        \begin{scope}[shift={(-.5,0)}, xscale=.4]
            \draw[very thick] (0,.5) arc (90:270:.5);
            \draw[very thick] (0,.5) arc (90:-90:.5);
        \end{scope}
        \begin{scope}[shift={(1.875,0)}, xscale=.775, yscale=.4]
            \draw[dashed, very thick, RoyalBlue] (-.4,0) arc (180:360:.4);
            \draw[very thick, RoyalBlue] (-.4,0) arc (180:0:.4);
        \end{scope}
        \node at (-0.5,0) {$b$};
        \node[RoyalBlue] at (2.4,0) {$a$};
        \node[ForestGreen] at (0.7,-0.85) {$\alpha$};
        \node[ForestGreen] at (0,0.225) {$\alpha$};
        \node[ForestGreen] at (0.65,0.375) {$\beta$};
        \draw[very thick, <->, bend right=20] (-.15,-0.95) to (0.25,-1.4);
        \node at (-.3,-1.35) {$\Phi$};
    \end{scope}

\end{tikzpicture}
\caption{Annulus boundary one-point function in the bulk (left) and boundary (right) channels.
Below, we show the orientation double cover $\widehat{\Sigma}$ together with the associated pair-of-pants decomposition in each channel.}
\label{fig:crossing relation for boundary three-point function}
\end{figure}

First, let's describe how to obtain $C^{\alpha\alpha\beta}_{aab}$ by considering the annulus diagram with one boundary insertion, with boundary conditions $\alpha$ and $\beta$ on the two boundaries of the annulus, and a boundary operator $\Uop{b}$ inserted on the boundary with condition $\alpha$.
In the bulk channel, this correlation function decomposes into the bulk one-point function and the bulk-to-boundary two-point function, both of which we have already determined.
In the boundary channel, it decomposes into the boundary three-point function.
This is depicted in figure \ref{fig:crossing relation for boundary three-point function}.
From this relation, we can in principle solve for the boundary three-point function $C^{\alpha\alpha\beta}_{aab}$.

\begin{figure}[ht]
\centering
\begin{tikzpicture}[x=1cm,y=1cm, line cap=round, line join=round, >=stealth, scale=0.95]
    \begin{scope}[shift={(0,1.68)}]
        \filldraw[bcft surface] (0,0) circle[radius=0.72];
        \node[bcft insert] at (-0.51,0.51) {};
        \node[bcft insert] at (0.51,0.51) {};
        \node[bcft insert] at (-0.51,-0.51) {};
        \node[bcft insert] at (0.51,-0.51) {};
        \node[bcft label] at (-0.67,0.67) {$a$};
        \node[bcft label] at (0.67,0.67) {$b$};
        \node[bcft label] at (-0.67,-0.67) {$a$};
        \node[bcft label] at (0.67,-0.67) {$b$};
        \node[bcft label] at (0,0.88) {$\gamma$};
        \node[bcft label] at (0,-0.88) {$\gamma$};
        \node[bcft label] at (-0.88,0) {$\beta$};
        \node[bcft label] at (0.88,0) {$\alpha$};
    \end{scope}

    \draw[bcft arrow] (-0.36,0.60) -- (-0.93,0.03);
    \draw[bcft arrow] (0.36,0.60) -- (0.93,0.03);

    \begin{scope}[shift={(-2.2,-1.08)}]
        \filldraw[bcft surface] (-0.82,0) circle[radius=0.5];
        \filldraw[bcft surface] (0.82,0) circle[radius=0.5];
        \node[bcft insert] at (-0.32,0) {};
        \node[bcft insert] at (0.32,0) {};
        \draw[bcft propagator] (-0.32,0) -- (0.32,0);

        \node[bcft insert] at (-1.17,0.35) {};
        \node[bcft insert] at (-1.17,-0.35) {};
        \node[bcft label] at (-1.34,0.53) {$a$};
        \node[bcft label] at (-1.34,-0.53) {$a$};

        \node[bcft insert] at (1.17,0.35) {};
        \node[bcft insert] at (1.17,-0.35) {};
        \node[bcft label] at (1.34,0.53) {$b$};
        \node[bcft label] at (1.34,-0.53) {$b$};

        \node[bcft label] at (-1.48,0) {$\beta$};
        \node[bcft label] at (-0.32,0.49) {$\gamma$};
        \node[bcft label] at (-0.32,-0.49) {$\gamma$};

        \node[bcft label] at (1.48,0) {$\alpha$};
        \node[bcft label] at (0.32,0.49) {$\gamma$};
        \node[bcft label] at (0.32,-0.49) {$\gamma$};
        \node[bcft label] at (0,0.2) {$c$};
    \end{scope}

    \begin{scope}[shift={(-2.2,-4.1)}, xscale=.65, yscale=.55]
        \draw[very thick, out=0, in=180] (-2,1.7) to (0,.9) to (2,1.7);
        \draw[ForestGreen, dashed, very thick, out=0, in=180] (-2.2,1.4) to (0,.6) to (1.85,1.4);
        \draw[very thick, out=0, in=180] (-2,-1.7) to (0,-.9) to (2,-1.7);
        \draw[ForestGreen, very thick, out=0, in=180] (-1.8,-1.4) to (0,-.6) to (2.2,-1.4);
        \draw[very thick, out=0, in=0, looseness=2.5] (-2,-.7) to (-2,.7);
        \draw[ForestGreen, very thick, out=-10, in=80, looseness=1] (-1.8,1) to (-0.95,0);
        \draw[ForestGreen, dashed, very thick, out=0, in=-90, looseness=1.1] (-2.2,-.95) to (-0.95,0);
        \draw[very thick, out=180, in=180, looseness=2.5] (2,-.7) to (2,.7);
        \draw[ForestGreen, very thick, out=180, in=100, looseness=1.1] (2.2,1.05) to (0.95,0);
        \draw[ForestGreen, dashed, very thick, out=170, in=-90, looseness=1.1] (1.85,-.95) to (0.95,0);
        \draw[very thick] (-2,1.2) circle (.2 and .5);
        \draw[very thick] (-2,-1.2) circle (.2 and .5);
        \begin{scope}[shift={(2,1.2)}, xscale=.4]
            \draw[very thick] (0,-.5) arc (-90:90:.5);
            \draw[very thick, dashed] (0,.5) arc (90:270:.5);
        \end{scope}
        \begin{scope}[shift={(2,-1.2)}, xscale=.4]
            \draw[very thick] (0,-.5) arc (-90:90:.5);
            \draw[very thick, dashed] (0,.5) arc (90:270:.5);
        \end{scope}
        \begin{scope}[rotate=90, yscale=.3, xscale=.925]
            \draw[very thick, RoyalBlue] (-.97,0) arc (-180:0:.97);
            \draw[very thick, dashed, RoyalBlue] (.97,0) arc (0:180:.97);
        \end{scope}
        \node at (-2,1.2) {$a$};
        \node at (2.4,1.2) {$b$};            
        \node at (2.4,-1.2) {$b$};
        \node at (-2,-1.2) {$a$};   
        \node[ForestGreen] at (1.4,0) {$\alpha$};
        \node[ForestGreen] at (-1.4,0) {$\beta$};
        \node[ForestGreen] at (-0.8,1.6) {$\gamma$};
        \node[ForestGreen] at (0.8,-1.6) {$\gamma$};
        \node[RoyalBlue] at (0,0) {$c$};
        \draw[very thick, <->, bend right=20] (-.3,-1.5) to (0.3,-2.2);
        \node at (-.5,-2.2) {$\Phi$};
    \end{scope}

    \begin{scope}[shift={(2.2,-1.08)}]
        \filldraw[bcft surface] (0,0.82) circle[radius=0.5];
        \filldraw[bcft surface] (0,-0.82) circle[radius=0.5];
        \node[bcft insert] at (0,0.32) {};
        \node[bcft insert] at (0,-0.32) {};
        \draw[bcft propagator] (0,0.32) -- (0,-0.32);

        \node[bcft insert] at (-0.35,1.17) {};
        \node[bcft insert] at (0.35,1.17) {};
        \node[bcft insert] at (-0.35,-1.17) {};
        \node[bcft insert] at (0.35,-1.17) {};

        \node[bcft label] at (-0.53,1.35) {$a$};
        \node[bcft label] at (0.53,1.35) {$b$};
        \node[bcft label] at (-0.53,-1.35) {$a$};
        \node[bcft label] at (0.53,-1.35) {$b$};

        \node[bcft label] at (0,1.48) {$\gamma$};
        \node[bcft label] at (0,-1.48) {$\gamma$};
        \node[bcft label] at (-0.53,0.33) {$\beta$};
        \node[bcft label] at (-0.53,-0.33) {$\beta$};
        \node[bcft label] at (0.53,0.33) {$\alpha$};
        \node[bcft label] at (0.53,-0.33) {$\alpha$};
        \node[bcft label] at (0.2,0) {$c$};
    \end{scope}

    \begin{scope}[shift={(2.2,-4.1)}, xscale=.65, yscale=.55]
        \draw[very thick, out=0, in=180] (-2,1.7) to (0,.9) to (2,1.7);
        \draw[ForestGreen, dashed, very thick, out=0, in=180] (-2.2,1.4) to (0,.6) to (1.85,1.4);
        \draw[very thick, out=0, in=180] (-2,-1.7) to (0,-.9) to (2,-1.7);
        \draw[ForestGreen, very thick, out=0, in=180] (-1.8,-1.4) to (0,-.6) to (2.2,-1.4);
        \draw[very thick, out=0, in=0, looseness=2.5] (-2,-.7) to (-2,.7);
        \draw[ForestGreen, very thick, out=-10, in=80, looseness=1] (-1.8,1) to (-0.95,0);
        \draw[ForestGreen, dashed, very thick, out=0, in=-90, looseness=1.1] (-2.2,-.95) to (-0.95,0);
        \draw[very thick, out=180, in=180, looseness=2.5] (2,-.7) to (2,.7);
        \draw[ForestGreen, very thick, out=180, in=100, looseness=1.1] (2.2,1.05) to (0.95,0);
        \draw[ForestGreen, dashed, very thick, out=170, in=-90, looseness=1.1] (1.85,-.95) to (0.95,0);
        \draw[very thick] (-2,1.2) circle (.2 and .5);
        \draw[very thick] (-2,-1.2) circle (.2 and .5);
        \begin{scope}[shift={(2,1.2)}, xscale=.4]
            \draw[very thick] (0,-.5) arc (-90:90:.5);
            \draw[very thick, dashed] (0,.5) arc (90:270:.5);
        \end{scope}
        \begin{scope}[shift={(2,-1.2)}, xscale=.4]
            \draw[very thick] (0,-.5) arc (-90:90:.5);
            \draw[very thick, dashed] (0,.5) arc (90:270:.5);
        \end{scope}
        \begin{scope}[rotate=0, yscale=.4, xscale=1]
            \draw[very thick, RoyalBlue] (-.97,0) arc (-180:0:.97);
            \draw[very thick, dashed, RoyalBlue] (.97,0) arc (0:180:.97);
        \end{scope}
        \node at (-2,1.2) {$a$};
        \node at (2.4,1.2) {$b$};            
        \node at (2.4,-1.2) {$b$};
        \node at (-2,-1.2) {$a$};   
        \node[ForestGreen] at (1.4,0) {$\alpha$};
        \node[ForestGreen] at (-1.4,0) {$\beta$};
        \node[ForestGreen] at (-0.8,1.6) {$\gamma$};
        \node[ForestGreen] at (0.8,-1.6) {$\gamma$};
        \node[RoyalBlue] at (0,0) {$c$};
        \draw[very thick, <->, bend right=20] (-.3,-1.5) to (0.3,-2.2);
        \node at (-.5,-2.2) {$\Phi$};
    \end{scope}

\end{tikzpicture}
\caption{Disk boundary four-point function in the s- and t-channel decompositions.
Below, we show the orientation double cover $\widehat{\Sigma}$ together with the associated pair-of-pants decomposition in each channel.}
\label{fig:crossing relation for more general boundary three-point function}
\end{figure}
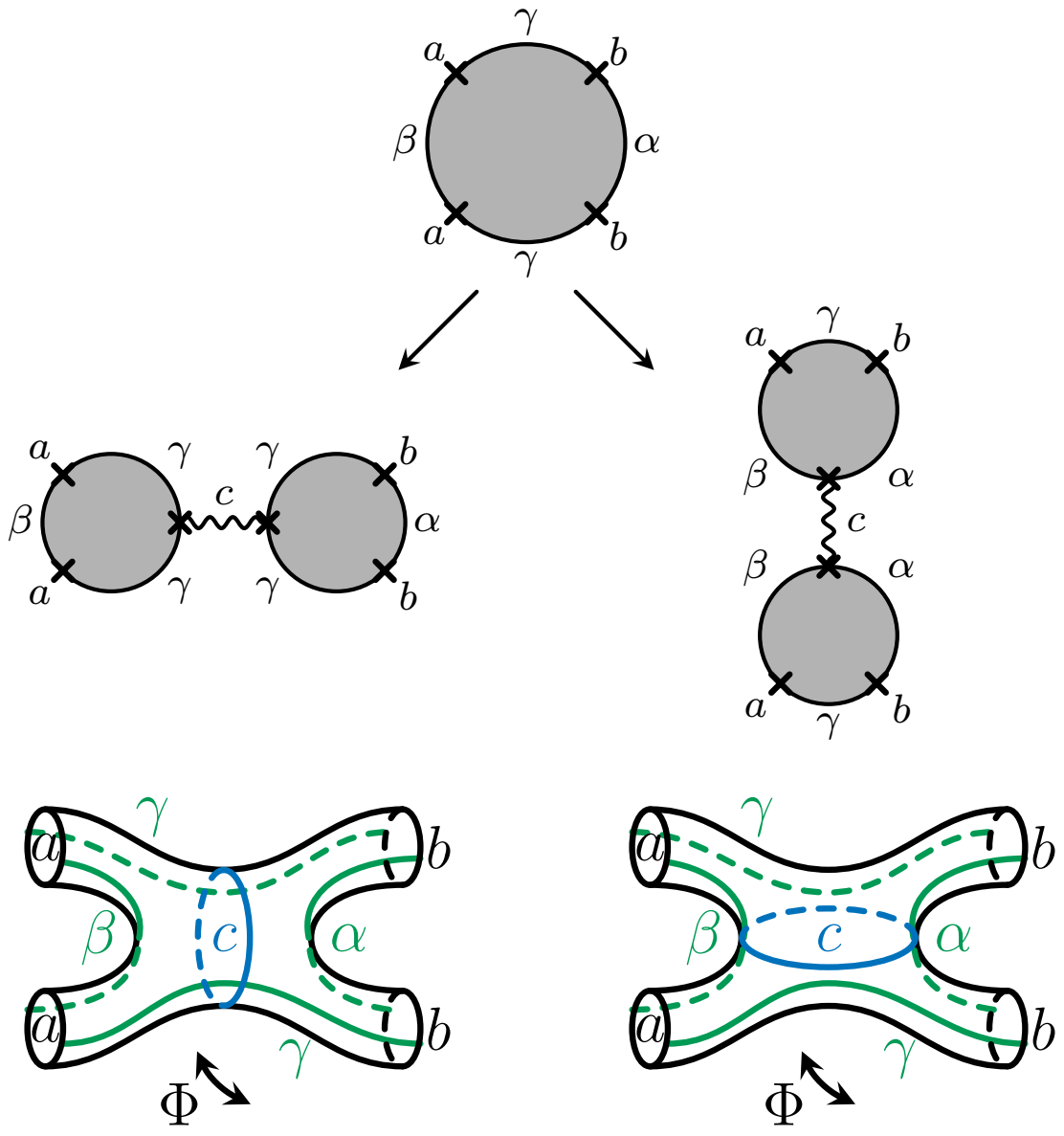

In order to obtain the more general boundary three-point function $C^{\alpha\beta\gamma}_{abc}$, we can consider the disk four-point function of two pairs of identical boundary operators, as depicted in figure \ref{fig:crossing relation for more general boundary three-point function}. 
In the s-channel, the correlation function can be decomposed in terms of the boundary three-point function for the special case that we determined in the previous step. 
In the t-channel, the correlation function can be decomposed in terms of the square of the more general boundary three-point function $C^{\alpha\beta\gamma}_{abc}$, which hence can in principle be determined by this crossing relation. 

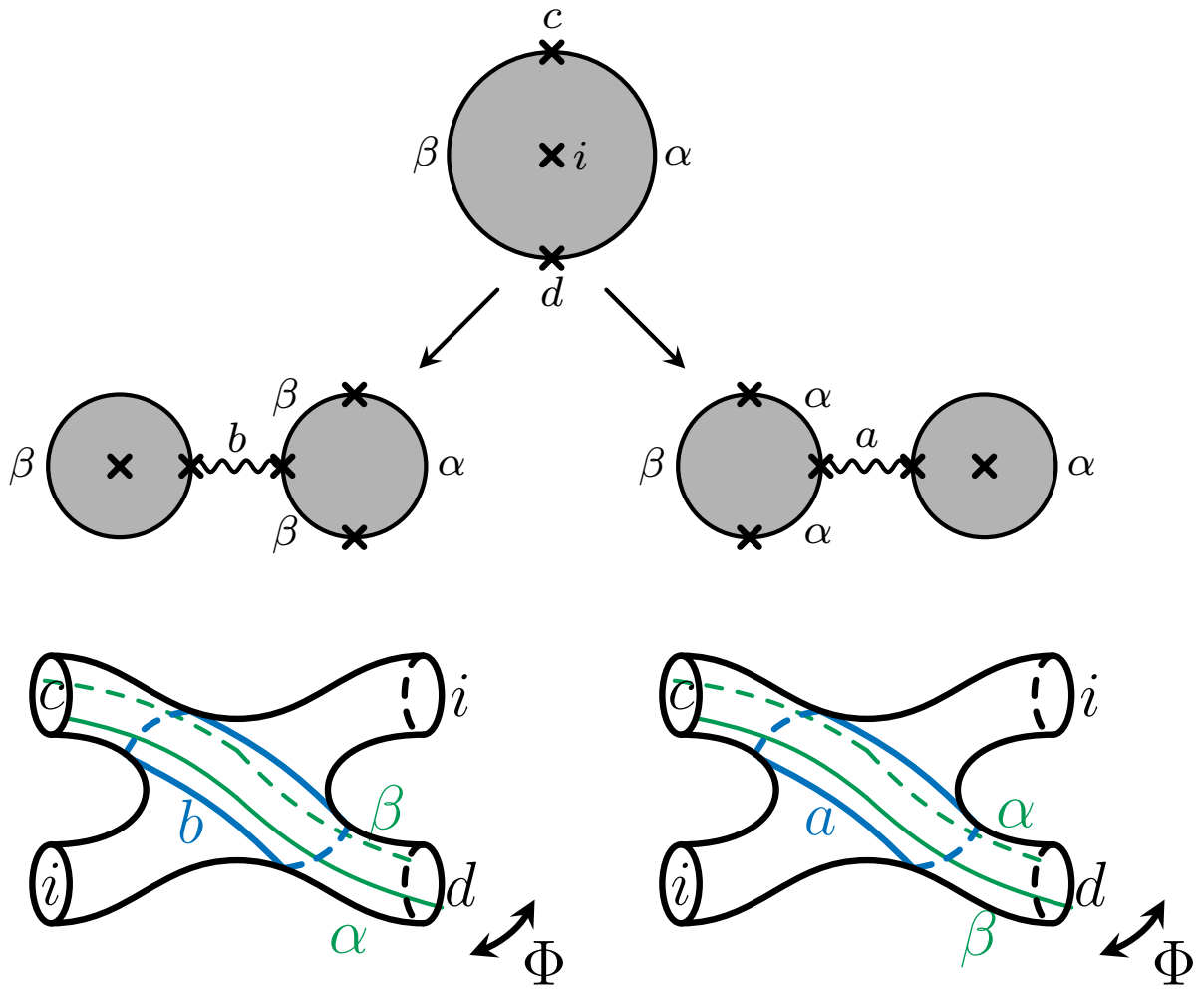
\begin{figure}[ht]
\centering
\begin{tikzpicture}[x=1cm,y=1cm, line cap=round, line join=round, >=stealth, scale=0.95]
    \begin{scope}[shift={(0,1.68)}]
        \filldraw[bcft surface] (0,0) circle[radius=0.72];
        \node[bcft insert] at (0,0) {};
        \node[bcft insert] at (0,0.72) {};
        \node[bcft insert] at (0,-0.72) {};
        \node[bcft label] at (-0.88,0) {$\beta$};
        \node[bcft label] at (0.88,0) {$\alpha$};
        \node[bcft label] at (0,0.95) {$c$};
        \node[bcft label] at (0,-0.95) {$d$};
        \node[bcft label] at (0.2,0) {$i$};
    \end{scope}

    \draw[bcft arrow] (-0.38,0.74) -- (-0.93,0.19);
    \draw[bcft arrow] (0.38,0.74) -- (0.93,0.19);

    \begin{scope}[shift={(-2.2,-0.49)}]
        \filldraw[bcft surface] (-0.82,0) circle[radius=0.5];
        \filldraw[bcft surface] (0.82,0) circle[radius=0.5];
        \node[bcft insert] at (-0.82,0) {};
        \node[bcft insert] at (0.82,0.5) {};
        \node[bcft insert] at (0.82,-0.5) {};
        \node[bcft insert] at (-0.32,0) {};
        \node[bcft insert] at (0.32,0) {};
        \draw[bcft propagator] (-0.32,0) -- (0.32,0);
        \node[bcft label] at (-1.5,0) {$\beta$};
        \node[bcft label] at (1.5,0) {$\alpha$};
        \node[bcft label] at (0.34,0.48) {$\beta$};
        \node[bcft label] at (0.34,-0.48) {$\beta$};
        \node[bcft label] at (0,0.2) {$b$};
    \end{scope}

    \begin{scope}[shift={(-2.2,-2.75)}, xscale=.65, yscale=.55]
        \draw[thick, ForestGreen, bend left=15] (2.2,-1.5) to (0.0,-0.1);
        \draw[thick, ForestGreen, bend right=15] (0,-0.1) to (-1.8,0.9);
        \draw[thick, dashed, ForestGreen, bend left=15] (1.85,-0.9) to (0.0,0.5);
        \draw[thick, dashed, ForestGreen, bend right=15] (0,0.5) to (-2.2,1.4);
        \node[ForestGreen] at (1.6,-0.3) {$\beta$};
        \node[ForestGreen] at (1.2,-1.9) {$\alpha$};
        \draw[very thick, RoyalBlue, bend left=10] (-1.15,.4) to (.5,-1);
        \draw[very thick, RoyalBlue, bend right=10] (1.15,-.4) to (-.5,1);
        \draw[very thick, RoyalBlue, bend left=30, dashed] (-1.2,.45) to (-.5,1);
        \draw[very thick, RoyalBlue, bend left=30, dashed] (1.2,-.45) to (.5,-1);
        \draw[very thick] (-2,1.2) circle (.2 and .5);
        \draw[very thick] (-2,-1.2) circle (.2 and .5);
        \begin{scope}[shift={(2,1.2)}, xscale=.4]
            \draw[very thick] (0,-.5) arc (-90:90:.5);
            \draw[very thick, dashed] (0,.5) arc (90:270:.5);
        \end{scope}
        \begin{scope}[shift={(2,-1.2)}, xscale=.4]
            \draw[very thick] (0,-.5) arc (-90:90:.5);
            \draw[very thick, dashed] (0,.5) arc (90:270:.5);
        \end{scope}
        \draw[very thick, out=0, in=180] (-2,1.7) to (0,.9) to (2,1.7);
        \draw[very thick, out=0, in=180] (-2,-1.7) to (0,-.9) to (2,-1.7);
        \draw[very thick, out=0, in=0, looseness=2.5] (-2,-.7) to (-2,.7);
        \draw[very thick, out=180, in=180, looseness=2.5] (2,-.7) to (2,.7);
        \node at (-2,-1.2) {$i$}; 
        \node at (-2,1.2) {$c$};
        \node at (2.4,1.2) {$i$};            
        \node at (2.4,-1.2) {$d$};
        \node[RoyalBlue] at (-0.5,-0.4) {$b$};
        \draw[very thick, <->, bend right=20] (2.5,-2.1) to (3.2,-1.4);
        \node at (3.3,-2.2) {$\Phi$};
    \end{scope}

    \begin{scope}[shift={(2.2,-0.49)}]
        \filldraw[bcft surface] (-0.82,0) circle[radius=0.5];
        \filldraw[bcft surface] (0.82,0) circle[radius=0.5];
        \node[bcft insert] at (-0.82,0.5) {};
        \node[bcft insert] at (-0.82,-0.5) {};
        \node[bcft insert] at (0.82,0) {};
        \node[bcft insert] at (-0.32,0) {};
        \node[bcft insert] at (0.32,0) {};
        \draw[bcft propagator] (-0.32,0) -- (0.32,0);
        \node[bcft label] at (-1.5,0) {$\beta$};
        \node[bcft label] at (-0.34,0.48) {$\alpha$};
        \node[bcft label] at (-0.34,-0.48) {$\alpha$};
        \node[bcft label] at (1.5,0) {$\alpha$};
        \node[bcft label] at (0,0.2) {$a$};
    \end{scope}

    \begin{scope}[shift={(2.2,-2.75)}, xscale=.65, yscale=.55]
        \draw[thick, ForestGreen, bend left=15] (2.2,-1.5) to (0.0,-0.1);
        \draw[thick, ForestGreen, bend right=15] (0,-0.1) to (-1.8,0.9);
        \draw[thick, dashed, ForestGreen, bend left=15] (1.85,-0.9) to (0.0,0.5);
        \draw[thick, dashed, ForestGreen, bend right=15] (0,0.5) to (-2.2,1.4);
        \node[ForestGreen] at (1.6,-0.3) {$\alpha$};
        \node[ForestGreen] at (1.2,-1.9) {$\beta$};
        \draw[very thick, RoyalBlue, bend left=10] (-1.15,.4) to (.5,-1);
        \draw[very thick, RoyalBlue, bend right=10] (1.15,-.4) to (-.5,1);
        \draw[very thick, RoyalBlue, bend left=30, dashed] (-1.2,.45) to (-.5,1);
        \draw[very thick, RoyalBlue, bend left=30, dashed] (1.2,-.45) to (.5,-1);
        \draw[very thick] (-2,1.2) circle (.2 and .5);
        \draw[very thick] (-2,-1.2) circle (.2 and .5);
        \begin{scope}[shift={(2,1.2)}, xscale=.4]
            \draw[very thick] (0,-.5) arc (-90:90:.5);
            \draw[very thick, dashed] (0,.5) arc (90:270:.5);
        \end{scope}
        \begin{scope}[shift={(2,-1.2)}, xscale=.4]
            \draw[very thick] (0,-.5) arc (-90:90:.5);
            \draw[very thick, dashed] (0,.5) arc (90:270:.5);
        \end{scope}
        \draw[very thick, out=0, in=180] (-2,1.7) to (0,.9) to (2,1.7);
        \draw[very thick, out=0, in=180] (-2,-1.7) to (0,-.9) to (2,-1.7);
        \draw[very thick, out=0, in=0, looseness=2.5] (-2,-.7) to (-2,.7);
        \draw[very thick, out=180, in=180, looseness=2.5] (2,-.7) to (2,.7);
        \node at (-2,-1.2) {$i$}; 
        \node at (-2,1.2) {$c$};
        \node at (2.4,1.2) {$i$};            
        \node at (2.4,-1.2) {$d$};
        \node[RoyalBlue] at (-0.5,-0.4) {$a$};
        \draw[very thick, <->, bend right=20] (2.5,-2.1) to (3.2,-1.4);
        \node at (3.3,-2.2) {$\Phi$};
    \end{scope}

\end{tikzpicture}
\caption{Disk correlation function with one bulk and two boundary insertions in the two boundary-channel decompositions.
Below, we show the orientation double cover $\widehat{\Sigma}$ together with the corresponding pair-of-pants decomposition in each channel.}
\label{fig:crossing disk 2bdry 1bulk}
\end{figure}

\paragraph{Crossing from disk with one bulk and two boundary insertions.} 
A further consistency condition on the BCFT data obtained in the procedure above follows from the disk correlation function with one bulk and two boundary insertions, depicted in figure \ref{fig:crossing disk 2bdry 1bulk}. The crossing relation compares the two boundary-channel decompositions obtained by bringing the bulk operator toward either of the two boundary segments. Both decompositions involve sphere four-point conformal blocks on the orientation double cover. However, the corresponding blocks lie on branches related by a non-trivial monodromy, in which a boundary puncture is transported around one of the punctures associated with the bulk insertion. We explain this monodromy in greater detail for the Liouville case in the following section.

\begin{figure}[htbp]
\centering
\begin{tikzpicture}[x=1cm,y=1cm,line cap=round,line join=round,>=stealth,scale=0.95]
    \begin{scope}[shift={(0,1.65)}]
        \filldraw[bcft surface] (-1.05,-.44) -- (1.05,-.44)
            -- (1.05,.44) -- (-1.05,.44) -- cycle;
        \filldraw[bcft surface] (-1.05,0) ellipse (.28 and .44);
        \fill[black!30] (1.05,0) ellipse (.28 and .44);
        \draw[black,thick] (1.05,.44)
            arc[start angle=90,end angle=-90,x radius=.28,y radius=.44];
        \draw[black,thick,dashed] (1.05,.44)
            arc[start angle=90,end angle=270,x radius=.28,y radius=.44];
        \node[bcft insert] at (-1.25,.31) {};
        \node[bcft insert] at (1.25,.31) {};
        \node[bcft label] at (-1.44,.50) {$b$};
        \node[bcft label] at (1.44,.50) {$a$};
        \node[bcft label] at (-1.38,-.42) {$\beta$};
        \node[bcft label] at (1.38,-.42) {$\alpha$};
    \end{scope}
    \draw[bcft arrow] (-.65,1.03) -- (-1.55,.65);
    \draw[bcft arrow] (.65,1.03) -- (1.55,.65);

    \begin{scope}[shift={(-2.6,-.4)}]
        \filldraw[bcft surface] (-.7,0) circle[radius=.5];
        \filldraw[bcft surface] (.7,0) circle[radius=.5];
        \draw[bcft propagator] (-.65,0) -- (.65,0);
        \node[bcft insert] at (-.7,0) {};
        \node[bcft insert] at (.7,0) {};
        \node[bcft insert] at (-1.2,0) {};
        \node[bcft insert] at (1.2,0) {};
        \node[bcft label,left] at (-1.23,.12) {$b$};
        \node[bcft label,right] at (1.23,.12) {$a$};
        \node[bcft label] at (-1.26,-.39) {$\beta$};
        \node[bcft label] at (1.26,-.39) {$\alpha$};
        \node[bcft label] at (0,.2) {$j$};
    \end{scope}

    \begin{scope}[shift={(2.6,-.4)}]
        \filldraw[bcft surface] (-.7,0) circle[radius=.5];
        \filldraw[bcft surface] (.7,0) circle[radius=.5];
        \draw[bcft propagator] (-.2,0) -- (.2,0);
        \draw[bcft propagator] (-.7,-.5)
            .. controls (-.7,-.82) and (-1.55,-.82) .. (-1.55,-.15)
            .. controls (-1.55,.43) and (-1.24,.9) .. (-.85,.9)
            .. controls (-.15,.9) and (.7,.9) .. (.7,.5);
        \node[bcft insert] at (-1.2,0) {};
        \node[bcft insert] at (-.2,0) {};
        \node[bcft insert] at (-.7,-.5) {};
        \node[bcft insert] at (.2,0) {};
        \node[bcft insert] at (1.2,0) {};
        \node[bcft insert] at (.7,.5) {};
        \node[bcft label] at (-.99,0) {$b$};
        \node[bcft label,right] at (1.23,.12) {$a$};
        \node[bcft label] at (0,-.2) {$d$};
        \node[bcft label] at (0,.65) {$e$};
        \node[bcft label] at (-1.13,.45) {$\beta$};
        \node[bcft label] at (-1.13,-.47) {$\beta$};
        \node[bcft label] at (-.28,-.46) {$\alpha$};
        \node[bcft label] at (.27,.45) {$\beta$};
        \node[bcft label] at (1.02,.49) {$\alpha$};
        \node[bcft label] at (.7,-.68) {$\alpha$};
    \end{scope}

    \node[inner sep=0] at (-2.6,-2.5) {\scalebox{0.75}{%
\begin{tikzpicture}[baseline={([yshift=-.5ex]current bounding box.center)}]
        \draw[very thick, out=180, in=0] (0,1.1) to (-1.6,.5);
        \draw[very thick, out=180, in=0] (0,-1.1) to (-1.6,-.5);
        \draw[very thick, out=0, in=180] (0,1.1) to (1.6,.5);
        \draw[very thick, out=0, in=180] (0,-1.1) to (1.6,-.5);
        \draw[very thick, RoyalBlue, dashed] (0,1.1)
            .. controls (-.24,.85) and (-.24,.48) .. (0,.2);
        \draw[very thick, RoyalBlue] (0,1.1)
            .. controls (.24,.85) and (.24,.48) .. (0,.2);
        \draw[very thick, RoyalBlue, dashed] (0,-.23)
            .. controls (-.24,-.52) and (-.24,-.85) .. (0,-1.1);
        \draw[very thick, RoyalBlue] (0,-.23)
            .. controls (.24,-.52) and (.24,-.85) .. (0,-1.1);
        \draw[very thick, bend left=70] (-.5,-.075) to (.5,-.075);
        \draw[very thick, bend right=70] (-.6,.1) to (.6,.1);
        \draw[ForestGreen, very thick, out=-10, in=-110, looseness=1]
            (-1.44,-.3) to (-.5,-.05);
        \draw[ForestGreen, dashed, very thick, out=10, in=110, looseness=.7]
            (-1.768,.27) to (-.5,0);
        \draw[Orange, very thick, out=190, in=-70, looseness=1]
            (1.44,-.3) to (.5,-.05);
        \draw[Orange, dashed, very thick, out=170, in=70, looseness=.7]
            (1.768,.27) to (.5,0);
        \node[ForestGreen, left, inner sep=1pt] at (-1.77,.3) {$\beta$};
        \node[Orange, right, inner sep=1pt] at (1.77,.3) {$\alpha$};
        \draw[very thick] (-1.6,0) ellipse (.2 and .5);
        \draw[very thick] (1.6,0) ellipse (.2 and .5);
        \node at (-1.6,0) {$b$};
        \node at (1.6,0) {$a$};
        \node[black, above, inner sep=1pt] at (0,1.1) {$j$};
        \node[black, below, inner sep=1pt] at (0,-1.1) {$j$};
\end{tikzpicture}
    }};
    \node[inner sep=0] at (2.6,-2.5) {\scalebox{0.75}{%
\begin{tikzpicture}[baseline={([yshift=-.5ex]current bounding box.center)}, line cap=round, line join=round]
        \draw[very thick] (-2.7,-0.4)
            .. controls (-2.03,-0.4) and (-1.95,-1.16) .. (-1.1,-1.16);
        \draw[very thick] (-1.1,-1.16)
            .. controls (-0.75,-1.16) and (-0.47813,-1.07) .. (-0.25703,-0.935);
        \draw[very thick, dashed] (-0.25703,-0.935)
            .. controls (0.22938,-0.638) and (0.47,-0.1232) .. (0.756,0.13024);
        \draw[very thick] (0.756,0.13024)
            .. controls (0.86,0.2224) and (0.97,0.28) .. (1.1,0.28);
        \draw[very thick] (1.1,0.28)
            .. controls (1.376,0.28) and (1.6,0.155) .. (1.6,0);
        \draw[very thick] (2.7,0.4)
            .. controls (2.03,0.4) and (1.95,1.16) .. (1.1,1.16);
        \draw[very thick] (1.1,1.16)
            .. controls (0.75,1.16) and (0.47813,1.07) .. (0.25703,0.935);
        \draw[very thick, dashed] (0.25703,0.935)
            .. controls (-0.22938,0.638) and (-0.47,0.1232) .. (-0.756,-0.13024);
        \draw[very thick] (-0.756,-0.13024)
            .. controls (-0.86,-0.2224) and (-0.97,-0.28) .. (-1.1,-0.28);
        \draw[very thick] (-1.1,-0.28)
            .. controls (-1.376,-0.28) and (-1.6,-0.155) .. (-1.6,0);
        \draw[very thick] (-2.7,0.4)
            .. controls (-2.03,0.4) and (-1.95,1.16) .. (-1.1,1.16);
        \draw[very thick] (-1.1,1.16)
            .. controls (0.3,1.16) and (0.45,-0.28) .. (1.1,-0.28);
        \draw[very thick] (1.1,-0.28)
            .. controls (1.376,-0.28) and (1.6,-0.155) .. (1.6,0);
        \draw[very thick] (2.7,-0.4)
            .. controls (2.03,-0.4) and (1.95,-1.16) .. (1.1,-1.16);
        \draw[very thick] (1.1,-1.16)
            .. controls (-0.3,-1.16) and (-0.45,0.28) .. (-1.1,0.28);
        \draw[very thick] (-1.1,0.28)
            .. controls (-1.376,0.28) and (-1.6,0.155) .. (-1.6,0);
        \draw[ForestGreen, very thick] (-2.54,-0.24)
            .. controls (-1.95,-0.24) and (-1.87,-0.84) .. (-1.1,-0.84);
        \draw[ForestGreen, very thick] (-1.1,-0.84)
            .. controls (-0.775,-0.84) and (-0.52188,-0.755) .. (-0.31328,-0.6275);
        \draw[ForestGreen, very thick, dashed] (-0.31328,-0.6275)
            .. controls (0.14563,-0.347) and (0.389,0.1392) .. (0.708,0.37856);
        \draw[ForestGreen, very thick] (0.708,0.37856)
            .. controls (0.824,0.4656) and (0.95,0.52) .. (1.1,0.52);
        \draw[ForestGreen, very thick] (1.1,0.52)
            .. controls (1.376,0.52) and (1.6,0.287) .. (1.6,0);
        \draw[ForestGreen, very thick, dashed] (1.6,0)
            .. controls (1.6,-0.287) and (1.376,-0.52) .. (1.1,-0.52);
        \draw[ForestGreen, very thick, dashed] (1.1,-0.52)
            .. controls (0.35,-0.52) and (0.2,0.84) .. (-1.1,0.84);
        \draw[ForestGreen, very thick, dashed] (-1.1,0.84)
            .. controls (-1.87,0.84) and (-1.95,0.24) .. (-2.86,0.24);
        \draw[Orange, very thick] (2.54,-0.24)
            .. controls (1.95,-0.24) and (1.87,-0.84) .. (1.1,-0.84);
        \draw[Orange, very thick] (1.1,-0.84)
            .. controls (-0.2,-0.84) and (-0.35,0.52) .. (-1.1,0.52);
        \draw[Orange, very thick] (-1.1,0.52)
            .. controls (-1.376,0.52) and (-1.6,0.287) .. (-1.6,0);
        \draw[Orange, very thick, dashed] (-1.6,0)
            .. controls (-1.6,-0.287) and (-1.376,-0.52) .. (-1.1,-0.52);
        \draw[Orange, very thick, dashed] (-1.1,-0.52)
            .. controls (-0.35,-0.52) and (-0.2,0.84) .. (1.1,0.84);
        \draw[Orange, very thick, dashed] (1.1,0.84)
            .. controls (1.87,0.84) and (1.95,0.24) .. (2.86,0.24);
        \draw[RoyalBlue, very thick, dashed] (-1.1,1.16)
            arc[start angle=90, end angle=270, x radius=.2, y radius=.44];
        \draw[RoyalBlue, very thick] (-1.1,1.16)
            arc[start angle=90, end angle=-90, x radius=.2, y radius=.44];
        \draw[RoyalBlue, very thick, dashed] (1.1,1.16)
            arc[start angle=90, end angle=270, x radius=.2, y radius=.44];
        \draw[RoyalBlue, very thick] (1.1,1.16)
            arc[start angle=90, end angle=-90, x radius=.2, y radius=.44];
        \draw[very thick] (-2.7,0) ellipse (.2 and .4);
        \draw[very thick] (2.7,0) ellipse (.2 and .4);
        \node at (-2.7,0) {$b$};
        \node at (2.7,0) {$a$};
        \node[ForestGreen, left, inner sep=1pt] at (-2.87,.24) {$\beta$};
        \node[Orange, right, inner sep=1pt] at (2.87,.24) {$\alpha$};
        \node[black, above, inner sep=1pt] at (-1.1,1.16) {$d$};
        \node[black, above, inner sep=1pt] at (1.1,1.16) {$e$};
\end{tikzpicture}
    }};
\end{tikzpicture}
\caption{Annulus with one boundary insertion $a$ on $\alpha$ and one insertion $b$
on $\beta$, decomposed in the bulk (left) and boundary (right) channels.
The lower panels show the corresponding orientation double covers $\widehat{\Sigma}$,
with intermediate labels $j$ and $d,e$, respectively. The fixed curve corresponding to the boundary $\alpha$ is drawn in orange rather than green to distinguish it from the one corresponding to $\beta$. The same coloring is used for the boundary $s_2$ in \eqref{eq:FZZT annulus 1bdry one each bdry}.}
\label{fig:crossing annulus 1bdry each bdry}
\end{figure}
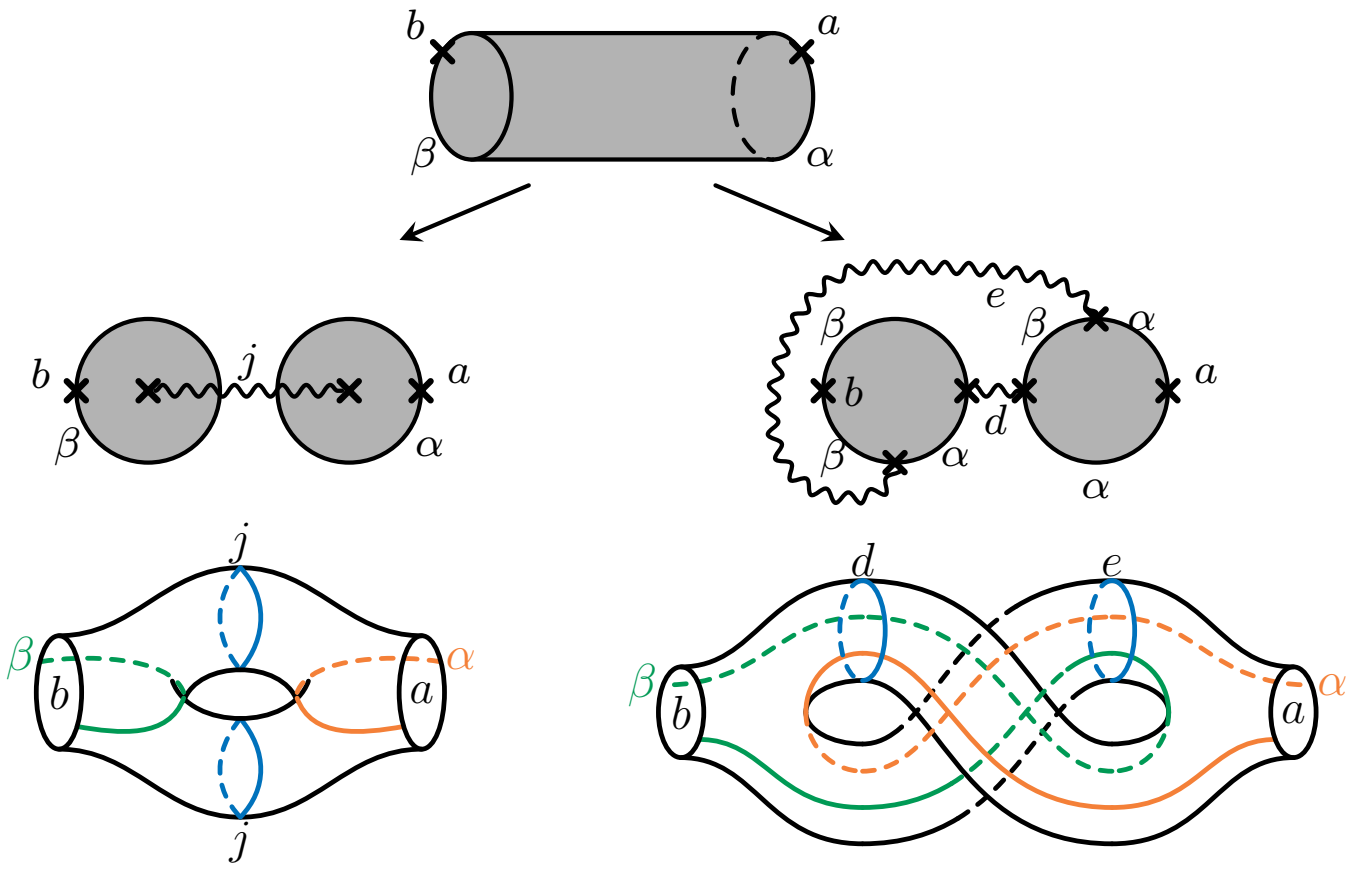

\paragraph{Crossing from annulus with one insertion on each boundary.}
The next crossing condition to consider is the one stemming from the bulk and boundary channels of the annulus with one insertion on each boundary, depicted in figure \ref{fig:crossing annulus 1bdry each bdry}. 
Both channels are expanded in necklace-channel blocks of the doubled surface (a twice-punctured torus), but the two pair-of-pants decompositions are cut along dual cycles, and so the blocks are related by a non-trivial crossing transformation, which we discuss in detail in section \ref{sec:FZZT bootstrap}.

\begin{figure}[ht]
\centering
\begin{tikzpicture}[x=1cm,y=1cm,line cap=round,line join=round,>=stealth,scale=.95]
    \begin{scope}[shift={(0,1.68)}]
        \filldraw[bcft surface] (0,0) circle[radius=.72];
        \node[bcft insert] at (-.28,0) {};
        \node[bcft insert] at (.28,0) {};
        \node[bcft insert] at (0,.72) {};
        \node[bcft label] at (0,.96) {$a$};
        \node[bcft label] at (.66,-.66) {$\alpha$};
        \node[bcft label] at (.28,-.25) {$j$};
        \node[bcft label] at (-.28,-.25) {$i$};
    \end{scope}

    \draw[bcft arrow] (-.38,.74) -- (-.93,.19);
    \draw[bcft arrow] (.38,.74) -- (.93,.19);

    \begin{scope}[shift={(-2.2,-.49)}]
        \filldraw[bcft surface] (-.85,0) circle[radius=.58];
        \draw[black,thick] (-1.43,0)
            arc[start angle=180,end angle=360,x radius=.58,y radius=.16];
        \draw[black,thick,dashed] (-1.43,0)
            arc[start angle=180,end angle=0,x radius=.58,y radius=.16];
        \filldraw[bcft surface] (1.08,0) circle[radius=.5];
        \draw[bcft propagator] (-.66,0) -- (1.08,0);
        \node[bcft insert] at (-.66,0) {};
        \node[bcft insert] at (-1.04,.26) {};
        \node[bcft insert] at (-1.04,-.26) {};
        \node[bcft insert] at (1.08,0) {};
        \node[bcft insert] at (1.58,0) {};
        \node[bcft label,right] at (1.62,.08) {$a$};
        \node[bcft label] at (-1.23,.29) {$i$};
        \node[bcft label] at (-1.23,-.29) {$j$};
        \node[bcft label] at (1.64,-.39) {$\alpha$};
        \node[bcft label] at (.2,.2) {$k$};
    \end{scope}

    \begin{scope}[shift={(2.2,-.49)}]
        \filldraw[bcft surface] (-1.5,0) circle[radius=.38];
        \filldraw[bcft surface] (0,0) circle[radius=.52];
        \filldraw[bcft surface] (1.5,0) circle[radius=.38];
        \draw[bcft propagator] (-1.12,0) -- (-.52,0);
        \draw[bcft propagator] (.52,0) -- (1.12,0);
        \node[bcft insert] at (-1.5,0) {};
        \node[bcft insert] at (1.5,0) {};
        \node[bcft insert] at (-1.12,0) {};
        \node[bcft insert] at (-.52,0) {};
        \node[bcft insert] at (.52,0) {};
        \node[bcft insert] at (1.12,0) {};
        \node[bcft insert] at (0,.52) {};
        \node[bcft label] at (0,.78) {$a$};
        \node[bcft label] at (-1.5,-.22) {$i$};
        \node[bcft label] at (1.5,-.22) {$j$};
        \node[bcft label] at (-.82,.2) {$d$};
        \node[bcft label] at (.82,.2) {$e$};
        \node[bcft label] at (-1.65,.56) {$\alpha$};
        \node[bcft label] at (1.65,.56) {$\alpha$};
        \node[bcft label] at (-.37,.62) {$\alpha$};
        \node[bcft label] at (.37,.62) {$\alpha$};
        \node[bcft label] at (0,-.70) {$\alpha$};
    \end{scope}

    \begin{scope}[shift={(-2.2,-3.35)},xscale=.65,yscale=.55]
        \draw[very thick] (-2,1.7)
            .. controls (-1.62,1.7) and (-1.38,1.35) .. (-1,1.35)
            .. controls (-.62,1.35) and (-.45,1.65) .. (-.45,2.35);
        \draw[very thick] (2,1.7)
            .. controls (1.62,1.7) and (1.38,1.35) .. (1,1.35)
            .. controls (.62,1.35) and (.45,1.65) .. (.45,2.35);
        \draw[very thick,out=0,in=180] (-2,-1.7) to (0,-.9) to (2,-1.7);
        \draw[very thick] (-2,-.7)
            .. controls (-1.24,-.7) and (-1.24,.7) .. (-2,.7);
        \draw[very thick] (2,-.7)
            .. controls (1.24,-.7) and (1.24,.7) .. (2,.7);
        \draw[very thick,ForestGreen] (-.12,2.18)
            .. controls (-.25,1.45) and (-.25,-.55) .. (0,-.9);
        \draw[very thick,ForestGreen,dashed] (0,-.9)
            .. controls (.25,-.55) and (.25,1.80) .. (.12,2.52);
        \node[ForestGreen,font=\small] at (-.48,.72) {$\alpha$};
        \draw[very thick,RoyalBlue] (-1,1.35)
            arc[start angle=90,end angle=270,x radius=.24,y radius=1.325];
        \draw[very thick,RoyalBlue,dashed] (-1,1.35)
            arc[start angle=90,end angle=-90,x radius=.24,y radius=1.325];
        \draw[very thick,RoyalBlue] (1,1.35)
            arc[start angle=90,end angle=-90,x radius=.24,y radius=1.325];
        \draw[very thick,RoyalBlue,dashed] (1,1.35)
            arc[start angle=90,end angle=270,x radius=.24,y radius=1.325];
        \draw[very thick] (-2,1.2) ellipse (.2 and .5);
        \draw[very thick] (-2,-1.2) ellipse (.2 and .5);
        \begin{scope}[shift={(2,1.2)},xscale=.4]
            \draw[very thick] (0,-.5) arc (-90:90:.5);
            \draw[very thick,dashed] (0,.5) arc (90:270:.5);
        \end{scope}
        \begin{scope}[shift={(2,-1.2)},xscale=.4]
            \draw[very thick] (0,-.5) arc (-90:90:.5);
            \draw[very thick,dashed] (0,.5) arc (90:270:.5);
        \end{scope}
        \draw[very thick] (0,2.35) ellipse (.45 and .18);
        \node[above,inner sep=2pt] at (0,2.53) {$a$};
        \node at (-2,1.2) {$i$};
        \node at (-2,-1.2) {$j$};
        \node at (2.4,1.2) {$i$};
        \node at (2.4,-1.2) {$j$};
        \node[RoyalBlue,font=\small] at (-.55,-.48) {$k$};
        \node[RoyalBlue,font=\small] at (.55,-.48) {$k$};
        \draw[very thick,<->,bend right=20] (-1.25,-1.9)
            to node[below] {$\Phi$} (1.25,-1.9);
    \end{scope}

    \begin{scope}[shift={(2.2,-3.35)},xscale=.65,yscale=.55]
        \draw[very thick] (-2,1.7)
            .. controls (-1.62,1.7) and (-1.38,1.35) .. (-1,1.35)
            .. controls (-.62,1.35) and (-.45,1.65) .. (-.45,2.35);
        \draw[very thick] (2,1.7)
            .. controls (1.62,1.7) and (1.38,1.35) .. (1,1.35)
            .. controls (.62,1.35) and (.45,1.65) .. (.45,2.35);
        \draw[very thick,out=0,in=180] (-2,-1.7) to (0,-.9) to (2,-1.7);
        \draw[very thick] (-2,-.7)
            .. controls (-1.24,-.7) and (-1.24,.7) .. (-2,.7);
        \draw[very thick] (2,-.7)
            .. controls (1.24,-.7) and (1.24,.7) .. (2,.7);
        \draw[very thick,ForestGreen] (-.35,2.24)
            .. controls (-.33,1.72) and (-.65,1.35) .. (-1,1.35);
        \draw[very thick,ForestGreen,dashed,bend right=30] (-1.1,1.35) to (-1.39,0);
        \draw[very thick,ForestGreen] (-1.37,0)
            .. controls (-.60,-.10) and (.60,-.10) .. (1.37,0);
        \draw[very thick,ForestGreen,dashed,bend left=30] (1.1,1.35) to (1.39,0);
        \draw[very thick,ForestGreen] (1,1.35)
            .. controls (.65,1.35) and (.33,1.72) .. (.35,2.24);
        \node[ForestGreen] at (0,.25) {$\alpha$};
        \draw[very thick,RoyalBlue] (-1,1.35)
            arc[start angle=90,end angle=270,x radius=.24,y radius=1.325];
        \draw[very thick,RoyalBlue,dashed] (-1,1.35)
            arc[start angle=90,end angle=-90,x radius=.24,y radius=1.325];
        \draw[very thick,RoyalBlue] (1,1.35)
            arc[start angle=90,end angle=-90,x radius=.24,y radius=1.325];
        \draw[very thick,RoyalBlue,dashed] (1,1.35)
            arc[start angle=90,end angle=270,x radius=.24,y radius=1.325];
        \draw[very thick] (-2,1.2) ellipse (.2 and .5);
        \draw[very thick] (-2,-1.2) ellipse (.2 and .5);
        \begin{scope}[shift={(2,1.2)},xscale=.4]
            \draw[very thick] (0,-.5) arc (-90:90:.5);
            \draw[very thick,dashed] (0,.5) arc (90:270:.5);
        \end{scope}
        \begin{scope}[shift={(2,-1.2)},xscale=.4]
            \draw[very thick] (0,-.5) arc (-90:90:.5);
            \draw[very thick,dashed] (0,.5) arc (90:270:.5);
        \end{scope}
        \draw[very thick] (0,2.35) ellipse (.45 and .18);
        \node[above,inner sep=2pt] at (0,2.53) {$a$};
        \node at (-2,1.2) {$i$};
        \node at (-2,-1.2) {$i$};
        \node at (2.4,1.2) {$j$};
        \node at (2.4,-1.2) {$j$};
        \node[RoyalBlue,font=\small] at (-.55,-.48) {$d$};
        \node[RoyalBlue,font=\small] at (.55,-.48) {$e$};
        \draw[very thick,<->] (2.95,-.55) -- node[right] {$\Phi$} (2.95,.55);
    \end{scope}

\end{tikzpicture}
\caption{Disk with two bulk insertions $i,j$ and one boundary insertion $a$ on the boundary with condition $\alpha$, decomposed in the bulk (left) and boundary (right) channels.
The lower panels show the corresponding orientation double covers $\widehat{\Sigma}$,
with intermediate labels $k$ and $d,e$, respectively.}
\label{fig:crossing relation disk two bulk one bdry}
\end{figure}
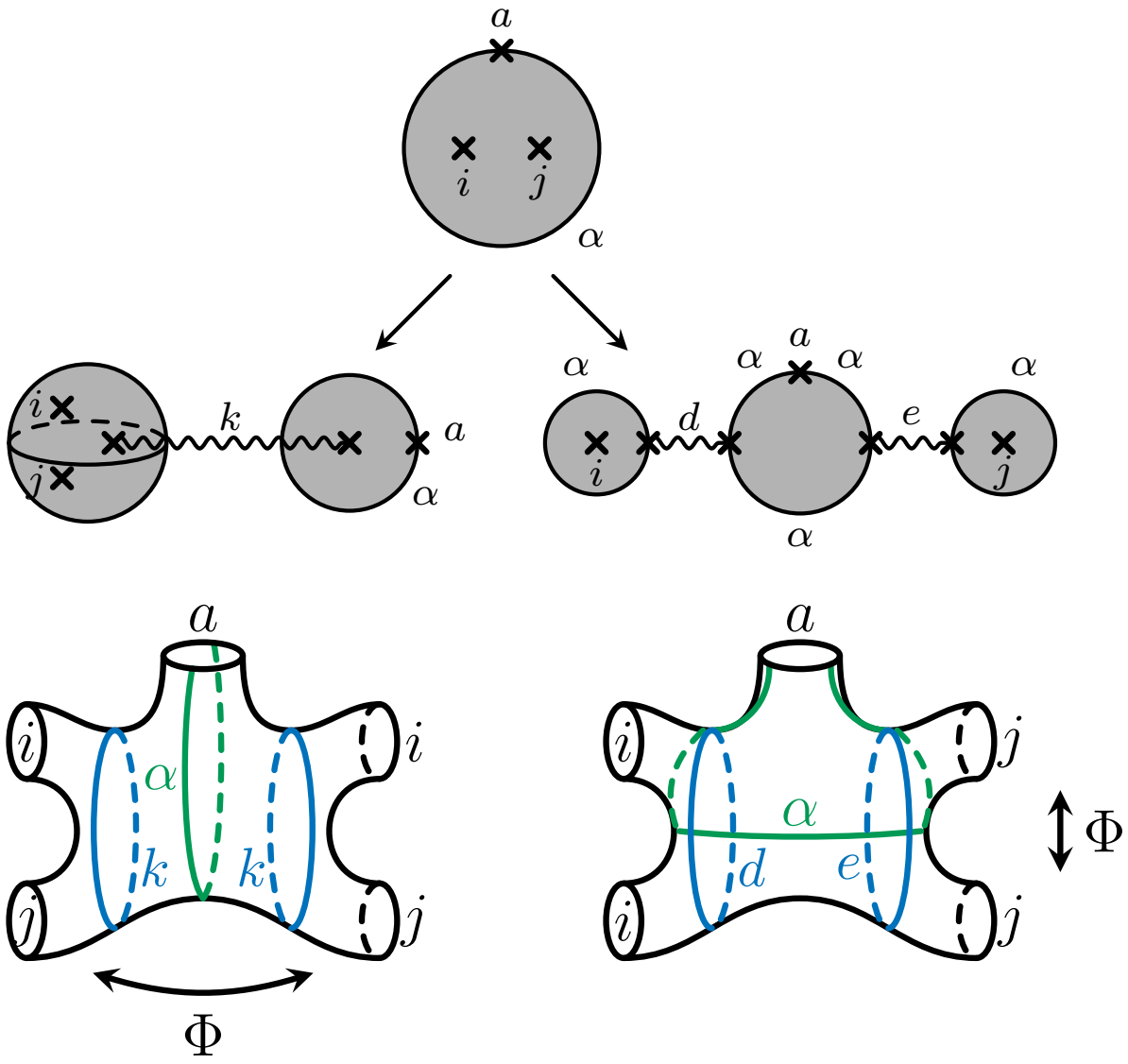

\paragraph{Crossing from disk with one boundary and two bulk insertions.}
The last crossing condition comes from the bulk and boundary channels of the disk with one boundary and two bulk insertions, depicted in figure \ref{fig:crossing relation disk two bulk one bdry}. 
Note that a special case of this crossing relation, where the boundary insertion is the identity, is the one considered in figure \ref{fig:crossing relation for bulk-boundary two-point function}, and from which one can derive the bulk-to-boundary two-point function.
Both channels are expanded into sphere five-point conformal blocks of the doubled surface, but in different channels. 

\subsection{Liouville FZZT BCFT bootstrap}
\label{sec:FZZT bootstrap}
In this section, we will show that the known wavefunctions of bulk vertex operators in the presence of the FZZT conformal boundary condition are sufficient to determine the complete Liouville BCFT data for FZZT boundaries, following the procedure described in the previous section. The Liouville BCFT data for ZZ boundaries can be obtained from the FZZT data by taking careful limits of the Liouville momenta to values corresponding to degenerate Virasoro representations, as we will explain in section \ref{sec:ZZ from FZZT BCFT}.

Much like the bulk sector of Liouville CFT, the FZZT boundary sector of Liouville BCFT also has a continuous spectrum. The boundary Hilbert space $\mathcal{H}^{s_1 s_2}$ on the strip with FZZT boundary conditions $s_1,s_2\in\mathbb{R}_{\geq 0}$ on each side is composed of non-degenerate Virasoro representations. It consists of a continuum of primary boundary operators $\Uop{P}^{s_1 s_2}$ labeled by the Liouville momentum $P\in\mathbb{R}_{\geq 0}$, of conformal weight $h_P = \frac{Q^2}{4} + P^2$ with $Q=b+b^{-1}$, where $c=1+6Q^2$, together with their Virasoro descendants. As in the introduction, we abbreviate $h_i\equiv h_{P_i}$, and similarly for other labels.

The standard cylinder modular bootstrap yields the following wavefunction for a bulk vertex operator $\Vop{P}$ in the presence of the $\text{FZZT}(s)$ boundary condition \cite{Fateev:2000ik,Teschner:2000md}
\begin{align} \label{eq:FZZT wavefunction}
\psidisk{s}{P} =  \frac{2\sqrt{2}\cos(4\pi s P)}{\rho(P)} = \frac{\mathbb{S}_{sP}[\mathds{1}]}{\rho(P)} \,,
\end{align}
where $\rho(P)=4\sqrt{2}\sinh(2\pi bP)\sinh(2\pi b^{-1}P)$ is the bulk integration measure, which may be written in terms of the modular S-matrix $\mathbb{S}_{sP}[\mathds{1}]$ as
\begin{align} \label{eq:rho in terms of S}
\rho(P) = \mathbb{S}_{\mathds{1}P}[\mathds{1}] \equiv \mathbb{S}_{\frac{i}{2}(b+b^{-1}),P}[\mathds{1}] - \mathbb{S}_{\frac{i}{2}(b-b^{-1}),P}[\mathds{1}] \,.
\end{align}
Appendix~\ref{sec:wavefunctions} briefly reviews the bootstrap of wavefunctions in Liouville BCFT.

Let us begin from the disk two-point function of two bulk vertex operators $\Vop{P_1}$ and $\Vop{P_2}$ in the presence of the FZZT boundary condition $s$, as depicted in figure \ref{fig:crossing relation for bulk-boundary two-point function}.
The crossing relation for this correlation function involves an s-channel sphere four-point conformal block, in the OPE channel where the two bulk vertex operators fuse together. It also involves a t-channel conformal block, in the OPE channel where each of the bulk vertex operators fuses with its mirror image across the boundary. 
The main idea is to write the s-channel conformal block as an integral transform of the t-channel conformal block with the use of the fusion kernel $\mathbb{F}$. This allows us to remove the conformal blocks from the crossing relation, and to obtain a direct relation between the bulk-to-boundary two-point function and the bulk three-point function together with the disk one-point function. 
This strategy was discussed for RCFTs in \cite{Cardy:1991tv}.

The precise parametrization of the cross-ratios in the s- and t-channel conformal blocks, or more generally of the moduli, is not important for our discussion, as long as they are related by a crossing transformation. We therefore leave them implicit in the notation for the conformal blocks.
The disk two-point function can then be written as

\begin{align}
\tikz[baseline={([yshift=-1.5ex]current bounding box.center)}]{\pic{disk2={s}}} 
&= \int_0^\infty \!\!\d P' \, \rho(P') C(P_1,P_2,P') \psidisk{s}{P'}
    
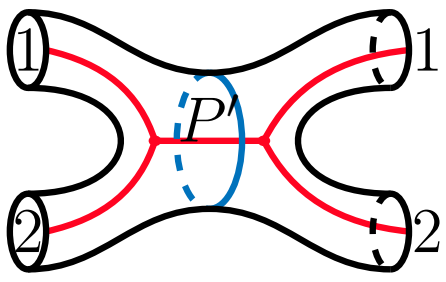
\begin{tikzpicture}[baseline={([yshift=-.5ex]current bounding box.center)}, xscale=.6, yscale=.5]
        \draw[very thick, WilsonRed, bend left=30] (-1.8,1.2) to (-.6,0);
        \draw[very thick, WilsonRed, bend right=30] (-1.8,-1.2) to (-.6,0);
        \draw[very thick, WilsonRed, bend right=30] (2.2,1.2) to (.6,0);
        \draw[very thick, WilsonRed, bend left=30] (2.2,-1.2) to (.6,0);
        \draw[very thick, WilsonRed] (-.6,0) to (.6,0);
        \fill[WilsonRed] (-.6,0) circle (.07);
        \fill[WilsonRed] (.6,0) circle (.07);
        \draw[very thick] (-2,1.2) circle (.2 and .5);
        \draw[very thick] (-2,-1.2) circle (.2 and .5);
        \begin{scope}[shift={(2,1.2)}, xscale=.4]
            \draw[very thick] (0,-.5) arc (-90:90:.5);
            \draw[very thick, dashed] (0,.5) arc (90:270:.5);
        \end{scope}
        \begin{scope}[shift={(2,-1.2)}, xscale=.4]
            \draw[very thick] (0,-.5) arc (-90:90:.5);
            \draw[very thick, dashed] (0,.5) arc (90:270:.5);
        \end{scope}
        \begin{scope}[xscale=.4]
            \draw[very thick, RoyalBlue] (0,-.9) arc (-90:90:.9);
            \draw[very thick, dashed, RoyalBlue] (0,.9) arc (90:270:.9);
        \end{scope}
        \draw[very thick, out=0, in=180] (-2,1.7) to (0,.9) to (2,1.7);
        \draw[very thick, out=0, in=180] (-2,-1.7) to (0,-.9) to (2,-1.7);
        \draw[very thick, out=0, in=0, looseness=2.5] (-2,-.7) to (-2,.7);
        \draw[very thick, out=180, in=180, looseness=2.5] (2,-.7) to (2,.7);
        \node at (-2,1.2) {1};
        \node at (2.4,1.2) {1};            
        \node at (2.4,-1.2) {2};
        \node at (-2,-1.2) {2}; 
        \node at (0,.3) {$P'$};
    \end{tikzpicture}   
\nonumber\\
&= \int_0^\infty \!\!\d P' \int_0^\infty \!\!\d P \, \rho(P') C(P_1,P_2,P') \psidisk{s}{P'} \Fkernel{P'}{P}{P_1}{P_1}{P_2}{P_2}  
    
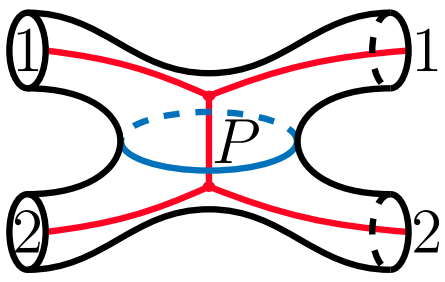
\begin{tikzpicture}[baseline={([yshift=-.5ex]current bounding box.center)}, xscale=.6, yscale=.5]
        \draw[very thick, WilsonRed, bend left=10] (-1.8,1.2) to (0,.6);
        \draw[very thick, WilsonRed, bend right=10] (-1.8,-1.2) to (0,-.6);
        \draw[very thick, WilsonRed, bend right=10] (2.2,1.2) to (0,.6);
        \draw[very thick, WilsonRed, bend left=10] (2.2,-1.2) to (0,-.6);
        \draw[very thick, WilsonRed] (0,-.6) to (0,.6);
        \fill[WilsonRed] (0,.6) circle (.07);
        \fill[WilsonRed] (0,-.6) circle (.07);
        \draw[very thick] (-2,1.2) circle (.2 and .5);
        \draw[very thick] (-2,-1.2) circle (.2 and .5);
        \begin{scope}[shift={(2,1.2)}, xscale=.4]
            \draw[very thick] (0,-.5) arc (-90:90:.5);
            \draw[very thick, dashed] (0,.5) arc (90:270:.5);
        \end{scope}
        \begin{scope}[shift={(2,-1.2)}, xscale=.4]
            \draw[very thick] (0,-.5) arc (-90:90:.5);
            \draw[very thick, dashed] (0,.5) arc (90:270:.5);
        \end{scope}
        \begin{scope}[yscale=.4]
            \draw[very thick, RoyalBlue] (-.97,0) arc (-180:0:.97);
            \draw[very thick, dashed, RoyalBlue] (.97,0) arc (0:180:.97);
        \end{scope}
        \draw[very thick, out=0, in=180] (-2,1.7) to (0,.9) to (2,1.7);
        \draw[very thick, out=0, in=180] (-2,-1.7) to (0,-.9) to (2,-1.7);
        \draw[very thick, out=0, in=0, looseness=2.5] (-2,-.7) to (-2,.7);
        \draw[very thick, out=180, in=180, looseness=2.5] (2,-.7) to (2,.7);
        \node at (-2,1.2) {1};
        \node at (2.4,1.2) {1};            
        \node at (2.4,-1.2) {2};
        \node at (-2,-1.2) {2};   
        \node at (.3,0) {$P$};
    \end{tikzpicture}
\nonumber\\
&\overset{!}{=} \int_0^\infty \!\!\d P \, \mu_{ss}(P) \Bbulkbdy{s}{P_1}{P} \Bbulkbdy{s}{P_2}{P}
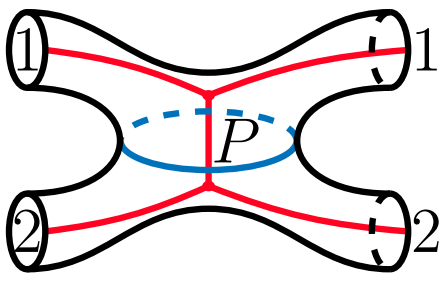
    \begin{tikzpicture}[baseline={([yshift=-.5ex]current bounding box.center)}, xscale=.6, yscale=.5]
        \draw[very thick, WilsonRed, bend left=10] (-1.8,1.2) to (0,.6);
        \draw[very thick, WilsonRed, bend right=10] (-1.8,-1.2) to (0,-.6);
        \draw[very thick, WilsonRed, bend right=10] (2.2,1.2) to (0,.6);
        \draw[very thick, WilsonRed, bend left=10] (2.2,-1.2) to (0,-.6);
        \draw[very thick, WilsonRed] (0,-.6) to (0,.6);
        \fill[WilsonRed] (0,.6) circle (.07);
        \fill[WilsonRed] (0,-.6) circle (.07);
        \draw[very thick] (-2,1.2) circle (.2 and .5);
        \draw[very thick] (-2,-1.2) circle (.2 and .5);
        \begin{scope}[shift={(2,1.2)}, xscale=.4]
            \draw[very thick] (0,-.5) arc (-90:90:.5);
            \draw[very thick, dashed] (0,.5) arc (90:270:.5);
        \end{scope}
        \begin{scope}[shift={(2,-1.2)}, xscale=.4]
            \draw[very thick] (0,-.5) arc (-90:90:.5);
            \draw[very thick, dashed] (0,.5) arc (90:270:.5);
        \end{scope}
        \begin{scope}[yscale=.4]
            \draw[very thick, RoyalBlue] (-.97,0) arc (-180:0:.97);
            \draw[very thick, dashed, RoyalBlue] (.97,0) arc (0:180:.97);
        \end{scope}
        \draw[very thick, out=0, in=180] (-2,1.7) to (0,.9) to (2,1.7);
        \draw[very thick, out=0, in=180] (-2,-1.7) to (0,-.9) to (2,-1.7);
        \draw[very thick, out=0, in=0, looseness=2.5] (-2,-.7) to (-2,.7);
        \draw[very thick, out=180, in=180, looseness=2.5] (2,-.7) to (2,.7);
        \node at (-2,1.2) {1};
        \node at (2.4,1.2) {1};            
        \node at (2.4,-1.2) {2};
        \node at (-2,-1.2) {2};   
        \node at (.3,0) {$P$};
    \end{tikzpicture} \,,\label{eq:Lcrossing disk two-point 1}
\end{align}
where in the last line we noted the crossing relation. Here, $\rho(P)$ is the bulk integration measure and $\mu_{ss}(P)$ is the boundary integration measure on a strip with boundary conditions $s$ on both ends. 
These measures are convention-dependent, and can be absorbed into a normalization of the bulk and boundary operators. Below, we will choose a convenient form for $\mu_{ss}(P)$. 

Importantly, since the conformal blocks are linearly independent, we can equate the integrands in the last two lines to obtain the relation\footnote{Note that all integrals in \eqref{eq:Lcrossing disk two-point 1} are convergent for Liouville momenta in the original spectrum $P_j,P,P'\in\mathbb{R}_{\geq 0}$, and hence we can freely exchange the order of integration.}
\begin{align} \label{eq:Lcrossing disk two-point 2}
\mu_{ss}(P) \Bbulkbdy{s}{P_1}{P} \Bbulkbdy{s}{P_2}{P}
= \int_0^\infty \!\!\d P' \, \rho(P') C(P_1,P_2,P') \psidisk{s}{P'} \Fkernel{P'}{P}{P_1}{P_1}{P_2}{P_2} \,.
\end{align}
The RHS of this equation depends only on known functions: the DOZZ structure constant $C$ and the crossing kernels $\mathbb{F}$ and $\mathbb{S}$. 
In fact, the RHS can be simplified with the use of Moore--Seiberg relations for the fusion kernels \eqref{eq:g12 relation} --- which are derived from the consistency of the bulk CFT data --- in order to arrive at
\begin{align} \label{eq:RHS Lcrossing disk two-point 3}
\int_0^\infty \!\!\d P' \, C(P_1,P_2,P') \mathbb{S}_{sP'}[\mathds{1}] \Fkernel{P'}{P}{P_1}{P_1}{P_2}{P_2}
= \mathbb{S}_{sP_1}[P] \mathbb{S}_{sP_2}[P] \frac{\rho(P) \ex^{-\pi i h_P}C(s,s,P)}{\rho(P_1)\rho(P_2)} \,.
\end{align}
Note that the DOZZ structure constant now appears evaluated at two Liouville momenta equal to the FZZT label $s$. 
The details of this simplification are given in appendix \ref{app:additional details of FZZT bootstrap}. 
Thus, by equating the LHS of \eqref{eq:Lcrossing disk two-point 2} and the RHS of \eqref{eq:RHS Lcrossing disk two-point 3}, we can read off the bulk-to-boundary two-point function $\Bbulkbdy{s}{P_j}{P}$, up to a choice of normalization for the boundary operators which we can fix by choosing a convenient form for the boundary integration measure $\mu_{ss}(P)$.
In particular, a convenient choice is
\begin{align} \label{eq:bdry measure choice}
    \mu_{ss}(P) = \rho(P) C(s,s,P) \,,
\end{align}
so that we obtain the following simple expression for the bulk-to-boundary two-point function,
\begin{align} \label{eq:FZZT bulk-bdry two-point}
\Bbulkbdy{s}{P}{P'} = \frac{\ex^{-\frac{\pi i h_{P'}}{2}}\mathbb{S}_{sP}[P']}{\rho(P)} \,.
\end{align}
An expression for the bulk-to-boundary two-point function of Liouville BCFT was first proposed in \cite{Hosomichi:2001xc}.

\paragraph{Boundary three-point function.}
Next, we consider the annulus with FZZT boundary conditions $s'$ and $s$, and a boundary operator $\Uop{P_1}^{s s}$ inserted on the boundary with condition $s$, as in figure \ref{fig:crossing relation for boundary three-point function}.
Both channel decompositions involve a holomorphic torus one-point conformal block.
Denoting the modulus by $\tau$, the two channels are related by the modular transformation $\tau \mapsto -1/\tau$.
We can therefore use the modular kernel $\mathbb{S}$ to express the bulk-channel block in terms of boundary-channel blocks, whose coefficients can then be equated by linear independence.
Starting with the boundary channel, we have

\begin{align}
    \begin{tikzpicture}[baseline={([yshift=-1.5ex]current bounding box.center)}]
        \filldraw[color=black,fill=black!30, thick] circle (0.35);
        \filldraw[color=black, fill=white, thick]  circle (0.17);
        \node[color=black] at (0,0.51) {\scriptsize $s$};
        \node[color=black] at (0,0) {\scriptsize $s'$};
        \node[cross=3pt, very thick] at (.35,0) {};
        \node at (.6,0) {\scriptsize $P_1$};
    \end{tikzpicture}
&= \int_0^\infty \!\!\d P \, \mu_{ss'}(P) \Cbdry{s'ss}{P_1,P,P}
    \,
    \ex^{-\frac{\pi i}{2}h_1}
    \begin{tikzpicture}[baseline={([yshift=-.5ex]current bounding box.center)}, xscale=.7, yscale=.7]
        \draw[very thick, out=180, in=0] (1,-1.1) to (-.5,-.5);
        \draw[very thick, out=180, in=0] (1,1.1) to (-.5,.5);
        \draw[very thick, out=0, in=90] (1,1.1) to (2.2,0);
        \draw[very thick, out=-90,in=0] (2.2,0) to (1,-1.1);
        \draw[very thick, bend left=70] (.6,-.075) to (1.6,-.075);
        \draw[very thick, bend right=70] (.5,.1) to (1.7,.1);
        \draw[very thick, WilsonRed] (-.325,0) to (0.1,0);
        \fill[WilsonRed] (0.1,0) circle (.07);
        \draw[very thick, WilsonRed, out=50, in=-150] (0.1,0) to (.8,0.6);
        \draw[very thick, WilsonRed, out=30, in=90] (.8,0.6) to (1.85,0.1);
        \draw[very thick, WilsonRed, out=-50, in=150] (0.1,0) to (.8,-0.6);
        \draw[very thick, WilsonRed, out=-30, in=-90] (.8,-0.6) to (1.85,0.1);
        \begin{scope}[shift={(-.5,0)}, xscale=.4]
            \draw[very thick] (0,.5) arc (90:270:.5);
            \draw[very thick] (0,.5) arc (90:-90:.5);
        \end{scope}
        \begin{scope}[shift={(1.875,0)}, xscale=.775, yscale=.4]
            \draw[dashed, very thick, RoyalBlue] (-.4,0) arc (180:360:.4);
            \draw[very thick, RoyalBlue] (-.4,0) arc (180:0:.4);
        \end{scope}
        \node at (.2,-.5) {$P$};
        \node at (-0.5,0) {$1$};
    \end{tikzpicture}
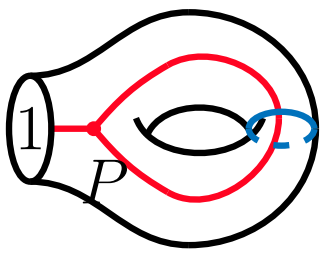
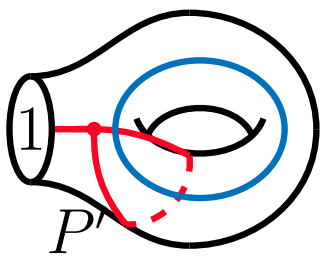
\nonumber\\
&\overset{!}{=} \int_0^\infty \!\!\d P' \, \rho(P') \psidisk{s'}{P'} \Bbulkbdy{s}{P'}{P_1}
    \,\,
    \begin{tikzpicture}[baseline={([yshift=-.5ex]current bounding box.center)}, xscale=.7, yscale=.7]
        \draw[very thick, out=180, in=0] (1,-1.1) to (-.5,-.5);
        \draw[very thick, out=180, in=0] (1,1.1) to (-.5,.5);
        \draw[very thick, out=0, in=90] (1,1.1) to (2.2,0);
        \draw[very thick, out=-90,in=0] (2.2,0) to (1,-1.1);
        \draw[very thick, bend left=70] (.6,-.075) to (1.6,-.075);
        \draw[very thick, bend right=70] (.5,.1) to (1.7,.1);
        \draw[very thick, WilsonRed] (-.325,0) to (0.1,0);
        \fill[WilsonRed] (0.1,0) circle (.07);
        \draw[very thick, WilsonRed, bend left=15] (-.1,0) to (1,-.25);
        \draw[very thick, WilsonRed, dashed, bend left=50] (1,-.25) to (.4,-.9);
        \draw[very thick, WilsonRed, bend left=20] (.4,-.9) to (0.1,0);
        \begin{scope}[shift={(-.5,0)}, xscale=.4]
            \draw[very thick] (0,.5) arc (90:270:.5);
            \draw[very thick] (0,.5) arc (90:-90:.5);
        \end{scope}
        \draw[very thick, RoyalBlue] (1.1,0) circle (.8 and 0.65);
        \node at (-0.05,-.95) {$P'$};
        \node at (-0.5,0) {$1$};
    \end{tikzpicture}
\nonumber\\
&= \int_0^\infty \!\!\d P \int_0^\infty \!\!\d P' \, \rho(P') \psidisk{s'}{P'} \Bbulkbdy{s}{P'}{P_1} \Big[\ex^{-\frac{\pi i}{2}h_1} \mathbb{S}_{P'P}[P_1] \Big] \nonumber\\
&\hspace{8cm}\times 
    \ex^{-\frac{\pi i}{2}h_1}
    
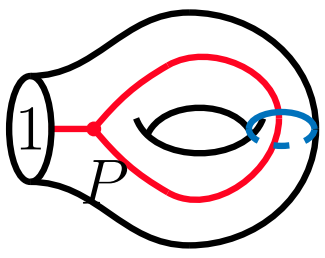
\begin{tikzpicture}[baseline={([yshift=-.5ex]current bounding box.center)}, xscale=.7, yscale=.7]
        \draw[very thick, out=180, in=0] (1,-1.1) to (-.5,-.5);
        \draw[very thick, out=180, in=0] (1,1.1) to (-.5,.5);
        \draw[very thick, out=0, in=90] (1,1.1) to (2.2,0);
        \draw[very thick, out=-90,in=0] (2.2,0) to (1,-1.1);
        \draw[very thick, bend left=70] (.6,-.075) to (1.6,-.075);
        \draw[very thick, bend right=70] (.5,.1) to (1.7,.1);
        \draw[very thick, WilsonRed] (-.325,0) to (0.1,0);
        \fill[WilsonRed] (0.1,0) circle (.07);
        \draw[very thick, WilsonRed, out=50, in=-150] (0.1,0) to (.8,0.6);
        \draw[very thick, WilsonRed, out=30, in=90] (.8,0.6) to (1.85,0.1);
        \draw[very thick, WilsonRed, out=-50, in=150] (0.1,0) to (.8,-0.6);
        \draw[very thick, WilsonRed, out=-30, in=-90] (.8,-0.6) to (1.85,0.1);
        \begin{scope}[shift={(-.5,0)}, xscale=.4]
            \draw[very thick] (0,.5) arc (90:270:.5);
            \draw[very thick] (0,.5) arc (90:-90:.5);
        \end{scope}
        \begin{scope}[shift={(1.875,0)}, xscale=.775, yscale=.4]
            \draw[dashed, very thick, RoyalBlue] (-.4,0) arc (180:360:.4);
            \draw[very thick, RoyalBlue] (-.4,0) arc (180:0:.4);
        \end{scope}
        \node at (.2,-.5) {$P$};
        \node at (-0.5,0) {$1$};
    \end{tikzpicture}
\,,\label{eq:Lcrossing annulus one-point 1}
\end{align}
where the second line imposes crossing symmetry, and the last line uses the inverse modular kernel $\mathbb{S}^{-1}=\ex^{-\pi i h_1}\mathbb{S}$ to transform the conformal block (with the phase split up suggestively, as will be discussed shortly).
Here, $\mu_{ss'}(P)$ is the boundary integration measure on the strip with boundary conditions $s$ and $s'$ on each end.

The phase factors $\ex^{-\pi i h_1/2}$ multiplying the conformal blocks in \eqref{eq:Lcrossing annulus one-point 1} are precisely what accounts for their reality convention.
In the diagrammatic convention used here, the block in the first and last line is not itself invariant under the orientation-reversing map $\Phi$, but acquires a braiding phase\footnote{The block in the second line of \eqref{eq:Lcrossing annulus one-point 1} is invariant under $\Phi$, and hence real-valued.} 
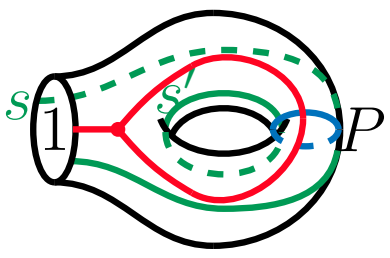
\begin{align} \label{eq:torus one-point reality}
    \begin{tikzpicture}[baseline={([yshift=-.5ex]current bounding box.center)}, xscale=.7, yscale=.7]
    \draw[very thick, out=180, in=0] (1,-1.1) to (-.5,-.5);
    \draw[very thick, out=180, in=0] (1,1.1) to (-.5,.5);
    \draw[very thick, out=0, in=90] (1,1.1) to (2.2,0);
    \draw[very thick, out=-90,in=0] (2.2,0) to (1,-1.1);
    \draw[very thick, bend left=70] (.6,-.075) to (1.6,-.075);
    \draw[ForestGreen, very thick, bend left=80] (.55,0.025) to (1.65,0.025);
    \draw[very thick, bend right=70] (.5,.1) to (1.7,.1);
    \draw[ForestGreen, dashed, very thick] (.55,-.025) to [out=-90, in=180] (1.1,-.425) to [out=0, in=-90] (1.65,-.025);
    \draw[ForestGreen, very thick] (-0.35,-0.3) to [out=0, in=180] (1.1,-0.75) to [out=0, in=-100] (2.175,-0.2);
    \draw[ForestGreen, dashed, very thick] (-0.65,0.27) to [out=0, in=180] (1.1,0.75) to [out=0, in=100] (2.175,0.2);
    \begin{scope}[shift={(-.5,0)}, xscale=.4]
        \draw[very thick] (0,.5) arc (90:270:.5);
        \draw[very thick] (0,.5) arc (90:-90:.5);
    \end{scope}
    \begin{scope}[shift={(1.875,0)}, xscale=.775, yscale=.4]
        \draw[dashed, very thick, RoyalBlue] (-.4,0) arc (180:360:.4);
        \draw[very thick, RoyalBlue] (-.4,0) arc (180:0:.4);
    \end{scope}
    \node at (-0.5,0) {$1$};
    \node[] at (2.4,0) {$P$};
    \node[ForestGreen] at (-0.85,0.225) {$s$};
    \node[ForestGreen] at (0.65,0.375) {$s'$};
    \draw[very thick, WilsonRed] (-.325,0) to (0.1,0);
    \fill[WilsonRed] (0.1,0) circle (.07);
    \draw[very thick, WilsonRed, out=50, in=-150] (0.1,0) to (.8,0.6);
    \draw[very thick, WilsonRed, out=30, in=90] (.8,0.6) to (1.85,0.1);
    \draw[very thick, WilsonRed, out=-50, in=150] (0.1,0) to (.8,-0.6);
    \draw[very thick, WilsonRed, out=-30, in=-90] (.8,-0.6) to (1.85,0.1);
\end{tikzpicture}
\overset{\Phi}{\longrightarrow} 
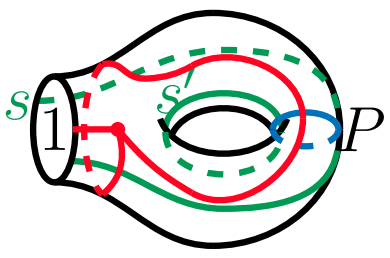
\begin{tikzpicture}[baseline={([yshift=-.5ex]current bounding box.center)}, xscale=.7, yscale=.7]
    \draw[very thick, out=180, in=0] (1,-1.1) to (-.5,-.5);
    \draw[very thick, out=180, in=0] (1,1.1) to (-.5,.5);
    \draw[very thick, out=0, in=90] (1,1.1) to (2.2,0);
    \draw[very thick, out=-90,in=0] (2.2,0) to (1,-1.1);
    \draw[very thick, bend left=70] (.6,-.075) to (1.6,-.075);
    \draw[ForestGreen, very thick, bend left=80] (.55,0.025) to (1.65,0.025);
    \draw[very thick, bend right=70] (.5,.1) to (1.7,.1);
    \draw[ForestGreen, dashed, very thick] (.55,-.025) to [out=-90, in=180] (1.1,-.425) to [out=0, in=-90] (1.65,-.025);
    \draw[ForestGreen, very thick] (-0.35,-0.3) to [out=0, in=180] (1.1,-0.75) to [out=0, in=-100] (2.175,-0.2);
    \draw[ForestGreen, dashed, very thick] (-0.65,0.27) to [out=0, in=180] (1.1,0.75) to [out=0, in=100] (2.175,0.2);
    \begin{scope}[shift={(-.5,0)}, xscale=.4]
        \draw[very thick] (0,.5) arc (90:270:.5);
        \draw[very thick] (0,.5) arc (90:-90:.5);
    \end{scope}
    \begin{scope}[shift={(1.875,0)}, xscale=.775, yscale=.4]
        \draw[dashed, very thick, RoyalBlue] (-.4,0) arc (180:360:.4);
        \draw[very thick, RoyalBlue] (-.4,0) arc (180:0:.4);
    \end{scope}
    \node at (-0.5,0) {$1$};
    \node[] at (2.4,0) {$P$};
    \node[ForestGreen] at (-0.85,0.225) {$s$};
    \node[ForestGreen] at (0.65,0.375) {$s'$};
    \path[out=180, in=0] (1,1.1)
        to coordinate[pos=.72] (WilsonRed-wrap-top) (-.5,.5);
    \path[out=180, in=0] (1,-1.1)
        to coordinate[pos=.72] (WilsonRed-wrap-bottom) (-.5,-.5);
    \draw[very thick, WilsonRed] (-.325,0) to (0.1,0);
    \draw[very thick, WilsonRed] (WilsonRed-wrap-top)
        .. controls (.16,.66) and (.14,.47) .. (.38,.48)
        .. controls (.55,.49) and (.67,.525) .. (.8,.6);
    \draw[very thick, WilsonRed, out=30, in=90] (.8,0.6) to (1.85,0.1);
    \draw[very thick, WilsonRed, out=-50, in=150] (0.1,0) to (.8,-0.6);
    \draw[very thick, WilsonRed, out=-30, in=-90] (.8,-0.6) to (1.85,0.1);
    \draw[very thick, WilsonRed, dashed] (WilsonRed-wrap-top)
        .. controls (-.3,.35) and (-.25,-.45) .. (WilsonRed-wrap-bottom);
    \draw[very thick, WilsonRed] (WilsonRed-wrap-bottom)
        .. controls (.18,-.43) and (.16,-.19) .. (0.1,0);
    \fill[WilsonRed] (0.1,0) circle (.07);
\end{tikzpicture}
= \mathbb{B}^{P_1P}_{P} \,
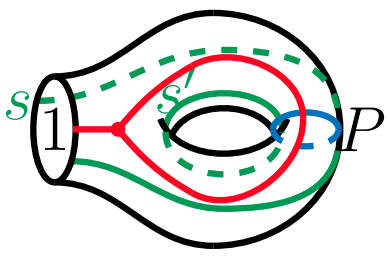
\begin{tikzpicture}[baseline={([yshift=-.5ex]current bounding box.center)}, xscale=.7, yscale=.7]
    \draw[very thick, out=180, in=0] (1,-1.1) to (-.5,-.5);
    \draw[very thick, out=180, in=0] (1,1.1) to (-.5,.5);
    \draw[very thick, out=0, in=90] (1,1.1) to (2.2,0);
    \draw[very thick, out=-90,in=0] (2.2,0) to (1,-1.1);
    \draw[very thick, bend left=70] (.6,-.075) to (1.6,-.075);
    \draw[ForestGreen, very thick, bend left=80] (.55,0.025) to (1.65,0.025);
    \draw[very thick, bend right=70] (.5,.1) to (1.7,.1);
    \draw[ForestGreen, dashed, very thick] (.55,-.025) to [out=-90, in=180] (1.1,-.425) to [out=0, in=-90] (1.65,-.025);
    \draw[ForestGreen, very thick] (-0.35,-0.3) to [out=0, in=180] (1.1,-0.75) to [out=0, in=-100] (2.175,-0.2);
    \draw[ForestGreen, dashed, very thick] (-0.65,0.27) to [out=0, in=180] (1.1,0.75) to [out=0, in=100] (2.175,0.2);
    \begin{scope}[shift={(-.5,0)}, xscale=.4]
        \draw[very thick] (0,.5) arc (90:270:.5);
        \draw[very thick] (0,.5) arc (90:-90:.5);
    \end{scope}
    \begin{scope}[shift={(1.875,0)}, xscale=.775, yscale=.4]
        \draw[dashed, very thick, RoyalBlue] (-.4,0) arc (180:360:.4);
        \draw[very thick, RoyalBlue] (-.4,0) arc (180:0:.4);
    \end{scope}
    \node at (-0.5,0) {$1$};
    \node[] at (2.4,0) {$P$};
    \node[ForestGreen] at (-0.85,0.225) {$s$};
    \node[ForestGreen] at (0.65,0.375) {$s'$};
    \draw[very thick, WilsonRed] (-.325,0) to (0.1,0);
    \fill[WilsonRed] (0.1,0) circle (.07);
    \draw[very thick, WilsonRed, out=50, in=-150] (0.1,0) to (.8,0.6);
    \draw[very thick, WilsonRed, out=30, in=90] (.8,0.6) to (1.85,0.1);
    \draw[very thick, WilsonRed, out=-50, in=150] (0.1,0) to (.8,-0.6);
    \draw[very thick, WilsonRed, out=-30, in=-90] (.8,-0.6) to (1.85,0.1);
\end{tikzpicture}
\,.
\end{align} 
Here we have restored the green lines representing the annulus boundaries, omitted from \eqref{eq:Lcrossing annulus one-point 1} to avoid clutter, to make the action of $\Phi$ explicit, and $\mathbb{B}^{P_aP_b}_{P_c}=\ex^{\pi i(h_c-h_a-h_b)}$ denotes the braiding phase. Multiplying the block by $(\mathbb{B}^{P_1P}_{P})^{\frac12} = \ex^{-\pi i h_1/2}$ gives a combination that is invariant under $\Phi$, and hence real-valued for $P_1,P\in\mathbb{R}_{\geq 0}$. Indeed, both the block times this phase and the factor in the square brackets in the last line of \eqref{eq:Lcrossing annulus one-point 1} are real-valued for $P_1,P\in\mathbb{R}_{\geq 0}$. 

Returning to \eqref{eq:Lcrossing annulus one-point 1}, we equate the coefficients of the boundary channel blocks to obtain
\begin{align}
    \Cbdry{s'ss}{P_1,P,P}
    &= \frac{\ex^{-\frac{\pi i h_1}{2}}}{\mu_{ss'}(P)} \int_0^\infty \!\!\d P' \, \rho(P') \psidisk{s'}{P'} \Bbulkbdy{s}{P'}{P_1} \mathbb{S}_{P'P}[P_1] 
    \nonumber\\
    &= \frac{1}{\mu_{ss'}(P)} \int_0^\infty \!\!\d P' \frac{\mathbb{S}_{sP'}[P_1] \mathbb{S}_{s'P'}[\mathds{1}] \mathbb{S}^*_{P'P}[P_1]}{\mathbb{S}_{\mathds{1}P'}[\mathds{1}]} \,,\label{eq:bdry 3pt from crossing 1}
\end{align}
where in the second line we plugged in \eqref{eq:FZZT wavefunction}, \eqref{eq:rho in terms of S}, and \eqref{eq:FZZT bulk-bdry two-point}, and used the reality of $\ex^{-\frac{\pi i h_1}{2}} \mathbb{S}_{P'P}[P_1]$. 
The RHS of \eqref{eq:bdry 3pt from crossing 1} is a non-rational analogue of the Verlinde formula \cite{Verlinde:1988sn}. This integral was recently evaluated in closed form in terms of the fusion kernel $\mathbb{F}$ in \cite{Post:2024itb}. The result can be interpreted as a ``regularized fusion density'' for non-degenerate Virasoro primary operators, or equivalently for FZZT topological defect lines \cite{Sarkissian:2009aa,Drukker:2010jp,Chang:2018iay}.
Using \cite[eq.~(1.3)]{Post:2024itb}, we obtain
\begin{align} \label{eq:FZZT bry 3pt special case}
\Cbdry{s'ss}{P_1,P,P} 
= \frac{1}{\mu_{ss'}(P)} \Fkernel{s}{P}{P}{P_1}{s}{s'} \,.
\end{align} 

Lastly, to determine the general three-point function $\Cbdry{s_1s_2s_3}{P_1,P_2,P_3}$, we consider next the disk four-point function of pairwise identical boundary operators, as shown in figure~\ref{fig:crossing relation for more general boundary three-point function}.
Equating its t- and s-channel decompositions gives
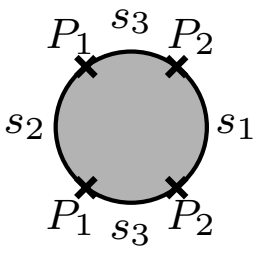
\begin{align}
    \tikz[baseline={([yshift=-1.5ex]current bounding box.center)}]{
        \filldraw[color=black, fill=black!30, thick] circle (0.5);
        \node[color=black] at (0,0.7) {\scriptsize $s_3$};
        \node[color=black] at (0,-0.7) {\scriptsize $s_3$};
        \node[color=black] at (-.7,0) {\scriptsize $s_2$};
        \node[color=black] at (.7,0) {\scriptsize $s_1$};
        \node[color=black] at (-.4,0.6) {\scriptsize $P_1$};
        \node[color=black] at (-.4,-.6) {\scriptsize $P_1$};
        \node[color=black] at (.4,0.6) {\scriptsize $P_2$};
        \node[color=black] at (.4,-0.6) {\scriptsize $P_2$};
        \node[cross=3pt, very thick] at (.3,.4) {};
        \node[cross=3pt, very thick] at (.3,-.4) {};
        \node[cross=3pt, very thick] at (-.3,.4) {};
        \node[cross=3pt, very thick] at (-.3,-.4) {};
    }
    &= \int_0^\infty \!\!\d P_3 \, \mu_{s_1s_2}(P_3) \big(\Cbdry{s_1 s_2 s_3}{P_1,P_2,P_3}\big)^{2} 
    
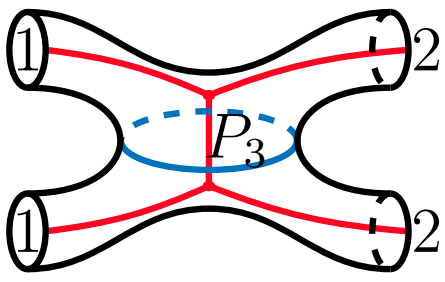
\begin{tikzpicture}[baseline={([yshift=-.5ex]current bounding box.center)}, xscale=.6, yscale=.5]
        \draw[very thick, WilsonRed, bend left=10] (-1.8,1.2) to (0,.6);
        \draw[very thick, WilsonRed, bend right=10] (-1.8,-1.2) to (0,-.6);
        \draw[very thick, WilsonRed, bend right=10] (2.2,1.2) to (0,.6);
        \draw[very thick, WilsonRed, bend left=10] (2.2,-1.2) to (0,-.6);
        \draw[very thick, WilsonRed] (0,-.6) to (0,.6);
        \fill[WilsonRed] (0,.6) circle (.07);
        \fill[WilsonRed] (0,-.6) circle (.07);
        \draw[very thick] (-2,1.2) circle (.2 and .5);
        \draw[very thick] (-2,-1.2) circle (.2 and .5);
        \begin{scope}[shift={(2,1.2)}, xscale=.4]
            \draw[very thick] (0,-.5) arc (-90:90:.5);
            \draw[very thick, dashed] (0,.5) arc (90:270:.5);
        \end{scope}
        \begin{scope}[shift={(2,-1.2)}, xscale=.4]
            \draw[very thick] (0,-.5) arc (-90:90:.5);
            \draw[very thick, dashed] (0,.5) arc (90:270:.5);
        \end{scope}
        \begin{scope}[yscale=.4]
            \draw[very thick, RoyalBlue] (-.97,0) arc (-180:0:.97);
            \draw[very thick, dashed, RoyalBlue] (.97,0) arc (0:180:.97);
        \end{scope}
        \draw[very thick, out=0, in=180] (-2,1.7) to (0,.9) to (2,1.7);
        \draw[very thick, out=0, in=180] (-2,-1.7) to (0,-.9) to (2,-1.7);
        \draw[very thick, out=0, in=0, looseness=2.5] (-2,-.7) to (-2,.7);
        \draw[very thick, out=180, in=180, looseness=2.5] (2,-.7) to (2,.7);
        \node at (-2,1.2) {1};
        \node at (2.4,1.2) {2};            
        \node at (2.4,-1.2) {2};
        \node at (-2,-1.2) {1};   
        \node at (.3,0) {$P_3$};
    \end{tikzpicture}
    \nonumber\\
    &\overset{!}{=} \int_0^\infty \!\!\d P \, \mu_{s_3s_3}(P) \Cbdry{s_2 s_3 s_3}{P,P_1,P_1} \Cbdry{s_1 s_3 s_3}{P,P_2,P_2}
    
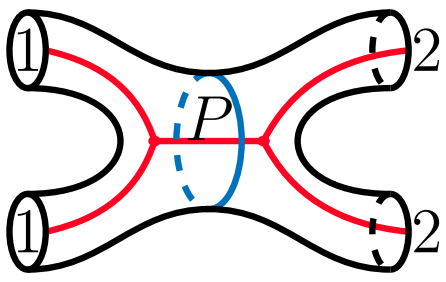
\begin{tikzpicture}[baseline={([yshift=-.5ex]current bounding box.center)}, xscale=.6, yscale=.5]
        \draw[very thick, WilsonRed, bend left=30] (-1.8,1.2) to (-.6,0);
        \draw[very thick, WilsonRed, bend right=30] (-1.8,-1.2) to (-.6,0);
        \draw[very thick, WilsonRed, bend right=30] (2.2,1.2) to (.6,0);
        \draw[very thick, WilsonRed, bend left=30] (2.2,-1.2) to (.6,0);
        \draw[very thick, WilsonRed] (-.6,0) to (.6,0);
        \fill[WilsonRed] (-.6,0) circle (.07);
        \fill[WilsonRed] (.6,0) circle (.07);
        \draw[very thick] (-2,1.2) circle (.2 and .5);
        \draw[very thick] (-2,-1.2) circle (.2 and .5);
        \begin{scope}[shift={(2,1.2)}, xscale=.4]
            \draw[very thick] (0,-.5) arc (-90:90:.5);
            \draw[very thick, dashed] (0,.5) arc (90:270:.5);
        \end{scope}
        \begin{scope}[shift={(2,-1.2)}, xscale=.4]
            \draw[very thick] (0,-.5) arc (-90:90:.5);
            \draw[very thick, dashed] (0,.5) arc (90:270:.5);
        \end{scope}
        \begin{scope}[xscale=.4]
            \draw[very thick, RoyalBlue] (0,-.9) arc (-90:90:.9);
            \draw[very thick, dashed, RoyalBlue] (0,.9) arc (90:270:.9);
        \end{scope}
        \draw[very thick, out=0, in=180] (-2,1.7) to (0,.9) to (2,1.7);
        \draw[very thick, out=0, in=180] (-2,-1.7) to (0,-.9) to (2,-1.7);
        \draw[very thick, out=0, in=0, looseness=2.5] (-2,-.7) to (-2,.7);
        \draw[very thick, out=180, in=180, looseness=2.5] (2,-.7) to (2,.7);
        \node at (-2,1.2) {1};
        \node at (2.4,1.2) {2};            
        \node at (2.4,-1.2) {2};
        \node at (-2,-1.2) {1}; 
        \node at (0,.3) {$P$};
    \end{tikzpicture}
    \nonumber\\
    &= \int_0^\infty \!\!\d P_3 \int_0^\infty \!\!\d P \, \mu_{s_3s_3}(P) \Cbdry{s_2 s_3 s_3}{P,P_1,P_1} \Cbdry{s_1 s_3 s_3}{P,P_2,P_2} \Fkernel{P}{P_3}{P_2}{P_1}{P_1}{P_2} 
    \nonumber\\
    &\qquad\qquad\qquad\qquad\qquad\qquad\qquad\qquad\qquad\times
    \begin{tikzpicture}[baseline={([yshift=-.5ex]current bounding box.center)}, xscale=.6, yscale=.5]
        \draw[very thick, WilsonRed, bend left=10] (-1.8,1.2) to (0,.6);
        \draw[very thick, WilsonRed, bend right=10] (-1.8,-1.2) to (0,-.6);
        \draw[very thick, WilsonRed, bend right=10] (2.2,1.2) to (0,.6);
        \draw[very thick, WilsonRed, bend left=10] (2.2,-1.2) to (0,-.6);
        \draw[very thick, WilsonRed] (0,-.6) to (0,.6);
        \fill[WilsonRed] (0,.6) circle (.07);
        \fill[WilsonRed] (0,-.6) circle (.07);
        \draw[very thick] (-2,1.2) circle (.2 and .5);
        \draw[very thick] (-2,-1.2) circle (.2 and .5);
        \begin{scope}[shift={(2,1.2)}, xscale=.4]
            \draw[very thick] (0,-.5) arc (-90:90:.5);
            \draw[very thick, dashed] (0,.5) arc (90:270:.5);
        \end{scope}
        \begin{scope}[shift={(2,-1.2)}, xscale=.4]
            \draw[very thick] (0,-.5) arc (-90:90:.5);
            \draw[very thick, dashed] (0,.5) arc (90:270:.5);
        \end{scope}
        \begin{scope}[yscale=.4]
            \draw[very thick, RoyalBlue] (-.97,0) arc (-180:0:.97);
            \draw[very thick, dashed, RoyalBlue] (.97,0) arc (0:180:.97);
        \end{scope}
        \draw[very thick, out=0, in=180] (-2,1.7) to (0,.9) to (2,1.7);
        \draw[very thick, out=0, in=180] (-2,-1.7) to (0,-.9) to (2,-1.7);
        \draw[very thick, out=0, in=0, looseness=2.5] (-2,-.7) to (-2,.7);
        \draw[very thick, out=180, in=180, looseness=2.5] (2,-.7) to (2,.7);
        \node at (-2,1.2) {1};
        \node at (2.4,1.2) {2};            
        \node at (2.4,-1.2) {2};
        \node at (-2,-1.2) {1};   
        \node at (.3,0) {$P_3$};
    \end{tikzpicture}
    \,,\label{eq:Lcrossing disk four-point}
\end{align}
where the second line imposes crossing symmetry, and the last line uses the fusion kernel $\mathbb{F}$ to express the s-channel block in terms of t-channel blocks. Equating the coefficients of the t-channel blocks then yields 
\begin{align} 
    &\big(\Cbdry{s_1 s_2 s_3}{P_1,P_2,P_3}\big)^{2} \nonumber\\
    &\quad= \int_0^\infty \!\!\d P \frac{\mu_{s_3s_3}(P)}{\mu_{s_1s_2}(P_3)} \Cbdry{s_2 s_3 s_3}{P,P_1,P_1} \Cbdry{s_1 s_3 s_3}{P,P_2,P_2} \Fkernel{P}{P_3}{P_2}{P_1}{P_1}{P_2} 
    \nonumber\\
    &\quad= \int_0^\infty \!\!\d P \frac{\mu_{s_3s_3}(P)}{\mu_{s_1s_2}(P_3) \mu_{s_1s_3}(P_2) \mu_{s_2s_3}(P_1)} \Fkernel{s_3}{P_1}{P_1}{P}{s_3}{s_2} \Fkernel{s_3}{P_2}{P_2}{P}{s_3}{s_1} \Fkernel{P}{P_3}{P_2}{P_1}{P_1}{P_2} \,,\label{eq:bdry 3pt from crossing 2}
\end{align}
where in the last line we plugged in the special case \eqref{eq:FZZT bry 3pt special case}. The RHS can be simplified using the pentagon identity for the fusion kernel $\mathbb{F}$ \eqref{eq:sixj pentagon general boundary}, as detailed in appendix \ref{app:additional details of FZZT bootstrap}. 
Furthermore, with the following choice of the boundary integration measure,
\begin{align} \label{eq:bdry measure choice 2}
    \mu_{ss'}(P) = \rho(P) C(P,s,s')  \,,
\end{align}
we obtain the following expression, which is meromorphic in the Liouville momenta $P_j$ and boundary parameters $s_j$:
\begin{align}
    \Cbdry{s_1 s_2 s_3}{P_1,P_2,P_3} 
    &= \frac{C(P_1,P_2,P_3)}{\rho(s_3) C(P_1,s_2,s_3) C(P_2,s_1,s_3)} \Fkernel{P_3}{s_3}{P_2}{s_1}{s_2}{P_1} 
    \nonumber \\
    &= \frac{1}{\rho(P_3)C(s_1,s_2,P_3)}\Fkernel{s_3}{P_3}{P_2}{P_1}{s_2}{s_1}\,.\label{eq:FZZT bry 3pt general case}
\end{align}
The boundary three-point function was first expressed in terms of the fusion kernel in \cite{Ponsot:2001ng}. 
With \eqref{eq:FZZT bry 3pt general case}, crossing symmetry of the general disk boundary four-point function (the first sewing constraint in section~\ref{subsec:crossing}) amounts to the pentagon identity for the fusion kernel \cite[eq.~(2.47)]{Eberhardt:2023mrq}, as in rational BCFT \cite{Runkel:1998he} (see also \cite{Ponsot:2001ng}).

\paragraph{Boundary two-point function.} As a consistency check, we can also consider the disk two-point function of two boundary operators. For this, we set $s_1=s_2$ in \eqref{eq:FZZT bry 3pt general case} and take the limit $P_3 \to i\frac{Q}{2} \equiv\mathds{1}$. In this limit, the DOZZ structure constant in the numerator becomes $C(P_1,P_2,P_3\to\mathds{1}) \to \rho(P_1)^{-1} \delta(P_1-P_2)$, see for instance \cite[eq. (3.14)]{Eberhardt:2023mrq}. Thus, we can set $P_2=P_1$ in the remaining factors. Likewise, the fusion kernel becomes $\rho(s_3)C(P_1,s_1,s_3)$ in the $P_3\to\id$ limit \cite[eq. (2.60)]{Eberhardt:2023mrq}. Putting everything together, we arrive at
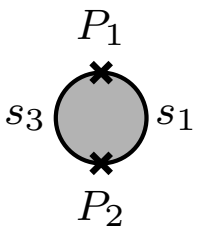
\begin{align}
    \tikz[baseline={([yshift=-1.5ex]current bounding box.center)}]{
        \filldraw[color=black, fill=black!30, thick] circle (0.3);
        \node[color=black] at (0,0.6) {\scriptsize $P_1$};
        \node[color=black] at (0,-0.6) {\scriptsize $P_2$};
        \node[color=black] at (.5,0) {\scriptsize $s_1$};
        \node[color=black] at (-.5,0) {\scriptsize $s_3$};
        \node[cross=3pt, very thick] at (0,.3) {};
        \node[cross=3pt, very thick] at (0,-.3) {};
    }
    &= \langle \Uop{P_1}^{s_1 s_3}(0) \Uop{P_2}^{s_3 s_1}(1) \rangle_{\mathrm{D}^2} 
    =\frac{\delta(P_1-P_2)}{\rho(s_3) \rho(P_1) \big(C(P_1,s_1,s_3)\big)^2} \lim_{P_3 \to \id} \Fkernel{P_3}{s_3}{P_1}{s_1}{s_1}{P_1}
    \nonumber\\
    &=\frac{\delta(P_1-P_2)}{ \rho(P_1)C(P_1,s_1,s_3)}
    = \frac{\delta(P_1-P_2)}{\mu_{s_1s_3}(P_1)} \,,\label{eq:FZZT bry 2pt}
\end{align}
which is precisely the expected inverse of the boundary integration measure $\mu_{s_1s_3}(P)$ chosen in \eqref{eq:bdry measure choice 2}. See also \cite{Fateev:2000ik} for the boundary two-point function.

\paragraph{Consistency check: Disk with one bulk and two boundary insertions.}
Lastly, it remains to verify three additional crossing relations, the first stemming from the disk with one bulk and two boundary insertions, as depicted in figure~\ref{fig:crossing disk 2bdry 1bulk}. We will see that this case is slightly trickier than the cases described above, since the action of $\Phi$ on the natural conformal blocks associated with the doubled surface involves non-trivial braiding of the bulk and boundary operators. 

As in the annulus one-point example (see \eqref{eq:torus one-point reality}), the conformal blocks in our diagrammatic convention require a phase factor to be invariant under the orientation-reversing map $\Phi$.
For the channel in which the bulk operator approaches the boundary segment with condition $s$, we have 
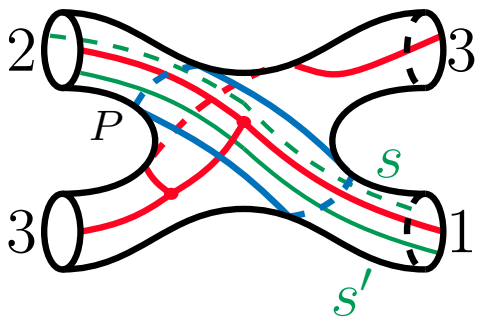
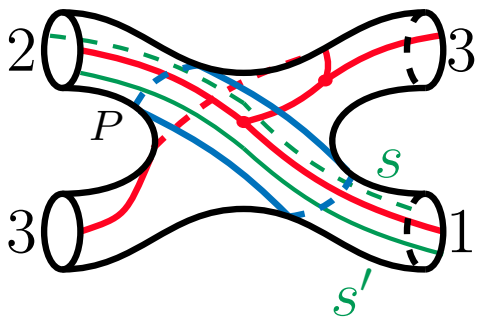
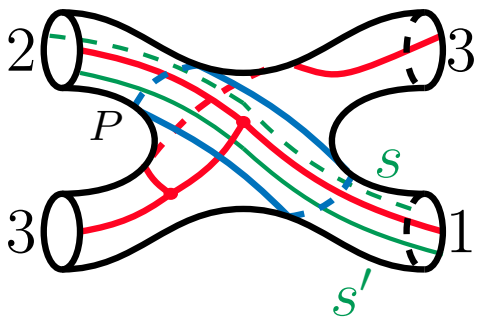
\begin{align} \label{eq:block Phi transformation}
\begin{tikzpicture}[baseline={([yshift=0ex]current bounding box.center)}, xscale=.6, yscale=.5]
    \begin{scope}[shift={(9,-3.5)}, scale=1]
        \draw[thick, ForestGreen, bend left=15] (2.2,-1.5) to (0.0,-0.1);
        \draw[thick, ForestGreen, bend right=15] (0,-0.1) to (-1.8,0.9);
        \draw[thick, dashed, ForestGreen, bend left=15] (1.85,-0.9) to (0.0,0.5);
        \draw[thick, dashed, ForestGreen, bend right=15] (0,0.5) to (-2.2,1.4);
        \node[ForestGreen] at (1.6,-0.3) {$s$};
        \node[ForestGreen] at (1.2,-2) {$s'$};
        \draw[very thick, WilsonRed, bend left=15] (2.2,-1.2) to (0,.25);
        \draw[very thick, WilsonRed, bend right=15] (0,.25) to (-1.8,1.2);
        \draw[very thick, WilsonRed] (.5667,1) .. controls (1.0667,.8) .. (2.2,1.4);
        \draw[very thick, WilsonRed, bend left=15] (-0.8,-0.7) to (-1.8,-1.2);
        \draw[very thick, WilsonRed, bend left=15] (-0.8,-0.7) to (-1.1,-0.3);
        \draw[very thick, WilsonRed, bend right=15] (-0.8,-0.7) to (0,.25);
        \draw[very thick, WilsonRed, bend left=15, dashed] (-1.0,-0.2) to (.35,1);
        \fill[WilsonRed] (0,.25) circle (.08);
        \fill[WilsonRed] (-0.8,-0.7) circle (.08);
        \draw[very thick, RoyalBlue, bend left=10] (-1.15,.4) to (.5,-1);
        \draw[very thick, RoyalBlue, bend right=10] (1.15,-.4) to (-.5,1);
        \draw[very thick, RoyalBlue, bend left=30, dashed] (-1.2,.45) to (-.5,1);
        \draw[very thick, RoyalBlue, bend left=30, dashed] (1.2,-.45) to (.5,-1);
        \draw[very thick] (-2,1.2) circle (.2 and .5);
        \draw[very thick] (-2,-1.2) circle (.2 and .5);
        \begin{scope}[shift={(2,1.2)}, xscale=.4]
            \draw[very thick] (0,-.5) arc (-90:90:.5);
            \draw[very thick, dashed] (0,.5) arc (90:270:.5);
        \end{scope}
        \begin{scope}[shift={(2,-1.2)}, xscale=.4]
            \draw[very thick] (0,-.5) arc (-90:90:.5);
            \draw[very thick, dashed] (0,.5) arc (90:270:.5);
        \end{scope}
        \draw[very thick, out=0, in=180] (-2,1.7) to (0,.9) to (2,1.7);
        \draw[very thick, out=0, in=180] (-2,-1.7) to (0,-.9) to (2,-1.7);
        \draw[very thick, out=0, in=0, looseness=2.5] (-2,-.7) to (-2,.7);
        \draw[very thick, out=180, in=180, looseness=2.5] (2,-.7) to (2,.7);
        \node at (-2.45,-1.2) {3}; 
        \node at (-2.45,1.2) {2};
        \node at (2.4,1.2) {3};            
        \node at (2.4,-1.2) {1};
        \node at (-1.5,0.2) {${}_{P}$};
    \end{scope}
\end{tikzpicture}
\overset{\Phi}{\longrightarrow} 
\begin{tikzpicture}[baseline={([yshift=0ex]current bounding box.center)}, xscale=.6, yscale=.5]
    \begin{scope}[shift={(9,-3.5)}, scale=1]
        \draw[thick, ForestGreen, bend left=15] (2.2,-1.5) to (0.0,-0.1);
        \draw[thick, ForestGreen, bend right=15] (0,-0.1) to (-1.8,0.9);
        \draw[thick, dashed, ForestGreen, bend left=15] (1.85,-0.9) to (0.0,0.5);
        \draw[thick, dashed, ForestGreen, bend right=15] (0,0.5) to (-2.2,1.4);
        \node[ForestGreen] at (1.6,-0.3) {$s$};
        \node[ForestGreen] at (1.2,-2) {$s'$};
        \draw[very thick, WilsonRed, bend left=15] (2.2,-1.2) to (0,.25);
        \draw[very thick, WilsonRed, bend right=15] (0,.25) to (-1.8,1.2);
        \fill[WilsonRed] (0,.25) circle (.08);
        \draw[very thick, WilsonRed, bend left=15] (0.9,0.8) to (0,.25);
        \fill[WilsonRed] (0.9,0.8) circle (.08);
        \draw[very thick, WilsonRed, bend left=15] (0.9,0.8) to (2.2,1.4);
        \draw[very thick, WilsonRed, bend right=15] (0.9,0.8) to (0.9,1.2);
        \draw[very thick, WilsonRed] (-1.8,-1.2) .. controls (-1.3,-1.0)  .. (-1.025,-0.225);
        \draw[very thick, WilsonRed, bend left=15, dashed] (-1.0,-0.1) to (0.8,1.15);
        \draw[very thick, RoyalBlue, bend left=10] (-1.15,.4) to (.5,-1);
        \draw[very thick, RoyalBlue, bend right=10] (1.15,-.4) to (-.5,1);
        \draw[very thick, RoyalBlue, bend left=30, dashed] (-1.2,.45) to (-.5,1);
        \draw[very thick, RoyalBlue, bend left=30, dashed] (1.2,-.45) to (.5,-1);
        \draw[very thick] (-2,1.2) circle (.2 and .5);
        \draw[very thick] (-2,-1.2) circle (.2 and .5);
        \begin{scope}[shift={(2,1.2)}, xscale=.4]
            \draw[very thick] (0,-.5) arc (-90:90:.5);
            \draw[very thick, dashed] (0,.5) arc (90:270:.5);
        \end{scope}
        \begin{scope}[shift={(2,-1.2)}, xscale=.4]
            \draw[very thick] (0,-.5) arc (-90:90:.5);
            \draw[very thick, dashed] (0,.5) arc (90:270:.5);
        \end{scope}
        \draw[very thick, out=0, in=180] (-2,1.7) to (0,.9) to (2,1.7);
        \draw[very thick, out=0, in=180] (-2,-1.7) to (0,-.9) to (2,-1.7);
        \draw[very thick, out=0, in=0, looseness=2.5] (-2,-.7) to (-2,.7);
        \draw[very thick, out=180, in=180, looseness=2.5] (2,-.7) to (2,.7);
        \node at (-2.45,-1.2) {3}; 
        \node at (-2.45,1.2) {2};
        \node at (2.4,1.2) {3};            
        \node at (2.4,-1.2) {1};
        \node at (-1.5,0.2) {${}_{P}$};
    \end{scope}
\end{tikzpicture}
=
\mathbb{B}^{P_2P}_{P_1} 
\begin{tikzpicture}[baseline={([yshift=0ex]current bounding box.center)}, xscale=.6, yscale=.5]
    \begin{scope}[shift={(9,-3.5)}, scale=1]
        \draw[thick, ForestGreen, bend left=15] (2.2,-1.5) to (0.0,-0.1);
        \draw[thick, ForestGreen, bend right=15] (0,-0.1) to (-1.8,0.9);
        \draw[thick, dashed, ForestGreen, bend left=15] (1.85,-0.9) to (0.0,0.5);
        \draw[thick, dashed, ForestGreen, bend right=15] (0,0.5) to (-2.2,1.4);
        \node[ForestGreen] at (1.6,-0.3) {$s$};
        \node[ForestGreen] at (1.2,-2) {$s'$};
        \draw[very thick, WilsonRed, bend left=15] (2.2,-1.2) to (0,.25);
        \draw[very thick, WilsonRed, bend right=15] (0,.25) to (-1.8,1.2);
        \draw[very thick, WilsonRed] (.5667,1) .. controls (1.0667,.8) .. (2.2,1.4);
        \draw[very thick, WilsonRed, bend left=15] (-0.8,-0.7) to (-1.8,-1.2);
        \draw[very thick, WilsonRed, bend left=15] (-0.8,-0.7) to (-1.1,-0.3);
        \draw[very thick, WilsonRed, bend right=15] (-0.8,-0.7) to (0,.25);
        \draw[very thick, WilsonRed, bend left=15, dashed] (-1.0,-0.2) to (.35,1);
        \fill[WilsonRed] (0,.25) circle (.08);
        \fill[WilsonRed] (-0.8,-0.7) circle (.08);
        \draw[very thick, RoyalBlue, bend left=10] (-1.15,.4) to (.5,-1);
        \draw[very thick, RoyalBlue, bend right=10] (1.15,-.4) to (-.5,1);
        \draw[very thick, RoyalBlue, bend left=30, dashed] (-1.2,.45) to (-.5,1);
        \draw[very thick, RoyalBlue, bend left=30, dashed] (1.2,-.45) to (.5,-1);
        \draw[very thick] (-2,1.2) circle (.2 and .5);
        \draw[very thick] (-2,-1.2) circle (.2 and .5);
        \begin{scope}[shift={(2,1.2)}, xscale=.4]
            \draw[very thick] (0,-.5) arc (-90:90:.5);
            \draw[very thick, dashed] (0,.5) arc (90:270:.5);
        \end{scope}
        \begin{scope}[shift={(2,-1.2)}, xscale=.4]
            \draw[very thick] (0,-.5) arc (-90:90:.5);
            \draw[very thick, dashed] (0,.5) arc (90:270:.5);
        \end{scope}
        \draw[very thick, out=0, in=180] (-2,1.7) to (0,.9) to (2,1.7);
        \draw[very thick, out=0, in=180] (-2,-1.7) to (0,-.9) to (2,-1.7);
        \draw[very thick, out=0, in=0, looseness=2.5] (-2,-.7) to (-2,.7);
        \draw[very thick, out=180, in=180, looseness=2.5] (2,-.7) to (2,.7);
        \node at (-2.45,-1.2) {3}; 
        \node at (-2.45,1.2) {2};
        \node at (2.4,1.2) {3};            
        \node at (2.4,-1.2) {1};
        \node at (-1.5,0.2) {${}_{P}$};
    \end{scope}
\end{tikzpicture} 
\,.
\end{align}
Thus, multiplying the block by $(\mathbb{B}^{P_2P}_{P_1})^{\frac12} = \ex^{\frac{i\pi}{2}(-h_P-h_2+h_1)}$ gives a $\Phi$-invariant, and hence a real-valued combination.

Including the corresponding phase in each channel, the crossing relation reads
\begin{align}
&\int_0^\infty \d P\,\mu_{ss}(P) C^{s' s s}(P,P_1,P_2) B^s(P_3;P) \,(\mathbb{B}^{P_2P}_{P_1})^{\frac12}
\begin{tikzpicture}[baseline={([yshift=0ex]current bounding box.center)}, xscale=.6, yscale=.5]
    \begin{scope}[shift={(9,-3.5)}, scale=1]
        \draw[thick, ForestGreen, bend left=15] (2.2,-1.5) to (0.0,-0.1);
        \draw[thick, ForestGreen, bend right=15] (0,-0.1) to (-1.8,0.9);
        \draw[thick, dashed, ForestGreen, bend left=15] (1.85,-0.9) to (0.0,0.5);
        \draw[thick, dashed, ForestGreen, bend right=15] (0,0.5) to (-2.2,1.4);
        \node[ForestGreen] at (1.6,-0.3) {$s$};
        \node[ForestGreen] at (1.2,-2) {$s'$};
        \draw[very thick, WilsonRed, bend left=15] (2.2,-1.2) to (0,.25);
        \draw[very thick, WilsonRed, bend right=15] (0,.25) to (-1.8,1.2);
        \draw[very thick, WilsonRed] (.5667,1) .. controls (1.0667,.8) .. (2.2,1.4);
        \draw[very thick, WilsonRed, bend left=15] (-0.8,-0.7) to (-1.8,-1.2);
        \draw[very thick, WilsonRed, bend left=15] (-0.8,-0.7) to (-1.1,-0.3);
        \draw[very thick, WilsonRed, bend right=15] (-0.8,-0.7) to (0,.25);
        \draw[very thick, WilsonRed, bend left=15, dashed] (-1.0,-0.2) to (.35,1);
        \fill[WilsonRed] (0,.25) circle (.08);
        \fill[WilsonRed] (-0.8,-0.7) circle (.08);
        \draw[very thick, RoyalBlue, bend left=10] (-1.15,.4) to (.5,-1);
        \draw[very thick, RoyalBlue, bend right=10] (1.15,-.4) to (-.5,1);
        \draw[very thick, RoyalBlue, bend left=30, dashed] (-1.2,.45) to (-.5,1);
        \draw[very thick, RoyalBlue, bend left=30, dashed] (1.2,-.45) to (.5,-1);
        \draw[very thick] (-2,1.2) circle (.2 and .5);
        \draw[very thick] (-2,-1.2) circle (.2 and .5);
        \begin{scope}[shift={(2,1.2)}, xscale=.4]
            \draw[very thick] (0,-.5) arc (-90:90:.5);
            \draw[very thick, dashed] (0,.5) arc (90:270:.5);
        \end{scope}
        \begin{scope}[shift={(2,-1.2)}, xscale=.4]
            \draw[very thick] (0,-.5) arc (-90:90:.5);
            \draw[very thick, dashed] (0,.5) arc (90:270:.5);
        \end{scope}
        \draw[very thick, out=0, in=180] (-2,1.7) to (0,.9) to (2,1.7);
        \draw[very thick, out=0, in=180] (-2,-1.7) to (0,-.9) to (2,-1.7);
        \draw[very thick, out=0, in=0, looseness=2.5] (-2,-.7) to (-2,.7);
        \draw[very thick, out=180, in=180, looseness=2.5] (2,-.7) to (2,.7);
        \node at (-2.45,-1.2) {3}; 
        \node at (-2.45,1.2) {2};
        \node at (2.4,1.2) {3};            
        \node at (2.4,-1.2) {1};
        \node at (-1.5,0.2) {${}_{P}$};
    \end{scope}
\end{tikzpicture}
\nonumber\\
&=\int_0^\infty \d P\,\mu_{ss}(P) C^{s' s s}(P,P_1,P_2) B^s(P_3;P) 
\,(\mathbb{B}^{P_2P}_{P_1})^{\frac12}
\int_0^\infty \d P'\,\Fkernel{P}{P'}{P_2}{P_3}{P_3}{P_1} 
(\mathbb{B}^{P_2P_3}_{P'})^{-1}\nonumber\\
&\hspace{10cm}\times
\begin{tikzpicture}[baseline={([yshift=-0ex]current bounding box.center)}, xscale=.6, yscale=.5]
    \begin{scope}[shift={(9,-3.5)}, scale=1]
        \draw[thick, ForestGreen, bend left=15] (2.2,-1.5) to (0.0,-0.1);
        \draw[thick, ForestGreen, bend right=15] (0,-0.1) to (-1.8,0.9);
        \draw[thick, dashed, ForestGreen, bend left=15] (1.85,-0.9) to (0.0,0.5);
        \draw[thick, dashed, ForestGreen, bend right=15] (0,0.5) to (-2.2,1.4);
        \node[ForestGreen] at (1.6,-0.3) {$s$};
        \node[ForestGreen] at (1.2,-2) {$s'$};
        \begin{scope}[rotate=0, yscale=.4, xscale=1]
            \draw[very thick, RoyalBlue] (-.97,0) arc (-180:0:.97);
            \draw[very thick, dashed, RoyalBlue] (.97,0) arc (0:180:.97);
        \end{scope}
        \draw[very thick, WilsonRed, bend left=10] (-1.8,1.2) to (0,.6);
        \draw[very thick, WilsonRed, bend right=10] (-1.8,-1.2) to (0,-.6);
        \draw[very thick, WilsonRed, bend right=10] (2.2,1.2) to (0,.6);
        \draw[very thick, WilsonRed, bend left=10] (2.2,-1.2) to (0,-.6);
        \draw[very thick, WilsonRed] (0,-.6) to (0,.6);
        \fill[WilsonRed] (0,.6) circle (.08);
        \fill[WilsonRed] (0,-.6) circle (.08);
        \draw[very thick] (-2,1.2) circle (.2 and .5);
        \draw[very thick] (-2,-1.2) circle (.2 and .5);
        \begin{scope}[shift={(2,1.2)}, xscale=.4]
            \draw[very thick] (0,-.5) arc (-90:90:.5);
            \draw[very thick, dashed] (0,.5) arc (90:270:.5);
        \end{scope}
        \begin{scope}[shift={(2,-1.2)}, xscale=.4]
            \draw[very thick] (0,-.5) arc (-90:90:.5);
            \draw[very thick, dashed] (0,.5) arc (90:270:.5);
        \end{scope}
        \draw[very thick, out=0, in=180] (-2,1.7) to (0,.9) to (2,1.7);
        \draw[very thick, out=0, in=180] (-2,-1.7) to (0,-.9) to (2,-1.7);
        \draw[very thick, out=0, in=0, looseness=2.5] (-2,-.7) to (-2,.7);
        \draw[very thick, out=180, in=180, looseness=2.5] (2,-.7) to (2,.7);
        \node at (-2.45,-1.2) {3}; 
        \node at (-2.45,1.2) {2};
        \node at (2.4,1.2) {3};            
        \node at (2.4,-1.2) {1};
        \node at (-1.5,0) {${}_{P'}$};
    \end{scope}
\end{tikzpicture}
\nonumber\\
&=\int_0^\infty \d P\,\mu_{ss}(P) C^{s' s s}(P,P_1,P_2) B^s(P_3;P) 
\,(\mathbb{B}^{P_2P}_{P_1})^{\frac12}
\int_0^\infty \d P'\,\Fkernel{P}{P'}{P_2}{P_3}{P_3}{P_1} 
(\mathbb{B}^{P_2P_3}_{P'})^{-1}
\nonumber\\
&\hspace{6cm} \times
\int_0^\infty \d P''\,\Fkernel{P'}{P''}{P_1}{P_3}{P_2}{P_3}
\mathbb{B}^{P_3P_2}_{P''}
\begin{tikzpicture}[baseline={([yshift=-0ex]current bounding box.center)}, xscale=.6, yscale=.5]
    \begin{scope}[shift={(9,-3.5)}, scale=1]
        \draw[thick, ForestGreen, bend left=15] (2.2,-1.5) to (0.0,-0.1);
        \draw[thick, ForestGreen, bend right=15] (0,-0.1) to (-1.8,0.9);
        \draw[thick, dashed, ForestGreen, bend left=15] (1.85,-0.9) to (0.0,0.5);
        \draw[thick, dashed, ForestGreen, bend right=15] (0,0.5) to (-2.2,1.4);
        \node[ForestGreen] at (1.6,-0.3) {$s$};
        \node[ForestGreen] at (1.2,-2) {$s'$};
        \begin{scope}[xscale=.4]
            \draw[very thick, RoyalBlue] (0,-.9) arc (-90:90:.9);
            \draw[very thick, dashed, RoyalBlue] (0,.9) arc (90:270:.9);
        \end{scope}
        \draw[very thick, WilsonRed, bend right=30] (-1.8,-1.2) to (-.6,0);
        \draw[very thick, WilsonRed, bend right=30] (-0.7,-1.1) to (-.6,0);
        \draw[very thick, dashed, WilsonRed, bend left=40] (-0.75,-1.1) to (-0.9,0);
        \draw[very thick, WilsonRed] (-0.975,0) .. controls (-0.9,.7) .. (-1.8,1.2);
        \draw[very thick, WilsonRed, bend right=30] (2.2,1.2) to (.6,0);
        \draw[very thick, WilsonRed, bend left=30] (2.2,-1.2) to (.6,0);
        \draw[very thick, WilsonRed] (-.6,0) to (.6,0);
        \fill[WilsonRed] (-.6,0) circle (.08);
        \fill[WilsonRed] (.6,0) circle (.08);
        \draw[very thick] (-2,1.2) circle (.2 and .5);
        \draw[very thick] (-2,-1.2) circle (.2 and .5);
        \begin{scope}[shift={(2,1.2)}, xscale=.4]
            \draw[very thick] (0,-.5) arc (-90:90:.5);
            \draw[very thick, dashed] (0,.5) arc (90:270:.5);
        \end{scope}
        \begin{scope}[shift={(2,-1.2)}, xscale=.4]
            \draw[very thick] (0,-.5) arc (-90:90:.5);
            \draw[very thick, dashed] (0,.5) arc (90:270:.5);
        \end{scope}
        \draw[very thick, out=0, in=180] (-2,1.7) to (0,.9) to (2,1.7);
        \draw[very thick, out=0, in=180] (-2,-1.7) to (0,-.9) to (2,-1.7);
        \draw[very thick, out=0, in=0, looseness=2.5] (-2,-.7) to (-2,.7);
        \draw[very thick, out=180, in=180, looseness=2.5] (2,-.7) to (2,.7);
        \node at (-2.45,-1.2) {3}; 
        \node at (-2.45,1.2) {2};
        \node at (2.4,1.2) {3};            
        \node at (2.4,-1.2) {1}; 
        \node at (0,-1.3) {${}_{P''}$};
    \end{scope}
\end{tikzpicture}
\nonumber\\
&=\int_0^\infty \d P\,\mu_{ss}(P) C^{s' s s}(P,P_1,P_2) B^s(P_3;P) 
\,(\mathbb{B}^{P_2P}_{P_1})^{\frac12}
\int_0^\infty \d P'\,\Fkernel{P}{P'}{P_2}{P_3}{P_3}{P_1} 
(\mathbb{B}^{P_2P_3}_{P'})^{-1}
\nonumber\\
&\quad \times
\int_0^\infty \d P''\,\Fkernel{P'}{P''}{P_1}{P_3}{P_2}{P_3}
\mathbb{B}^{P_3P_2}_{P''}
\int_0^\infty \d P'''\,\Fkernel{P''}{P'''}{P_3}{P_3}{P_2}{P_1}
\begin{tikzpicture}[baseline={([yshift=-0ex]current bounding box.center)}, xscale=.6, yscale=.5]
    \begin{scope}[shift={(9,-3.5)}, scale=1]
        \draw[thick, ForestGreen, bend left=15] (2.2,-1.5) to (0.0,-0.1);
        \draw[thick, ForestGreen, bend right=15] (0,-0.1) to (-1.8,0.9);
        \draw[thick, dashed, ForestGreen, bend left=15] (1.85,-0.9) to (0.0,0.5);
        \draw[thick, dashed, ForestGreen, bend right=15] (0,0.5) to (-2.2,1.4);
        \node[ForestGreen] at (1.6,-0.3) {$s$};
        \node[ForestGreen] at (1.2,-2) {$s'$};
        \draw[very thick, RoyalBlue, bend right=30, dashed] (-1.2,-.45) to (-.5,-1);
        \draw[very thick, RoyalBlue, bend right=30, dashed] (1.2,.45) to (.5,1);
        \draw[very thick, WilsonRed, bend right=15] (2.2,1.2) to (0,.25);
        \draw[very thick, WilsonRed, bend left=15] (0,.25) to (-1.8,-1.2);
        \draw[very thick, WilsonRed, bend left=10] (2.2,-1.2) to (0.4,-.6);
        \draw[very thick, WilsonRed, bend left=10] (0.4,-.6) to (0,.25);
        \draw[very thick, dashed, WilsonRed, bend left=40] (0.1,-0.9) to (-1.0,-0.2);
        \draw[very thick, WilsonRed] (-0.975,0) .. controls (-0.9,.7) .. (-1.8,1.2);
        \draw[very thick, WilsonRed, bend left=20] (-0,-0.9) to (0.4,-.6);
        \fill[WilsonRed] (0,.25) circle (.08);
        \fill[WilsonRed] (0.4,-.6) circle (.08);
        \draw[very thick, RoyalBlue, bend left=10] (-1.15,-.4) to (.5,1);
        \draw[very thick, RoyalBlue, bend right=10] (1.15,.4) to (-.5,-1);
        \draw[very thick] (-2,1.2) circle (.2 and .5);
        \draw[very thick] (-2,-1.2) circle (.2 and .5);
        \begin{scope}[shift={(2,1.2)}, xscale=.4]
            \draw[very thick] (0,-.5) arc (-90:90:.5);
            \draw[very thick, dashed] (0,.5) arc (90:270:.5);
        \end{scope}
        \begin{scope}[shift={(2,-1.2)}, xscale=.4]
            \draw[very thick] (0,-.5) arc (-90:90:.5);
            \draw[very thick, dashed] (0,.5) arc (90:270:.5);
        \end{scope}
        \draw[very thick, out=0, in=180] (-2,1.7) to (0,.9) to (2,1.7);
        \draw[very thick, out=0, in=180] (-2,-1.7) to (0,-.9) to (2,-1.7);
        \draw[very thick, out=0, in=0, looseness=2.5] (-2,-.7) to (-2,.7);
        \draw[very thick, out=180, in=180, looseness=2.5] (2,-.7) to (2,.7);
        \node at (-2.45,-1.2) {3}; 
        \node at (-2.45,1.2) {2};
        \node at (2.4,1.2) {3};            
        \node at (2.4,-1.2) {1};
        \node at (-1.5,-0.2) {${}_{P'''}$};
    \end{scope}
\end{tikzpicture}
\nonumber\\
&\overset{!}{=}
\int_0^\infty \d P'''\,\mu_{s's'}(P''') C^{s s' s'}(P''',P_2,P_1) B^{s'}(P_3;P''')
\,(\mathbb{B}^{P_2P'''}_{P_1})^{\frac12}
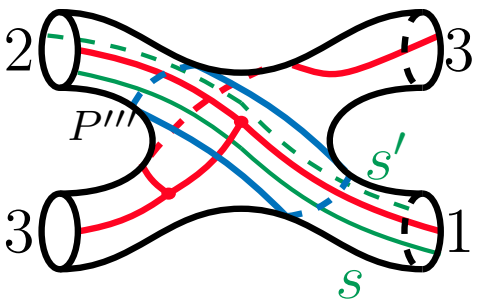
\begin{tikzpicture}[baseline={([yshift=-0ex]current bounding box.center)}, xscale=.6, yscale=.5]
    \begin{scope}[shift={(9,-3.5)}, scale=1]
        \draw[thick, ForestGreen, bend left=15] (2.2,-1.5) to (0.0,-0.1);
        \draw[thick, ForestGreen, bend right=15] (0,-0.1) to (-1.8,0.9);
        \draw[thick, dashed, ForestGreen, bend left=15] (1.85,-0.9) to (0.0,0.5);
        \draw[thick, dashed, ForestGreen, bend right=15] (0,0.5) to (-2.2,1.4);
        \node[ForestGreen] at (1.6,-0.2) {$s'$};
        \node[ForestGreen] at (1.2,-1.9) {$s$};
        \draw[very thick, WilsonRed, bend left=15] (2.2,-1.2) to (0,.25);
        \draw[very thick, WilsonRed, bend right=15] (0,.25) to (-1.8,1.2);
        \draw[very thick, WilsonRed] (.5667,1) .. controls (1.0667,.8) .. (2.2,1.4);
        \draw[very thick, WilsonRed, bend left=15] (-0.8,-0.7) to (-1.8,-1.2);
        \draw[very thick, WilsonRed, bend left=15] (-0.8,-0.7) to (-1.1,-0.3);
        \draw[very thick, WilsonRed, bend right=15] (-0.8,-0.7) to (0,.25);
        \draw[very thick, WilsonRed, bend left=15, dashed] (-1.0,-0.2) to (.35,1);
        \fill[WilsonRed] (0,.25) circle (.08);
        \fill[WilsonRed] (-0.8,-0.7) circle (.08);
        \draw[very thick, RoyalBlue, bend left=10] (-1.15,.4) to (.5,-1);
        \draw[very thick, RoyalBlue, bend right=10] (1.15,-.4) to (-.5,1);
        \draw[very thick, RoyalBlue, bend left=30, dashed] (-1.2,.45) to (-.5,1);
        \draw[very thick, RoyalBlue, bend left=30, dashed] (1.2,-.45) to (.5,-1);
        \draw[very thick] (-2,1.2) circle (.2 and .5);
        \draw[very thick] (-2,-1.2) circle (.2 and .5);
        \begin{scope}[shift={(2,1.2)}, xscale=.4]
            \draw[very thick] (0,-.5) arc (-90:90:.5);
            \draw[very thick, dashed] (0,.5) arc (90:270:.5);
        \end{scope}
        \begin{scope}[shift={(2,-1.2)}, xscale=.4]
            \draw[very thick] (0,-.5) arc (-90:90:.5);
            \draw[very thick, dashed] (0,.5) arc (90:270:.5);
        \end{scope}
        \draw[very thick, out=0, in=180] (-2,1.7) to (0,.9) to (2,1.7);
        \draw[very thick, out=0, in=180] (-2,-1.7) to (0,-.9) to (2,-1.7);
        \draw[very thick, out=0, in=0, looseness=2.5] (-2,-.7) to (-2,.7);
        \draw[very thick, out=180, in=180, looseness=2.5] (2,-.7) to (2,.7);
        \node at (-2.45,-1.2) {3}; 
        \node at (-2.45,1.2) {2};
        \node at (2.4,1.2) {3};            
        \node at (2.4,-1.2) {1};
        \node at (-1.5,0.2) {${}_{P'''}$};
    \end{scope} 
\end{tikzpicture} 
\,.\label{eq:crossing disk 2bdry 1bulk}
\end{align}
Recognizing that the two blocks on the last two lines of \eqref{eq:crossing disk 2bdry 1bulk} are the same, equating their coefficients then gives the following consistency condition on the bulk-to-boundary and boundary three-point structure constants:
\begin{align}
\mu_{s's'}&(P''') C^{s s' s'}(P''',P_2,P_1) B^{s'}(P_3;P''')
\nonumber\\
&\overset{!}{=}\int \d P\,\mu_{ss}(P) C^{s' s s}(P,P_1,P_2) B^s(P_3;P) 
\, \ex^{-\frac{\pi i}{2}h_P} 
\int \d P'\,\Fkernel{P}{P'}{P_2}{P_3}{P_3}{P_1} 
(\mathbb{B}^{P_2P_3}_{P'})^{-1}
\nonumber\\
&\hspace{90pt} \times
\int \d P''\,\Fkernel{P'}{P''}{P_1}{P_3}{P_2}{P_3}
\mathbb{B}^{P_3P_2}_{P''}
\, \Fkernel{P''}{P'''}{P_3}{P_3}{P_2}{P_1}
\, \ex^{\frac{\pi i}{2}h_{P'''}}  \,.\label{eq:crossing disk 2bdry 1bulk final}
\end{align}
Substituting the structure constants \eqref{eq:FZZT bulk-bdry two-point} and \eqref{eq:FZZT bry 3pt general case} together with the measure \eqref{eq:bdry measure choice} reduces \eqref{eq:crossing disk 2bdry 1bulk final} to an identity involving the $\mathbb{S}$ and $\mathbb{F}$ kernels. This identity follows from the Moore--Seiberg consistency relation on the two-punctured torus \eqref{eq:g12 relation} that relates these kernels. Details of this verification are given in appendix~\ref{app:additional details of FZZT bootstrap}.

\paragraph{Consistency check: Annulus with one insertion on each boundary.}
The second consistency check we perform is the annulus with one insertion on each boundary, decomposed into its bulk and boundary channels, as in figure~\ref{fig:crossing annulus 1bdry each bdry}. Starting from the bulk channel, we have
\begin{align}
&\int \mathrm dP''\,\rho(P'')
B^{s_1}(P'';P_1)B^{s_2}(P'';P_2)
\,
\scalebox{0.75}{%
\begin{tikzpicture}[baseline={([yshift=-.5ex]current bounding box.center)}]
        \draw[very thick, out=180, in=0] (0,1.1) to (-1.6,.5);
        \draw[very thick, out=180, in=0] (0,-1.1) to (-1.6,-.5);
        \draw[very thick, out=0, in=180] (0,1.1) to (1.6,.5);
        \draw[very thick, out=0, in=180] (0,-1.1) to (1.6,-.5);
        \draw[very thick, RoyalBlue, dashed] (0,1.1)
            .. controls (-.24,.85) and (-.24,.48) .. (0,.2);
        \draw[very thick, RoyalBlue] (0,1.1)
            .. controls (.24,.85) and (.24,.48) .. (0,.2);
        \draw[very thick, RoyalBlue, dashed] (0,-.23)
            .. controls (-.24,-.52) and (-.24,-.85) .. (0,-1.1);
        \draw[very thick, RoyalBlue] (0,-.23)
            .. controls (.24,-.52) and (.24,-.85) .. (0,-1.1);
        \draw[very thick, bend left=70] (-.5,-.075) to (.5,-.075);
        \draw[very thick, bend right=70] (-.6,.1) to (.6,.1);
        \draw[ForestGreen, very thick, out=-10, in=-110, looseness=1]
            (-1.44,-.3) to (-.5,-.05);
        \draw[ForestGreen, dashed, very thick, out=10, in=110, looseness=.7]
            (-1.768,.27) to (-.5,0);
        \draw[Orange, very thick, out=190, in=-70, looseness=1]
            (1.44,-.3) to (.5,-.05);
        \draw[Orange, dashed, very thick, out=170, in=70, looseness=.7]
            (1.768,.27) to (.5,0);
        \node[ForestGreen, left, inner sep=1pt] at (-1.77,.3) {$s_1$};
        \node[Orange, right, inner sep=1pt] at (1.77,.3) {$s_2$};
        \draw[very thick] (-1.6,0) ellipse (.2 and .5);
        \draw[very thick] (1.6,0) ellipse (.2 and .5);
        \node at (-1.6,0) {$1$};
        \node at (1.6,0) {$2$};
        \node[black, above, inner sep=1pt] at (0,1.1) {$P''$};
        \node[black, below, inner sep=1pt] at (0,-1.1) {$P''$};
        \draw[very thick, WilsonRed] (-1.4,0) -- (-1,0);
        \draw[very thick, WilsonRed] (1,0) -- (1.4,0);
        \draw[very thick, WilsonRed] (-1,0)
            .. controls (-.8,.48) and (-.4,.65) .. (0,.65)
            .. controls (.4,.65) and (.8,.48) .. (1,0);
        \draw[very thick, WilsonRed] (-1,0)
            .. controls (-.8,-.48) and (-.4,-.65) .. (0,-.65)
            .. controls (.4,-.65) and (.8,-.48) .. (1,0);
        \fill[WilsonRed] (-1,0) circle (.07);
        \fill[WilsonRed] (1,0) circle (.07);
\end{tikzpicture}%
}
\nonumber\\[2ex]
&=
\int \mathrm dP''\,\rho(P'')
B^{s_1}(P'';P_1)B^{s_2}(P'';P_2)
\int \mathrm dP'''\,
\Fkernel{P''}{P'''}{P_2}{P_1}{P''}{P''}
\,
\scalebox{0.75}{%
\begin{tikzpicture}[baseline={([yshift=-.5ex]current bounding box.center)}]
        \draw[very thick, out=180, in=0] (0,1.1) to (-1.6,.5);
        \draw[very thick, out=180, in=0] (0,-1.1)
            to coordinate[pos=.75] (cycle-left) (-1.6,-.5);
        \draw[very thick, out=0, in=180] (0,1.1) to (1.6,.5);
        \draw[very thick, out=0, in=180] (0,-1.1)
            to coordinate[pos=.75] (cycle-right) (1.6,-.5);
        \draw[very thick, RoyalBlue, dashed] (0,-.23)
            .. controls (-.24,-.52) and (-.24,-.85) .. (0,-1.1);
        \draw[very thick, RoyalBlue] (0,-.23)
            .. controls (.24,-.52) and (.24,-.85) .. (0,-1.1);
        \draw[very thick, bend left=70] (-.5,-.075) to (.5,-.075);
        \draw[very thick, bend right=70] (-.6,.1) to (.6,.1);
        \draw[ForestGreen, very thick, out=-10, in=-110, looseness=1]
            (-1.44,-.3) to (-.5,-.05);
        \draw[ForestGreen, dashed, very thick, out=10, in=110, looseness=.7]
            (-1.768,.27) to (-.5,0);
        \draw[Orange, very thick, out=190, in=-70, looseness=1]
            (1.44,-.3) to (.5,-.05);
        \draw[Orange, dashed, very thick, out=170, in=70, looseness=.7]
            (1.768,.27) to (.5,0);
        \node[ForestGreen, left, inner sep=1pt] at (-1.77,.3) {$s_1$};
        \node[Orange, right, inner sep=1pt] at (1.77,.3) {$s_2$};
        \draw[very thick, RoyalBlue, dashed] (cycle-left)
            .. controls (-1.58,-.1) and (-.55,.94) .. (0,.94)
            .. controls (.55,.94) and (1.58,-.1) .. (cycle-right);
        \draw[very thick, RoyalBlue] (cycle-left)
            .. controls (-1.10,-.35) and (-1.03,-.11) .. (-.9,.04)
            .. controls (-.67,.29) and (-.34,.54) .. (0,.54)
            .. controls (.34,.54) and (.67,.29) .. (.9,.04)
            .. controls (1.03,-.11) and (1.10,-.35) .. (cycle-right);
        \draw[very thick] (-1.6,0) ellipse (.2 and .5);
        \draw[very thick] (1.6,0) ellipse (.2 and .5);
        \node at (-1.6,0) {$1$};
        \node at (1.6,0) {$2$};
        \node[black, below, inner sep=1pt] at (-1.3,-.70) {$P'''$};
        \node[black, below, inner sep=1pt] at (0,-1.1) {$P''$};
        \draw[very thick, WilsonRed] (-1.4,0)
            .. controls (-.9,-.1) and (-.5,.73) .. (0,.73)
            .. controls (.5,.73) and (.9,-.1) .. (1.4,0);
        \draw[very thick, WilsonRed] (0,.73) -- (0,.37);
        \draw[very thick, WilsonRed] (0,.37)
            .. controls (-.4,.37) and (-.73,.23) .. (-.73,-.05)
            .. controls (-.73,-.38) and (-.4,-.52) .. (0,-.52)
            .. controls (.4,-.52) and (.73,-.38) .. (.73,-.05)
            .. controls (.73,.23) and (.4,.37) .. (0,.37);
        \fill[WilsonRed] (0,.73) circle (.07);
        \fill[WilsonRed] (0,.37) circle (.07);
\end{tikzpicture}%
}
\nonumber\\[2ex]
&=
\int \mathrm dP''\,\rho(P'')
B^{s_1}(P'';P_1)B^{s_2}(P'';P_2)
\int \mathrm dP'''\,
\Fkernel{P''}{P'''}{P_2}{P_1}{P''}{P''}
\nonumber\\*
&\quad\times
\int \mathrm dP\,
\Skernel{P''}{P}{P'''}
\,
\scalebox{0.75}{%
\begin{tikzpicture}[baseline={([yshift=-.5ex]current bounding box.center)}]
        \draw[very thick, out=180, in=0] (0,1.1) to (-1.6,.5);
        \draw[very thick, out=180, in=0] (0,-1.1)
            to coordinate[pos=.75] (cycle-left) (-1.6,-.5);
        \draw[very thick, out=0, in=180] (0,1.1) to (1.6,.5);
        \draw[very thick, out=0, in=180] (0,-1.1)
            to coordinate[pos=.45] (WilsonRed-turn)
               coordinate[pos=.75] (cycle-right) (1.6,-.5);
        \draw[very thick, RoyalBlue] (0,-.01) ellipse (.64 and .28);
        \draw[very thick, RoyalBlue, dashed] (cycle-left)
            .. controls (-1.58,-.1) and (-.55,.94) .. (0,.94)
            .. controls (.55,.94) and (1.58,-.1) .. (cycle-right);
        \draw[very thick, RoyalBlue] (cycle-left)
            .. controls (-1.10,-.35) and (-1.03,-.11) .. (-.9,.04)
            .. controls (-.67,.29) and (-.34,.54) .. (0,.54)
            .. controls (.34,.54) and (.67,.29) .. (.9,.04)
            .. controls (1.03,-.11) and (1.10,-.35) .. (cycle-right);
        \draw[very thick, bend left=70] (-.5,-.075) to (.5,-.075);
        \draw[very thick, bend right=70] (-.6,.1) to (.6,.1);
        \draw[ForestGreen, very thick] (-1.44,-.3)
            .. controls (-.9,-.25) and (-.5,-.43) .. (0,-.43)
            .. controls (.36,-.43) and (.62,-.22) .. (.5,-.06)
            .. controls (.47,.01) and (.4,.075) .. (.35,.105);
        \draw[ForestGreen, dashed, very thick] (.35,.105)
            .. controls (.1,.43) and (-.75,.33) .. (-1.768,.27);
        \draw[Orange, very thick] (1.44,-.3)
            .. controls (.9,-.25) and (.5,-.33) .. (0,-.33)
            .. controls (-.36,-.33) and (-.62,-.22) .. (-.5,-.06)
            .. controls (-.47,.01) and (-.4,.075) .. (-.35,.105);
        \draw[Orange, dashed, very thick] (-.35,.105)
            .. controls (-.1,.43) and (.75,.33) .. (1.768,.27);
        \draw[very thick] (-1.6,0) ellipse (.2 and .5);
        \draw[very thick] (1.6,0) ellipse (.2 and .5);
        \node at (-1.6,0) {$1$};
        \node at (1.6,0) {$2$};
        \node[ForestGreen, left, inner sep=1pt] at (-1.77,.3) {$s_1$};
        \node[Orange, right, inner sep=1pt] at (1.77,.3) {$s_2$};
        \node[black, below, inner sep=1pt] at (-1.3,-.70) {$P'''$};
        \node[black, below] at (-.1,-.48) {$P$};
        \draw[very thick, WilsonRed] (-1.4,0)
            .. controls (-.9,-.1) and (-.5,.73) .. (0,.73)
            .. controls (.5,.73) and (.9,-.1) .. (1.4,0);
        \draw[very thick, WilsonRed] (0,.73)
            .. controls (.16,.35) and (.3,.32) .. (.53,.2);
        \draw[very thick, WilsonRed] (.53,.2)
            .. controls (.82,-.13) and (.9,-.59) .. (WilsonRed-turn);
        \draw[very thick, WilsonRed, dashed] (WilsonRed-turn)
            .. controls (.27,-.98) and (.18,-.48) .. (.27,-.19);
        \draw[very thick, WilsonRed] (.27,-.19)
            .. controls (.46,-.1) and (.61,-.04) .. (.53,.2);
        \fill[WilsonRed] (0,.73) circle (.07);
        \fill[WilsonRed] (.53,.2) circle (.07);
\end{tikzpicture}%
}
\nonumber\\[2ex]
&=
\int \mathrm dP''\,\rho(P'')
B^{s_1}(P'';P_1)B^{s_2}(P'';P_2)
\int \mathrm dP'''\,
\Fkernel{P''}{P'''}{P_2}{P_1}{P''}{P''}
\nonumber\\*
&\quad\times
\int \mathrm dP\,
\Skernel{P''}{P}{P'''}
\int \mathrm dP'\,
\Fkernel{P'''}{P'}{P_2}{P}{P}{P_1}
\mathbb B^{P_2,P}_{P'}
\,
\scalebox{0.75}{%
\begin{tikzpicture}[baseline={([yshift=-.5ex]current bounding box.center)}]
        \draw[very thick, out=180, in=0] (0,1.1) to (-1.6,.5);
        \draw[very thick, out=180, in=0] (0,-1.1) to (-1.6,-.5);
        \draw[very thick, out=0, in=180] (0,1.1)
            to coordinate[pos=.65] (WilsonRed-turn) (1.6,.5);
        \draw[very thick, out=0, in=180] (0,-1.1) to (1.6,-.5);
        \draw[very thick, RoyalBlue, dashed] (0,1.1)
            .. controls (-.42,1.04) and (-.76,.48) .. (-.76,-.02)
            .. controls (-.76,-.47) and (-.34,-1.03) .. (0,-1.1);
        \draw[very thick, RoyalBlue] (0,1.1)
            .. controls (.08,.75) and (.12,.58) .. (.35,.4)
            .. controls (.62,.2) and (.83,.03) .. (.83,-.22)
            .. controls (.83,-.56) and (.37,-.62) .. (.2,-.83)
            .. controls (.12,-.94) and (.1,-1.04) .. (0,-1.1);
        \draw[very thick, RoyalBlue] (0,-.01) ellipse (.64 and .28);
        \draw[very thick, bend left=70] (-.5,-.075) to (.5,-.075);
        \draw[very thick, bend right=70] (-.6,.1) to (.6,.1);
        \draw[ForestGreen, very thick] (-1.44,-.3)
            .. controls (-.9,-.25) and (-.5,-.43) .. (0,-.43)
            .. controls (.36,-.43) and (.62,-.22) .. (.5,-.06)
            .. controls (.47,.01) and (.4,.075) .. (.35,.105);
        \draw[ForestGreen, dashed, very thick] (.35,.105)
            .. controls (.1,.43) and (-.75,.33) .. (-1.768,.27);
        \draw[Orange, very thick] (1.44,-.3)
            .. controls (.9,-.25) and (.5,-.33) .. (0,-.33)
            .. controls (-.36,-.33) and (-.62,-.22) .. (-.5,-.06)
            .. controls (-.47,.01) and (-.4,.075) .. (-.35,.105);
        \draw[Orange, dashed, very thick] (-.35,.105)
            .. controls (-.1,.43) and (.75,.33) .. (1.768,.27);
        \draw[very thick] (-1.6,0) ellipse (.2 and .5);
        \draw[very thick] (1.6,0) ellipse (.2 and .5);
        \node at (-1.6,0) {$1$};
        \node at (1.6,0) {$2$};
        \node[ForestGreen, left, inner sep=1pt] at (-1.77,.3) {$s_1$};
        \node[Orange, right, inner sep=1pt] at (1.77,.3) {$s_2$};
        \node[black, font=\small] at (-.12,.44) {$P$};
        \node[black, below, inner sep=1pt] at (0,-1.1) {$P'$};
        \draw[very thick, WilsonRed] (-1.4,0) -- (-1,0);
        \draw[very thick, WilsonRed] (1,0) -- (1.4,0);
        \draw[very thick, WilsonRed] (-1,0)
            .. controls (-.8,.48) and (-.4,.65) .. (0,.65)
            .. controls (.4,.65) and (.8,.48) .. (1,0);
        \draw[very thick, WilsonRed] (-1,0)
            .. controls (-.85,-.33) and (-.53,-.56) .. (-.3,-.56)
            .. controls (-.12,-.56) and (-.06,-.28) .. (.12,-.2);
        \draw[very thick, WilsonRed, dashed] (.12,-.2)
            .. controls (.24,-.52) and (.61,-.43) .. (.74,-.12)
            .. controls (.87,.17) and (.72,.5) .. (WilsonRed-turn);
        \draw[very thick, WilsonRed] (WilsonRed-turn)
            .. controls (1.06,.42) and (1.02,.18) .. (1,0);
        \fill[WilsonRed] (-1,0) circle (.07);
        \fill[WilsonRed] (1,0) circle (.07);
\end{tikzpicture}%
}
\nonumber\\[2ex]
&\overset{!}{=}
\int \mathrm dP\,\mu_{s_1s_2}(P)
\int \mathrm dP'\,\mu_{s_1s_2}(P')
\Cbdry{s_2s_1s_1}{P_1,P,P'}
\Cbdry{s_1s_2s_2}{P_2,P,P'}
\nonumber\\*
&\quad\times
\left(
\mathbb B^{P_2,P}_{P'}
\mathbb B^{P,P'}_{P_1}
\ex^{2\pi i h_P}
\right)^{\frac{1}{2}} 
\,
\scalebox{0.75}{%
\begin{tikzpicture}[baseline={([yshift=-.5ex]current bounding box.center)}, line cap=round, line join=round]
        \draw[very thick] (-2.7,-0.4)
            .. controls (-2.03,-0.4) and (-1.95,-1.16) .. (-1.1,-1.16);
        \draw[very thick] (-1.1,-1.16)
            .. controls (-0.75,-1.16) and (-0.47813,-1.07) .. (-0.25703,-0.935);
        \draw[very thick, dashed] (-0.25703,-0.935)
            .. controls (0.22938,-0.638) and (0.47,-0.1232) .. (0.756,0.13024);
        \draw[very thick] (0.756,0.13024)
            .. controls (0.86,0.2224) and (0.97,0.28) .. (1.1,0.28);
        \draw[very thick] (1.1,0.28)
            .. controls (1.376,0.28) and (1.6,0.155) .. (1.6,0);
        \draw[very thick] (2.7,0.4)
            .. controls (2.03,0.4) and (1.95,1.16) .. (1.1,1.16);
        \draw[very thick] (1.1,1.16)
            .. controls (0.75,1.16) and (0.47813,1.07) .. (0.25703,0.935);
        \draw[very thick, dashed] (0.25703,0.935)
            .. controls (-0.22938,0.638) and (-0.47,0.1232) .. (-0.756,-0.13024);
        \draw[very thick] (-0.756,-0.13024)
            .. controls (-0.86,-0.2224) and (-0.97,-0.28) .. (-1.1,-0.28);
        \draw[very thick] (-1.1,-0.28)
            .. controls (-1.376,-0.28) and (-1.6,-0.155) .. (-1.6,0);
        \draw[very thick] (-2.7,0.4)
            .. controls (-2.03,0.4) and (-1.95,1.16) .. (-1.1,1.16);
        \draw[very thick] (-1.1,1.16)
            .. controls (0.3,1.16) and (0.45,-0.28) .. (1.1,-0.28);
        \draw[very thick] (1.1,-0.28)
            .. controls (1.376,-0.28) and (1.6,-0.155) .. (1.6,0);
        \draw[very thick] (2.7,-0.4)
            .. controls (2.03,-0.4) and (1.95,-1.16) .. (1.1,-1.16);
        \draw[very thick] (1.1,-1.16)
            .. controls (-0.3,-1.16) and (-0.45,0.28) .. (-1.1,0.28);
        \draw[very thick] (-1.1,0.28)
            .. controls (-1.376,0.28) and (-1.6,0.155) .. (-1.6,0);
        \draw[ForestGreen, very thick] (-2.54,-0.24)
            .. controls (-1.95,-0.24) and (-1.87,-0.84) .. (-1.1,-0.84);
        \draw[ForestGreen, very thick] (-1.1,-0.84)
            .. controls (-0.775,-0.84) and (-0.52188,-0.755) .. (-0.31328,-0.6275);
        \draw[ForestGreen, very thick, dashed] (-0.31328,-0.6275)
            .. controls (0.14563,-0.347) and (0.389,0.1392) .. (0.708,0.37856);
        \draw[ForestGreen, very thick] (0.708,0.37856)
            .. controls (0.824,0.4656) and (0.95,0.52) .. (1.1,0.52);
        \draw[ForestGreen, very thick] (1.1,0.52)
            .. controls (1.376,0.52) and (1.6,0.287) .. (1.6,0);
        \draw[ForestGreen, very thick, dashed] (1.6,0)
            .. controls (1.6,-0.287) and (1.376,-0.52) .. (1.1,-0.52);
        \draw[ForestGreen, very thick, dashed] (1.1,-0.52)
            .. controls (0.35,-0.52) and (0.2,0.84) .. (-1.1,0.84);
        \draw[ForestGreen, very thick, dashed] (-1.1,0.84)
            .. controls (-1.87,0.84) and (-1.95,0.24) .. (-2.86,0.24);
        \draw[Orange, very thick] (2.54,-0.24)
            .. controls (1.95,-0.24) and (1.87,-0.84) .. (1.1,-0.84);
        \draw[Orange, very thick] (1.1,-0.84)
            .. controls (-0.2,-0.84) and (-0.35,0.52) .. (-1.1,0.52);
        \draw[Orange, very thick] (-1.1,0.52)
            .. controls (-1.376,0.52) and (-1.6,0.287) .. (-1.6,0);
        \draw[Orange, very thick, dashed] (-1.6,0)
            .. controls (-1.6,-0.287) and (-1.376,-0.52) .. (-1.1,-0.52);
        \draw[Orange, very thick, dashed] (-1.1,-0.52)
            .. controls (-0.35,-0.52) and (-0.2,0.84) .. (1.1,0.84);
        \draw[Orange, very thick, dashed] (1.1,0.84)
            .. controls (1.87,0.84) and (1.95,0.24) .. (2.86,0.24);
        \draw[RoyalBlue, very thick, dashed] (-1.1,1.16)
            arc[start angle=90, end angle=270, x radius=.2, y radius=.44];
        \draw[RoyalBlue, very thick] (-1.1,1.16)
            arc[start angle=90, end angle=-90, x radius=.2, y radius=.44];
        \draw[RoyalBlue, very thick, dashed] (1.1,1.16)
            arc[start angle=90, end angle=270, x radius=.2, y radius=.44];
        \draw[RoyalBlue, very thick] (1.1,1.16)
            arc[start angle=90, end angle=-90, x radius=.2, y radius=.44];
        \draw[very thick] (-2.7,0) ellipse (.2 and .4);
        \draw[very thick] (2.7,0) ellipse (.2 and .4);
        \node at (-2.7,0) {$1$};
        \node at (2.7,0) {$2$};
        \node[ForestGreen, left, inner sep=1pt] at (-2.87,.24) {$s_1$};
        \node[Orange, right, inner sep=1pt] at (2.87,.24) {$s_2$};
        \node[black, above, inner sep=1pt] at (-1.1,1.16) {$P$};
        \node[black, above, inner sep=1pt] at (1.1,1.16) {$P'$};
        \draw[WilsonRed, very thick] (-2.5,0) -- (-1.95,0);
        \draw[WilsonRed, very thick] (1.95,0) -- (2.5,0);
        \draw[WilsonRed, very thick] (-1.95,0)
            .. controls (-1.7,0.4) and (-1.5,0.64) .. (-1.1,0.64);
        \draw[WilsonRed, very thick] (-1.1,0.64)
            .. controls (0.2,0.64) and (0.35,-0.64) .. (1.1,-0.64);
        \draw[WilsonRed, very thick] (1.1,-0.64)
            .. controls (1.5,-0.64) and (1.7,-0.4) .. (1.95,0);
        \draw[WilsonRed, very thick] (-1.95,0)
            .. controls (-1.7,-0.4) and (-1.5,-0.64) .. (-1.1,-0.64);
        \draw[WilsonRed, very thick] (-1.1,-0.64)
            .. controls (-0.775,-0.64) and (-0.52188,-0.56) .. (-0.31328,-0.44);
        \draw[WilsonRed, very thick, dashed] (-0.31328,-0.44)
            .. controls (0.14563,-0.176) and (0.389,0.2816) .. (0.708,0.50688);
        \draw[WilsonRed, very thick] (0.708,0.50688)
            .. controls (0.824,0.5888) and (0.95,0.64) .. (1.1,0.64);
        \draw[WilsonRed, very thick] (1.1,0.64)
            .. controls (1.5,0.64) and (1.7,0.4) .. (1.95,0);
        \fill[WilsonRed] (-1.95,0) circle (.07);
        \fill[WilsonRed] (1.95,0) circle (.07);
\end{tikzpicture}%
}
\label{eq:FZZT annulus 1bdry one each bdry}
\,.
\end{align}
As before in \eqref{eq:torus one-point reality}, the phase factor in the last line makes the accompanying block invariant under $\Phi$, and hence real-valued. 
Recognizing that the last two blocks are the same, we can equate their coefficients to yield a consistency condition on the FZZT boundary structure constants. 
Substituting \eqref{eq:FZZT bulk-bdry two-point}, \eqref{eq:bdry measure choice 2}, and \eqref{eq:FZZT bry 3pt general case}, and using the tetrahedral symmetry of the fusion kernel \cite[eq.~(2.62)]{Eberhardt:2023mrq}, we obtain the following identity between the $\mathbb{F}$ and $\mathbb{S}$ kernels:
\begin{align}
\Fkernel{s_1}{P'}{s_2}{s_1}{P_1}{P}
\Fkernel{s_2}{P}{s_1}{s_2}{P_2}{P'}
&=\ex^{\pi i(h_{P'}-h_P-h_1-h_2)}
\int_0^\infty\!\frac{\d P''}{\rho(P'')}
\Skernel{s_1}{P''}{P_1}\Skernel{s_2}{P''}{P_2}
\nonumber\\
&\quad\times\int_0^\infty\!\d P'''\,
\Fkernel{P''}{P'''}{P_2}{P_1}{P''}{P''}
\Skernel{P''}{P}{P'''}
\Fkernel{P'''}{P'}{P_2}{P}{P}{P_1}
\label{eq:FZZT annulus 1bdry each bdry kernel identity}
\,.
\end{align}
This identity can again be shown to be a consequence of the genus-one two-point Moore--Seiberg relation \eqref{eq:g12 relation}, as checked in appendix~\ref{app:additional details of FZZT bootstrap}.

\paragraph{Consistency check: disk with one boundary and two bulk insertions.} 
The remaining consistency check comes from the crossing symmetry of the disk with one boundary and two bulk insertions depicted in figure~\ref{fig:crossing relation disk two bulk one bdry}. 
The verification follows the same strategy as the previous examples.\footnote{The crossing moves are explained in the language of Virasoro TQFT in section~\ref{subsec:VTQFT disk}, see the discussion around \eqref{eq:2bulk1bdy VTQFT}.} After performing a few crossing moves and removing the conformal blocks as in the previous cases, the crossing equation reduces to 
\begin{align}
&\mu_{ss}(P)\mu_{ss}(P')
\Bbulkbdy{s}{P_1}{P}\Bbulkbdy{s}{P_2}{P'}
\Cbdry{sss}{P,P',P_3}
\nonumber\\
&\overset{!}{=}\int_0^\infty\!\d P'' \int_0^\infty\!\d P''' \,
\rho(P'')C(P_1,P_2,P'')\Bbulkbdy{s}{P''}{P_3}
\,\ex^{\pi i\big(
h_{P'''}-h_2-\frac{h_P+h_3-h_{P'}}2\big)}
\nonumber\\
&\quad\times
\Fkernel{P''}{P'''}{P_2}{P_3}{P''}{P_1}
\Fkernel{P''}{P}{P'''}{P_2}{P_1}{P_1}
\Fkernel{P'''}{P'}{P_2}{P_2}{P}{P_3} \,.
\label{eq:eq FZZT disk 2bulk 1bdry kernel identity}
\end{align}
The phase once again arises due to the reality of the conformal block decompositions.\footnote{In this example, it is helpful to assign explicit coordinates to the external insertions and analyze the phases of the coordinate dependence before and after the crossing moves are performed. The 3d VTQFT perspective of section \ref{sec:VTQFT} makes these phases transparent.}
Substituting the structure constants in terms of crossing kernels, equation \eqref{eq:eq FZZT disk 2bulk 1bdry kernel identity} can then be verified using a combination of the two-punctured torus Moore--Seiberg relation \eqref{eq:g12 relation}, the pentagon identity, and the $\mathbb{S}$-$\mathbb{F}$ relation \eqref{eq:S F relation}.\footnote{We omit the details, which are left as an exercise for the presumably human reader.}

Assuming the completeness of the sewing constraints discussed in section~\ref{subsec:crossing}, the above consistency checks are sufficient to prove the consistency of the CFT on any orientable surface with FZZT boundaries and any number of bulk and boundary insertions.

\paragraph{Crosscap normalization.} Finally, we have to determine the crosscap normalization. Once the FZZT boundary states are known, this is simple as one may carry out the M\"obius strip bootstrap. In the closed string channel, it is computed by the overlap of a boundary state and a crosscap state. In the open string channel, it is computed by a trace over the open string Hilbert space with an additional insertion of a twist. The result is well-known and in our operator normalization conventions it is given by $\Gamma(P)/\rho(P)$, where \cite{Bianchi:1990yu,Fioravanti:1993hf,Pradisi:1995qy,Hikida:2002bt}
\be 
\Gamma(P)=(\mathbb{T}^{\frac{1}{2}}\mathbb{S}\mathbb{T}^2\mathbb{S}\mathbb{T}^{\frac{1}{2}})_{\id P}=4 \cosh(\pi b P) \cosh(\pi b^{-1} P)\,.
\label{eq:crosscap normalization}
\ee
In appendix~\ref{app:crosscap crossing}, we show directly that this crosscap normalization, together with the DOZZ structure constants, leads to a crossing symmetric two-point function on $\mathbb{RP}^2$.
The basic FZZT BCFT structure constants derived above are summarized in table~\ref{tab:FZZT BCFT structure constants}.

\begin{table}[t]
\centering
\begingroup
\setlength{\tabcolsep}{3pt}
\newcommand{\diagramframe}{\path[use as bounding box] (-1.55,-1.45) rectangle (1.55,1.45);}
\newcommand{\mathcenter}[1]{\raisebox{-0.4ex}{\(\vcenter{\hbox{$#1$}}\)}}
\begin{tabular}{w{l}{0.15\textwidth}|w{l}{0.21\textwidth}|w{l}{0.52\textwidth}}
\textbf{diagram} & \textbf{symbol} & \textbf{expression} \\
\hline\hline
\begin{tikzpicture}[baseline=0pt, scale=0.65]
    \diagramframe
    \filldraw[bcft surface] circle[radius=0.75];
    \node[bcft insert] at (0,0) {};
    \node[bcft label] at (-0.4,0) {$P$};
    \node[bcft label] at (0,-1) {$s$};
\end{tikzpicture}
&
\mathcenter{\psidisk{s}{P}}
&
\mathcenter{\begin{aligned}
\frac{\mathbb{S}_{sP}[\id]}{\rho(P)}
\end{aligned}}
\\
\hline 
\begin{tikzpicture}[baseline={([yshift=-.5ex]current bounding box.center)}]
    \begin{scope}[shift={(-1.2,0)}]
        \filldraw[bcft surface]
            (0.89,0)
            .. controls (1.02,0.50) and (1.31,0.62) .. (1.48,0.58)
            arc[start angle=90,end angle=-90,x radius=0.16,y radius=0.58]
            .. controls (1.31,-0.62) and (1.02,-0.50) .. (0.89,0);
        \draw[black, thick] (1.48,0) ellipse (0.16 and 0.58);
        \draw[black, thick] (1.38,0.48) to[out=-70,in=110] (1.58,-0.48);
        \draw[black, thick] (1.58,0.48) to[out=-110,in=70] (1.38,-0.48);

        \node[bcft insert] at (0.89,0) {};
        \node[bcft label] at (0.6,0.18) {$P$};
    \end{scope}
\end{tikzpicture}
&
\mathcenter{\displaystyle \Gamma(P) / \rho(P)}
&
\mathcenter{\begin{aligned}
\frac{(\mathbb{T}^{\frac{1}{2}}\mathbb{S}\mathbb{T}^2\mathbb{S}\mathbb{T}^{\frac12})_{\id P}}{\rho(P)}
\end{aligned}}
\\
\hline
\begin{tikzpicture}[baseline=0pt, scale=0.65]
    \diagramframe
    \filldraw[bcft surface] circle[radius=0.75];
    \node[bcft insert] at (0,0) {};
    \node[bcft insert] at (0.75,0) {};
    \node[bcft label] at (-0.4,0) {$P$};
    \node[bcft label] at (1.15,0) {$P'$};
    \node[bcft label] at (0,-1) {$s$};
\end{tikzpicture}
&
\mathcenter{\Bbulkbdy{s}{P}{P'}}
&
\mathcenter{\begin{aligned}
\frac{\ex^{-\frac{\pi i h_{P'}}{2}}\mathbb{S}_{sP}[P']}{\rho(P)}
\end{aligned}}
\\
\hline
\begin{tikzpicture}[baseline=0pt, scale=0.65]
    \diagramframe
    \filldraw[bcft surface] circle[radius=0.75];
    \node[bcft label] at (0,1.15) {$P_1$};
    \node[bcft label] at (0,-1.15) {$P_2$};
    \node[bcft label] at (1.,0) {$s$};
    \node[bcft label] at (-1.,0) {$s'$};
    \node[bcft insert] at (0,0.75) {};
    \node[bcft insert] at (0,-0.75) {};
\end{tikzpicture}
&
\mathcenter{\displaystyle \frac{\delta(P_1-P_2)}{\mu_{ss'}(P_1)}}
&
\mathcenter{\begin{aligned}
\mu_{ss'}(P)
&= \rho(P)C(P,s,s')  = \Fkernel{\id}{P}{s'}{s}{s}{s'}
\end{aligned}}
\\
\hline
\begin{tikzpicture}[baseline=0pt, scale=0.65]
    \diagramframe
    \filldraw[bcft surface] circle[radius=0.75];
    \node[bcft insert] at (90:0.75) {};
    \node[bcft insert] at (210:0.75) {};
    \node[bcft insert] at (330:0.75) {};
    \node[bcft label] at (90:1.15) {$P_1$};
    \node[bcft label] at (210:1.15) {$P_2$};
    \node[bcft label] at (330:1.15) {$P_3$};
    \node[bcft label] at (150:1.05) {$s_3$};
    \node[bcft label] at (270:1.05) {$s_1$};
    \node[bcft label] at (30:1.05) {$s_2$};
\end{tikzpicture}
&
\mathcenter{\Cbdry{s_1s_2s_3}{P_1,P_2,P_3}}
&
\mathcenter{\begin{aligned}
\frac{\Fkernel{s_3}{P_3}{P_2}{P_1}{s_2}{s_1}}{\mu_{s_1s_2}(P_3)}
\end{aligned}}
\\
\hline

\end{tabular}
\endgroup
\caption{Liouville FZZT BCFT structure constants. Note the factor of $1/\rho$ in the definition of the crosscap normalization in terms of $\Gamma$.}
\label{tab:FZZT BCFT structure constants}
\end{table}

\paragraph{Imaginary Liouville momenta.}
For notational convenience, it is often useful to work with purely imaginary Liouville momenta, denoted by lowercase $p$. 
Similarly, we denote the FZZT boundary parameters --- associated with non-degenerate representations labeled by a momentum $s$, as in the case of bulk Virasoro primaries --- by lowercase $u$:
\begin{align}
p = -i P \,, \qquad
u = -i s \,.
\end{align}
In what follows, we will slightly abuse notation by writing, for example,
\begin{align}
    \Skernel{u}{p}{p'} \equiv \Skernel{s=iu}{P=ip}{P'=ip'} \,,
\end{align}
with the identification understood.\footnote{In particular, $\rho(p)=-4\sqrt{2}\sin(2\pi b p)\sin(2\pi b^{-1}p)$. In the conventions of \cite{Collier:2024kmo,Collier:2024kwt,Collier:2024lys,Collier:2024mlg,Collier:2025pbm}, the function $\rho(p)$ was defined without the minus sign.}

\paragraph{Analytic structure.} For our further analysis, we will need the zero and pole structure of the structure constants. They are summarized in table~\ref{tab:FZZT BCFT poles and zeros}.

\begin{table}[t]
\centering
\begingroup
\setlength{\tabcolsep}{2pt}
\newcommand{\polecell}[1]{\(\vcenter{\vbox{\kern0.75ex\hbox{$#1$}\kern0.75ex}}\)}
\begin{tabular}{m{0.21\textwidth}|m{0.41\textwidth}|m{0.34\textwidth}}
& \textbf{poles} & \textbf{zeros} \\
\hline\hline
\polecell{C(p_1,p_2,p_3)}
&
\polecell{\begin{aligned}
    &\pm p_1 \pm p_2 \pm p_3 
    = \tfrac{1}{2}Q+mb + nb^{-1} \\
\end{aligned}}
&
\polecell{\begin{aligned}
    &\pm p_j = \tfrac{1}{2}Q+\tfrac{mb}{2} + \tfrac{n}{2}b^{-1}
\end{aligned}}
\\
\hline
\polecell{\rho(p)/p}
&
\polecell{\,\mathrm{none}}
&
\polecell{\begin{aligned}
    \,p = \tfrac{k}{2}b^{\pm 1}
\end{aligned}}
\\
\hline\hline
\polecell{\Skernel{p_1}{p_2}{p_0}/p_2}
&
\polecell{\begin{aligned}
    &\pm p_0 \pm 2p_2 = \tfrac{1}{2}Q+mb + nb^{-1} \\
    &\pm p_1 = \tfrac{1}{2}Q+\tfrac{mb}{2} + \tfrac{n}{2}b^{-1}
\end{aligned}}
&
\polecell{\begin{aligned}
    &\pm p_2 = \tfrac{m}{2}b + \tfrac{n}{2}b^{-1}
\end{aligned}}
\\
\hline
\polecell{\displaystyle \Fkernel{p}{p'}{p_2}{p_3}{p_4}{p_1} / p'}
&
\polecell{\begin{aligned}
    &\pm p_2 \pm p_3 \pm p' = \tfrac{Q}{2}+mb + nb^{-1} \\
    &\pm p_1 \pm p_4 \pm p' = \tfrac{1}{2}Q+mb + nb^{-1} \\
    &\pm p = \tfrac{1}{2}Q+\tfrac{mb}{2} + \tfrac{n}{2}b^{-1}
\end{aligned}}
&
\polecell{\begin{aligned}
    &\pm p' = \tfrac{m}{2}b + \tfrac{n}{2}b^{-1}
\end{aligned}}
\\
\hline\hline
\polecell{p\, \psidisk{u}{p}}
&
\polecell{\begin{aligned}
    \,p = \tfrac{k}{2}b^{\pm 1} 
\end{aligned}}
&
\polecell{\begin{aligned}
    \,up = \tfrac{1}{8}(2k+1)
\end{aligned}}
\\
\hline
\polecell{p\,\Gamma(p)/\rho(p)}
&
\polecell{\begin{aligned}
    \,p = k\, b^{\pm 1}
\end{aligned}}
&
\polecell{\,\mathrm{none}}
\\
\hline
\polecell{\Bbulkbdy{u}{p}{p'}}
&
\polecell{\begin{aligned}
    &\pm p' \pm 2p = \tfrac{1}{2}Q+mb + nb^{-1} \\
    &\pm u = \tfrac{1}{2}Q+\tfrac{m}{2}b + \tfrac{n}{2}b^{-1} 
\end{aligned}}
&
\polecell{\begin{aligned}
    &\pm p = \tfrac{1}{2}Q+\tfrac{m}{2}b + \tfrac{n}{2}b^{-1}
\end{aligned}}
\\
\hline
\polecell{\Cbdry{u_1u_2u_3}{p_1,p_2,p_3}}
&
\polecell{\begin{aligned}
    &\pm p_1 \pm p_2 \pm p_3 = \tfrac{1}{2}Q+mb + nb^{-1} \\
    &\pm u_j = \tfrac{1}{2}Q+\tfrac{m}{2}b + \tfrac{n}{2}b^{-1}
\end{aligned}}
&
\polecell{\,\mathrm{none}}
\\
\hline
\polecell{\mu_{uu'}(p)/p}
&
\polecell{\begin{aligned}
    &\pm p \pm u \pm u' 
    = \tfrac{1}{2}Q+mb + nb^{-1} \\
\end{aligned}}
&
\polecell{\begin{aligned}
    &\pm p = \tfrac{m}{2}b + \tfrac{n}{2}b^{-1} \\
    &\pm u, \pm u' = \tfrac{1}{2}Q+\tfrac{m}{2}b + \tfrac{n}{2}b^{-1}
\end{aligned}}
\\
\hline
\end{tabular}
\endgroup
\caption{Simple poles and zeros of Liouville BCFT functions. Here, $m,n\in\mathbb{Z}_{\geq 0}$, $k\in\mathbb{Z}$, and the $\pm$ signs are independent. We assume $b^2\notin\mathbb{Q}$. The factors of $p$ are included to make the zero stemming from $\rho(p)/p$ at $p=0$ have multiplicity one.}
\label{tab:FZZT BCFT poles and zeros}
\end{table}

\section{ZZ BCFT data from FZZT}
\label{sec:ZZ from FZZT BCFT}
The ZZ boundary conditions $\mathrm{ZZ}_{\langle m,n\rangle}$, $m,n\in\ZZ_{\geq 1}$, are labeled by degenerate representations $\langle m,n \rangle$ of the Virasoro algebra \cite{Zamolodchikov:2001ah}.  Their wavefunctions are finite differences of analytically continued FZZT wavefunctions \eqref{eq:FZZT wavefunction} \cite{Martinec:2003ka,Seiberg:2003nm},
\be
\psi_{\langle m,n\rangle}(p)=\psi_{u_{\langle m,n\rangle}}(p)-\psi_{u_{\langle m,-n \rangle}}(p)=\frac{\mathbb{S}_{\langle m,n\rangle,p}[\id]}{\rho(p)}\ , \qquad u_{\langle m,n\rangle }=\frac{m b}{2}+ \frac{n}{2b}\,, \label{eq:ZZ wavefunction as FZZT difference}
\ee
where $\mathbb{S}_{\langle m,n\rangle,p}[\id]=-4\sqrt{2}\sin(2\pi m b p)\sin(2\pi n b^{-1}p)$ is the modular kernel of the degenerate character $\chi_{\langle m,n\rangle}$. As discussed at the end of section~\ref{sec:FZZT bootstrap}, here we adopt the lower-case momenta $p=-iP$ and $u=-is$.

We will now deduce the ZZ BCFT data starting from the FZZT BCFT data and its crossing symmetry. This requires one to carefully degenerate the FZZT crossing equation. 
\subsection{The disk two-point function}
We will start by demonstrating the method with the disk two-point function, appearing as a special case of item 3 in the list of basic crossing equations in section~\ref{subsec:crossing}.

\paragraph{Overview.} The crossing symmetry of the disk two-point function with FZZT boundary conditions is the statement \eqref{eq:Lcrossing disk two-point 1}
\begin{multline} 
\int_0^{i\infty} \!\frac{\d p'}{i} \, \rho(p') C(p_1,p_2,p') \psidisk{u}{p'}
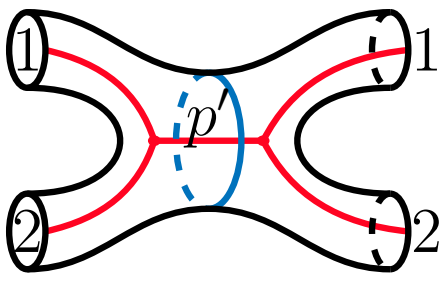
    \begin{tikzpicture}[baseline={([yshift=-.5ex]current bounding box.center)}, xscale=.6, yscale=.5]
        \draw[very thick, WilsonRed, bend left=30] (-1.8,1.2) to (-.6,0);
        \draw[very thick, WilsonRed, bend right=30] (-1.8,-1.2) to (-.6,0);
        \draw[very thick, WilsonRed, bend right=30] (2.2,1.2) to (.6,0);
        \draw[very thick, WilsonRed, bend left=30] (2.2,-1.2) to (.6,0);
        \draw[very thick, WilsonRed] (-.6,0) to (.6,0);
        \fill[WilsonRed] (-.6,0) circle (.07);
        \fill[WilsonRed] (.6,0) circle (.07);
        \draw[very thick] (-2,1.2) circle (.2 and .5);
        \draw[very thick] (-2,-1.2) circle (.2 and .5);
        \begin{scope}[shift={(2,1.2)}, xscale=.4]
            \draw[very thick] (0,-.5) arc (-90:90:.5);
            \draw[very thick, dashed] (0,.5) arc (90:270:.5);
        \end{scope}
        \begin{scope}[shift={(2,-1.2)}, xscale=.4]
            \draw[very thick] (0,-.5) arc (-90:90:.5);
            \draw[very thick, dashed] (0,.5) arc (90:270:.5);
        \end{scope}
        \begin{scope}[xscale=.4]
            \draw[very thick, RoyalBlue] (0,-.9) arc (-90:90:.9);
            \draw[very thick, dashed, RoyalBlue] (0,.9) arc (90:270:.9);
        \end{scope}
        \draw[very thick, out=0, in=180] (-2,1.7) to (0,.9) to (2,1.7);
        \draw[very thick, out=0, in=180] (-2,-1.7) to (0,-.9) to (2,-1.7);
        \draw[very thick, out=0, in=0, looseness=2.5] (-2,-.7) to (-2,.7);
        \draw[very thick, out=180, in=180, looseness=2.5] (2,-.7) to (2,.7);
        \node at (-2,1.2) {1};
        \node at (2.4,1.2) {1};            
        \node at (2.4,-1.2) {2};
        \node at (-2,-1.2) {2}; 
        \node at (0,.3) {$p'$};
    \end{tikzpicture}   \\
= \int_0^{i\infty} \!\frac{\d p}{i} \, \mu_{uu}(p) \Bbulkbdy{u}{p_1}{p} \Bbulkbdy{u}{p_2}{p}
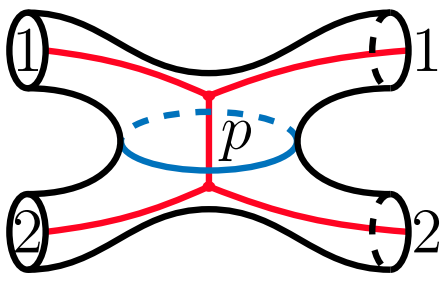
    \begin{tikzpicture}[baseline={([yshift=-.5ex]current bounding box.center)}, xscale=.6, yscale=.5]
        \draw[very thick, WilsonRed, bend left=10] (-1.8,1.2) to (0,.6);
        \draw[very thick, WilsonRed, bend right=10] (-1.8,-1.2) to (0,-.6);
        \draw[very thick, WilsonRed, bend right=10] (2.2,1.2) to (0,.6);
        \draw[very thick, WilsonRed, bend left=10] (2.2,-1.2) to (0,-.6);
        \draw[very thick, WilsonRed] (0,-.6) to (0,.6);
        \fill[WilsonRed] (0,.6) circle (.07);
        \fill[WilsonRed] (0,-.6) circle (.07);
        \draw[very thick] (-2,1.2) circle (.2 and .5);
        \draw[very thick] (-2,-1.2) circle (.2 and .5);
        \begin{scope}[shift={(2,1.2)}, xscale=.4]
            \draw[very thick] (0,-.5) arc (-90:90:.5);
            \draw[very thick, dashed] (0,.5) arc (90:270:.5);
        \end{scope}
        \begin{scope}[shift={(2,-1.2)}, xscale=.4]
            \draw[very thick] (0,-.5) arc (-90:90:.5);
            \draw[very thick, dashed] (0,.5) arc (90:270:.5);
        \end{scope}
        \begin{scope}[yscale=.4]
            \draw[very thick, RoyalBlue] (-.97,0) arc (-180:0:.97);
            \draw[very thick, dashed, RoyalBlue] (.97,0) arc (0:180:.97);
        \end{scope}
        \draw[very thick, out=0, in=180] (-2,1.7) to (0,.9) to (2,1.7);
        \draw[very thick, out=0, in=180] (-2,-1.7) to (0,-.9) to (2,-1.7);
        \draw[very thick, out=0, in=0, looseness=2.5] (-2,-.7) to (-2,.7);
        \draw[very thick, out=180, in=180, looseness=2.5] (2,-.7) to (2,.7);
        \node at (-2,1.2) {1};
        \node at (2.4,1.2) {1};            
        \node at (2.4,-1.2) {2};
        \node at (-2,-1.2) {2};   
        \node at (.3,0) {$p$};
    \end{tikzpicture} \,. \label{eq:FZZT disk 2-point crossing}
\end{multline}
The LHS is the bulk OPE and the RHS the boundary OPE. The integrals on both sides converge absolutely thanks to the presence of the blocks, which always give Gaussian suppression. Clearly, there is no problem in sending $u \to u_{\langle m,n \rangle}$ or $u \to u_{\langle m,-n \rangle}$ on the bulk OPE channel. The integrand develops no poles and remains absolutely convergent. Thus, the entire difficulty lies in computing the corresponding difference on the RHS.

When taking $u \to u_{\langle m,n \rangle}=\frac{m b}{2}+\frac{n}{2b}$ there are poles that cross the integration contour. A priori, they could either come from $\mu_{uu}(p)$ or from $B^u(p_1;p)$. The latter is essentially given by the modular crossing kernel $\mathbb{S}_{up_1}[p]$ \eqref{eq:FZZT bulk-bdry two-point}, whose poles in $p$ do not depend on $u$ (see table~\ref{tab:FZZT BCFT poles and zeros}). The only moving poles come from the measure $\mu_{uu}(p)=\rho(p) C(u,u,p)$, see \eqref{eq:bdry measure choice}, which has poles at $\pm p=\pm 2u +(m'+\frac{1}{2})b+(n'+\frac{1}{2})b^{-1}$ for $m',\,n' \in \NN_0$. Thus we will pick up the corresponding residues in the analytic continuation. The residues that we pick up in the analytic continuation give the discrete and finite open string spectrum of the ZZ boundary condition. This leaves a difference of two continuous pieces on the RHS of \eqref{eq:FZZT disk 2-point crossing} (for $u=u_{\langle m,n \rangle}$ and for $u=u_{\langle m,-n \rangle}$). We will show that this difference precisely cancels, thus demonstrating crossing symmetry. The bulk-to-boundary structure constants will be the natural analogue of \eqref{eq:FZZT bulk-bdry two-point},
\be\label{eq:ZZ bulk boundary ansatz}
B^{\langle m,n\rangle }(p;\langle m',n' \rangle)=\frac{\ex^{-\frac{\pi i}{2} h_{\langle m', n' \rangle}}\,\mathbb{S}_{\langle m,n\rangle,p}[\langle m',n' \rangle]}{\rho(p)}\,,
\ee
where $\mathbb{S}_{\langle m,n\rangle,p}[\langle m',n' \rangle]$ denotes the (degenerate) modular crossing kernel of the torus one-point block with null states removed. The bulk-to-boundary structure constant was previously studied in \cite{Ponsot:2003ss}. 
Below, we will express this kernel as a correlated limit of the non-degenerate kernel.

\paragraph{Discrete contributions.}
To make this precise, we first analyze the poles that are picked up in the process of deforming $u$. 
We may restrict $b$ to the interval characterized by $|m b-n b^{-1}| \le \frac{Q}{2}$, so that in this case, we do not need to deform the contour for $u \to u_{\langle m,-n \rangle}$. Since the answer is meromorphic, it suffices to look at this special case. Next, let us look at the process of taking $u \to u_{\langle m,n \rangle}$. We may restrict to the poles that move from the left half-plane (i.e.\ $\Re p<0$) into the right half-plane and pick their residues. The poles that move from the right half-plane to the left half-plane give identical contributions by reflection symmetry, but since we restrict to $\Im p \ge 0$, we should only pick up one set.
The relevant poles are thus of the form
\be 
p\in 2u-(m'+\tfrac{1}{2})b-(n'+\tfrac{1}{2})b^{-1}\,,
\ee
with $m',\, n' \in \NN_0$.
Let us set $u=u_{\langle m,n \rangle}+\delta$, so that the poles are located at
\be 
p \in 2\delta+(m-m'-\tfrac{1}{2})b+(n-n'-\tfrac{1}{2})b^{-1}\,.
\ee
For $\delta \to 0$, this precisely corresponds to the set of degenerate representations, provided that $m' \le m-1$ and $n' \le n-1$, in which case the pole moves from the left half-plane to the right half-plane. It is then natural to rename $m-m'-\frac{1}{2} \to \frac{m'}{2}$ and $n-n'-\frac{1}{2} \to \frac{n'}{2}$ with $1 \le m' \le 2m-1$ odd and $1 \le n' \le 2n-1$ odd, which correspond precisely to the degenerate Kac labels. Poles with $m' \ge m$ or $n' \ge n$ can also cross the contour. They land at $\pm p_{\langle r,-s \rangle}$ with $r,s>0$ for $\delta \to 0$, where the residue of $\mu_{uu}(p)$ vanishes linearly in $\delta$ while $B^u(p_j;p)$ stays finite, so that they do not contribute in the limit.

The corresponding measure factor becomes
\begin{align} 
\mu_{\langle m,n \rangle, \langle m,n \rangle}(\langle m',n' \rangle)&=2\pi \lim_{\delta \to 0} \Res_{p=p_{\langle m',n' \rangle}+2\delta} \rho(p) C(u_{\langle m,n \rangle}+\delta,u_{\langle m,n \rangle}+\delta,p)\nonumber\\
&=\rho(p_{\langle m',n'\rangle}) C(\langle m,n \rangle,\langle m,n \rangle,\langle m',n'\rangle)\,, \label{eq:degenerate open string measure}
\end{align}
where
\begin{multline} 
C(\langle m_1,n_1 \rangle,\langle m_2,n_2 \rangle,\langle m_3,n_3 \rangle)\\
=\frac{2\pi \Gamma_b(2Q)\, \prod_{\pm_1,\pm_2,\pm_3}\!\!\text{(Res)}\Gamma_b(\frac{Q}{2}+\frac{b}{2}(\pm_1 m_1 \pm_2 m_2 \pm_3 m_3)+\frac{1}{2b}(\pm_1 n_1 \pm_2 n_2 \pm_3 n_3))}{\sqrt{2}\Gamma_b(Q)^3 \prod_{j=1}^3 \Gamma_b(Q+m_j b+ n_j b^{-1})\text{Res}\Gamma_b(Q-m_j b- n_j b^{-1})} \!\!\! \label{eq:degenerate structure constant}
\end{multline}
is the degenerate structure constant. Here, $\mathrm{Res}\,\Gamma_b$ denotes the residue at a pole $z\in-b\NN_0-b^{-1}\NN_0$.
For labels satisfying the degenerate fusion rules, the numerator factors with more minus signs than plus signs are replaced by their residues, while the remaining factors are evaluated at their regular values. An explicit finite-product expression in terms of ordinary Gamma functions is given in appendix~\ref{subapp:ZZ finite C}, together with the corresponding boundary measure.

In the following we will use fraktur letters $\mathfrak{p}$ to denote the degenerate momenta labeled by $\langle m,n \rangle$ and similarly for the FZZT parameters, which get replaced by $\mathfrak{u}$. Thus, the degenerate structure constant \eqref{eq:degenerate structure constant} will also be written as 
\begin{equation} \label{eq:mathfrak notation}
    C(\langle m_1,n_1 \rangle,\langle m_2,n_2 \rangle,\langle m_3,n_3 \rangle) \leftrightarrow C(\mathfrak{p}_1,\mathfrak{p}_2,\mathfrak{p}_3) \,.
\end{equation}
Similarly, the bulk-to-boundary structure constant becomes
\be 
B^{\mathfrak{u}}(p;\mathfrak{p}')=B^{\langle m,n\rangle }(p;\langle m',n' \rangle)=\lim_{\delta \to 0} B^{u_{\langle m,n \rangle}+\delta}(p;p_{\langle m',n' \rangle}+2\delta)\,. \label{eq:ZZ bulk-boundary 2-pt function as limit}
\ee
We emphasize that no additional subtraction at $u_{\langle m,-n\rangle}$ is required in this formula: the difference of FZZT wavefunctions acts on the full disk correlator, and we claim that the limit above already removes the null descendants, as we demonstrate in appendix~\ref{subapp:degenerate torus block}. This limit of the non-degenerate $\mathbb{S}$-kernel is somewhat delicate, and our proof is based on a corresponding relation for the Virasoro conformal block on the once-punctured torus, see \eqref{eq:torus one-point block limit} and \eqref{eq:degenerate block combination of 2 blocks}. The explicit evaluation of this limit as finite sums and products of ordinary Gamma and trigonometric functions is given in appendix~\ref{subapp:ZZ finite bulk boundary}.

\paragraph{Cancellation of the continuum.} It remains to see that the continuum cancels. This is the statement that
\begin{multline} 
0=\int_0^{i \infty}\!\! \frac{\d p}{i}\, \bigg[\lim_{u \to u_{\langle m,n \rangle}}\mu_{uu}(p) B^{u}(p_1;p)B^{u}(p_2;p) \\ 
-\lim_{u \to u_{\langle m,-n \rangle}}\mu_{uu}(p) B^{u}(p_1;p)B^{u}(p_2;p)\bigg]
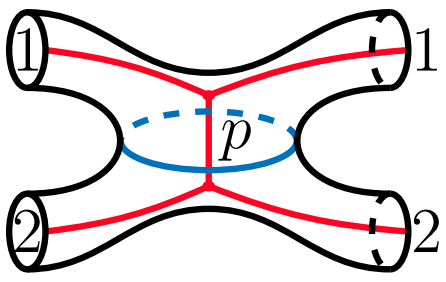
\begin{tikzpicture}[baseline={([yshift=-.5ex]current bounding box.center)}, xscale=.6, yscale=.5]
        \draw[very thick, WilsonRed, bend left=10] (-1.8,1.2) to (0,.6);
        \draw[very thick, WilsonRed, bend right=10] (-1.8,-1.2) to (0,-.6);
        \draw[very thick, WilsonRed, bend right=10] (2.2,1.2) to (0,.6);
        \draw[very thick, WilsonRed, bend left=10] (2.2,-1.2) to (0,-.6);
        \draw[very thick, WilsonRed] (0,-.6) to (0,.6);
        \fill[WilsonRed] (0,.6) circle (.07);
        \fill[WilsonRed] (0,-.6) circle (.07);
        \draw[very thick] (-2,1.2) circle (.2 and .5);
        \draw[very thick] (-2,-1.2) circle (.2 and .5);
        \begin{scope}[shift={(2,1.2)}, xscale=.4]
            \draw[very thick] (0,-.5) arc (-90:90:.5);
            \draw[very thick, dashed] (0,.5) arc (90:270:.5);
        \end{scope}
        \begin{scope}[shift={(2,-1.2)}, xscale=.4]
            \draw[very thick] (0,-.5) arc (-90:90:.5);
            \draw[very thick, dashed] (0,.5) arc (90:270:.5);
        \end{scope}
        \begin{scope}[yscale=.4]
            \draw[very thick, RoyalBlue] (-.97,0) arc (-180:0:.97);
            \draw[very thick, dashed, RoyalBlue] (.97,0) arc (0:180:.97);
        \end{scope}
        \draw[very thick, out=0, in=180] (-2,1.7) to (0,.9) to (2,1.7);
        \draw[very thick, out=0, in=180] (-2,-1.7) to (0,-.9) to (2,-1.7);
        \draw[very thick, out=0, in=0, looseness=2.5] (-2,-.7) to (-2,.7);
        \draw[very thick, out=180, in=180, looseness=2.5] (2,-.7) to (2,.7);
        \node at (-2,1.2) {1};
        \node at (2.4,1.2) {1};            
        \node at (2.4,-1.2) {2};
        \node at (-2,-1.2) {2};   
        \node at (.3,0) {$p$};
    \end{tikzpicture}\,.
\end{multline}
Since the conformal blocks are linearly independent, this can only hold provided that the integrand already vanishes identically. Setting $p_1=p_2$ gives the prediction
\be 
\lim_{u \to u_{\langle m,n \rangle}}\mu_{uu}(p) B^{u}(p_1;p)^2 =\lim_{u \to u_{\langle m,-n \rangle}}\mu_{uu}(p) B^{u}(p_1;p)^2\,. \label{eq:cancellation identity}
\ee
From \eqref{eq:cancellation identity} one can recover the general statement for $p_1 \ne p_2$ by taking the product of the identities with $p_1$ and $p_2$ and extracting the square root. The sign in the square root is uniquely fixed from the case $p_1=p_2$, together with continuity in $p_2$.

Equation \eqref{eq:cancellation identity} is an identity on the modular crossing kernel. We prove it in appendix~\ref{subapp:S first index identity} as a consequence of the three-term recurrence relation \eqref{eq:S shift relation first index} that the modular crossing kernel obeys. Thus the continuum cancels.
\paragraph{Summary.} We have demonstrated the crossing symmetry of the disk two-point function with ZZ boundary conditions, 
\begin{multline} 
\int_0^{i\infty} \!\!\frac{\d p'}{i} \, \rho(p') C(p_1,p_2,p') \psidisk{\mathfrak u}{p'}
    \begin{tikzpicture}[baseline={([yshift=-.5ex]current bounding box.center)}, xscale=.6, yscale=.5]
        \draw[very thick, WilsonRed, bend left=30] (-1.8,1.2) to (-.6,0);
        \draw[very thick, WilsonRed, bend right=30] (-1.8,-1.2) to (-.6,0);
        \draw[very thick, WilsonRed, bend right=30] (2.2,1.2) to (.6,0);
        \draw[very thick, WilsonRed, bend left=30] (2.2,-1.2) to (.6,0);
        \draw[very thick, WilsonRed] (-.6,0) to (.6,0);
        \fill[WilsonRed] (-.6,0) circle (.07);
        \fill[WilsonRed] (.6,0) circle (.07);
        \draw[very thick] (-2,1.2) circle (.2 and .5);
        \draw[very thick] (-2,-1.2) circle (.2 and .5);
        \begin{scope}[shift={(2,1.2)}, xscale=.4]
            \draw[very thick] (0,-.5) arc (-90:90:.5);
            \draw[very thick, dashed] (0,.5) arc (90:270:.5);
        \end{scope}
        \begin{scope}[shift={(2,-1.2)}, xscale=.4]
            \draw[very thick] (0,-.5) arc (-90:90:.5);
            \draw[very thick, dashed] (0,.5) arc (90:270:.5);
        \end{scope}
        \begin{scope}[xscale=.4]
            \draw[very thick, RoyalBlue] (0,-.9) arc (-90:90:.9);
            \draw[very thick, dashed, RoyalBlue] (0,.9) arc (90:270:.9);
        \end{scope}
        \draw[very thick, out=0, in=180] (-2,1.7) to (0,.9) to (2,1.7);
        \draw[very thick, out=0, in=180] (-2,-1.7) to (0,-.9) to (2,-1.7);
        \draw[very thick, out=0, in=0, looseness=2.5] (-2,-.7) to (-2,.7);
        \draw[very thick, out=180, in=180, looseness=2.5] (2,-.7) to (2,.7);
        \node at (-2,1.2) {1};
        \node at (2.4,1.2) {1};            
        \node at (2.4,-1.2) {2};
        \node at (-2,-1.2) {2}; 
        \node at (0,.3) {$p'$};
    \end{tikzpicture}\\   = \sum_{\mathfrak{p}'} \mu_{\mathfrak u,\mathfrak u}(\mathfrak{p}') \Bbulkbdy{\mathfrak u}{p_1}{\mathfrak{p}'} \Bbulkbdy{\mathfrak{u}}{p_2}{\mathfrak{p}'}
    \begin{tikzpicture}[baseline={([yshift=-.5ex]current bounding box.center)}, xscale=.6, yscale=.5]
        \draw[very thick, WilsonRed, bend left=10] (-1.8,1.2) to (0,.6);
        \draw[very thick, WilsonRed, bend right=10] (-1.8,-1.2) to (0,-.6);
        \draw[very thick, WilsonRed, bend right=10] (2.2,1.2) to (0,.6);
        \draw[very thick, WilsonRed, bend left=10] (2.2,-1.2) to (0,-.6);
        \draw[very thick, WilsonRed] (0,-.6) to (0,.6);
        \fill[WilsonRed] (0,.6) circle (.07);
        \fill[WilsonRed] (0,-.6) circle (.07);
        \draw[very thick] (-2,1.2) circle (.2 and .5);
        \draw[very thick] (-2,-1.2) circle (.2 and .5);
        \begin{scope}[shift={(2,1.2)}, xscale=.4]
            \draw[very thick] (0,-.5) arc (-90:90:.5);
            \draw[very thick, dashed] (0,.5) arc (90:270:.5);
        \end{scope}
        \begin{scope}[shift={(2,-1.2)}, xscale=.4]
            \draw[very thick] (0,-.5) arc (-90:90:.5);
            \draw[very thick, dashed] (0,.5) arc (90:270:.5);
        \end{scope}
        \begin{scope}[yscale=.4]
            \draw[very thick, RoyalBlue] (-.97,0) arc (-180:0:.97);
            \draw[very thick, dashed, RoyalBlue] (.97,0) arc (0:180:.97);
        \end{scope}
        \draw[very thick, out=0, in=180] (-2,1.7) to (0,.9) to (2,1.7);
        \draw[very thick, out=0, in=180] (-2,-1.7) to (0,-.9) to (2,-1.7);
        \draw[very thick, out=0, in=0, looseness=2.5] (-2,-.7) to (-2,.7);
        \draw[very thick, out=180, in=180, looseness=2.5] (2,-.7) to (2,.7);
        \node at (-2,1.2) {1};
        \node at (2.4,1.2) {1};            
        \node at (2.4,-1.2) {2};
        \node at (-2,-1.2) {2};   
        \node at (2.4,0) {$\mathfrak{p}'$};
    \end{tikzpicture} \,. \label{eq:ZZ disk 2-point crossing}
\end{multline}

\subsection{Annulus correlator with a boundary puncture}
We now follow the same logic as in the FZZT case and show that the complete ZZ BCFT data is determined.

After the disk bulk two-point function, a natural next target is the annulus correlator with one boundary puncture, which will give us access to some disk boundary three-point functions as in the FZZT case discussed in section~\ref{sec:FZZT bootstrap}. 
Crossing of the FZZT case \eqref{eq:Lcrossing annulus one-point 1} means
\begin{multline} 
 \int_0^{i\infty} \!\!\frac{\d p}{i} \, \mu_{uu'}(p) \Cbdry{u'uu}{p_1,p,p}
    \,
    \ex^{-\frac{\pi i}{2}h_1}
    
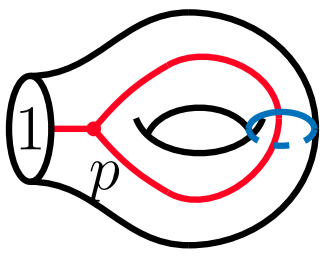
\begin{tikzpicture}[baseline={([yshift=-.5ex]current bounding box.center)}, xscale=.7, yscale=.7]
        \draw[very thick, out=180, in=0] (1,-1.1) to (-.5,-.5);
        \draw[very thick, out=180, in=0] (1,1.1) to (-.5,.5);
        \draw[very thick, out=0, in=90] (1,1.1) to (2.2,0);
        \draw[very thick, out=-90,in=0] (2.2,0) to (1,-1.1);
        \draw[very thick, bend left=70] (.6,-.075) to (1.6,-.075);
        \draw[very thick, bend right=70] (.5,.1) to (1.7,.1);
        \draw[very thick, WilsonRed] (-.325,0) to (0.1,0);
        \fill[WilsonRed] (0.1,0) circle (.07);
        \draw[very thick, WilsonRed, out=50, in=-150] (0.1,0) to (.8,0.6);
        \draw[very thick, WilsonRed, out=30, in=90] (.8,0.6) to (1.85,0.1);
        \draw[very thick, WilsonRed, out=-50, in=150] (0.1,0) to (.8,-0.6);
        \draw[very thick, WilsonRed, out=-30, in=-90] (.8,-0.6) to (1.85,0.1);
        \begin{scope}[shift={(-.5,0)}, xscale=.4]
            \draw[very thick] (0,.5) arc (90:270:.5);
            \draw[very thick] (0,.5) arc (90:-90:.5);
        \end{scope}
        \begin{scope}[shift={(1.875,0)}, xscale=.775, yscale=.4]
            \draw[dashed, very thick, RoyalBlue] (-.4,0) arc (180:360:.4);
            \draw[very thick, RoyalBlue] (-.4,0) arc (180:0:.4);
        \end{scope}
        \node at (.2,-.5) {$p$};
        \node at (-0.5,0) {$1$};
    \end{tikzpicture}
\\
= \int_0^{i\infty} \!\!\frac{\d p}{i} \, \rho(p) \psidisk{u'}{p} \Bbulkbdy{u}{p}{p_1}
    \,\,
    
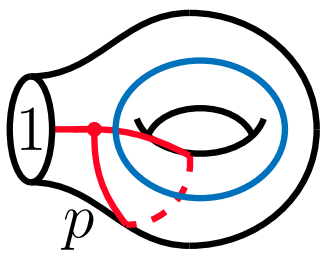
\begin{tikzpicture}[baseline={([yshift=-.5ex]current bounding box.center)}, xscale=.7, yscale=.7]
        \draw[very thick, out=180, in=0] (1,-1.1) to (-.5,-.5);
        \draw[very thick, out=180, in=0] (1,1.1) to (-.5,.5);
        \draw[very thick, out=0, in=90] (1,1.1) to (2.2,0);
        \draw[very thick, out=-90,in=0] (2.2,0) to (1,-1.1);
        \draw[very thick, bend left=70] (.6,-.075) to (1.6,-.075);
        \draw[very thick, bend right=70] (.5,.1) to (1.7,.1);
        \draw[very thick, WilsonRed] (-.325,0) to (0.1,0);
        \fill[WilsonRed] (0.1,0) circle (.07);
        \draw[very thick, WilsonRed, bend left=15] (-.1,0) to (1,-.25);
        \draw[very thick, WilsonRed, dashed, bend left=50] (1,-.25) to (.4,-.9);
        \draw[very thick, WilsonRed, bend left=20] (.4,-.9) to (0.1,0);
        \begin{scope}[shift={(-.5,0)}, xscale=.4]
            \draw[very thick] (0,.5) arc (90:270:.5);
            \draw[very thick] (0,.5) arc (90:-90:.5);
        \end{scope}
        \draw[very thick, RoyalBlue] (1.1,0) circle (.8 and 0.65);
        \node at (-0.05,-.95) {$p$};
        \node at (-0.5,0) {$1$};
    \end{tikzpicture}\,. \label{eq:annulus one-point function crossing}
\end{multline}
Let us take $u' \to u_{\langle m',n' \rangle}$ and set $u=u_{\langle m,n \rangle}+\delta$ as well as $p_1=p_{\langle m_1,n_1 \rangle}+2\delta$. To take the $u'$ boundary condition to its ZZ value, we again have to explicitly subtract the null-descendant as in \eqref{eq:ZZ wavefunction as FZZT difference}.

The bulk channel correlator with ZZ boundary conditions can thus be straightforwardly obtained by the limit
\begin{multline} 
\int_0^{i\infty} \!\!\frac{\d p}{i} \, \rho(p) \psidisk{\langle m',n' \rangle}{p} \Bbulkbdy{\langle m,n \rangle}{p}{\langle m_1,n_1 \rangle}
    \,\,
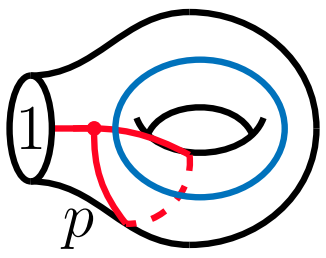
    \begin{tikzpicture}[baseline={([yshift=-.5ex]current bounding box.center)}, xscale=.7, yscale=.7]
        \draw[very thick, out=180, in=0] (1,-1.1) to (-.5,-.5);
        \draw[very thick, out=180, in=0] (1,1.1) to (-.5,.5);
        \draw[very thick, out=0, in=90] (1,1.1) to (2.2,0);
        \draw[very thick, out=-90,in=0] (2.2,0) to (1,-1.1);
        \draw[very thick, bend left=70] (.6,-.075) to (1.6,-.075);
        \draw[very thick, bend right=70] (.5,.1) to (1.7,.1);
        \draw[very thick, WilsonRed] (-.325,0) to (0.1,0);
        \fill[WilsonRed] (0.1,0) circle (.07);
        \draw[very thick, WilsonRed, bend left=15] (-.1,0) to (1,-.25);
        \draw[very thick, WilsonRed, dashed, bend left=50] (1,-.25) to (.4,-.9);
        \draw[very thick, WilsonRed, bend left=20] (.4,-.9) to (0.1,0);
        \begin{scope}[shift={(-.5,0)}, xscale=.4]
            \draw[very thick] (0,.5) arc (90:270:.5);
            \draw[very thick] (0,.5) arc (90:-90:.5);
        \end{scope}
        \draw[very thick, RoyalBlue] (1.1,0) circle (.8 and 0.65);
        \node at (-0.05,-.95) {$p$};
        \node at (-0.5,0) {$1$};
    \end{tikzpicture}=\int_0^{i\infty} \!\!\frac{\d p}{i} \, \rho(p) \\
    \times \bigg[\lim_{u' \to u_{\langle m',n' \rangle}}-\lim_{u' \to u_{\langle m',-n' \rangle}}\bigg]\psidisk{u'}{p} \lim_{\delta \to 0}\Bbulkbdy{u_{\langle m,n \rangle}+\delta}{p}{p_{\langle m_1,n_1 \rangle}+2\delta}
    \,\,
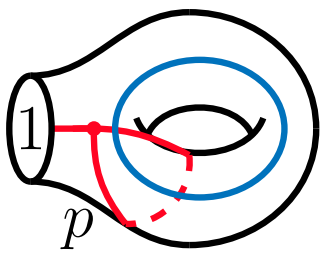
    \begin{tikzpicture}[baseline={([yshift=-.5ex]current bounding box.center)}, xscale=.7, yscale=.7]
        \draw[very thick, out=180, in=0] (1,-1.1) to (-.5,-.5);
        \draw[very thick, out=180, in=0] (1,1.1) to (-.5,.5);
        \draw[very thick, out=0, in=90] (1,1.1) to (2.2,0);
        \draw[very thick, out=-90,in=0] (2.2,0) to (1,-1.1);
        \draw[very thick, bend left=70] (.6,-.075) to (1.6,-.075);
        \draw[very thick, bend right=70] (.5,.1) to (1.7,.1);
        \draw[very thick, WilsonRed] (-.325,0) to (0.1,0);
        \fill[WilsonRed] (0.1,0) circle (.07);
        \draw[very thick, WilsonRed, bend left=15] (-.1,0) to (1,-.25);
        \draw[very thick, WilsonRed, dashed, bend left=50] (1,-.25) to (.4,-.9);
        \draw[very thick, WilsonRed, bend left=20] (.4,-.9) to (0.1,0);
        \begin{scope}[shift={(-.5,0)}, xscale=.4]
            \draw[very thick] (0,.5) arc (90:270:.5);
            \draw[very thick] (0,.5) arc (90:-90:.5);
        \end{scope}
        \draw[very thick, RoyalBlue] (1.1,0) circle (.8 and 0.65);
        \node at (-0.05,-.95) {$p$};
        \node at (-0.5,0) {$1$};
    \end{tikzpicture}\,.
\end{multline}
We thus compute the same limit on the LHS of \eqref{eq:annulus one-point function crossing}. This will again deform the contour and we will pick up some explicit poles. Continuing $p_1$ to $p_{\langle m_1,n_1 \rangle}+2\delta$ makes further poles cross the contour on both sides. In the bulk channel, the residues of $\Bbulkbdy{u}{p}{p_1}$ at these poles vanish in the correlated limit, while in the boundary channel they cancel between $u'=u_{\langle m',n' \rangle}$ and $u'=u_{\langle m',-n' \rangle}$ because of the identity \eqref{eq:mathcal F cancellation identity} discussed below.

The remaining integral is a difference and the integrand will again vanish due to a continuum cancellation identity similar to \eqref{eq:cancellation identity}. Let us notice that the measure can be written as $\mu_{uu'}(p)\Cbdry{u'uu}{p_1,p,p}=\Fkernel{u}{p}{p}{p_1}{u}{u'}$ due to the tetrahedral symmetry of the Virasoro crossing kernel appearing in \eqref{eq:FZZT bry 3pt special case}. The cancellation identity is \eqref{eq:mathcal F cancellation identity} for $u_1=u_2$, which holds even before a limit in $u$ is taken. We derive it in appendix~\ref{subapp:continuum cancellation F}.

It remains to compute the residues in the boundary channel. This is less subtle than for the disk bulk-to-boundary two-point function that we encountered in \eqref{eq:ZZ bulk-boundary 2-pt function as limit} because it features the Virasoro fusion kernel, which relates sphere four-point blocks. When the fusion rules are satisfied, degenerate sphere four-point blocks require no null-state subtraction, since the null descendant of a degenerate internal representation decouples at both vertices. Thus, it does not matter how the limit is exactly approached in this case.
We have
\begin{align}
    &2\pi \Res_{p=p_{\langle m'',n'' \rangle}} \mu_{u_{\langle m,n \rangle},u_{\langle m',n' \rangle}}(p) \Cbdry{u_{\langle m',n' \rangle}u_{\langle m,n \rangle}u_{\langle m,n \rangle}}{p_{\langle m_1,n_1 \rangle},p,p} \nonumber\\
    &\qquad =2\pi \Res_{p=p_{\langle m'',n'' \rangle}} \Fkernel{u_{\langle m,n \rangle},}{p}{p}{p_{\langle m_1,n_1 \rangle}}{u_{\langle m,n \rangle}}{u_{\langle m',n' \rangle}} \nonumber\\
    &\qquad =\Fkernel{\langle m,n \rangle,}{\langle m'',n'' \rangle}{\langle m'',n'' \rangle}{\langle m_1,n_1 \rangle}{\langle m,n \rangle}{\langle m',n' \rangle}\,,
\end{align}
where the notation is meant to denote the degenerate fusion kernel. By stripping off the degenerate open string measure \eqref{eq:degenerate open string measure}, we obtain
\be 
\Cbdry{\mathfrak{u}'\mathfrak{u}\mathfrak{u}}{\mathfrak{p}_1,\mathfrak{p},\mathfrak{p}}=\frac{1}{\mu_{\mathfrak{u},\mathfrak{u}'}(\mathfrak{p})}\, \Fkernel{\mathfrak{u},}{\mathfrak{p}}{\mathfrak{p}}{\mathfrak{p}_1}{\mathfrak{u}}{\mathfrak{u}'}\,.
\ee
\subsection{Disk boundary four-point function}
In analogy with the FZZT boundary condition, we next look at the disk boundary four-point function with pairwise identical operators as we did in the FZZT case in \eqref{eq:Lcrossing disk four-point}. In one channel, we can use the now known fact that the open string channel only involves degenerate fields. The Virasoro fusion kernel closes on degenerate conformal blocks and satisfies the pentagon equation for the degenerate blocks that expresses the consistency of crossing on the five-punctured sphere, see e.g.\ \cite{Eberhardt:2023mrq}. Therefore, the same arguments as those leading up to \eqref{eq:FZZT bry 3pt general case} show that
\be\label{eq:ZZ boundary three-point coefficient}
C^{\mathfrak{u}_1\mathfrak{u}_2\mathfrak{u}_3}(\mathfrak{p}_1,\mathfrak{p}_2,\mathfrak{p}_3)=\frac{1}{\rho(\mathfrak{p}_3)C(\mathfrak{u}_1,\mathfrak{u}_2,\mathfrak{p}_3)}\Fkernel{\mathfrak{u}_3,}{\mathfrak{p}_3}{\mathfrak{p}_2}{\mathfrak{p}_1}{\mathfrak{u}_2}{\mathfrak{u}_1}\,,
\ee
where the degenerate structure constant was defined in \eqref{eq:degenerate structure constant} and we set $\rho(\langle m, n \rangle)\equiv \rho(p_{\langle m,n \rangle})$.
Crossing symmetry of the general disk boundary four-point function then follows as a consequence of the pentagon identity for degenerate blocks.

The degenerate fusion kernel admits a finite recursive evaluation in terms of ordinary Gamma functions \cite[eq.~(3.15)]{Eberhardt:2023mrq}. Together with the finite-product expression for \eqref{eq:degenerate structure constant}, this gives an explicit evaluation of the boundary three-point coefficient. We collect these formulas in appendix~\ref{app:ZZ finite formulas}.

\paragraph{Summary.}
The above examples determine all of the ZZ BCFT data \eqref{eq:intro ZZ data} and establish crossing symmetry of the corresponding correlators with ZZ boundary conditions. We have not treated the remaining elementary constraints of section~\ref{subsec:crossing}: the disk with one bulk and two boundary insertions, the disk with two bulk insertions and a boundary insertion, and the annulus with an insertion on each boundary. Since the ZZ data take the same form as the FZZT data with the crossing kernels replaced by their degenerate counterparts, we expect these constraints to follow from degenerations of the corresponding FZZT kernel identities, together with suitable continuum cancellation identities such as \eqref{eq:cancellation identity} and \eqref{eq:mathcal F cancellation identity}.

\section{Liouville BCFT from Virasoro TQFT}\label{sec:VTQFT}
As described in section \ref{subsec:conformal blocks and the double cover}, BCFT correlation functions can be expressed, through the doubling trick, as linear combinations of holomorphic Virasoro conformal blocks associated with the doubled surface. 
In this section we show that, in Liouville theory, these correlators define states in the Hilbert space of Virasoro TQFT prepared by Wilson line networks in a three-manifold whose boundary is the doubled surface. 
We begin in section \ref{subsec:VTQFT disk} with disk correlators, for which this three-manifold is a three-ball bounded by the punctured sphere. 
In section \ref{subsec:VTQFT general boundaries} we construct the corresponding three-manifold for more general orientable surfaces with FZZT boundaries. 
Finally, in section \ref{subsec:VTQFT nonorientable} we extend the construction to non-orientable surfaces, where crosscaps are implemented by Dehn fillings.

For instance, for disk correlators the corresponding state is prepared by a Wilson line network in a three-ball whose boundary is the punctured sphere (the doubling of the disk). 
Pairing this state with a reference conformal block closes the three-ball to $S^3$, allowing the coefficients in the conformal block expansion to be computed using the usual VTQFT diagrammatic rules. 
More generally, this construction implements the doubling trick geometrically and makes the conformal block expansion of BCFT observables manifest. 
All of the Liouville FZZT BCFT data are captured by elementary configurations of Wilson lines. 
The crossing relations derived in section \ref{sec:FZZT bootstrap} arise from different ways of evaluating the same VTQFT partition function through insertions of fictitious identity lines, and thus crossing symmetry of BCFT observables follows automatically from topological invariance of the VTQFT partition functions. 

\paragraph{Lightning review of VTQFT.}
Virasoro TQFT \cite{Collier:2023fwi,Collier:2024mgv} is the three-dimensional topological theory whose Hilbert space on a (possibly punctured) Riemann surface $\mathcal{H}_{\rm Vir}(\Sigma_{g,n})$ is the space of Liouville holomorphic Virasoro conformal blocks on the surface \cite{Verlinde:1989ua}.\footnote{The modifier Liouville refers to the fact that the space of delta-function normalizable blocks is the space of blocks with all internal conformal weights above the $\frac{c-1}{24}$ threshold, which is the spectrum of Liouville CFT. In the conventions of this paper this amounts to purely imaginary internal Liouville momenta, $p_i\in i\mathbb{R}$.} Here we will collect the minimal set of information needed for our BCFT discussion; for a more complete treatment we refer the reader to previous works on VTQFT (see particularly appendix C of \cite{Belin:2026pko} for a compendium of VTQFT identities). 

The vector space of conformal blocks on the surface $\Sigma_{g,n}$ is equipped with an inner product. Each choice of channel $\mathcal{C}$ on the surface (which amounts to a choice of pair-of-pants decomposition of the surface together with a dual graph with trivalent vertices at each pair of pants) provides an orthogonal basis for this Hilbert space, which in a natural normalization for the conformal blocks is assigned the diagonal inner product
\begin{equation}\label{eq:VTQFT inner product}
    \braket{\mathcal{F}^{\mathcal{C}}_{g,n}(\boldsymbol{p})|\mathcal{F}^{\mathcal{C}}_{g,n}(\boldsymbol{p'})} = \frac{\delta^{3g-3+n}(\boldsymbol{p}-\boldsymbol{p'})}{\rho^{\mathcal{C}}_{g,n}(\boldsymbol{p})}\,.
\end{equation}
Here $\boldsymbol{p}$ is the vector of $3g-3+n$ internal momenta $p_i$ labeling conformal weights $h_i = \frac{c-1}{24}-p_i^2$, and $\rho^{\mathcal{C}}_{g,n}(\boldsymbol{p})$ is the OPE density of the Liouville CFT correlation function on $\Sigma_{g,n}$ when expanded in the channel $\mathcal{C}$ \cite{Collier:2023fwi}.\footnote{The delta functions are understood on the reflection quotient $p_i\sim-p_i$, normalized with respect to $\d p_i/(2i)$ on the upward-oriented imaginary axis.} To a (hyperbolic) three-manifold $M$ with $\partial M = \sqcup_i \Sigma_i$, VTQFT assigns a state in the tensor product of the Hilbert spaces associated with its boundaries, $Z_{\rm Vir}(M) \in \otimes_i\mathcal{H}_{\rm Vir}(\Sigma_i)$. 

In what follows we will largely be discussing networks of Wilson lines as avatars of specific bulk three-manifold topologies. The precise relation is the following. We think of the VTQFT partition function associated to a bulk topology as a vector in the conformal block Hilbert space associated with its boundary. Taking the inner product of that state with a reference conformal block (represented by a trivalent network of Wilson lines with prescribed momenta inside a handlebody) produces a closed three-manifold containing a Wilson line network, whose partition function we can evaluate using standard diagrammatic rules of TQFT. We explain many of the diagrammatic rules below since they are related to the elementary building blocks of BCFT data. The TQFT partition function on the Wilson line network thus provides the coefficients for the expansion of the partition function of the bulk manifold into conformal blocks. For the topologies corresponding to BCFT observables discussed below, the VTQFT partition function of the associated Wilson line network thus computes the BCFT data that enter the conformal block expansion.

The VTQFT conformal block Hilbert space carries a projective unitary representation of the mapping class group of the surface $\Sigma_{g,n}$. The mapping class group acts on the Hilbert space through crossing transformations. A general crossing transformation is generated by composing a set of basic moves that act locally on Wilson line configurations: the fusion transformation acting on four-holed spheres, the modular-S transformation acting on once-holed tori, and braiding of trivalent vertices on pairs of pants. Our conventions follow those of \cite{Eberhardt:2023mrq}, where details of these crossing moves are summarized.

\paragraph{Framing.}
Strictly speaking, we should remember that Wilson lines in Virasoro TQFT are \emph{framed} Wilson lines, or ribbons. In the diagrams below we typically only draw the core of the ribbon and suppress its framing. Unless otherwise indicated, a planar Wilson line diagram should be understood to carry the usual blackboard framing.

We denote by
\begin{equation}\label{eq:framing phase}
    \vartheta_p \equiv \ex^{2\pi i h_p}
\end{equation}
the phase associated with a full twist of the framed Wilson line. Fractional twists, which we will encounter below, are treated as
\begin{equation}\label{eq:fractional framing phase}
    \vartheta_p^r = \ex^{2\pi i r h_p}\,.
\end{equation}
The twist of the framed Wilson lines relative to their endpoints should be understood as part of the specification of the Wilson line network.

We will distinguish these local ribbon twists from the modular $\mathbb{T}$ transformation. Acting locally on a single Wilson line (in the usual normalization $\chi_p(\tau+1)=\mathbb{T}_p\chi_p(\tau)$), the latter produces the phase\footnote{Note that our $\vartheta_p$ and $\mathbb{T}_p$ are the inverses of the corresponding Dehn twist crossing coefficients in the conventions of \cite{Eberhardt:2023mrq}.}
\begin{equation}\label{eq:modular T phase}
    \mathbb{T}_p \equiv \ex^{2\pi i(h_p - \frac{c}{24})} \,.
\end{equation}
The two phases \eqref{eq:framing phase} and \eqref{eq:modular T phase} differ by a momentum-independent phase that is associated with the framing anomaly of the TQFT. In what follows we will encounter momentum-dependent phases when comparing the standard blackboard framing of the VTQFT diagrams with the framing that is geometrically preferred by the Wilson line networks associated with FZZT boundaries and crosscaps. We will be careful to highlight these when they arise.

\subsection{Disk correlators} 
\label{subsec:VTQFT disk}

\begin{figure}[t]
\centering
\begin{tikzpicture}[line cap=round, line join=round, baseline={(0,0)}]
    \filldraw[bcft surface] (0,0) circle (1.3);
    \draw[very thick, ForestGreen] (0,0) circle (1.3);
    \node[cross=3pt, very thick, WilsonRed] at (-0.6,0.3) {};
    \node[WilsonRed, font=\small] at (-0.6,0.6) {$p_1$};
    \node[cross=3pt, very thick, WilsonRed] at (0.2,0.6) {};
    \node[WilsonRed, font=\small] at (0.2,0.9) {$p_2$};
    \node at (0.55,0.05) {$\cdots$};
    \node[cross=3pt, very thick, WilsonRed] at (-0.15,-0.5) {};
    \node[WilsonRed, font=\small] at (-0.15,-0.8) {$p_n$};
    \foreach \a/\l in {-45/p'_1, -5/p'_2, 190/p'_m} {
        \node[cross=3pt, very thick, WilsonRed] at (\a:1.3) {};
        \node[WilsonRed, font=\small] at (\a:1.65) {$\l$};
    }
    \foreach \a in {25,40,55} \fill (\a:1.55) circle (0.6pt);
    \node[ForestGreen, font=\small] at (-25:1.62) {$u_1$};
    \node[ForestGreen, font=\small] at (260:1.6) {$u_m$};
\end{tikzpicture}
\qquad$\longleftrightarrow$\qquad
\begin{tikzpicture}[line cap=round, line join=round, baseline={(0,0)}]
    \draw[thick, fill=gray, fill opacity=.08] (0,0) circle (1.8);
    \draw[thin, densely dashed] (0,0) [partial ellipse=0:180:1.8 and .7];
    \foreach \x in {-0.55,-0.2,0.45} \draw[very thick, WilsonRed] (\x,0) -- (\x,{-sqrt(3.24-\x*\x)});
    \fill[gray, opacity=.5] (0,0) ellipse (1.15 and .45);
    \draw[very thick, ForestGreen, densely dashed] (0,0) [partial ellipse=0:180:1.15 and .45];
    \foreach \x in {-0.55,-0.2,0.45} \draw[very thick, WilsonRed] (\x,0) -- (\x,{sqrt(3.24-\x*\x)});
    \draw[very thick, ForestGreen] (0,0) [partial ellipse=180:360:1.15 and .45];
    \foreach \a in {-45,-5,190} {
        \draw[very thick, WilsonRed] ({1.15*cos(\a)},{.45*sin(\a)}) -- ({1.8*cos(\a)},{.7*sin(\a)});
        \fill[WilsonRed] ({1.15*cos(\a)},{.45*sin(\a)}) circle (1.2pt);
        \node[cross=3pt, very thick, WilsonRed] at ({1.8*cos(\a)},{.7*sin(\a)}) {};
    }
    \foreach \a in {25,40,55} \fill ({1.45*cos(\a)},{.565*sin(\a)}) circle (0.6pt);
    \draw[thin] (0,0) [partial ellipse=180:360:1.8 and .7];
    \foreach \x in {-0.55,-0.2,0.45} {
        \node[cross=3pt, very thick, WilsonRed] at (\x,{sqrt(3.24-\x*\x)}) {};
        \node[cross=3pt, very thick, WilsonRed] at (\x,{-sqrt(3.24-\x*\x)}) {};
    }
    \node at (0.125,1.2) {$\cdots$};
    \node at (0.125,-1.2) {$\cdots$};
    \node[WilsonRed, font=\small] at (-0.74,1.97) {$p_1$};
    \node[WilsonRed, font=\small] at (-0.16,2.08) {$p_2$};
    \node[WilsonRed, font=\small] at (0.48,2.03) {$p_n$};
    \node[WilsonRed, font=\small] at (1.48,-0.72) {$p'_1$};
    \node[WilsonRed, font=\small] at (2.15,-0.07) {$p'_2$};
    \node[WilsonRed, font=\small] at (-2.15,-0.15) {$p'_m$};
    \node[ForestGreen, font=\small] at (1.35,-0.26) {$u_1$};
    \node[ForestGreen, font=\small] at (-1.08,-0.37) {$u_m$};
\end{tikzpicture}
\caption{Left: a disk correlator with bulk insertions of momenta $p_1,\dots,p_n$ and boundary insertions of momenta $p'_1,\dots,p'_m$, and carrying FZZT parameters $u_1,\ldots, u_m$. Right: the corresponding network of Wilson lines in the three-ball. The shaded equatorial disk is the BCFT surface, bounded by the FZZT loop, which is itself made up of Wilson line segments carrying the Liouville momenta $u_1,\ldots,u_m$. Each bulk insertion becomes a Wilson line that joins its two punctures on the boundary sphere and pierces the disk, and each boundary insertion becomes a Wilson line from a puncture on the equator to a trivalent vertex on the FZZT loop.}
\label{fig:disk general correlator}
\end{figure}
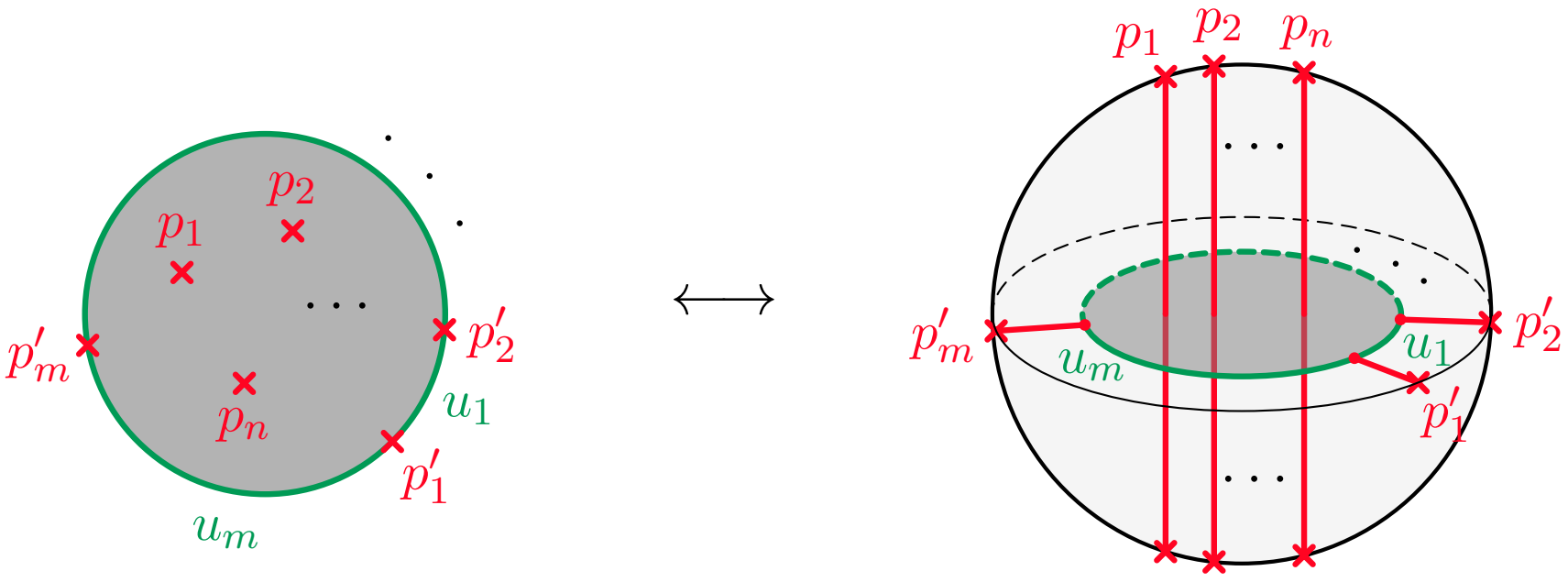

The procedure is most cleanly illustrated by considering Liouville BCFT correlation functions on the disk with FZZT boundary conditions. Consider for example the disk correlator shown on the left of figure \ref{fig:disk general correlator}, with $n$ bulk insertions and $m$ boundary insertions. The central claim of this section is that the corresponding FZZT correlation function prepares a state in the VTQFT Hilbert space of the sphere with $2n+m$ punctures (which is the doubled surface associated with the disk), which is computed by the VTQFT amplitude associated with the network of Wilson lines in the three-ball shown on the right of figure \ref{fig:disk general correlator}.\footnote{In what follows we will mostly omit the three-ball in drawing the Wilson line networks that compute FZZT correlators on the disk.} To explain how this state is computed, it will be instructive to first consider some simpler configurations.

\paragraph{Bulk one-point function: Verlinde loop.}
The simplest example is furnished by the bulk one-point function on the FZZT disk. We claim that the disk one-point function is captured by the following simple configuration of Wilson lines in a three-ball
\begin{equation}\label{eq:Verlinde loop}
    \vcenter{\hbox{
        \begin{tikzpicture}
            \draw[very thick,fill=gray,draw=black,opacity=.5] (0,0) circle (3/5);
            \node[cross=4pt,very thick] at (0,0) {};
            \node[above] at (0,3/5) {$u$};
            \node[below,white] at (0,-3/5) {};
            \node[left] at (0,0) {$p$};
        \end{tikzpicture}
    }}
    \longleftrightarrow
    \vcenter{\hbox{
        \begin{tikzpicture}
            \draw[very thick, WilsonRed] (-1,0) to (.1,0);
            \draw[very thick, WilsonRed] (.3,0) to (1,0);
            \draw[very thick, ForestGreen] (0,0) [partial ellipse=170:-170:.2 and .5];
            \node[left] at (-1,0) {$p$};
            \node[above] at (0,1/2) {$u$};
            \node[below,white] at (0,-1/2) {$u$};
        \end{tikzpicture}
    }}\,.
\end{equation}
The configuration on the right-hand side is known as a ``Verlinde loop'' \cite{Verlinde:1988sn,Drukker:2010jp,Sarkissian:2009aa}. We think of it as preparing a state in the one-dimensional Hilbert space of the two-punctured sphere, and thus it must be proportional to the state created by the Wilson line (with Liouville momentum $p$) without the loop. The constant of proportionality is computed to be \cite{Gaiotto:2014lma,Eberhardt:2023mrq}
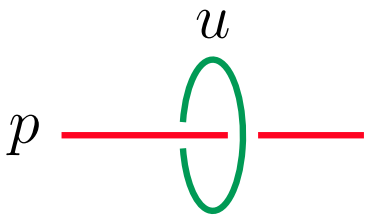
\begin{equation}\label{eq:Verlinde loop 2}
    \vcenter{\hbox{
        \begin{tikzpicture}
            \draw[very thick, WilsonRed] (-1,0) to (.1,0);
            \draw[very thick, WilsonRed] (.3,0) to (1,0);
            \draw[very thick, ForestGreen] (0,0) [partial ellipse=170:-170:.2 and .5];
            \node[left] at (-1,0) {$p$};
            \node[above] at (0,1/2) {$u$};
            \node[below,white] at (0,-1/2) {$u$};
        \end{tikzpicture}
    }}
    = 
    \underbrace{\frac{\Skernel{u}{p}{\id}}{\rho(p)}}_{\psi_u(p)}
    \vcenter
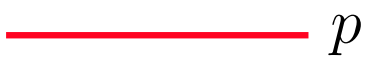
{\hbox{
        \begin{tikzpicture}
            \draw[very thick, WilsonRed] (-1,0) to (1,0);
            \node[right] at (1,0) {$p$};
        \end{tikzpicture}
    }}\,.
\end{equation}
This equality should be understood to hold at the level of the VTQFT partition function. We recognize the factor on the right-hand side as precisely the bulk one-point function \eqref{eq:FZZT wavefunction} of a primary operator in the presence of FZZT boundary conditions. We notice that the Liouville momentum of the Verlinde loop is mapped to the FZZT parameter $u$ of the conformal boundary. In what follows we will refer to the Wilson lines that are associated with the boundary of the disk as ``FZZT lines'' and will color them in green, but we emphasize that conceptually they are like any other Wilson line in VTQFT.

\paragraph{Boundary three-point function: Wilson triangle.}
Slightly more non-trivial is the example of the boundary three-point function, which is encoded in the VTQFT partition function of the ``Wilson triangle'' in a three-ball:
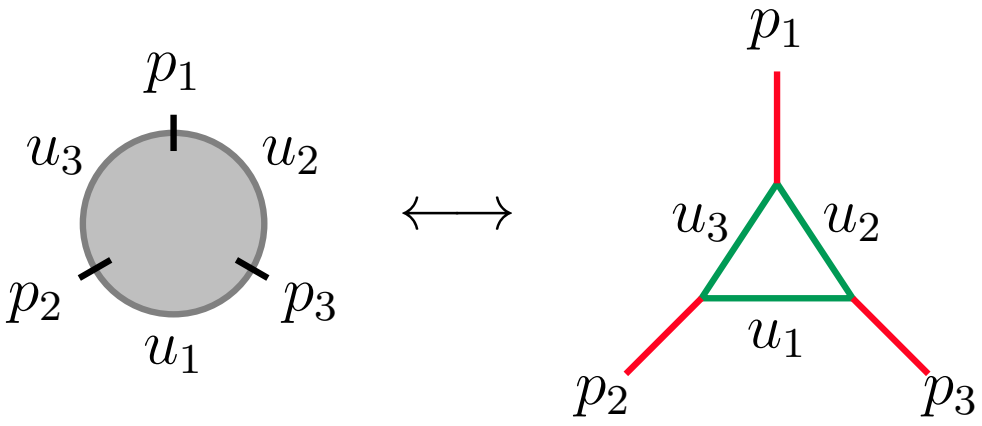
\begin{equation}\label{eq:Wilson triangle correspondence}
    \vcenter{\hbox{
        \begin{tikzpicture}
            \draw[very thick,fill=gray,draw=black,opacity=.5] (0,0) circle (3/5);
            \node[below] at (0,-3/5) {$u_1$};
            \draw[black, very thick] (0,1.2*3/5) to (0,0.8*3/5);
            \node[above] at (0,1.2*3/5) {$p_1$};
            \draw[black, very thick] ({0.8*3/5*cos(210)},{0.8*3/5*sin(210)}) to ({1.2*3/5*cos(210)},{1.2*3/5*sin(210)});
            \draw[black, very thick] ({0.8*3/5*cos(330)},{0.8*3/5*sin(330)}) to ({1.2*3/5*cos(330)},{1.2*3/5*sin(330)});
            \node at ({1.5*3/5*cos(150)}, {1.5*3/5*sin(150)}) {$u_3$};
            \node at ({1.5*3/5*cos(30)}, {1.5*3/5*sin(30)}) {$u_2$};
            \node at ({1.75*3/5*cos(330)}, {1.75*3/5*sin(330)}) {$p_3$};
            \node at ({1.75*3/5*cos(210)}, {1.75*3/5*sin(210)}) {$p_2$};
        \end{tikzpicture}
    }}
    \longleftrightarrow
    \vcenter{\hbox{
        \begin{tikzpicture}
            \draw[very thick, ForestGreen] (0,.76) -- (-1/2,0) -- (1/2,0) -- (0,.76);
            \draw[very thick, WilsonRed] (0,.76) -- (0,1.5);
            \draw[very thick, WilsonRed] (-1/2,0) -- (-1,-1/2);
            \draw[very thick, WilsonRed] (1/2,0) -- (1,-1/2);
            \node[above] at (0,1.5) {$p_1$};
            \node[below] at (0,0) {$u_1$};
            \node at (-1/2,1/2) {$u_3$};
            \node at (1/2,1/2) {$u_2$};
            \node at (-1.15,-.65) {$p_2$};
            \node at (1.15,-.65) {$p_3$};
        \end{tikzpicture}
    }}\,.
\end{equation}
The Wilson lines associated with the boundary primaries meet the FZZT lines associated with the conformal boundaries at trivalent vertices.
The configuration on the right-hand side prepares a state in the VTQFT Hilbert space of the three-punctured sphere, which is one-dimensional like the previous example. Thus the resulting state must be proportional to the simple trivalent vertex where the $p_1,p_2,p_3$ Wilson lines meet. Indeed the constant of proportionality is nothing but the Virasoro $6j$ symbol in the Racah-Wigner normalization \eqref{eq:RW normalization general boundary} \cite{Teschner:2012em}:
\begin{multline}\label{eq:Wilson triangle}
    \vcenter{\hbox{
        \begin{tikzpicture}
            \draw[very thick, ForestGreen] (0,.76) -- (-1/2,0) -- (1/2,0) -- (0,.76);
            \draw[very thick, WilsonRed] (0,.76) -- (0,1.5);
            \draw[very thick, WilsonRed] (-1/2,0) -- (-1,-1/2);
            \draw[very thick, WilsonRed] (1/2,0) -- (1,-1/2);
            \node[above] at (0,1.5) {$p_1$};
            \node[below] at (0,0) {$u_1$};
            \node at (-1/2,1/2) {$u_3$};
            \node at (1/2,1/2) {$u_2$};
            \node at (-1.15,-.65) {$p_2$};
            \node at (1.15,-.65) {$p_3$};
        \end{tikzpicture}
    }}
    \\
    =
    \underbrace{\sqrt{\frac{C(p_1,p_2,p_3)}{C(u_1,u_2,p_3)C(u_1,p_2,u_3)C(p_1,u_2,u_3)}}
    \begin{Bmatrix}
        p_1 & p_2 & p_3 \\ u_1 & u_2 & u_3
    \end{Bmatrix}}_{C^{u_1u_2u_3}(p_1,p_2,p_3)}
    \vcenter{\hbox{
    \begin{tikzpicture}
        \draw[very thick, WilsonRed] (0,0) -- (0,1);
        \draw[very thick, WilsonRed] (0,0) -- ({cos(210)},{sin(210)});
        \draw[very thick, WilsonRed] (0,0) -- ({cos(330)},{sin(330)});
        \node[above] at (0,1) {$p_1$};
        \node at ({1.25*cos(210)},{1.25*sin(210)}) {$p_2$};
        \node at ({1.25*cos(330)},{1.25*sin(330)}) {$p_3$};
    \end{tikzpicture}
    }}\,.
\end{multline}
The factor on the right-hand side is precisely the FZZT boundary three-point function \eqref{eq:FZZT bry 3pt general case} (expressed in terms of the $6j$ symbol \eqref{eq:RW normalization general boundary} rather than the fusion kernel), and we interpret the remaining trivalent vertex as the trivial conformal block of the three-punctured sphere (the doubled surface associated to the disk with three boundary punctures). 

That the boundary three-point function matches the VTQFT partition function of the Wilson triangle without any further normalization factors suggests that the boundary measure \eqref{eq:bdry measure choice 2} is also natural from the perspective of VTQFT. Indeed, the boundary two-point function on the disk is captured by the ``Wilson bubble,'' which is reached from the Wilson triangle by taking one of the external lines to the identity \cite{Collier:2023fwi}:
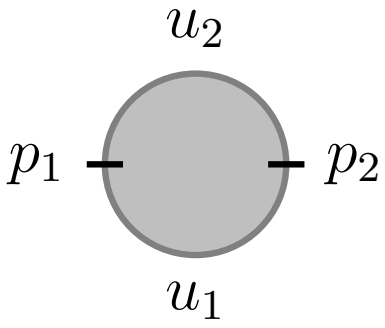
\begin{equation}\label{eq:Wilson bubble}
    \vcenter{\hbox{
    \begin{tikzpicture}
        \draw[very thick,fill=gray,draw=black,opacity=.5] (0,0) circle (3/5);
        \draw[black, very thick] ({0.8*3/5*cos(180)},{0.8*3/5*sin(180)}) to ({1.2*3/5*cos(180)},{1.2*3/5*sin(180)});
        \draw[black, very thick] ({0.8*3/5*cos(0)},{0.8*3/5*sin(0)}) to ({1.2*3/5*cos(0)},{1.2*3/5*sin(0)});
        \node at ({1.5*3/5*cos(90)}, {1.5*3/5*sin(90)}) {$u_2$};
        \node at ({1.5*3/5*cos(270)}, {1.5*3/5*sin(270)}) {$u_1$};
        \node at ({1.75*3/5*cos(180)}, {1.75*3/5*sin(180)}) {$p_1$};
        \node at ({1.75*3/5*cos(0)}, {1.75*3/5*sin(0)}) {$p_2$};
    \end{tikzpicture}
    }}
    \longleftrightarrow
    \vcenter
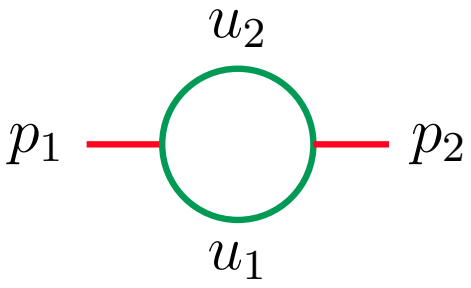
{\hbox{
        \begin{tikzpicture}
            \draw[very thick, WilsonRed] (-1,0) to (-1/2,0);
              \draw[very thick, ForestGreen] (0,0) circle (1/2 and 1/2);
              \draw[very thick, WilsonRed] (1/2,0) to (1,0);
              \node[left] at (-1,0) {$p_1$};
              \node[above] at (0,1/2) {$u_2$};
              \node[below] at (0,-1/2) {$u_1$};
              \node[right] at (1,0) {$p_2$};
        \end{tikzpicture}
    }}
    = 
    \underbrace{\frac{\delta(p_1-p_2)}{\rho(p_1)C(p_1,u_1,u_2)}}_{\frac{\delta(p_1-p_2)}{\mu_{u_1u_2}(p_1)}}
    \vcenter
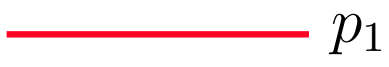
{\hbox{
    \begin{tikzpicture}
        \draw[very thick, WilsonRed] (-1,0) to (1,0);
        \node[right] at (1,0) {$p_1$};
    \end{tikzpicture}
    }}\,.
\end{equation}
The factor on the right-hand side is precisely the two-point function of boundary primaries on the FZZT disk that leads to the measure \eqref{eq:bdry measure choice 2}. While this amounts to a choice of normalization of the boundary primaries, we see that this choice is compatible with the natural normalization of the conformal blocks in Virasoro TQFT, with inner product \eqref{eq:VTQFT inner product}.

\paragraph{Bulk-to-boundary two-point function: Verlinde lasso.}
Finally, consider the bulk-to-boundary two-point function. In VTQFT the associated state is prepared by the ``Verlinde lasso,'' which is a Verlinde loop with an extra Wilson line attached to the loop at a trivalent vertex:
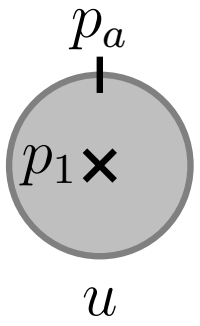
\begin{equation}
    \vcenter{\hbox{
    \begin{tikzpicture}
        \draw[very thick,fill=gray,draw=black,opacity=.5] (0,0) circle (3/5);
        \draw[black, very thick] ({0.8*3/5*cos(90)},{0.8*3/5*sin(90)}) to ({1.2*3/5*cos(90)},{1.2*3/5*sin(90)});
        \node at ({1.5*3/5*cos(90)}, {1.5*3/5*sin(90)}) {$p_a$};
        \node at ({1.5*3/5*cos(270)}, {1.5*3/5*sin(270)}) {$u$};
        \node[cross=4pt, very thick] at (0,0) {};
        \node[left] at (0,0) {$p_1$};
    \end{tikzpicture}
    }}
    \longleftrightarrow
    \vcenter
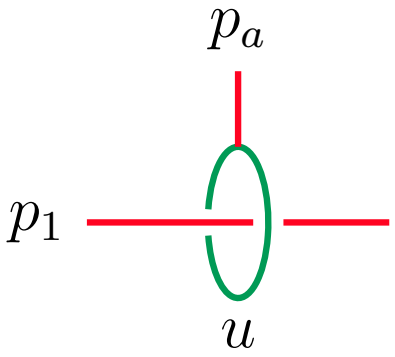
{\hbox{
    \begin{tikzpicture}
        \draw[very thick, WilsonRed] (-1,0) -- (.1,0);
        \draw[very thick, WilsonRed] (.3,0) -- (1,0);
        \draw[very thick, ForestGreen] (0,0) [partial ellipse=170:-170:.2 and .5];
        \draw[very thick, WilsonRed] (0,.5) -- (0,1);
        \node[left] at (-1,0) {$p_1$};
        \node[above] at (0,1) {$p_a$};
        \node[below,white] at (0,-1) {$p_a$};
        \node[below] at (0,-.5) {$u$};
    \end{tikzpicture}
    }}\,.
\end{equation}
As before we think of the Wilson line passing through the FZZT loop as the bulk primary and the Wilson line attached to the loop at a trivalent vertex as the boundary primary. As in the previous example the Verlinde lasso prepares a state in the one-dimensional Hilbert space of the three-punctured sphere (with two $p_1$ insertions and one $p_a$ insertion), and thus it is proportional to that of the simple trivalent vertex. The partition function of this state has been computed in \cite{Collier:2024mgv, Takahashi:2024ukk, Belin:2026pko}, with a result proportional to the Virasoro modular kernel 
\begin{equation}\label{eq:Verlinde lasso 1}
    \vcenter{\hbox{
    \begin{tikzpicture}
        \draw[very thick, WilsonRed] (-1,0) -- (.1,0);
        \draw[very thick, WilsonRed] (.3,0) -- (1,0);
        \draw[very thick, ForestGreen] (0,0) [partial ellipse=170:-170:.2 and .5];
        \draw[very thick, WilsonRed] (0,.5) -- (0,1);
        \node[left] at (-1,0) {$p_1$};
        \node[above] at (0,1) {$p_a$};
        \node[below,white] at (0,-1) {$p_a$};
        \node[below] at (0,-.5) {$u$};
    \end{tikzpicture}
    }}
    =
    \underbrace{\frac{\Skernel{u}{p_1}{p_a}}{\rho(p_1)}}_{B^u(p_1;p_a)\vartheta_{p_a}^{\frac14}}
    \vcenter{\hbox{
        \begin{tikzpicture}
            \draw[very thick, WilsonRed] (-1,0) to (1,0);
            \draw[very thick, WilsonRed] (0,1) to (0,0);
            \node[above] at (0,1) {$p_a$};
            \node[below, white] at (0,-1) {$p_a$};
            \node[left] at (-1,0) {$p_1$};
            \node[right] at (1,0) {$p_1$};
        \end{tikzpicture}
    }}\,.
\end{equation}

Compared to the cases discussed above there is a small subtlety. Even for Liouville momenta and FZZT parameters in the usual physical regime ($p_{i,a},u\in i\mathbb{R}$), the constant of proportionality on the right-hand side is not real. Indeed the Wilson line configuration with the opposite pattern of over- and under-crossings computes the complex-conjugated VTQFT amplitude
\begin{equation}\label{eq:Verlinde lasso 2}
     \vcenter{\hbox{
        \begin{tikzpicture}
            \draw[very thick, WilsonRed] (-1,0) -- (-.3,0);
            \draw[very thick, WilsonRed] (-.1,0) -- (1,0);
            \draw[very thick, ForestGreen] (0,0) [partial ellipse=10:350:.2 and .5];
            \draw[very thick, WilsonRed] (0,.5) -- (0,1);
            \node[left] at (-1,0) {$p_1$};
            \node[above] at (0,1) {$p_a$};
            \node[below,white] at (0,-1) {$p_a$};
            \node[below] at (0,-.5) {$u$};
        \end{tikzpicture}
    }}
    =
    \underbrace{\frac{\Skernel{u}{p_1}{p_a}^*}{\rho(p_1)}}_{B^u(p_1;p_a)\vartheta_{p_a}^{-\frac14}}
    \vcenter{\hbox{
        \begin{tikzpicture}
            \draw[very thick, WilsonRed] (-1,0) to (1,0);
            \draw[very thick, WilsonRed] (0,1) to (0,0);
            \node[above] at (0,1) {$p_a$};
            \node[below, white] at (0,-1) {$p_a$};
            \node[left] at (-1,0) {$p_1$};
            \node[right] at (1,0) {$p_1$};
        \end{tikzpicture}
    }}\,.
\end{equation}
The relation between the two amplitudes \eqref{eq:Verlinde lasso 1} and \eqref{eq:Verlinde lasso 2} makes the framing dependence quite explicit. In the physical regime, the reality property of the modular kernel gives
\begin{equation}\label{eq:S reality}
    \Skernel{u}{p_1}{p_a}^* = \ex^{-\pi i h_a}\Skernel{u}{p_1}{p_a} = \vartheta_{p_a}^{-\frac{1}{2}}\Skernel{u}{p_1}{p_a}\,.
\end{equation}
We interpret the diagrams above in the blackboard framing. The relative phase $\vartheta_{p_a}^{-\frac{1}{2}}$ thus corresponds to a (reverse) half-twist of the framed Wilson line associated with the boundary insertion. 

To identify the configuration that corresponds to the BCFT bulk-to-boundary structure constant, we choose the framing that is symmetric between these two reflected presentations. The reflection corresponds to the equatorial involution $\Phi$ of the doubled surface, which fixes the boundary insertion and swaps the two ends of the bulk Wilson line. The corresponding framing is thus a reverse quarter-twist of the ribbon associated with the boundary puncture in \eqref{eq:Verlinde lasso 1} and a quarter-twist in \eqref{eq:Verlinde lasso 2}. This gives
\begin{equation}\label{eq:Phi equivariant lasso}
    B^u(p_1;p_a) = \vartheta_{p_a}^{-\frac{1}{4}}\frac{\mathbb{S}_{up_1}[p_a]}{\rho(p_1)} = \vartheta_{p_a}^{+\frac{1}{4}}\frac{\mathbb{S}^*_{up_1}[p_a]}{\rho(p_1)}\,,
\end{equation}
exactly as we had already argued from the bootstrap in \eqref{eq:FZZT bulk-bdry two-point}. Thus we can interpret the phase in \eqref{eq:FZZT bulk-bdry two-point} as implementing the conversion from the blackboard framing implicit in \eqref{eq:Verlinde lasso 1} to this reflection-symmetric framing appropriate for BCFT observables.\footnote{In principle reality of the structure constant leaves a sign choice associated with normalization of the boundary primaries, which was fixed in \eqref{eq:FZZT bulk-bdry two-point}.} We will shortly return to the geometric interpretation of this framing when discussing the construction of more general surfaces. In short, the BCFT disk sits inside the three-ball as the fixed surface of a reflection, and the frame of a boundary insertion that is preferred by this reflection is tangent to the boundary of the disk. The two lassos \eqref{eq:Verlinde lasso 1} and \eqref{eq:Verlinde lasso 2} both present the disk edge-on, tilted in opposite directions. Their blackboard frames on the $p_a$ ribbon are therefore perpendicular to the boundary of the disk, and differ from the preferred frame by a quarter-twist in opposite directions. Diagrams that present the disk face-on, such as the Wilson triangle \eqref{eq:Wilson triangle}, carry no such phases.

Let us further comment that this distinction and the associated phase is important when the Verlinde lasso appears as a sub-diagram in an OPE decomposition of more general BCFT observables prepared from VTQFT Wilson lines. The replacement of the (blackboard-framed) factor $\mathbb{S}_{up_1}[p_a]/\rho(p_1)$ by the reflection-symmetric BCFT bulk-to-boundary two-point function $B^u(p_1;p_a)$ requires a compensating factor of $\vartheta_{p_a}^{+\frac{1}{4}}$. We will see in some examples below that these intermediate phases play a crucial role in consistency of the corresponding BCFT observables (in the sense that they are needed for the validity of the Moore--Seiberg consistency conditions that prove crossing symmetry). Equivalently, the compensating phase gives the framing correction necessary for the remaining graph to transform compatibly with $\Phi$. 

\paragraph{Bulk and boundary OPE via insertions of fictitious identity lines.}
In VTQFT there are many (ultimately equivalent) ways of computing the state associated to any given network of Wilson lines. For the Wilson line networks associated with Liouville BCFT observables these correspond to the different possible expansions into conformal blocks, using some combination of the bulk, bulk-to-boundary, and boundary operator product expansions. Here we explain how these OPEs are reflected in the VTQFT computations via crossing transformations following the insertion of fictitious identity lines. 

The OPE between bulk primaries proceeds by inserting a fictitious identity line between the Wilson lines associated to the bulk primaries followed by a fusion move:\footnote{In the following, all momentum integrals are understood to run over $i\mathbb{R}$, oriented from $-i\infty$ to $+i\infty$, with measure $\d p/(2i)$ for each independent momentum.}
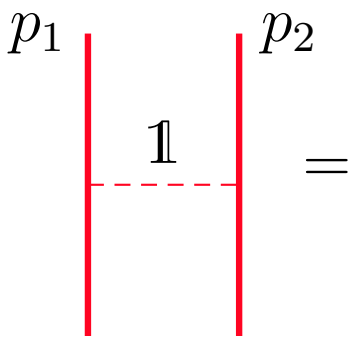
\begin{equation}\label{eq:bulk OPE}
    \vcenter{\hbox{
        \begin{tikzpicture}
            \draw[very thick, WilsonRed] (-1/2,-1) to (-1/2,1);
            \draw[very thick, WilsonRed] (1/2,-1) to (1/2,1);
            \draw[densely dashed, WilsonRed] (-1/2,0) to (1/2,0);
            \node[above] at (0,0) {$\id$};
            \node[left] at (-1/2,1) {$p_1$};
            \node[right] at (1/2,1) {$p_2$};
        \end{tikzpicture}
    }}\!\!\!\!\!\!\!
    = \int\frac{\d p}{2i}\, \Fkernel{\id}{p}{p_2}{p_1}{p_1}{p_2}
    \!\!\!\!\vcenter{\hbox{
        \begin{tikzpicture}
            \draw[very thick,WilsonRed] (-1/2,1) to (0,1/2) to (0,-1/2);
            \draw[very thick, WilsonRed] (0,1/2) to (1/2,1);
            \draw[very thick, WilsonRed] (0,-1/2) to (-1/2,-1);
            \draw[very thick, WilsonRed] (0,-1/2) to (1/2,-1);
            \node[left] at (0,0) {$p$};
            \node[left] at (-1/2,1) {$p_1$};
            \node[right] at (1/2,1) {$p_2$};
            \node[left] at (-1/2,-1) {$p_1$};
            \node[right] at (1/2,-1) {$p_2$};
        \end{tikzpicture}
    }}\!\!\!\!\!
    =
    \int \frac{\d p}{2i} \,\rho(p) C(p_1,p_2,p)
   \!\!\!\! \vcenter
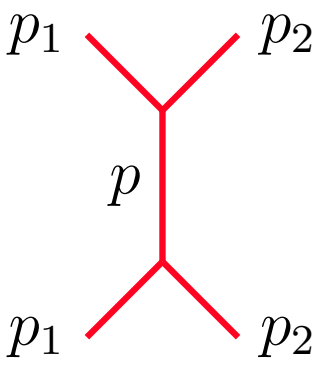
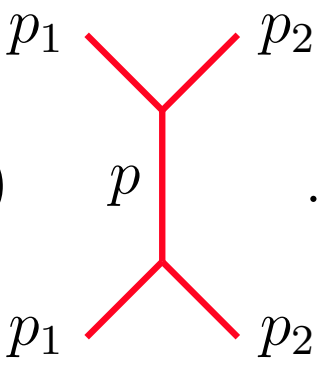
{\hbox{
        \begin{tikzpicture}
            \draw[very thick,WilsonRed] (-1/2,1) to (0,1/2) to (0,-1/2);
            \draw[very thick, WilsonRed] (0,1/2) to (1/2,1);
            \draw[very thick, WilsonRed] (0,-1/2) to (-1/2,-1);
            \draw[very thick, WilsonRed] (0,-1/2) to (1/2,-1);
            \node[left] at (0,0) {$p$};
            \node[left] at (-1/2,1) {$p_1$};
            \node[right] at (1/2,1) {$p_2$};
            \node[left] at (-1/2,-1) {$p_1$};
            \node[right] at (1/2,-1) {$p_2$};
        \end{tikzpicture}
    }}\!\!\!\!\!.
\end{equation}
We see that the fusion transformation of the identity block captures the OPE between bulk primary operators in Liouville CFT. Remember that the crossing move can be performed locally within any larger Wilson line network. 

The OPE between boundary primaries is computed similarly. Rather than inserting the fictitious identity line between Wilson lines associated to bulk primaries, we instead insert it between two FZZT lines between which there are neighboring boundary insertions. 
In what follows, we will often use the shorthand notation for the DOZZ structure constant $\mathsf{C}_{p_1 p_2 p_3}\equiv C(p_1, p_2, p_3)$. 
Explicitly, we have
\begin{align}
    \vcenter{\hbox{
        \begin{tikzpicture}
            \draw[very thick, ForestGreen] (0,0) [partial ellipse=90:270:1 and 1]; 
            \draw[very thick, WilsonRed] ({cos(135)},{sin(135)}) to ({1.5*cos(135)},{1.5*sin(135)}); 
            \draw[very thick, WilsonRed] ({cos(225)},{sin(225)}) to ({1.5*cos(225)},{1.5*sin(225)});
            \draw[densely dashed, ForestGreen] ({cos(120)},{sin(120)}) to[out=-30,in=30] ({{cos(240)}},{sin(240)});
            \node[right] at (0,0) {$\id$};
            \node at ({1.8*cos(135)},{1.8*sin(135)}) {$p_1$};
            \node at ({1.8*cos(225)},{1.8*sin(225)}) {$p_2$};
            \node[left] at (-1,0) {$u_3$};
            \node[above] at (0,1) {$u_2$};
            \node[below] at (0,-1) {$u_1$};
        \end{tikzpicture}
    }}
    &= \int\frac{\d p}{2i}\, \rho(p) \mathsf{C}_{u_1u_2p}
    \vcenter{\hbox{
        \begin{tikzpicture}
            \draw[very thick, ForestGreen] (0,0) circle (1);
            \draw[very thick, WilsonRed] (1,0) to (1.5,0);
            \draw[very thick, WilsonRed] ({cos(120)},{sin(120)}) to ({1.5*cos(120)},{1.5*sin(120)});
            \draw[very thick, WilsonRed] ({cos(240)},{sin(240)}) to ({1.5*cos(240)},{1.5*sin(240)});
            \node[above] at (1.25,0) {$p$};
            \node at ({1.8*cos(120)},{1.8*sin(120)}) {$p_1$};
            \node at ({1.8*cos(240)},{1.8*sin(240)}) {$p_2$};
            \node at (-1.3,0) {$u_3$};
            \node at ({1.3*cos(60)},{1.3*sin(60)}) {$u_2$};
            \node at ({1.3*cos(300)},{1.3*sin(300)}) {$u_1$};
            \draw[very thick, ForestGreen] (2.5,0) [partial ellipse=90:270:1 and 1];
            \node[above] at (2.5,1) {$u_2$};
            \node[below] at (2.5,-1) {$u_1$};
        \end{tikzpicture}
    }}
    \nonumber\\
    &= \int\frac{\d p}{2i}\, \underbrace{\rho(p) \mathsf{C}_{u_1u_2p}}_{\textstyle\mu_{u_1u_2}(p)} \,\underbrace{\sqrt{\frac{\mathsf{C}_{p_1p_2p}}{\mathsf{C}_{u_1u_2p}\mathsf{C}_{p_1u_2u_3}\mathsf{C}_{u_1p_2u_3}}}
    \begin{Bmatrix}
        p_1 & p_2 & p\\
        u_1 & u_2 & u_3
    \end{Bmatrix}
    }_{\textstyle C^{u_1u_2u_3}(p_1,p_2,p)} \nonumber\\
    &\qquad\qquad\times
    \vcenter{\hbox{
        \begin{tikzpicture}
            \draw[very thick, WilsonRed] (0,0) to (1,0);
            \draw[very thick, WilsonRed] (0,0) to ({cos(120)},{sin(120)});
            \draw[very thick, WilsonRed] (0,0) to ({cos(240)},{sin(240)});
            \draw[very thick, ForestGreen] (2,0) [partial ellipse=90:270:1 and 1];
            \node[above] at (2,1) {$u_2$};
            \node[below] at (2,-1) {$u_1$};
            \node[above] at (1/2,0) {$p$};
            \node at ({1.3*cos(120)},{1.3*sin(120)}) {$p_1$};
            \node at ({1.3*cos(240)},{1.3*sin(240)}) {$p_2$};
        \end{tikzpicture}
    }}\,.\label{eq:boundary OPE}
\end{align}
We see that the fusion of the identity line produces the boundary measure (inverse two-point function), while the resulting Wilson triangle \eqref{eq:Wilson triangle} contributes the boundary three-point structure constant as explained above. 

Finally, the bulk-to-boundary OPE can be realized through the insertion of a fictitious identity line connecting FZZT lines surrounding a Wilson line associated with a bulk insertion. Performing a fusion transformation on the identity line then produces a factor of the bulk-to-boundary two-point function as follows: 
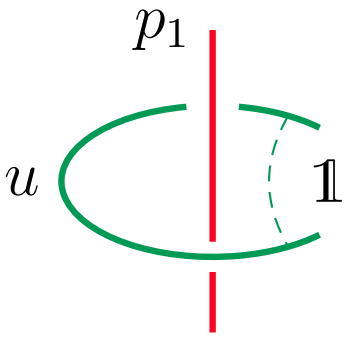
\begin{align}
    \vcenter{\hbox{
        \begin{tikzpicture}
            \draw[very thick, ForestGreen] (0,0) [partial ellipse=100:315:1 and .5];
            \draw[very thick, ForestGreen] (0,0) [partial ellipse=45:80:1 and .5];
            \draw[very thick, WilsonRed] (0,1) to (0,-.4);
            \draw[very thick, WilsonRed] (0,-.6) to (0,-1);
            \draw[densely dashed, ForestGreen] ({cos(60)},{.5*sin(60)}) to[out=240,in=120] ({{cos(300)}},{.5*sin(300)});
            \node[right] at (.5,0) {$\id$};
            \node[left] at (-1,0) {$u$};
            \node[left] at (0,1) {$p_1$};
            \node[left,white] at (0,-1) {$p_1$};
        \end{tikzpicture}
    }}
    &=
    \int \frac{\d p}{2i}\,\rho(p) \mathsf{C}_{uup}
    \vcenter
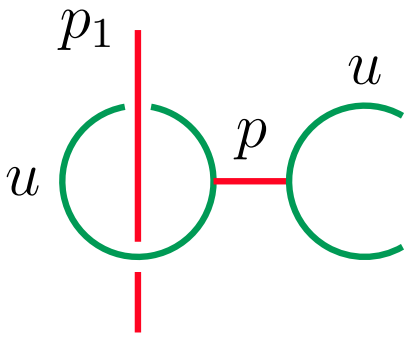
{\hbox{
        \begin{tikzpicture}
            \draw[very thick, ForestGreen] (0,0) [partial ellipse=100:440:.5 and .5];
            \draw[very thick, WilsonRed] (.5,0) to (1,0);
            \node[above] at (0.75,0) {$p$};
            \draw[very thick, ForestGreen] (1.5,0) [partial ellipse=60:300:.5 and .5];
            \draw[very thick, WilsonRed] (0,1) to (0,-.4);
            \draw[very thick, WilsonRed] (0,-.6) to (0,-1);
            \node[left] at (0,1) {$p_1$};
            \node[left,white] at (0,-1) {$p_1$};
            \node[left] at (-.5,0) {$u$};
            \node[above] at (1.5,0.5){$u$};
        \end{tikzpicture}
    }}\nonumber\\
    &= \int \frac{\d p}{2i}\, \underbrace{\rho(p) \mathsf{C}_{uup}}_{\textstyle \mu_{uu}(p)}\, \underbrace{\frac{\Skernel{u}{p_1}{p}}{\rho(p_1)}}_{\vartheta_{p}^{\frac{1}{4}}\textstyle B^u(p_1;p)}
    \vcenter
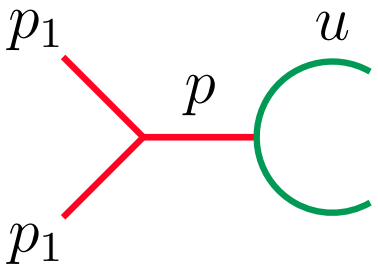
{\hbox{
        \begin{tikzpicture}
            \draw[very thick, WilsonRed] (0,0) to ({.75*cos(135)},{.75*sin(135)});
            \draw[very thick, WilsonRed] (0,0) to ({.75*cos(225)},{.75*sin(225)});
            \draw[very thick, WilsonRed] (0,0) to (.75,0);
            \node at ({cos(135)},{sin(135)}) {$p_1$};
            \draw[very thick, WilsonRed] (0,0) to (.75,0);
            \node at ({cos(225)},{sin(225)}) {$p_1$};
            \node[above] at (.375,0) {$p$};
            \draw[very thick, ForestGreen] (1.25,0) [partial ellipse=60:300:.5 and .5];
            \node[above] at (1.25,.5) {$u$};
        \end{tikzpicture}
    }}\,.\label{eq:bulk boundary OPE}
\end{align}
The factor $\vartheta_p^{\frac14}$ in the last line is absorbed into the remaining diagram, which converts the blackboard-framed boundary-channel block into the reflection-symmetric one. With this understanding the resulting bulk-to-boundary OPE coefficient is exactly $\mu_{uu}(p)B^u(p_1;p)$. For the mirror-image lasso \eqref{eq:Verlinde lasso 2} the quarter-twist is reversed.

\paragraph{Example: boundary four-point function.}
Consider the example of the boundary four-point function of Liouville BCFT on the disk with FZZT boundary conditions. This maps onto the following network of Wilson lines in VTQFT, which we might call the Wilson square
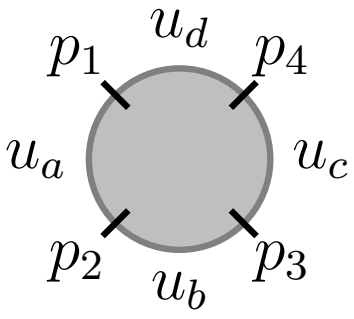
\begin{equation}
    \vcenter{\hbox{
        \begin{tikzpicture}
            \draw[very thick,fill=gray,draw=black,opacity=.5] (0,0) circle (3/5);
            \draw[black, very thick] ({0.8*3/5*cos(45)},{0.8*3/5*sin(45}) to ({1.2*3/5*cos(45},{1.2*3/5*sin(45)});
            \node at ({1.6*3/5*cos(45)},{1.6*3/5*sin(45}) {$p_4$};
            \draw[black, very thick] ({0.8*3/5*cos(135)},{0.8*3/5*sin(135}) to ({1.2*3/5*cos(135},{1.2*3/5*sin(135)});
            \node at ({1.6*3/5*cos(135)},{1.6*3/5*sin(135}) {$p_1$};
            \draw[black, very thick] ({0.8*3/5*cos(225)},{0.8*3/5*sin(225}) to ({1.2*3/5*cos(225)},{1.2*3/5*sin(225)});
            \node at ({1.6*3/5*cos(225)},{1.6*3/5*sin(225}) {$p_2$};
            \draw[black, very thick] ({0.8*3/5*cos(315)},{0.8*3/5*sin(315)}) to ({1.2*3/5*cos(315)},{1.2*3/5*sin(315)});
            \node at ({1.6*3/5*cos(315)},{1.6*3/5*sin(315}) {$p_3$};
            \node[left] at (-3/5,0) {$u_a$};
            \node[below] at (0,-3/5) {$u_b$};
            \node[right] at (3/5,0) {$u_c$};
            \node[above] at (0,3/5) {$u_d$};
        \end{tikzpicture}
    }}
    \longleftrightarrow 
    \vcenter
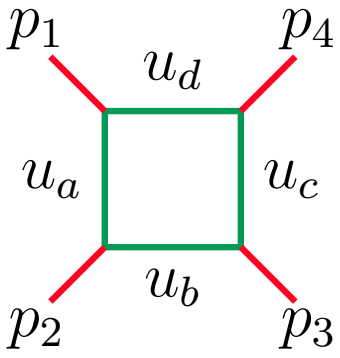
{\hbox{
   \begin{tikzpicture}[scale=0.9]
      \draw[very thick, ForestGreen] (-1/2,1/2) to (1/2,1/2) to (1/2,-1/2) to (-1/2,-1/2) to (-1/2,1/2);
      \draw[very thick, WilsonRed] (-1/2,1/2) to (-.9,.9);
      \draw[very thick, WilsonRed] (1/2,1/2) to (.9,.9);
      \draw[very thick, WilsonRed] (1/2,-1/2) to (.9,-.9);
      \draw[very thick, WilsonRed] (-1/2,-1/2) to (-.9,-.9);
      \node[above] at (0,1/2) {$u_d$};
      \node[right] at (1/2,0)  {$u_c$};
      \node[below] at (0,-1/2) {$u_b$};
      \node[left] at (-1/2,0) {$u_a$};
      \node at (-1,1.1) {$p_1$};
      \node at (1,1.1) {$p_4$};
      \node at (1,-1.1) {$p_3$};
      \node at (-1,-1.1) {$p_2$};
   \end{tikzpicture}
   }}\,.
\end{equation}
This defines a particular state in the Hilbert space of the four-punctured sphere, which is the doubled surface of the disk with four boundary punctures. We can compute this state as a linear combination of sphere four-point conformal blocks through the boundary OPE \eqref{eq:boundary OPE} as outlined above. In the s-channel we have
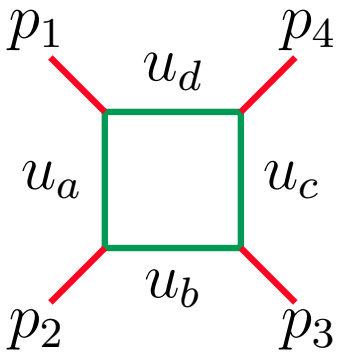
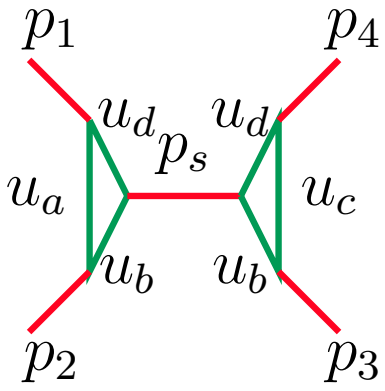
\begin{align}
  \vcenter{\hbox{
       \begin{tikzpicture}[scale=0.9]
          \draw[very thick, ForestGreen] (-1/2,1/2) to (1/2,1/2) to (1/2,-1/2) to (-1/2,-1/2) to (-1/2,1/2);
          \draw[very thick, WilsonRed] (-1/2,1/2) to (-.9,.9);
          \draw[very thick, WilsonRed] (1/2,1/2) to (.9,.9);
          \draw[very thick, WilsonRed] (1/2,-1/2) to (.9,-.9);
          \draw[very thick, WilsonRed] (-1/2,-1/2) to (-.9,-.9);
          \node[above] at (0,1/2) {$u_d$};
          \node[right] at (1/2,0)  {$u_c$};
          \node[below] at (0,-1/2) {$u_b$};
          \node[left] at (-1/2,0) {$u_a$};
          \node at (-1,1.1) {$p_1$};
          \node at (1,1.1) {$p_4$};
          \node at (1,-1.1) {$p_3$};
          \node at (-1,-1.1) {$p_2$};
       \end{tikzpicture}
   }}  &= 
   \int \frac{\d p_s}{2i} \, \rho(p_s) \mathsf{C}_{u_bu_d p_s}
   \vcenter{\hbox{
   \begin{tikzpicture}
        \draw[very thick, ForestGreen] (-1/2,1/2) to (-1/4,0) to (-1/2,-1/2) to (-1/2,1/2);
        \draw[very thick, WilsonRed] (-1/4,0) to (1/2,0);
        \draw[very thick, WilsonRed] (-1/2,1/2) to (-.9,.9);
        \draw[very thick, WilsonRed] (-1/2,-1/2) to (-.9,-.9);
        \node[above] at (-1/4,1/4) {$u_d$};
        \node[below] at (-1/4,-1/4) {$u_b$};
        \node[left] at (-1/2,0) {$u_a$};
        \node[above] at (1/8,0) {$p_s$};
        \begin{scope}[shift={(1/4,0)}]
            \draw[very thick, ForestGreen] (1/4,0) to (1/2,1/2) to (1/2,-1/2) to (1/4,0);
            \draw[very thick, WilsonRed] (1/2,1/2) to (.9,.9);
            \draw[very thick, WilsonRed] (1/2,-1/2) to (.9,-.9);
            \node[right] at (1/2,0)  {$u_c$};
            \node[above] at (1/4,1/4) {$u_d$};
            \node[below] at (1/4,-1/4) {$u_b$};
            \node at (-1,1.1) {$p_1$};
            \node at (1,1.1) {$p_4$};
            \node at (1,-1.1) {$p_3$};
            \node at (-1,-1.1) {$p_2$};
        \end{scope}
   \end{tikzpicture}
   }}\nonumber\\
   &= \int \frac{\d p_s}{2i}\, \mu_{u_bu_d}(p_s) C^{u_bu_du_a}(p_1,p_2,p_s)C^{u_cu_du_b}(p_s,p_3,p_4)\nonumber\\
   &\hspace{6cm}\times
   \vcenter{\hbox{
      \begin{tikzpicture}
         \draw[very thick,WilsonRed] (-3/4,1/2) to (-1/4,0);
         \draw[very thick,WilsonRed] (-3/4,-1/2) to (-1/4,0);
         \draw[very thick,WilsonRed] (-1/4,0) to (1/4,0);
         \draw[very thick,WilsonRed] (1/4,0) to (3/4,1/2);
         \draw[very thick,WilsonRed] (1/4,0) to (3/4,-1/2);
         \node[left] at (-.67,1/2) {$p_1$};
         \node[left] at (-.67,-1/2) {$p_2$};
         \node[right] at (.67,1/2) {$p_4$};
         \node[right] at (.67,-1/2) {$p_3$};
         \node[above] at (0,0) {$p_s$};
      \end{tikzpicture}
   }}\,.\label{eq:disk 4pt S channel}
\end{align}
The Wilson triangles that arose from performing fusion on the fictitious identity line contributed factors of the boundary structure constants as in \eqref{eq:Wilson triangle}. Similarly, we obtain the t-channel expansion by inserting the fictitious identity line between the opposite pair of FZZT lines:
\begin{align}
    \vcenter{\hbox{
       \begin{tikzpicture}[scale=0.9]
          \draw[very thick, ForestGreen] (-1/2,1/2) to (1/2,1/2) to (1/2,-1/2) to (-1/2,-1/2) to (-1/2,1/2);
          \draw[very thick, WilsonRed] (-1/2,1/2) to (-.9,.9);
          \draw[very thick, WilsonRed] (1/2,1/2) to (.9,.9);
          \draw[very thick, WilsonRed] (1/2,-1/2) to (.9,-.9);
          \draw[very thick, WilsonRed] (-1/2,-1/2) to (-.9,-.9);
          \node[above] at (0,1/2) {$u_d$};
          \node[right] at (1/2,0)  {$u_c$};
          \node[below] at (0,-1/2) {$u_b$};
          \node[left] at (-1/2,0) {$u_a$};
          \node at (-1,1.1) {$p_1$};
          \node at (1,1.1) {$p_4$};
          \node at (1,-1.1) {$p_3$};
          \node at (-1,-1.1) {$p_2$};
       \end{tikzpicture}
   }}  &= \int \frac{\d p_t}{2i} \, \rho(p_t) \mathsf{C}_{u_au_cp_t}
   \vcenter{\hbox{
        \begin{tikzpicture}
            \begin{scope}[shift={(0,1/4)}]
                \draw[very thick, ForestGreen] (-1/2,1/2) to (0,1/4) to (1/2,1/2) to (-1/2,1/2);
                \draw[very thick, WilsonRed] (-1/2,1/2) to (-.9,.9);
                \draw[very thick, WilsonRed] (1/2,1/2) to (.9,.9);
                \node[below] at (-1/2,1/2) {$u_a$};
                \node[below] at (1/2,1/2) {$u_c$};
                \node[above] at (0,1/2) {$u_d$};
                \node at (-1,1.1) {$p_1$};
                \node at (1,1.1) {$p_4$};
            \end{scope}
            \node[left] at (0,1/8) {$p_t$};
            \draw[very thick, WilsonRed] (0,-1/4) to (0,1/2);
            \draw[very thick, ForestGreen] (0,-1/4) to (1/2,-1/2) to (-1/2,-1/2) to (0,-1/4);
            \draw[very thick, WilsonRed] (1/2,-1/2) to (.9,-.9);
            \draw[very thick, WilsonRed] (-1/2,-1/2) to (-.9,-.9);
            \node[above] at (-1/2,-1/2) {$u_a$};
            \node[above] at (1/2,-1/2) {$u_c$};
            \node[below] at (0,-1/2) {$u_b$};
            \node at (1,-1.1) {$p_3$};
            \node at (-1,-1.1) {$p_2$};
        \end{tikzpicture}
   }}\nonumber\\
   &= \int \frac{\d p_t}{2i} \, \mu_{u_au_c}(p_t) C^{u_cu_au_d}(p_1,p_4,p_t) C^{u_bu_au_c}(p_t,p_3,p_2) 
   \vcenter{\hbox{
      \begin{tikzpicture}
         \draw[very thick,WilsonRed] (-1/2,3/4) to (0,1/4) to (0,-1/4) to (-1/2,-3/4);
         \draw[very thick,WilsonRed] (1/2,3/4) to (0,1/4);
         \draw[very thick, WilsonRed] (0,-1/4) to (1/2,-3/4);
         \node[left] at (-.45,3/4) {$p_1$};
         \node[right] at (.45,3/4) {$p_4$};
         \node[left] at (-.45,-3/4) {$p_2$};
         \node[right] at (.45,-3/4) {$p_3$};
         \node[left] at (0,0) {$p_t$};
      \end{tikzpicture}
   }}\,.\label{eq:disk 4pt T channel}
\end{align}
Both expressions \eqref{eq:disk 4pt S channel} and \eqref{eq:disk 4pt T channel} write the state associated to the Wilson square as a linear combination of holomorphic sphere four-point conformal blocks (in different channels). The equality of these expressions, which is equivalent to crossing symmetry of the FZZT boundary four-point function, follows immediately from the consistency of VTQFT --- in this particular case, it amounts to the fact that the Virasoro $6j$ symbol that defines the boundary structure constants satisfies the pentagon identity \eqref{eq:sixj pentagon general boundary}, see \cite{Ponsot:1999uf, Ponsot:2001ng}.  

\paragraph{Example: bulk two-point function.}
A similarly instructive example is furnished by the two-point function of bulk primaries on the FZZT disk. In VTQFT, this is computed by an FZZT loop surrounding two Wilson lines:
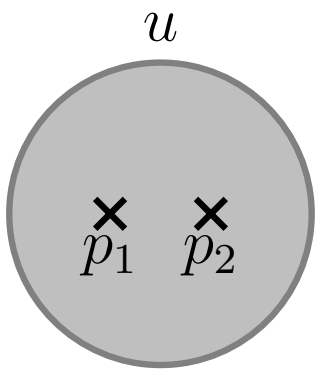
\begin{equation}
    \vcenter{\hbox{
        \begin{tikzpicture}
            \draw[very thick,fill=gray,draw=black,opacity=.5] (0,0) circle (1);
            \node[cross=4pt,very thick] at (-1/3,0) {};
            \node[cross=4pt,very thick] at (1/3,0) {};
            \node[above] at (0,1) {$u$};
            \node[below,white] at (0,-1) {};
            \node[below] at (-1/3,0) {$p_1$};
            \node[below] at (1/3,0) {$p_2$};
        \end{tikzpicture}
    }}
    \longleftrightarrow
    \vcenter
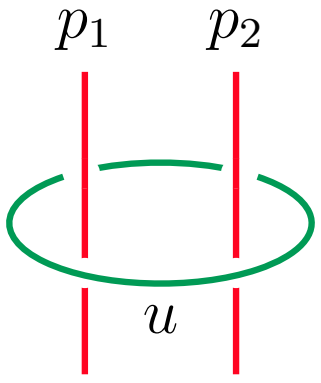
{\hbox{
        \begin{tikzpicture}
            \draw[very thick, WilsonRed] (-1/2,-1) to (-1/2,1);
            \draw[very thick, WilsonRed] (1/2,-1) to (1/2,1);
            \draw[draw=none,fill=white] (-1/2,-.33) circle (0.1);
            \draw[draw=none,fill=white] (1/2,-.33) circle (0.1);
            \draw[very thick, ForestGreen] (0,0) [partial ellipse=130:410:1 and .4];
            \draw[very thick, ForestGreen] (0,0) [partial ellipse=60:120:1 and .4];
            \draw[draw=none,fill=white] (-1/2,.33) circle (0.1);
            \draw[draw=none,fill=white] (1/2,.33) circle (0.1);
            \draw[very thick, WilsonRed] (-1/2, .23) to (-1/2,.43);
            \draw[very thick, WilsonRed] (1/2, .23) to (1/2,.43);
            \node[above] at (-1/2,1) {$p_1$};
            \node[above] at (1/2,1) {$p_2$};
            \node[below,white] at (-1/2,-1) {$p_1$};
            \node[below,white] at (1/2,-1) {$p_2$};
            \node[below] at (0,-.4) {$u$};
        \end{tikzpicture}
    }}\,.
\end{equation}
The Wilson line network prepares a state in the Hilbert space of the four-punctured sphere with pairwise identical insertions, which is the doubled surface of the twice-punctured disk. We can compute this state by inserting a fictitious identity line between the two Wilson lines
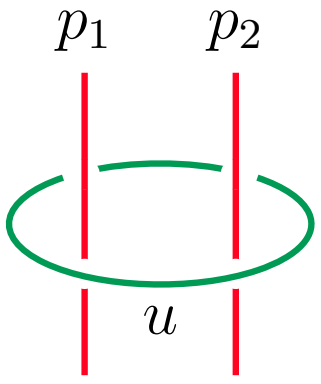
\begin{align}
    \vcenter{\hbox{
        \begin{tikzpicture}
            \draw[very thick, WilsonRed] (-1/2,-1) to (-1/2,1);
            \draw[very thick, WilsonRed] (1/2,-1) to (1/2,1);
            \draw[draw=none,fill=white] (-1/2,-.33) circle (0.1);
            \draw[draw=none,fill=white] (1/2,-.33) circle (0.1);
            \draw[very thick, ForestGreen] (0,0) [partial ellipse=130:410:1 and .4];
            \draw[very thick, ForestGreen] (0,0) [partial ellipse=60:120:1 and .4];
            \draw[draw=none,fill=white] (-1/2,.33) circle (0.1);
            \draw[draw=none,fill=white] (1/2,.33) circle (0.1);
            \draw[very thick, WilsonRed] (-1/2, .23) to (-1/2,.43);
            \draw[very thick, WilsonRed] (1/2, .23) to (1/2,.43);
            \node[above] at (-1/2,1) {$p_1$};
            \node[above] at (1/2,1) {$p_2$};
            \node[below,white] at (-1/2,-1) {$p_1$};
            \node[below,white] at (1/2,-1) {$p_2$};
            \node[below] at (0,-.4) {$u$};
        \end{tikzpicture}
    }}
    &= 
    \int \frac{\d p}{2i} \,\rho(p) \mathsf{C}_{p_1p_2p}
    \vcenter
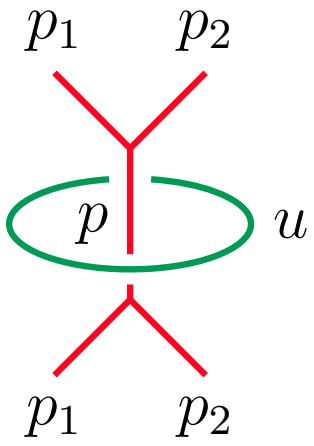
{\hbox{
        \begin{tikzpicture}
            \draw[very thick, WilsonRed] (-1/2,1) to (0,1/2) to (1/2,1);
            \draw[very thick, WilsonRed] (0,1/2) to (0,-.2);
            \draw[very thick, WilsonRed] (0,-.4) to (0,-1/2);
            \draw[very thick, WilsonRed] (-1/2,-1) to (0,-1/2) to (1/2,-1);
            \draw[very thick, ForestGreen] (0,0) [partial ellipse=100:440:.8 and .3];
            \node[above] at (-1/2,1) {$p_1$};
            \node[above] at (1/2,1) {$p_2$};
            \node[left] at (0,0) {$p$};
            \node[right] at (.8,0) {$u$};
            \node[below] at (-1/2,-1) {$p_1$};
            \node[below] at (1/2,-1) {$p_2$};
        \end{tikzpicture}
    }}\nonumber\\
    &= \int \frac{\d p}{2i} \, \rho(p) \mathsf{C}_{p_1p_2p} \, \psi_u(p)
    \vcenter
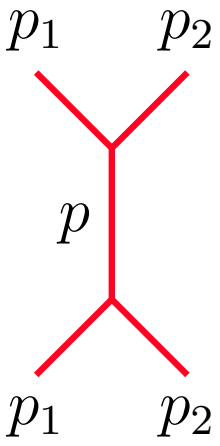
{\hbox{
        \begin{tikzpicture}
            \draw[very thick, WilsonRed] (-1/2,1) to (0,1/2) to (1/2,1);
            \draw[very thick, WilsonRed] (0,1/2) to (0,-1/2);
            \draw[very thick, WilsonRed] (-1/2,-1) to (0,-1/2) to (1/2,-1);
            \node[above] at (-1/2,1) {$p_1$};
            \node[above] at (1/2,1) {$p_2$};
            \node[left] at (0,0) {$p$};
            \node[below] at (-1/2,-1) {$p_1$};
            \node[below] at (1/2,-1) {$p_2$};
        \end{tikzpicture}
    }}\,.
\end{align}
In the second line we recognized the Verlinde loop rule \eqref{eq:Verlinde loop 2} as the disk one-point function. This corresponds to the channel where we take the OPE between the bulk primaries and sum over the resulting disk one-point functions. To compute the disk two-point function in the other channel, we insert the identity line between two segments of the FZZT line in such a way that it separates the two Wilson lines
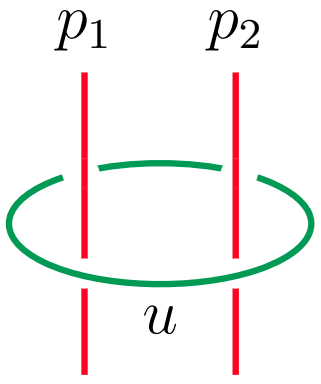
\begin{align}
    \vcenter{\hbox{
        \begin{tikzpicture}
            \draw[very thick, WilsonRed] (-1/2,-1) to (-1/2,1);
            \draw[very thick, WilsonRed] (1/2,-1) to (1/2,1);
            \draw[draw=none,fill=white] (-1/2,-.33) circle (0.1);
            \draw[draw=none,fill=white] (1/2,-.33) circle (0.1);
            \draw[very thick, ForestGreen] (0,0) [partial ellipse=130:410:1 and .4];
            \draw[very thick, ForestGreen] (0,0) [partial ellipse=60:120:1 and .4];
            \draw[draw=none,fill=white] (-1/2,.33) circle (0.1);
            \draw[draw=none,fill=white] (1/2,.33) circle (0.1);
            \draw[very thick, WilsonRed] (-1/2, .23) to (-1/2,.43);
            \draw[very thick, WilsonRed] (1/2, .23) to (1/2,.43);
            \node[above] at (-1/2,1) {$p_1$};
            \node[above] at (1/2,1) {$p_2$};
            \node[below,white] at (-1/2,-1) {$p_1$};
            \node[below,white] at (1/2,-1) {$p_2$};
            \node[below] at (0,-.4) {$u$};
        \end{tikzpicture}
    }}
    &= \int\frac{\d p}{2i} \, \rho(p) C(u,u,p)
        \vcenter
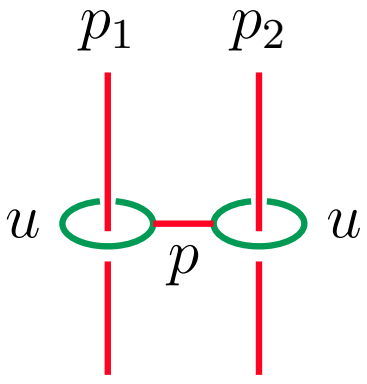
{\hbox{
        \begin{tikzpicture}
            \draw[very thick,ForestGreen] (-1/2,0) [partial ellipse=100:440:.3 and .15];
            \draw[very thick,ForestGreen] (1/2,0) [partial ellipse=100:440:.3 and .15];
            \draw[very thick,WilsonRed] (-.2,0) to (.2,0);
            \draw[very thick, WilsonRed] (-1/2,1) to (-1/2,-.05);
            \draw[very thick, WilsonRed] (1/2,1) to (1/2,-.05);
            \draw[very thick, WilsonRed] (-1/2,-.25) to (-1/2,-1);
            \draw[very thick, WilsonRed] (1/2,-.25) to (1/2,-1);
            \node[left] at (-1/2-.3,0) {$u$};
            \node[right] at (1/2+.3,0) {$u$};
            \node[below] at (0,0) {$p$};
            \node[above] at (-1/2,1) {$p_1$};
            \node[above] at (1/2,1) {$p_2$};
            \node[below,white] at (-1/2,-1) {$p_1$};
            \node[below,white] at (1/2,-1) {$p_2$};
        \end{tikzpicture}
    }}\nonumber\\
    &= 
    \int\frac{\d p}{2i}\, \mu_{uu}(p) B^u(p_1;p)B^u(p_2;p)
    \vcenter
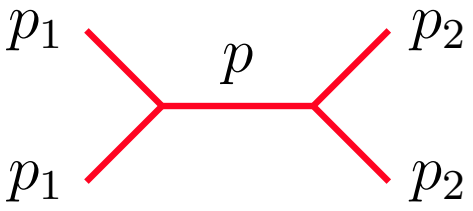
{\hbox{
        \begin{tikzpicture}
            \draw[very thick, WilsonRed] (-1/2,0) to (1/2,0);
            \draw[very thick, WilsonRed] (-1/2,0) to (-1/2-.5,.5);
            \draw[very thick, WilsonRed] (-1/2,0) to (-1/2-.5,-.5);
            \draw[very thick, WilsonRed] (1/2,0) to (1/2+.5,.5);
            \draw[very thick, WilsonRed] (1/2,0) to (1/2+.5,-.5);
            \node[left] at (-1/2-1/2,1/2) {$p_1$};
            \node[left] at (-1/2-1/2,-1/2) {$p_1$};
            \node[right] at (1/2+1/2,1/2) {$p_2$};
            \node[right] at (1/2+1/2,-1/2) {$p_2$};
            \node[above] at (0,0) {$p$};
        \end{tikzpicture}
    }}\,.
\end{align}
This corresponds to the channel where we take each bulk insertion to the boundary and expand using the bulk-to-boundary OPE; in the second line we recognized the Verlinde lassos \eqref{eq:Verlinde lasso 1} and \eqref{eq:Verlinde lasso 2} as realizing the bulk-to-boundary two-point function. The framing phases that distinguish the bare Verlinde lasso from the bulk-to-boundary two-point function \eqref{eq:FZZT bulk-bdry two-point} cancel since the two Verlinde lassos have opposite orientation.

\paragraph{Example: disk with two boundary insertions and one bulk insertion.}
As a final example we will consider the FZZT disk in Liouville BCFT with one bulk and two boundary insertions. In VTQFT this is computed by the following Wilson line network
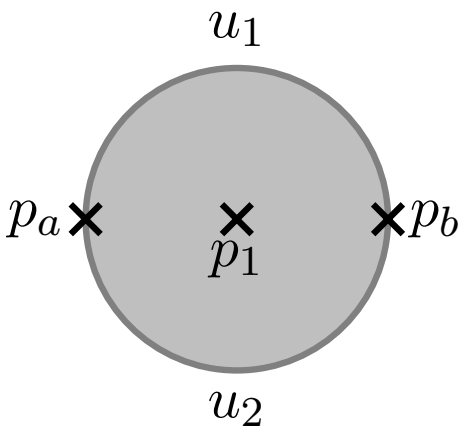
\begin{equation}
    \vcenter{\hbox{
        \begin{tikzpicture}
            \draw[very thick,fill=gray,draw=black,opacity=.5] (0,0) circle (1);
            \node[cross=4pt,very thick] at (0,0) {};
            \node[cross=4pt,very thick] at (-1,0) {};
            \node[cross=4pt,very thick] at (1,0) {};
            \node[font=\small,above] at (0,1) {$u_1$};
            \node[font=\small,below] at (0,-1) {$u_2$};
            \node[font=\small,below] at (0,0) {$p_1$};
            \node[font=\small,left] at (-1,0) {$p_a$};
            \node[font=\small,right] at (1,0) {$p_b$};
        \end{tikzpicture}
    }}
    \longleftrightarrow
    \vcenter
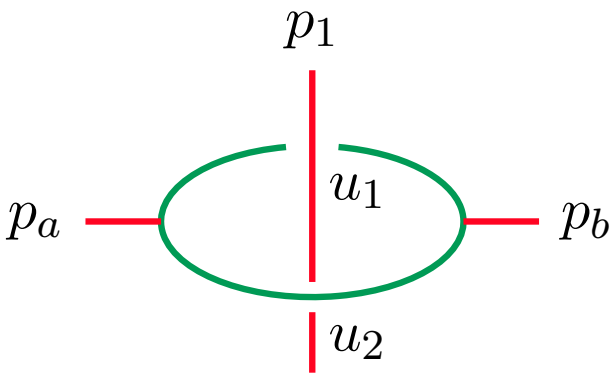
{\hbox{
        \begin{tikzpicture}
            \draw[very thick, ForestGreen] (0,0) [partial ellipse=100:440:1 and 1/2];
            \draw[very thick, WilsonRed] (0,1) to (0,-.4);
            \draw[very thick, WilsonRed] (0,-.6) to (0,-1);
            \draw[very thick, WilsonRed] (-1,0) to (-3/2,0);
            \draw[very thick, WilsonRed] (1,0) to (3/2,0);
            \node[font=\small,above] at (0,1) {$p_1$};
            \node[font=\small,right] at (3/2,0) {$p_b$};
            \node[font=\small,left] at (-3/2,0) {$p_a$};
            \node[font=\small] at (.3,-.8) {$u_2$};
            \node[font=\small] at (.3,.2) {$u_1$};
            \node[below,white] at (0,-1) {$p_1$};
        \end{tikzpicture}
    }}\,.
\end{equation}
This configuration produces a state in the Hilbert space of the four-punctured sphere. We can compute its conformal block decomposition using standard diagrammatic rules of VTQFT:
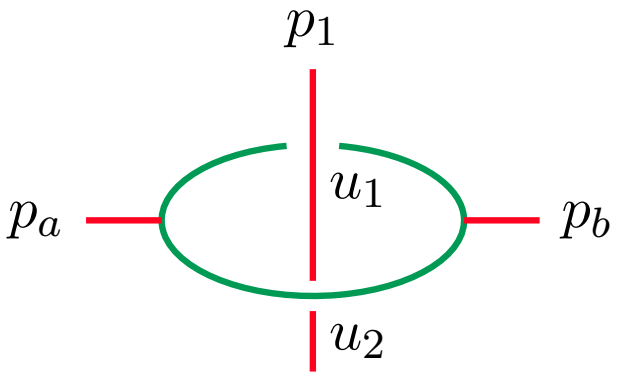
\begin{align}
    \vcenter{\hbox{
        \begin{tikzpicture}
            \draw[very thick, ForestGreen] (0,0) [partial ellipse=100:440:1 and 1/2];
            \draw[very thick, WilsonRed] (0,1) to (0,-.4);
            \draw[very thick, WilsonRed] (0,-.6) to (0,-1);
            \draw[very thick, WilsonRed] (-1,0) to (-3/2,0);
            \draw[very thick, WilsonRed] (1,0) to (3/2,0);
            \node[font=\small,above] at (0,1) {$p_1$};
            \node[font=\small,right] at (3/2,0) {$p_b$};
            \node[font=\small,left] at (-3/2,0) {$p_a$};
            \node[font=\small] at (.3,-.8) {$u_2$};
            \node[font=\small] at (.3,.2) {$u_1$};
            \node[below,white] at (0,-1) {$p_1$};
        \end{tikzpicture}
    }}
    &= \int \frac{\d p}{2i}\, \rho(p) C(u_2,u_2,p) \, 
    \vcenter
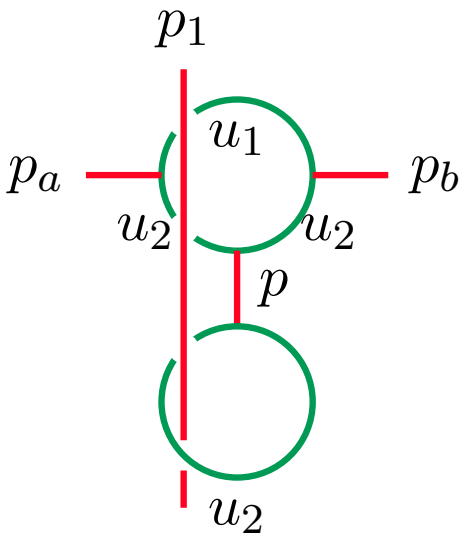
{\hbox{
        \begin{tikzpicture}
            \draw[very thick, ForestGreen] (0,1/2) ellipse (1/2 and 1/2);
            \draw[very thick, WilsonRed] (-1/2,1/2) to (-1,1/2);
            \draw[very thick, WilsonRed] (1/2,1/2) to (1,1/2);
            \draw[very thick, WilsonRed] (0,0) to (0,-1/2);
            \draw[very thick, ForestGreen] (0,-1) ellipse (1/2 and 1/2);
            \draw[draw=none,fill=white] ({1/2*cos(225)},{1/2+1/2*sin(225)}) circle (.1);
            \draw[draw=none,fill=white] ({1/2*cos(135)},{1/2+1/2*sin(135)}) circle (.1);
            \draw[draw=none,fill=white] ({1/2*cos(135)},{-1+1/2*sin(135)}) circle (.1);
            \draw[very thick, WilsonRed] ({1/2*cos(225)},{-1+1/2*sin(225)+.1}) to ({1/2*cos(225)},1.2);
            \draw[ very thick, WilsonRed] ({1/2*cos(225)},{-1+1/2*sin(225)-.1}) to ({1/2*cos(225)},-1.7);
            \node[font=\small,below] at (0,-3/2) {$u_2$};
            \node[font=\small,below] at (0, 1) {$u_1$};
            \node[font=\small,right] at (0,-1/4) {$p$};
            \node[font=\small] at ({.7*cos(-30)},{1/2+.75*sin(-30)}) {$u_2$};
            \node[font=\small] at ({.7*cos(210)},{1/2+.75*sin(210)}) {$u_2$};
            \node[font=\small,left] at (-1,1/2) {$p_a$};
            \node[font=\small,right] at (1,1/2) {$p_b$};
            \node[above,font=\small] at ({1/2*cos(225)},1.2) {$p_1$};
        \end{tikzpicture}
    }}\nonumber\\
    &= \int \frac{\d p}{2i}\, \frac{\mathbb{S}_{u_2p_1}[p]}{\rho(p_1)} \mathbb{F}_{u_1p}\begin{bmatrix} p_a & p_b \\ u_2 & u_2\end{bmatrix}
    \vcenter
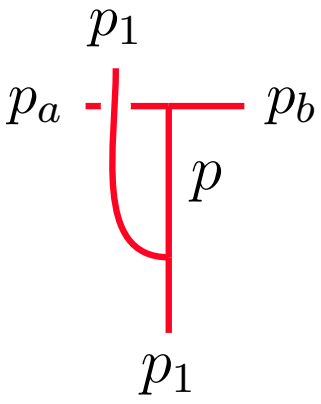
{\hbox{
        \begin{tikzpicture}
            \draw[very thick, WilsonRed] (0,1/2) to (0,-1/2);
            \draw[very thick, WilsonRed] (0,1/2) to (1/2,1/2);
            \draw[very thick, WilsonRed] (0,1/2) to (-.55,1/2);
            \draw[draw=none,fill=white] (-.35,1/2) circle (.1);
            \draw[very thick, WilsonRed] (0,-1/2) to[out=180,in=-90] (-.35,.75);
            \draw[very thick, WilsonRed] (0,-1/2) to (0,-1);
            \node[left,font=\small] at (-.55,1/2) {$p_a$};
            \node[right,font=\small] at (1/2,1/2) {$p_b$};
            \node[above,font=\small] at (-.35,.75) {$p_1$};
            \node[below] at (0,-1) {$p_1$};
            \node[right] at (0,0) {$p$};
        \end{tikzpicture}
    }}\nonumber\\
    &= \int \frac{\d p}{2i}\, \mu_{u_2u_2}(p)C^{u_1u_2u_2}(p,p_a,p_b)B^{u_2}(p_1;p)\vartheta_p^{\frac{1}{4}} \!\!\vcenter
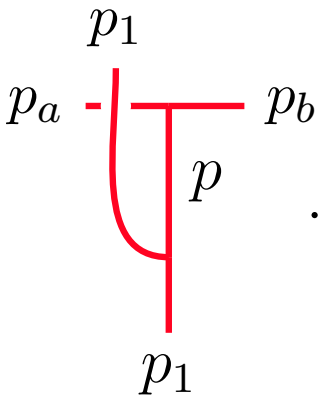
{\hbox{
        \begin{tikzpicture}
            \draw[very thick, WilsonRed] (0,1/2) to (0,-1/2);
            \draw[very thick, WilsonRed] (0,1/2) to (1/2,1/2);
            \draw[very thick, WilsonRed] (0,1/2) to (-.55,1/2);
            \draw[draw=none,fill=white] (-.35,1/2) circle (.1);
            \draw[very thick, WilsonRed] (0,-1/2) to[out=180,in=-90] (-.35,.75);
            \draw[very thick, WilsonRed] (0,-1/2) to (0,-1);
            \node[left,font=\small] at (-.55,1/2) {$p_a$};
            \node[right,font=\small] at (1/2,1/2) {$p_b$};
            \node[above,font=\small] at (-.35,.75) {$p_1$};
            \node[below] at (0,-1) {$p_1$};
            \node[right] at (0,0) {$p$};
        \end{tikzpicture}
    }}\!\!\!\!\! .\label{eq:2b1B channel 1}
\end{align}
In the last line we have expressed the coefficient in terms of the BCFT data. The BCFT data that appear in this decomposition are precisely those of the bootstrap analysis \eqref{eq:crossing disk 2bdry 1bulk}. The phase multiplying the block is however different. In \eqref{eq:crossing disk 2bdry 1bulk} it is the square root of the braiding phase that produces a $\Phi$-invariant block, whereas here we have $\vartheta_p^{\frac14}$, which converts the internal boundary-channel line to the reflection-symmetric frame, as in \eqref{eq:bulk boundary OPE}. This is not yet the complete reflection-symmetric normalization: the external ribbons $p_a$ and $p_b$ are drawn edge-on, and by the framing rules of section \ref{subsec:VTQFT general boundaries} they require the compensating factors $\vartheta_{p_a}^{-\frac14}$ and $\vartheta_{p_b}^{\frac14}$. These external factors are the same in both channels and drop out of the crossing equation, which is why we have not written them. With them included, the blackboard-framed block drawn above is multiplied by $\vartheta_p^{\frac14}\vartheta_{p_a}^{-\frac14}\vartheta_{p_b}^{\frac14}=\ex^{\frac{\pi i}{2}(h_p-h_a+h_b)}$, which is the inverse of the phase that appears on the left-hand side of \eqref{eq:crossing disk 2bdry 1bulk}. This is ultimately consistent because the blackboard-framed block drawn here is the $\Phi$-image of the block that appears in \eqref{eq:crossing disk 2bdry 1bulk}.

Above we effectively took the bulk-to-boundary OPE by taking the bulk $p_1$ Wilson line towards the $u_2$ FZZT boundary and applying \eqref{eq:bulk boundary OPE}. We can determine the constraints of crossing symmetry by instead taking the bulk Wilson line to the other FZZT boundary, which leads to the following conformal block expansion
\begin{align}
    \!\!\vcenter{\hbox{
        \begin{tikzpicture}
            \draw[very thick, ForestGreen] (0,0) [partial ellipse=100:440:1 and 1/2];
            \draw[very thick, WilsonRed] (0,1) to (0,-.4);
            \draw[very thick, WilsonRed] (0,-.6) to (0,-1);
            \draw[very thick, WilsonRed] (-1,0) to (-3/2,0);
            \draw[very thick, WilsonRed] (1,0) to (3/2,0);
            \node[font=\small,above] at (0,1) {$p_1$};
            \node[font=\small,right] at (3/2,0) {$p_b$};
            \node[font=\small,left] at (-3/2,0) {$p_a$};
            \node[font=\small] at (.3,-.8) {$u_2$};
            \node[font=\small] at (.3,.2) {$u_1$};
            \node[below,white] at (0,-1) {$p_1$};
        \end{tikzpicture}
    }}\!\!
    &=
    \int \frac{\d q}{2i}\, \frac{\mathbb{S}^*_{u_1 p_1}[q]}{\rho(p_1)}\mathbb{F}_{u_2 q}\begin{bmatrix} p_a & p_b \\ u_1 & u_1 \end{bmatrix}
    \vcenter{\hbox{
    \begin{tikzpicture}
        \draw[very thick, WilsonRed] (0,-1/2) to (0,1/2);
        \draw[very thick, WilsonRed] (0,1/2) to (0,1);
        \draw[very thick, WilsonRed] (0,1/2) to[out=0,in=0,in=90] (.35,-.75);
        \draw[draw=none,fill=white] (.35,-.5) circle (.1);
        \draw[very thick, WilsonRed] (0,-1/2) to (.55,-1/2);
        \draw[very thick, WilsonRed] (0,-1/2) to (-1/2,-1/2);
        \node[font=\small,left] at (-1/2,-1/2) {$p_a$};
        \node[font=\small,right] at (1/2,-1/2) {$p_b$};
        \node[font=\small, above] at (0,1) {$p_1$};
        \node[font=\small, below] at (.35,-.75) {$p_1$};
        \node[font=\small,left] at (0,0) {$q$};
    \end{tikzpicture}
    }}\nonumber\\
    &= \int \frac{\d q}{2i}\, \mu_{u_1u_1}(q)C^{u_2u_1u_1}(q,p_a,p_b)B^{u_1}(p_1;q)\vartheta_q^{-\frac{1}{4}}
    \!\!\!\vcenter
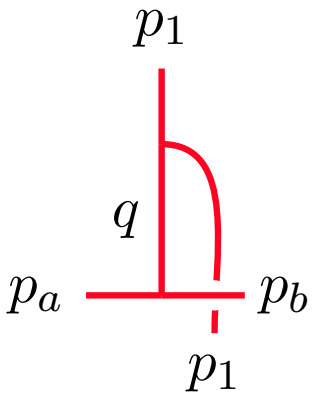
{\hbox{
    \begin{tikzpicture}
        \draw[very thick, WilsonRed] (0,-1/2) to (0,1/2);
        \draw[very thick, WilsonRed] (0,1/2) to (0,1);
        \draw[very thick, WilsonRed] (0,1/2) to[out=0,in=0,in=90] (.35,-.75);
        \draw[draw=none,fill=white] (.35,-.5) circle (.1);
        \draw[very thick, WilsonRed] (0,-1/2) to (.55,-1/2);
        \draw[very thick, WilsonRed] (0,-1/2) to (-1/2,-1/2);
        \node[font=\small,left] at (-1/2,-1/2) {$p_a$};
        \node[font=\small,right] at (1/2,-1/2) {$p_b$};
        \node[font=\small, above] at (0,1) {$p_1$};
        \node[font=\small, below] at (.35,-.75) {$p_1$};
        \node[font=\small,left] at (0,0) {$q$};
    \end{tikzpicture}
    }}
    \!\!\! .\label{eq:2b1B channel 2}
\end{align}

Crossing symmetry of the BCFT correlator is the statement that the two decompositions \eqref{eq:2b1B channel 1} and \eqref{eq:2b1B channel 2} are equivalent. To sharpen the comparison, we can express the blocks that appear in \eqref{eq:2b1B channel 1} in a complete basis of the blocks that appear in \eqref{eq:2b1B channel 2}. They are related by the following crossing transformation
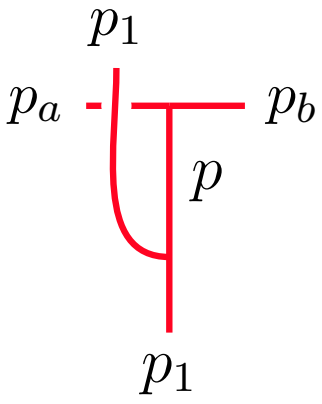
\begin{equation}
    \vcenter{\hbox{
        \begin{tikzpicture}
            \draw[very thick, WilsonRed] (0,1/2) to (0,-1/2);
            \draw[very thick, WilsonRed] (0,1/2) to (1/2,1/2);
            \draw[very thick, WilsonRed] (0,1/2) to (-.55,1/2);
            \draw[draw=none,fill=white] (-.35,1/2) circle (.1);
            \draw[very thick, WilsonRed] (0,-1/2) to[out=180,in=-90] (-.35,.75);
            \draw[very thick, WilsonRed] (0,-1/2) to (0,-1);
            \node[left,font=\small] at (-.55,1/2) {$p_a$};
            \node[right,font=\small] at (1/2,1/2) {$p_b$};
            \node[above,font=\small] at (-.35,.75) {$p_1$};
            \node[below] at (0,-1) {$p_1$};
            \node[right] at (0,0) {$p$};
        \end{tikzpicture}
    }}
    =
    \int \frac{\d q}{2i}\, \mathbb{K}_{pq}^{\mathbb{F}\mathbb{B}\mathbb{B}\mathbb{F}}
    \vcenter
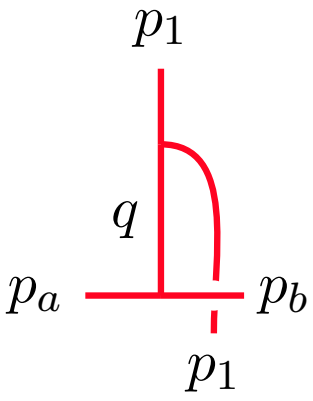
{\hbox{
    \begin{tikzpicture}
        \draw[very thick, WilsonRed] (0,-1/2) to (0,1/2);
        \draw[very thick, WilsonRed] (0,1/2) to (0,1);
        \draw[very thick, WilsonRed] (0,1/2) to[out=0,in=0,in=90] (.35,-.75);
        \draw[draw=none,fill=white] (.35,-.5) circle (.1);
        \draw[very thick, WilsonRed] (0,-1/2) to (.55,-1/2);
        \draw[very thick, WilsonRed] (0,-1/2) to (-1/2,-1/2);
        \node[font=\small,left] at (-1/2,-1/2) {$p_a$};
        \node[font=\small,right] at (1/2,-1/2) {$p_b$};
        \node[font=\small, above] at (0,1) {$p_1$};
        \node[font=\small, below] at (.35,-.75) {$p_1$};
        \node[font=\small,left] at (0,0) {$q$};
    \end{tikzpicture}
    }}\,,
\end{equation}
where
\begin{equation}
    \mathbb{K}_{pq}^{\mathbb{F}\mathbb{B}\mathbb{B}\mathbb{F}} = \int \frac{\d r}{2i}\, \mathbb{F}_{pr}\begin{bmatrix} p_1 & p_a \\ p_1 & p_b \end{bmatrix} \ex^{\pi i (2h_r-2h_1-h_a-h_b)}\mathbb{F}_{rq}\begin{bmatrix} p_1 & p_1 \\ p_a & p_b \end{bmatrix}\,.
\end{equation}
Then the statement of crossing symmetry can be reduced to the following crossing kernel identity
\begin{equation}
   \mathbb{S}^*_{u_1 p_1}[q]\mathbb{F}_{u_2 q}\begin{bmatrix} p_a & p_b \\ u_1 & u_1\end{bmatrix} = \int\frac{\d p}{2i}\, \mathbb{S}_{u_2 p_1}[p]\mathbb{F}_{u_1 p}\begin{bmatrix} p_a & p_b \\ u_2 & u_2\end{bmatrix}\mathbb{K}^{\mathbb{F}\mathbb{B}\mathbb{B}\mathbb{F}}_{pq}\,.
\end{equation}
This identity can be seen to follow from the Moore--Seiberg consistency condition on the two-punctured torus \eqref{eq:g12 relation}.\footnote{To see this, relabel $(P_0,P_0',P_1,P_2,P_3,P_4,P_5)\to (p_a,p_b,u_2,p_1,p,r,q)$ and integrate both sides against $\int \frac{\d p}{2i}\,\mathbb{F}_{u_1 p}\sbmatrix{p_a & p_b \\ u_2 & u_2}$. One additionally needs to make use of the reality condition \eqref{eq:S reality}.} We emphasize that the intermediate phases coming from the VTQFT realization of the BCFT observables were important for the validity of this identity. 

\paragraph{Example: disk with two bulk insertions and one boundary insertion.}
For completeness, we conclude our exhibit of examples of disk correlators with the FZZT disk with two bulk and one boundary insertion, whose crossing symmetry is one of the elementary sewing constraints as discussed in section \ref{sec:general surfaces}. In VTQFT the BCFT correlator is prepared by the following Wilson line network in the three-ball
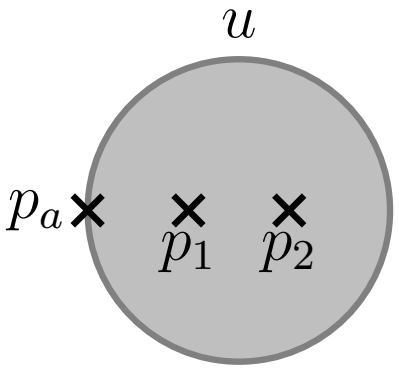
\begin{equation}
    \vcenter{\hbox{
        \begin{tikzpicture}
            \draw[very thick,fill=gray,draw=black,opacity=.5] (0,0) circle (1);
            \node[cross=4pt,very thick] at (-1/3,0) {};
            \node[cross=4pt,very thick] at (1/3,0) {};
            \node[cross=4pt,very thick] at (-1,0) {};
            \node[above] at (0,1) {$u$};
            \node[below] at (-1/3,0) {$p_1$};
            \node[below] at (1/3,0) {$p_2$};
            \node[left] at (-1,0) {$p_a$};
        \end{tikzpicture}
    }}
    \quad\longleftrightarrow\quad
    \vcenter
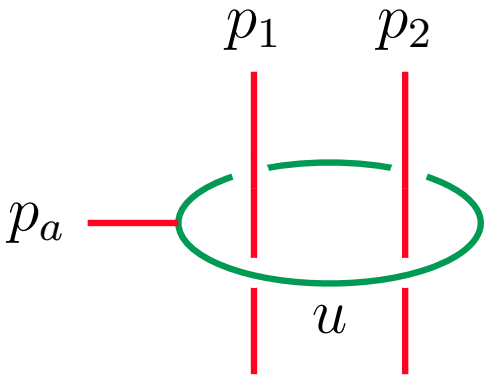
{\hbox{
        \begin{tikzpicture}
            \draw[very thick, WilsonRed] (-1/2,-1) to (-1/2,1);
            \draw[very thick, WilsonRed] (1/2,-1) to (1/2,1);
            \draw[draw=none,fill=white] (-1/2,-.33) circle (0.1);
            \draw[draw=none,fill=white] (1/2,-.33) circle (0.1);
            \draw[very thick, ForestGreen] (0,0) [partial ellipse=130:410:1 and .4];
            \draw[very thick, ForestGreen] (0,0) [partial ellipse=60:120:1 and .4];
            \draw[draw=none,fill=white] (-1/2,.33) circle (0.1);
            \draw[draw=none,fill=white] (1/2,.33) circle (0.1);
            \draw[very thick, WilsonRed] (-1/2, .23) to (-1/2,.43);
            \draw[very thick, WilsonRed] (1/2, .23) to (1/2,.43);
            \draw[very thick, WilsonRed] (-1,0) to (-1.6,0);
            \node[above] at (-1/2,1) {$p_1$};
            \node[above] at (1/2,1) {$p_2$};
            \node[left] at (-1.6,0) {$p_a$};
            \node[below] at (0,-.4) {$u$};
            \node[below,white] at (-1/2,-1) {$p_1$};
            \node[below,white] at (1/2,-1) {$p_2$};
        \end{tikzpicture}
    }}\,.\label{eq:2bulk1bdy VTQFT}
\end{equation}

We obtain the bulk channel decomposition by inserting a fictitious identity line between the two bulk Wilson lines, which implements the bulk OPE:
\begin{align}
    \eqref{eq:2bulk1bdy VTQFT}&=\int\frac{\d p}{2i}\,\rho(p)C(p_1,p_2,p)
    \vcenter{\hbox{
        \begin{tikzpicture}
            \draw[very thick, WilsonRed] (-1/2,1) to (0,1/2) to (1/2,1);
            \draw[very thick, WilsonRed] (0,1/2) to (0,-.2);
            \draw[very thick, WilsonRed] (0,-.4) to (0,-1/2);
            \draw[very thick, WilsonRed] (-1/2,-1) to (0,-1/2) to (1/2,-1);
            \draw[very thick, ForestGreen] (0,0) [partial ellipse=100:440:.8 and .3];
            \draw[very thick, WilsonRed] (-.8,0) to (-1.3,0);
            \node[above] at (-1/2,1) {$p_1$};
            \node[above] at (1/2,1) {$p_2$};
            \node[right] at (0,0) {$p$};
            \node[left] at (-1.3,0) {$p_a$};
            \node[right] at (.8,0) {$u$};
            \node[below,white] at (-1/2,-1){$p_1$};
            \node[below,white] at (1/2,-1) {$p_2$};
        \end{tikzpicture}
    }}\nonumber\\
    &=\int\frac{\d p}{2i}\,\rho(p)C(p_1,p_2,p)\,B^u(p;p_a)\vartheta_{p_a}^{-\frac{1}{4}}
    \vcenter
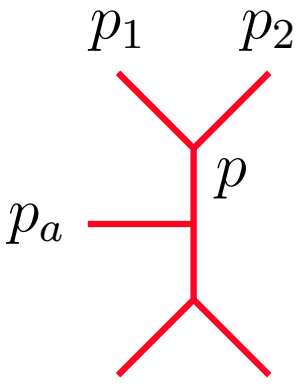
{\hbox{
        \begin{tikzpicture}
            \draw[very thick, WilsonRed] (-1/2,1) to (0,1/2) to (1/2,1);
            \draw[very thick, WilsonRed] (0,1/2) to (0,-1/2);
            \draw[very thick, WilsonRed] (-1/2,-1) to (0,-1/2) to (1/2,-1);
            \draw[very thick, WilsonRed] (0,0) to (-.7,0);
            \node[above] at (-1/2,1) {$p_1$};
            \node[above] at (1/2,1) {$p_2$};
            \node[right] at (0,.3) {$p$};
            \node[left] at (-.7,0) {$p_a$};
            \node[below,white] at (-1/2,-1){$p_1$};
            \node[below,white] at (1/2,-1) {$p_2$};
        \end{tikzpicture}
    }}\,. 
\end{align}
For the boundary channel, we instead insert a fictitious identity line between two ends of the FZZT loop separating the bulk Wilson lines. This leads to the decomposition
\begin{align}
    \eqref{eq:2bulk1bdy VTQFT}&=\int\frac{\d q_2}{2i}\,\rho(q_2)C(u,u,q_2)
    \vcenter{\hbox{
        \begin{tikzpicture}
            \draw[very thick,ForestGreen] (-1/2,0) [partial ellipse=100:440:.3 and .15];
            \draw[very thick,ForestGreen] (1/2,0) [partial ellipse=100:440:.3 and .15];
            \draw[very thick,WilsonRed] (-.2,0) to (.2,0);
            \draw[very thick,WilsonRed] (-.8,0) to (-1.2,0);
            \draw[very thick, WilsonRed] (-1/2,1) to (-1/2,-.05);
            \draw[very thick, WilsonRed] (1/2,1) to (1/2,-.05);
            \draw[very thick, WilsonRed] (-1/2,-.25) to (-1/2,-1);
            \draw[very thick, WilsonRed] (1/2,-.25) to (1/2,-1);
            \node[left] at (-1.2,0) {$p_a$};
            \node[below] at (0,0) {$q_2$};
            \node[above] at (-1/2,1) {$p_1$};
            \node[above] at (1/2,1) {$p_2$};
            \node[right] at (.8,0) {$u$};
            \node[below,white] at (-1/2,-1) {$p_1$};
            \node[below,white] at (1/2,-1) {$p_2$};
        \end{tikzpicture}
    }}\nonumber\\
    &= \int\frac{\d q_1}{2i}\,\frac{\d q_2}{2i}\,\mu_{uu}(q_1)\mu_{uu}(q_2)\Cbdry{uuu}{q_1,p_a,q_2}\nonumber\\
    &\qquad\times B^u(p_1;q_1)B^u(p_2;q_2)\,\Big(\frac{\vartheta_{q_1}}{\vartheta_{q_2}}\Big)^{\frac14}
    \vcenter
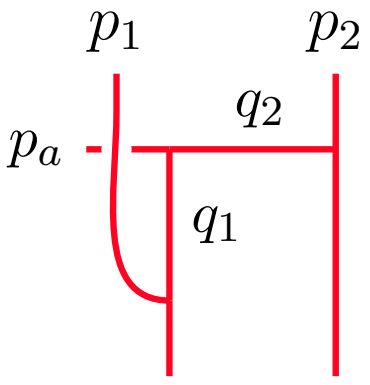
{\hbox{
        \begin{tikzpicture}
            \draw[very thick, WilsonRed] (0,1/2) to (0,-1/2);
            \draw[very thick, WilsonRed] (0,1/2) to (1.1,1/2);
            \draw[very thick, WilsonRed] (0,1/2) to (-.55,1/2);
            \draw[draw=none,fill=white] (-.35,1/2) circle (.1);
            \draw[very thick, WilsonRed] (0,-1/2) to[out=180,in=-90] (-.35,.75) to (-.35,1);
            \draw[very thick, WilsonRed] (0,-1/2) to (0,-1);
            \draw[very thick, WilsonRed] (1.1,1) to (1.1,-1);
            \node[left,font=\small] at (-.55,1/2) {$p_a$};
            \node[above,font=\small] at (.6,1/2) {$q_2$};
            \node[right,font=\small] at (0,0) {$q_1$};
            \node[above] at (-.35,1) {$p_1$};
            \node[above] at (1.1,1) {$p_2$};
            \node[white,below] at (-.35,-1) {$p_1$};
            \node[white,below] at (1.1,-1) {$p_2$};
        \end{tikzpicture}
    }}\,.
\end{align}
In arriving at this expression we recognized that the local configuration surrounding the $p_1$ bulk line is the one we studied above in \eqref{eq:2b1B channel 1}. The relative phases that appear occur due to the opposite orientations of the Verlinde lassos that locally appear in simplifying the Wilson line network. They will be important for establishing crossing symmetry of the correlator.

To verify crossing symmetry of this configuration, we expand the bulk channel blocks in a complete basis of boundary channel blocks
\begin{equation}
    \vcenter{\hbox{
        \begin{tikzpicture}
            \draw[very thick, WilsonRed] (-1/2,1) to (0,1/2) to (1/2,1);
            \draw[very thick, WilsonRed] (0,1/2) to (0,-1/2);
            \draw[very thick, WilsonRed] (-1/2,-1) to (0,-1/2) to (1/2,-1);
            \draw[very thick, WilsonRed] (0,0) to (-.7,0);
            \node[above] at (-1/2,1) {$p_1$};
            \node[above] at (1/2,1) {$p_2$};
            \node[right] at (0,.3) {$p$};
            \node[left] at (-.7,0) {$p_a$};
            \node[below,white] at (-1/2,-1){$p_1$};
            \node[below,white] at (1/2,-1) {$p_2$};
        \end{tikzpicture}
    }} = \int \frac{\d q_1}{2i} \, \frac{\d q_2}{2i}\, \mathbb{K}^{\mathbb{F}\mathbb{F}\mathbb{B}\mathbb{F}}_{p,p;q_1,q_2} \vcenter
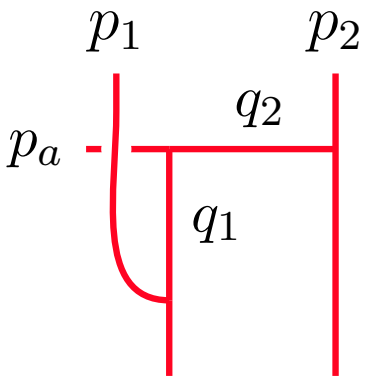
{\hbox{
        \begin{tikzpicture}
            \draw[very thick, WilsonRed] (0,1/2) to (0,-1/2);
            \draw[very thick, WilsonRed] (0,1/2) to (1.1,1/2);
            \draw[very thick, WilsonRed] (0,1/2) to (-.55,1/2);
            \draw[draw=none,fill=white] (-.35,1/2) circle (.1);
            \draw[very thick, WilsonRed] (0,-1/2) to[out=180,in=-90] (-.35,.75) to (-.35,1);
            \draw[very thick, WilsonRed] (0,-1/2) to (0,-1);
            \draw[very thick, WilsonRed] (1.1,1) to (1.1,-1);
            \node[left,font=\small] at (-.55,1/2) {$p_a$};
            \node[above,font=\small] at (.6,1/2) {$q_2$};
            \node[right,font=\small] at (0,0) {$q_1$};
            \node[above] at (-.35,1) {$p_1$};
            \node[above] at (1.1,1) {$p_2$};
            \node[white,below] at (-.35,-1) {$p_1$};
            \node[white,below] at (1.1,-1) {$p_2$};
        \end{tikzpicture}
    }}\,.
\end{equation}
The crossing kernel that implements the change of basis is explicitly given by
\begin{equation}
    \mathbb{K}^{\mathbb{F}\mathbb{F}\mathbb{B}\mathbb{F}}_{p,p;q_1,q_2} = \int \frac{\d r}{2i}\, \Fkernel{p}{r}{p_a}{p_1}{p_2}{p}\Fkernel{p}{q_2}{p_2}{p_2}{r}{p_1}\Fkernel{r}{q_1}{p_1}{p_1}{p_a}{q_2}\ex^{\pi i(-h_r+h_1+h_a)}\,.
\end{equation}
Thus crossing symmetry amounts to the crossing kernel identity
\begin{align}
    &\quad\mu_{uu}(q_1)\mu_{uu}(q_2)\,\Cbdry{uuu}{q_1,p_a,q_2}\,B^u(p_1;q_1)\,B^u(p_2;q_2)\nonumber\\
    &=  \vartheta_{p_a}^{-\frac{1}{4}}\Big(\frac{\vartheta_{q_2}}{\vartheta_{q_1}}\Big)^{\frac14}\int \frac{\d p}{2i}\, \rho(p) C(p_1,p_2,p)B^u(p;p_a)\,\mathbb{K}^{\mathbb{F}\mathbb{F}\mathbb{B}\mathbb{F}}_{p,p;q_1,q_2}\,.
\end{align}
As explained below \eqref{eq:eq FZZT disk 2bulk 1bdry kernel identity}, this identity is a consequence of the Moore--Seiberg consistency conditions. The main point of this discussion is that it is guaranteed by the consistency of Virasoro TQFT. 

\subsection{More general topologies with boundaries}\label{subsec:VTQFT general boundaries}

We now explain the more general construction. Suppose that $\Sigma$ is a surface with FZZT boundary components, possibly with bulk insertions in the interior of the surface and boundary insertions on the FZZT boundaries. Its orientation double cover $\widehat{\Sigma}$ is a closed Riemann surface equipped with an orientation-reversing map $\Phi$ such that $\Sigma = \widehat{\Sigma}/\{z\sim \Phi(z)\}$. The Liouville BCFT correlator on $\Sigma$ is a state in the VTQFT Hilbert space
\begin{equation}
    \ket{Z_\Sigma} \in \mathcal{H}_{\rm Vir}(\widehat{\Sigma})
\end{equation}
of holomorphic conformal blocks on the doubled surface. A choice of channel $\mathcal{C}$ on $\widehat{\Sigma}$ expands this state in the corresponding orthogonal basis of conformal blocks:
\begin{equation}\label{eq:boundary conformal block decomposition}
    \ket{Z_\Sigma} = \int \prod_j\frac{\d p_j}{2i}\, Z^{\mathcal{C}}_\Sigma(\boldsymbol{p})\ket{\mathcal{F}^{\mathcal{C}}_{\widehat{\Sigma}}(\boldsymbol{p})}\,.
\end{equation}
The coefficients $Z^{\mathcal{C}}_\Sigma(\boldsymbol{p})$ correspond to the BCFT data in the channel $\mathcal{C}$.

We claim that the state corresponding to the BCFT correlator is prepared by the partition function of Virasoro TQFT on a specific three-manifold $M_\Sigma$ that we construct below in terms of the BCFT data on $\Sigma$. This state can be reduced to a network of Wilson lines in $S^3$ by taking the inner product with a reference conformal block, which thereby provides the conformal block decomposition as in \eqref{eq:boundary conformal block decomposition}.

\paragraph{Euclidean wormhole.} The starting point for the construction of the 3-manifold that prepares the state corresponding to the BCFT observable is the thickening of the doubled surface into the Maldacena-Maoz Euclidean wormhole \cite{Maldacena:2004rf}
\begin{equation}
    W_{\widehat{\Sigma}} = \widehat{\Sigma}\times[0,1], \quad \partial W_{\widehat{\Sigma}} = \widehat{\Sigma} \sqcup \widehat{\Sigma}\,.
\end{equation}
This is the simplest manifold bounded by two copies of the doubled surface.  Equivalently, it is obtained from a handlebody bounded by $\widehat{\Sigma}$ by removing a smaller concentric handlebody, whose boundary is the second copy of $\widehat{\Sigma}$.
We will eventually identify the two ends of the wormhole by an orientation-preserving $\mathbb{Z}_2$ involution that combines the action of $\Phi$ with a reflection across the wormhole.
Note that operator insertions on $\Sigma$ lift to punctures on $\widehat{\Sigma}$ and acquire ``worldlines'' along the direction of the wormhole realized by Wilson lines in the bulk three-manifold:
\begin{itemize}
    \item A bulk insertion of momentum $p$ at $z\in\Sigma$ is lifted to a pair of punctures on $\widehat{\Sigma}$ exchanged by $\Phi$, which thus leads to a pair of parallel Wilson lines along the wormhole at $\{z\}\times[0,1]$ and $\{\Phi(z)\}\times [0,1]$ carrying the Liouville momentum label $p$. (Here and throughout we refer to Wilson lines that pass through the wormhole as ``vertical.'')
    \item A boundary insertion of momentum $p_b$ at $x\in\partial\Sigma$ is lifted to a single puncture on $\widehat{\Sigma}$ (which is fixed by $\Phi$), leading to a single vertical Wilson line along the wormhole at $\{x\}\times [0,1]$ carrying the Liouville momentum label $p_b$.
\end{itemize}

\paragraph{Quotient and the connecting manifold.} We then construct $M_\Sigma$ by extending the involution $\Phi$ to the wormhole via the $\mathbb{Z}_2$ action 
\begin{equation}\label{eq:wormhole reflection}
    (z,t)\sim (\Phi(z),1-t)\,,
\end{equation}
where $t\in[0,1]$ is a coordinate along the wormhole. The combined action of $\Phi$ and the reflection $t\mapsto 1-t$ preserves the orientation of the wormhole. The resulting manifold is the quotient
\begin{equation}
    M_\Sigma = W_{\widehat{\Sigma}}/\{(z,t)\sim(\Phi(z),1-t)\}\,,
\end{equation}
whose boundary is now a single copy of the doubled surface, $\partial M_\Sigma = \widehat{\Sigma}$. The VTQFT partition function on $M_\Sigma$
\begin{equation}
    \ket{Z_{\rm Vir}(M_\Sigma)} \equiv \ket{Z_{\Sigma}}
\end{equation}
thus produces a state in $\mathcal{H}_{\rm Vir}(\widehat{\Sigma})$. 

In this construction $M_\Sigma$ is the $c>1$ Virasoro analog of the ``connecting three-manifold'' that appears in the TQFT construction of RCFT boundary correlators \cite{Horava:1990ee,Felder:1999mq,Fuchs:2002cm}.
There is a simple way to picture it. Since $\Phi$ exchanges the two halves of $\widehat{\Sigma}$, we may restrict to one half, $\Sigma\subset\widehat{\Sigma}$, and keep the full range $0\leq t\leq 1$. The only identification left is then $(x,t)\sim(x,1-t)$ for $x\in\partial\Sigma$, which folds the sides $\partial\Sigma\times[0,1]$ in half. Topologically $M_\Sigma\cong\Sigma\times[0,1]$ is a thickening of the BCFT surface (e.g. a ball for the disk and a solid torus for the annulus). Its boundary $\Sigma\times\{0\}\cup\Sigma\times\{1\}$, glued along $\partial\Sigma$, is the doubled surface $\widehat{\Sigma}$. The BCFT surface itself sits in the middle, at $\Sigma\times\{\frac12\}$, with FZZT loops along its boundary $\partial\Sigma\times\{\frac12\}$. 

To summarize, the connecting manifold $M_\Sigma$ formed by the quotient of the wormhole of the doubled surface has the following features:
\begin{itemize}
    \item The $t=\frac{1}{2}$ slice is fixed by the wormhole reflection, and the quotient by the involution $\Phi$ collapses it to the BCFT surface $\widehat{\Sigma}\times\{\frac{1}{2}\}/\Phi \cong \Sigma$ embedded in the interior of $M_\Sigma$. The locus of the quotient fixed by $\Phi$ at $\partial\Sigma \times \{\frac{1}{2}\}$ is the boundary of the BCFT surface, which carries the corresponding FZZT label $u$. It is thus decorated with a Wilson loop carrying the Liouville momentum label $u$.\footnote{In the presence of boundary insertions the FZZT loop consists of multiple Wilson line segments carrying the appropriate FZZT labels joined by trivalent vertices at the location of boundary insertions.}
    \item Each pair of vertical bulk Wilson lines at $\{z\}\times[0,1]$ and $\{\Phi(z)\}\times [0,1]$ is identified by the quotient into a single Wilson line in the interior of $M_\Sigma$, joining the punctures at $z$ and $\Phi(z)$ on the boundary and piercing the BCFT surface at the bulk insertion point at $t=\frac{1}{2}$. A bulk Wilson line thus pierces $\Sigma$ at the insertion point (in the case of the disk, it hence links the FZZT loop).
    \item Each vertical boundary Wilson line at $\{x\}\times [0,1]$ is folded by the quotient to the half interval, running from the puncture at $x$ on $\partial M_\Sigma$ to a trivalent vertex on the FZZT loop (carrying the appropriate adjacent FZZT labels) at $(x,t=\frac{1}{2})$.
\end{itemize}

\paragraph{The reflection through $\Sigma$ (and the reality of $\ket{Z_\Sigma}$).}
The orientation-reversing reflection $(z,t)\mapsto(z,1-t)$ of the wormhole commutes with the quotient action, and therefore descends to an orientation-reversing involution of $M_\Sigma$,
\begin{equation}\label{eq:reflection R}
    R:\ (z,t)\longmapsto(z,1-t)=(\Phi(z),t)\,.
\end{equation}
The second equality is due to the identification \eqref{eq:wormhole reflection}, and shows that the reflection can equivalently be implemented by the action of $\Phi\times\mathrm{id}$. 
Taking $t\in[0,\half]$ as a fundamental domain, the set fixed by the action of $R$ has either $t=\half$ or $z=\Phi(z)$, and is thus given by
\begin{equation}
    S_\Sigma \equiv \Sigma \cup(\partial\Sigma\times[0,\tfrac{1}{2}])\,,
\end{equation}
namely the BCFT surface with a collar attached along each boundary component, ending on the fixed circles of $\Phi$ on the boundary $\partial M_\Sigma$.
$R$ is an orientation-reversing involution of $M_\Sigma$, which shows that $M_\Sigma$ is amphichiral. In order to translate amphichirality into a reality condition on $\ket{Z_\Sigma}$ and the coefficients appearing in its conformal block decomposition, we must choose the framings so that $R$ preserves the framed Wilson line network. We now turn to this.

\paragraph{Canonical framing.}
The construction of $M_\Sigma$ comes with a natural framing of the Wilson line network, which we take as the definition of the framing of the BCFT state $\ket{Z_\Sigma}$. We define the framing of the Wilson line network so that it is preserved by the reflection $R$. Since $R$ fixes $S_\Sigma$ pointwise, the ribbons of the FZZT loops and of the boundary Wilson lines can be taken to be thin neighborhoods of these lines inside $S_\Sigma$.

The orientation-reversing reflection $R$ restricts to $\Phi$ on the boundary and induces an anti-linear map $J_\Phi$ on $\mathcal{H}_{\rm Vir}(\widehat\Sigma)$. Since $R$ preserves the Wilson line configuration with our chosen framing, the corresponding state satisfies
\begin{equation}\label{eq:reality}
    J_\Phi\ket{Z_\Sigma}=\ket{Z_\Sigma}\,.
\end{equation}
In a basis of conformal blocks fixed by $J_\Phi$, the BCFT data encoded in $\ket{Z_\Sigma}$ are therefore real (on the physical spectrum).\footnote{A conformal block is fixed by $J_\Phi$ when $\Phi$ maps its pants decomposition and its dual graph (including the framing of its internal edges) to themselves.}

The VTQFT Wilson line diagrams corresponding to BCFT observables on the disk of the previous subsection are instead implicitly blackboard-framed (with every ribbon parallel to the page). The two framings agree for FZZT loops and bulk lines. For a closed loop drawn without self-crossings only the self-linking of the ribbon matters, and it vanishes in both framings regardless of whether $\Sigma$ is drawn face-on or edge-on. The blackboard frame of a bulk line is parallel to $S_\Sigma$, which the line crosses, and is therefore preserved by $R$. The framings can differ only for boundary lines, whose ribbon in the canonical framing is tangent to the boundary at the boundary insertion. When $\Sigma$ is drawn \emph{face-on}, as for the Wilson triangle, the Wilson bubble and the Wilson square, $S_\Sigma$ is the plane of the page and the two framings agree. When $\Sigma$ is drawn \emph{edge-on}, as for the Verlinde lasso, the blackboard ribbon of a boundary line is instead perpendicular to $S_\Sigma$, and the two framings differ by a quarter-twist of that line. The sign of the quarter-twist depends on which half of $\Sigma$ is drawn in front: $\vartheta_{p_a}^{-\frac14}$ for \eqref{eq:Verlinde lasso 1} and $\vartheta_{p_a}^{\frac14}$ for \eqref{eq:Verlinde lasso 2}, as in \eqref{eq:Phi equivariant lasso}. The same applies to internal edges in the open string channel, which is the origin of the phases in \eqref{eq:bulk boundary OPE}, \eqref{eq:2b1B channel 1} and \eqref{eq:2b1B channel 2}, and to external boundary insertions whose vertex is drawn edge-on in a given channel. Near a crosscap, by contrast, $\Phi$ acts freely, as a reflection combined with a rotation of the cuff by $\pi$, and the canonical frame of a bulk line differs from its blackboard frame by a half-twist, as discussed later in section~\ref{subsec:VTQFT nonorientable}.

\paragraph{Evaluation via the inner product.} To extract the BCFT data in the channel $\mathcal{C}$ as in \eqref{eq:boundary conformal block decomposition} we take the inner product of the resulting state with a reference conformal block in the channel $\mathcal{C}$:
\begin{equation}\label{eq:ZSigma}
    Z^{\mathcal{C}}_\Sigma(\boldsymbol{p}) = \rho^{\mathcal{C}}_{\widehat{\Sigma}}(\boldsymbol{p})\braket{\mathcal{F}^{\mathcal{C}}_{\widehat{\Sigma}}(\boldsymbol{p})|Z_\Sigma}\,.
\end{equation}
The inner product can be computed using the VTQFT formula \eqref{eq:VTQFT inner product} together with the standard diagrammatic rules discussed in the previous subsection to simplify the Wilson line network. 

\paragraph{Factorization and crossing symmetry.} Let us spell out why the VTQFT partition functions produced by this construction are automatically consistent as BCFT observables. There are two distinct points. The first is channel duality: the conformal block expansion \eqref{eq:boundary conformal block decomposition} in any two channels (which amounts to a choice of basis for the VTQFT Hilbert space) must reconstruct the same state. The only non-trivial content of this statement is that in any given channel the coefficients $Z^{\mathcal{C}}_\Sigma(\boldsymbol{p})$ must factorize into the corresponding BCFT data. It is this notion of factorization that the three-dimensional presentation makes transparent. The different channel decompositions correspond to different ways of computing the VTQFT partition function (e.g. through different resolutions of the identity, or by cutting along different surfaces). In any channel, the computation can be reduced to gluings of the elementary building blocks (Wilson line configurations) described in the previous subsection, which correspond to the basic BCFT data. 
That the resulting correlators satisfy the sewing constraints of section~\ref{subsec:crossing} then simply amounts to the statement that the different decompositions of $M_\Sigma$ yield the same partition function, and the constraints themselves reduce to the consistency conditions obeyed by the crossing kernels.

The second point is single-valuedness: the correlator produced by this construction must also be single-valued on the moduli space of the BCFT surface. In other words, the state $\ket{Z_\Sigma}$ should be invariant under the mapping class group $\mathop{\text{Map}}(\Sigma)$ of the BCFT surface (preserving all external operator and boundary component labels). This mapping class group is embedded in the mapping class group of the doubled surface $\mathop{\text{Map}}(\widehat{\Sigma})$ as the subgroup of $\Phi$-equivariant mapping classes.\footnote{Let us emphasize that the resulting BCFT observables are in general \emph{not} invariant under the full mapping class group of the doubled surface.} An element $\varphi\in\mathop{\text{Map}}(\Sigma)$ is lifted to a $\Phi$-equivariant element $\widehat{\varphi}\in\mathop{\text{Map}}(\widehat{\Sigma})$, and thus $\widehat{\varphi}\times\mathrm{id}$ on the wormhole $W_{\widehat{\Sigma}}$ automatically descends to the quotient $M_\Sigma$ because $\widehat{\varphi}$ commutes with the involution $\Phi$. Thus any element of the BCFT mapping class group extends to a homeomorphism of the 3d bulk that preserves the Wilson line configuration (including its canonical framing), and under which the VTQFT partition function is therefore invariant. Another way to say it is that the Euclidean wormhole $W_{\widehat{\Sigma}}$ represents the identity operator on the conformal block Hilbert space $\mathcal{H}_{\rm Vir}(\widehat{\Sigma})$, which commutes with the entire mapping class group of the doubled surface (indeed its VTQFT partition function is the Liouville correlator on $\widehat{\Sigma}$ \cite{Collier:2023fwi}, which is a bona fide solution of the bootstrap equations). The quotient by the combined involution $(z,t)\sim (\Phi(z),1-t)$ folds this into a state, and the folding preserves invariance under the mapping classes that commute with $\Phi$. 

\paragraph{Why does this work?} Before proceeding to examine some examples, let us pause to describe conceptually why this construction leads to VTQFT partition functions that correctly reproduce Liouville BCFT observables. The chain of reasoning goes as follows:
\begin{itemize}
    \item The VTQFT partition function on $M_\Sigma$ computes a state in the conformal block Hilbert space $\mathcal{H}_{\rm Vir}(\widehat{\Sigma})$ of the doubled surface. Thus it is a linear combination of the correct kind of conformal blocks, related to the BCFT surface by the doubling trick as described in section \ref{subsec:conformal blocks and the double cover}.
    \item $M_\Sigma$ is amphichiral, so its VTQFT partition function is real. More precisely, the reflection $R$ preserves $M_\Sigma$ together with its canonically framed Wilson line network. The state therefore satisfies \eqref{eq:reality}, and its coefficients are thus real in a $\Phi$-compatible basis.
    \item As described above, the VTQFT partition function $\ket{Z_{\Sigma}}$ is automatically crossing symmetric. In any given channel the resulting correlator factorizes properly into BCFT data, and is invariant under the mapping class group of the BCFT surface.
\end{itemize}
The above considerations are sufficient to conclude that the VTQFT partition function on $M_\Sigma$ defines a consistent correlator of Liouville BCFT with \emph{some} conformal boundary conditions. It remains to show that these are the FZZT boundary conditions. Since the BCFT data are determined by the disk wavefunction through the sewing conditions as argued in section~\ref{ssec:wavefunction}, it suffices that the construction reproduces the FZZT disk wavefunction, which is what the Verlinde loop \eqref{eq:Verlinde loop 2} does. This is also why the imprint of the boundary condition is a Wilson loop along $\partial\Sigma$. FZZT boundary states are of Cardy type (in the sense that the disk wavefunctions are computed by the modular S-matrix), and in the TQFT construction of RCFT correlators, Cardy boundary conditions are likewise represented by ribbons along $\partial\Sigma$ in the connecting manifold \cite{Felder:1999mq}. In the rest of this section we work through some examples to demonstrate this more explicitly.

\paragraph{The case without boundaries.}
This construction also applies in the case that $\Sigma$ is a closed orientable Riemann surface without any conformal boundaries. In this case $\widehat{\Sigma} = \Sigma\sqcup \overline{\Sigma}$ is disconnected, while $\Phi$ simply exchanges the two copies. Thus $M_\Sigma$ is the two-boundary Maldacena-Maoz Euclidean wormhole $\Sigma\times[0,1]$, whose VTQFT partition function indeed computes the Liouville CFT correlation function on $\Sigma$ \cite{Collier:2023fwi}.

\begin{figure}[t]
\centering
\begin{subfigure}[t]{0.27\textwidth}
\centering
\begin{minipage}[c][3.4cm][c]{\linewidth}\centering
\begin{tikzpicture}[x=0.85cm, y=0.85cm, line cap=round, line join=round, >=stealth]
    \useasboundingbox (-2.0, -1.95) rectangle (2.05, 1.95);
    \filldraw[bcft surface] (0, 0) circle (1.3);
    \draw[very thick, ForestGreen] (0, 0) circle (1.3);
    \node[ForestGreen] at (1.55, 0.75) {$u$};
    \node[cross=3pt, very thick, WilsonRed] at (0, 0) {};
    \node[WilsonRed] at (0.3, 0.25) {$p$};
    \node[cross=3pt, very thick, WilsonRed] at (-1.3, 0) {};
    \node[WilsonRed] at (-1.55, -0.25) {$p_0$};
\end{tikzpicture}
\end{minipage}
\subcaption{BCFT surface $\Sigma$}
\label{fig:disk wormhole quotient:a}
\end{subfigure}\hfill%
$\xrightarrow[\text{wormhole}]{\text{double}}$\hfill%
\begin{subfigure}[t]{0.27\textwidth}
\centering
\begin{minipage}[c][3.4cm][c]{\linewidth}\centering
\begin{tikzpicture}
	\draw[fill=gray,opacity=.3] (-1,.5) to[out=0,in=180] (1,1.5) to[out=0,in=0,looseness=.7] (1,0.5) to[out=180,in=180] (1,-.5) to[out=0,in=0,looseness=.7] (1,-1.5) to[out=180,in=0] (-1,-.5) to[out=0,in=0,looseness=.7] (-1,.5);
	\draw[very thick] (1,1) [partial ellipse=90:-90:.2 and .5];  
	\draw[very thick, densely dashed] (1,1) [partial ellipse=90:270:.2 and .5];
	\draw[very thick] (1,-1) [partial ellipse=90:-90:.2 and .5];  
	\draw[very thick, densely dashed] (1,-1) [partial ellipse=90:270:.2 and .5]; 
	\draw[very thick] (-1,0) ellipse (.2 and .5);
	\draw[very thick] (1,1.5) to[out=180,in=0] (-1,.5); 
	\draw[very thick] (1,-1.5) to[out=180,in=0] (-1,-.5); 
	\draw[very thick] (1,.5) to[out=180,in=180] (1,-.5); 
	\begin{scope}[scale=.5]
		\draw[fill=white] (-1,.5) to[out=0,in=180] (1,1.5) to[out=0,in=0,looseness=.7] (1,0.5) to[out=180,in=180] (1,-.5) to[out=0,in=0,looseness=.7] (1,-1.5) to[out=180,in=0] (-1,-.5) to[out=180,in=180,looseness=.7] (-1,.5);
		\draw (1,1) [partial ellipse=90:-90:.2 and .5];  
		\draw[densely dashed] (1,1) [partial ellipse=90:270:.2 and .5];
		\draw (1,-1) [partial ellipse=90:-90:.2 and .5];  
		\draw[densely dashed] (1,-1) [partial ellipse=90:270:.2 and .5]; 
		\draw (-1,0) ellipse (.2 and .5);
		\draw (1,1.5) to[out=180,in=0] (-1,.5); 
		\draw (1,-1.5) to[out=180,in=0] (-1,-.5); 
		\draw (1,.5) to[out=180,in=180] (1,-.5);
        \draw[ForestGreen] (-0.8,0) to[out=-30,in=-90,looseness=.5] (0.7,0);
		\draw[ForestGreen,densely dashed] (0.7,0) to[out=90,in=60,looseness=.5] (-1.2,0);
	\end{scope} 
	\draw[very thick, WilsonRed] (-1,0) to (-.5,0);
    \draw[very thick] (-1,0) [partial ellipse=-90:90:.2 and .5];
	\draw[very thick, WilsonRed] (.5,.5) to (1,1);
	\draw[very thick, WilsonRed] (.5,-.5) to (1,-1);
    \draw (.5,.5) [partial ellipse=-90:90:.1 and .25];
    \draw (.5,-.5) [partial ellipse=-90:90:.1 and .25];
    \node[WilsonRed,font=\small] at (-1.4,0) {$p_0$};
	\node[WilsonRed,font=\small] at (1.4,1) {$p$};
    \node[WilsonRed,font=\small] at (1.4,-1) {$p$};
\end{tikzpicture}
\end{minipage}
\subcaption{wormhole $\widehat\Sigma\times[0,1]$}
\label{fig:disk wormhole quotient:b}
\end{subfigure}\hfill%
$\xrightarrow{\text{quotient}}$\hfill%
\begin{subfigure}[t]{0.27\textwidth}
\centering
\begin{minipage}[c][3.4cm][c]{\linewidth}\centering
\begin{tikzpicture}
    \draw[fill=gray,opacity=.3] (-1,.5) to[out=0,in=180] (1,1.5) to[out=0,in=0,looseness=.7] (1,0.5) to[out=180,in=180] (1,-.5) to[out=0,in=0,looseness=.7] (1,-1.5) to[out=180,in=0] (-1,-.5) to[out=0,in=0,looseness=.7] (-1,.5);
	\draw[very thick] (1,1) [partial ellipse=90:-90:.2 and .5];  
	\draw[very thick, densely dashed] (1,1) [partial ellipse=90:270:.2 and .5];
	\draw[very thick] (1,-1) [partial ellipse=90:-90:.2 and .5];  
	\draw[very thick, densely dashed] (1,-1) [partial ellipse=90:270:.2 and .5]; 
	\draw[very thick] (-1,0) ellipse (.2 and .5);
	\draw[very thick] (1,1.5) to[out=180,in=0] (-1,.5); 
	\draw[very thick] (1,-1.5) to[out=180,in=0] (-1,-.5); 
	\draw[very thick] (1,.5) to[out=180,in=180] (1,-.5); 

	\draw[very thick, WilsonRed] (0,0) to[out=-90,in=180] (1,-1);
	\draw[fill=gray,opacity=.5,draw=none] (0,0) ellipse (.5 and .2);
	\draw[very thick, ForestGreen, densely dashed] (0,0) [partial ellipse=0:180:.5 and .2];
	\draw[very thick, ForestGreen] (0,0) [partial ellipse=180:360:.5 and .2];

	\draw[very thick, WilsonRed] (1,1) to [out=180,in=90] (0,0);
	\filldraw[WilsonRed] (0,0) circle (1.2pt);
	\draw[very thick, WilsonRed] (-1,0) to (-.5,0);
	\draw[very thick] (-1,0) [partial ellipse=-90:90:.2 and .5];
	\filldraw[WilsonRed,font=\small] (-.5,0) circle (1.2pt);

	\node[ForestGreen] at ({.65*cos(-30)},{.35*sin(-30)}) {$u$};
	\node[WilsonRed,font=\small] at (-1.4,0) {$p_0$};
	\node[WilsonRed,font=\small] at (1.4,1) {$p$};
\end{tikzpicture}
\end{minipage}
\subcaption{$M_\Sigma$}
\label{fig:disk wormhole quotient:c}
\end{subfigure}
\caption{The construction of the three-manifold $M_\Sigma$ for the case of the disk with one bulk puncture, one boundary puncture and FZZT boundary conditions labeled by $u$. (\subref{fig:disk wormhole quotient:a}) The BCFT observable on the disk $\Sigma$. (\subref{fig:disk wormhole quotient:b}) The wormhole $\widehat{\Sigma}\times[0,1]$ with boundaries given by the doubled surface, which is topologically a three-punctured sphere. The operator insertions are lifted to Wilson lines carrying the appropriate Liouville momentum across the wormhole.  (\subref{fig:disk wormhole quotient:c}) After the quotient $(z,t)\sim(\Phi(z),1-t)$, the two boundaries of the wormhole are identified and the $t=\half$ slice is reduced to the (appropriately punctured) equatorial disk, which is the BCFT surface $\Sigma$ in the interior of the three-ball $M_\Sigma$. The boundary of the disk becomes an FZZT loop carrying the parameter $u$. The resulting Wilson line network in the interior is precisely the Verlinde lasso, whose VTQFT partition function computes the FZZT bulk-to-boundary two-point function \eqref{eq:FZZT bulk-bdry two-point}.}
\label{fig:disk wormhole quotient}
\end{figure}
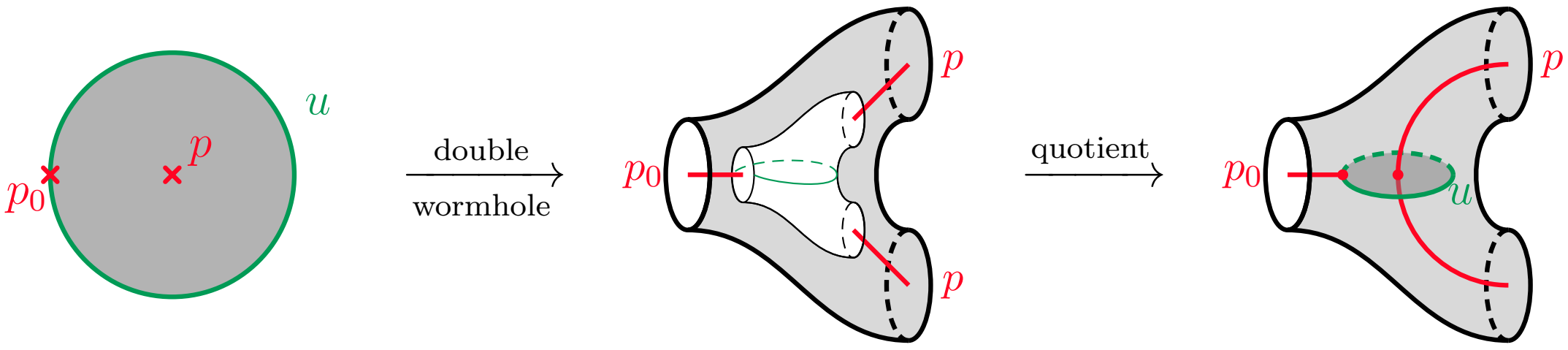

\paragraph{Example: disk observables.}
The heuristic rules described in the previous subsection that relate FZZT observables on the disk to VTQFT partition functions of simple Wilson line configurations in the interior of a three-ball immediately follow as a special case of this construction. In this case the doubled surface $\widehat{\Sigma}$ is a (punctured) sphere, with $\Phi$ the equatorial reflection. Bulk insertions lead to a pair of punctures on opposite sides of the equator, while boundary insertions lead to single punctures on the equator. In the wormhole-quotient procedure, $M_\Sigma$ is a three-ball with (i) bulk Wilson lines running from punctures in one hemisphere of the boundary $S^2$, through the equatorial BCFT disk to the paired puncture in the other hemisphere, threading the FZZT loop, and (ii) boundary Wilson lines running from punctures on the equator of the boundary $S^2$ meeting the FZZT loop in the interior at trivalent vertices. In figure \ref{fig:disk wormhole quotient} we illustrate this procedure in the case of the disk with one bulk insertion and one boundary insertion.

\paragraph{Example: annulus with one boundary puncture.}

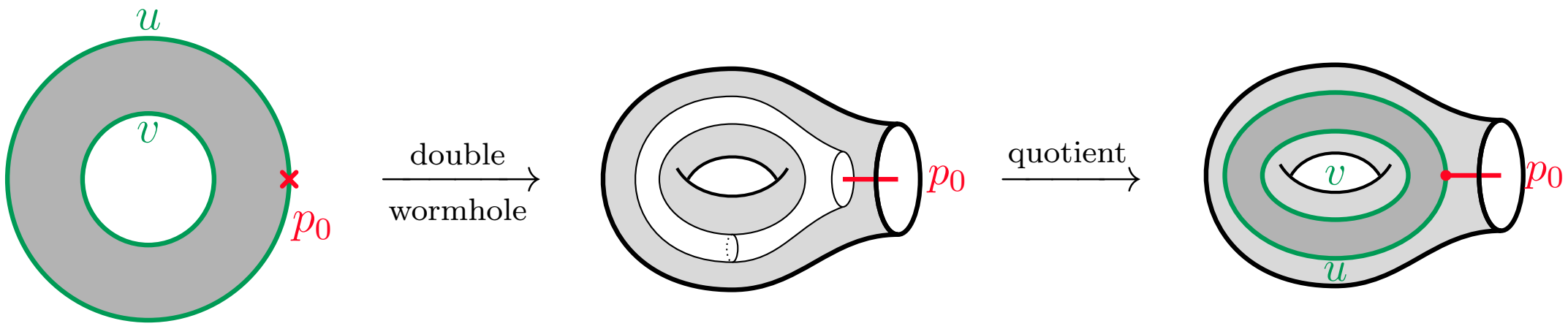
\begin{figure}[t]
\centering
\begin{subfigure}[t]{0.27\textwidth}
\centering
\begin{minipage}[c][3.4cm][c]{\linewidth}\centering
\begin{tikzpicture}[x=0.85cm, y=0.85cm, line cap=round, line join=round, >=stealth]
    \useasboundingbox (-2.0, -1.95) rectangle (2.05, 1.95);
    \filldraw[bcft surface] (0, 0) circle (1.5);
    \filldraw[bcft hole] (0, 0) circle (0.7);
    \draw[very thick, ForestGreen] (0, 0) circle (1.5);
    \draw[very thick, ForestGreen] (0, 0) circle (0.7);
    \node[ForestGreen] at (0, 1.7) {$u$};
    \node[ForestGreen] at (0, 0.5) {$v$};
    \node[cross=3pt, very thick, WilsonRed] at (1.5, 0) {};
    \node[WilsonRed] at (1.75, -0.5) {$p_0$};
\end{tikzpicture}
\end{minipage}
\subcaption{BCFT surface $\Sigma$}
\label{fig:annulus wormhole quotient:a}
\end{subfigure}\hfill%
$\xrightarrow[\text{wormhole}]{\text{double}}$\hfill%
\begin{subfigure}[t]{0.27\textwidth}
\centering
\begin{minipage}[c][3.4cm][c]{\linewidth}\centering
\begin{tikzpicture}
	\draw[fill=gray, opacity=.3,draw=none] (1.5,0.5) to[out=180,in=0] (0,1) to[out=180,in=180,looseness=2] (0,-1) to[out=0,in=180] (1.5,-.5) to[out=180,in=180,looseness=.7] (1.5,0.5);
	\draw[fill=white,draw=none] (-0.4,0) to[out=60,in=120] (0.4,0) to[out=225,in=-45] (-0.4,0);
	\draw[very thick] (1.5,0) ellipse (.2 and .5);
	\draw[very thick] (1.5,.5) to[out=180, in=0] (0,1) to[out=180,in=180,looseness=2] (0,-1) to[out=0,in=180] (1.5,-.5);
	\draw[thick,bend right=60] (-.5,.1) to (.5,.1);
	\draw[thick, bend left=60] (-.4,0) to (.4,0);

	\fill[white,even odd rule]
  	(1.1,0) to[out=90,in=0,looseness=.7] (1,.25) to[out=160,in=0] (0,.75) to[out=180,in=180,looseness=2] (0,-.75) to[out=0,in=200] (1,-.25) to[out=0,in=-90,looseness=.7] (1.1,0) -- cycle
  	(.66,0) to[out=90,in=0] (0,.5) to[out=180,in=90] (-.66,0) to[out=-90,in=180] (0,-.5) to[out=0,in=-90] (.66,0) -- cycle;
	\draw (1,0) ellipse (.1 and .25);
	\draw (1,.25) to[out=160,in=0] (0,0.75) to[out=180,in=180,looseness=2] (0,-.75) to[out=0,in=200] (1,-.25);
	\draw (0,0) ellipse (0.66 and 0.5);
	\draw[very thick, WilsonRed] (1,0) to (1.5,0);
	\draw[very thick] (1.5,0) [partial ellipse=90:270:.2 and .5];
	\node[font=\small, WilsonRed] at (1.95,0) {$p_0$};
	\draw (0,-.625) [partial ellipse=-90:90:.05 and .125];
	\draw[densely dotted] (0,-.625) [partial ellipse=90:270:.05 and .125];
\end{tikzpicture}
\end{minipage}
\subcaption{wormhole $\widehat{\Sigma}\times [0,1]$}
\label{fig:annulus wormhole quotient:b}
\end{subfigure}\hfill%
$\xrightarrow{\text{quotient}}$\hfill%
\begin{subfigure}[t]{0.27\textwidth}
\centering
\begin{minipage}[c][3.4cm][c]{\linewidth}\centering
\begin{tikzpicture}
	\draw[fill=gray, opacity=.3,draw=none] (1.5,0.5) to[out=180,in=0] (0,1) to[out=180,in=180,looseness=2] (0,-1) to[out=0,in=180] (1.5,-.5) to[out=180,in=180,looseness=.7] (1.5,0.5);
	\fill[black!30, even odd rule] (0,0) ellipse (1 and .75) (0,0) ellipse (.66 and .4);
	\draw[fill=white,draw=none] (-0.4,0) to[out=60,in=120] (0.4,0) to[out=225,in=-45] (-0.4,0);
	\draw[very thick] (1.5,0) ellipse (.2 and .5);
	\draw[very thick] (1.5,.5) to[out=180, in=0] (0,1) to[out=180,in=180,looseness=2] (0,-1) to[out=0,in=180] (1.5,-.5);
	\draw[thick,bend right=60] (-.5,.1) to (.5,.1);
	\draw[thick, bend left=60] (-.4,0) to (.4,0);
	\draw[very thick, WilsonRed] (1,0) to (1.5,0);
	\draw[very thick, ForestGreen] (0,0) ellipse (1 and .75);
	\draw[very thick, ForestGreen] (0,0) ellipse (.66 and .4);
	\draw[very thick] (1.5,0) [partial ellipse=90:270:.2 and .5];
	\node[font=\small, WilsonRed] at (1.9,0) {$p_0$};
	\filldraw[WilsonRed] (1,0) circle (1.2pt);
	\node[font=\small,ForestGreen] at (0,0) {$v$};
	\node[font=\small,ForestGreen] at (0,-.87) {$u$};
\end{tikzpicture}
\end{minipage}
\subcaption{$M_\Sigma$}
\label{fig:annulus wormhole quotient:c}
\end{subfigure}
\caption{The construction of the three-manifold $M_\Sigma$ for the case of the annulus with FZZT$(u)$ and FZZT$(v)$ boundary conditions and one boundary insertion of Liouville momentum $p_0$ on the FZZT$(u)$ boundary. (\subref{fig:annulus wormhole quotient:a}) The BCFT annulus with FZZT boundary conditions and a boundary insertion. (\subref{fig:annulus wormhole quotient:b}) The Euclidean wormhole $\widehat{\Sigma}\times[0,1]$ with boundaries given by the once-punctured torus, which is the doubling of the BCFT surface $\Sigma$. The outer torus $\widehat{\Sigma}\times\{1\}$ is drawn as a solid donut, while the inner torus $\widehat{\Sigma}\times\{0\}$ is the inner boundary drilled out in the interior. The boundary insertion lifts to a single vertical Wilson line running radially from the inner to outer torus. (\subref{fig:annulus wormhole quotient:c}) After the quotient by $(z,t)\sim(\Phi(z),1-t)$ the two boundary tori are identified as a single boundary, and the $t=\half$ slice becomes the BCFT annulus $\Sigma$ embedded in the interior of the solid torus. The two FZZT boundaries become Wilson loops carrying momenta $u$ and $v$ along the boundaries of the annulus, and the Wilson line associated to the boundary puncture terminates at a trivalent vertex on the $u$ FZZT loop.}
\label{fig:annulus wormhole quotient}
\end{figure}

A slightly more non-trivial example that illustrates this procedure is furnished by the case of the annulus with one boundary insertion. The BCFT partition function computes a state in the Hilbert space of the doubled surface (the once-punctured torus) that we computed in \eqref{eq:Lcrossing annulus one-point 1}. In figure \ref{fig:annulus wormhole quotient} we show the procedure that generates the corresponding state in VTQFT. Here we show that this state straightforwardly reproduces the correlator as computed from the boundary bootstrap.

The boundary channel is straightforward. We have the following decomposition in terms of torus one-point blocks:
\begin{align}
    \ket{Z_\Sigma} &= 
    \vcenter{\hbox{
        \begin{tikzpicture}
	\draw[fill=white,draw=none] (-0.4,0) to[out=60,in=120] (0.4,0) to[out=225,in=-45] (-0.4,0);
	\draw[very thick] (1.5,.5) to[out=180, in=0] (0,1) to[out=180,in=180,looseness=2] (0,-1) to[out=0,in=180] (1.5,-.5);
	\draw[thick,bend right=60] (-.5,.1) to (.5,.1);
	\draw[thick, bend left=60] (-.4,0) to (.4,0);
	\draw[very thick, WilsonRed] (1,.0) to (1.5,0);
	\draw[very thick, ForestGreen] (0,.0) ellipse (1 and .75);
	\draw[very thick, ForestGreen] (0,.0) ellipse (.66 and .4);
	\node[font=\small, WilsonRed] at (1.95,0) {$p_0$};
	\filldraw[WilsonRed,font=\small] (1,.0) circle (1.2pt);
	\node[font=\small,ForestGreen] at (0,0) {$v$};
	\node[font=\small,ForestGreen] at (0,-.87) {$u$};
    \draw[very thick] (1.5,0) ellipse (.2 and .5);
\end{tikzpicture}
    }} \nonumber\\
    &= \int \frac{\d p}{2i}\, \rho(p) \mathsf{C}_{uvp} \vcenter
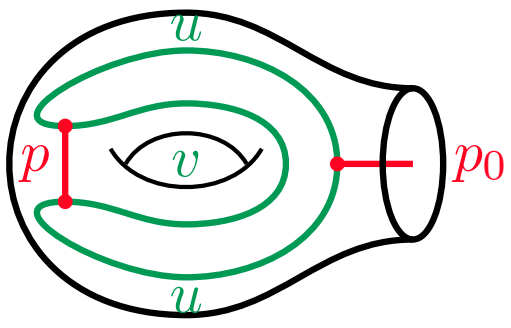
{\hbox{
        \begin{tikzpicture}
	\draw[fill=white,draw=none] (-0.4,0) to[out=60,in=120] (0.4,0) to[out=225,in=-45] (-0.4,0);
	\draw[very thick] (1.5,.5) to[out=180, in=0] (0,1) to[out=180,in=180,looseness=2] (0,-1) to[out=0,in=180] (1.5,-.5);
	\draw[thick,bend right=60] (-.5,.1) to (.5,.1);
	\draw[thick, bend left=60] (-.4,0) to (.4,0);
	\draw[very thick, WilsonRed] (1,.0) to (1.5,0);
	\node[font=\small, WilsonRed] at (1.95,0) {$p_0$};
	\node[font=\small,ForestGreen] at (0,0) {$v$};
	\node[font=\small,ForestGreen] at (0,-.9) {$u$};
	\node[font=\small,ForestGreen] at (0,.9){$u$};
	\node[font=\small,WilsonRed] at (-1,0) {$p$};
	\draw[very thick, WilsonRed] (-.8,-.25) to (-.8,.25);
	\draw[very thick, ForestGreen] (-.8,.25) to[out=180,in=180,looseness=1.5] (0,.75) to[out=0,in=90] (1,0);
	\draw[very thick, ForestGreen] (-.8,-.25) to[out=180,in=180,looseness=1.5] (0,-.75) to[out=0,in=-90] (1,0);
	\draw[very thick, ForestGreen] (-.8,.25) to[out=0,in=180] (0,.4) to[out=0,in=90] (.66,0) to[out=-90,in=0] (0,-.4) to[out=180,in=0] (-.8,-.25);
	\filldraw[WilsonRed,font=\small] (-.8,-.25) circle (1.2pt);
	\filldraw[WilsonRed,font=\small] (-.8,.25) circle (1.2pt);
	\filldraw[WilsonRed,font=\small] (1,.0) circle (1.2pt);
    \draw[very thick] (1.5,0) ellipse (.2 and .5);
\end{tikzpicture}
    }} \nonumber\\
    &= \int \frac{\d p}{2i} \, \mu_{uv}(p) C^{uuv}(p,p,p_0) 
    \vcenter
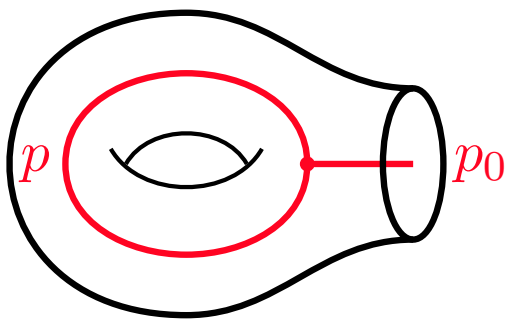
{\hbox{
        \begin{tikzpicture}
	\draw[fill=white,draw=none] (-0.4,0) to[out=60,in=120] (0.4,0) to[out=225,in=-45] (-0.4,0);
	\draw[very thick] (1.5,.5) to[out=180, in=0] (0,1) to[out=180,in=180,looseness=2] (0,-1) to[out=0,in=180] (1.5,-.5);
	\draw[thick,bend right=60] (-.5,.1) to (.5,.1);
	\draw[thick, bend left=60] (-.4,0) to (.4,0);
	\draw[very thick, WilsonRed] (.8,.0) to (1.5,0);
	\node[font=\small, WilsonRed] at (1.95,0) {$p_0$};
	\node[font=\small,WilsonRed] at (-1,0) {$p$};
	\draw[very thick, WilsonRed] (.8,0) to[out=90,in=0] (0,.6) to[out=180,in=90] (-.8,0) to[out=-90,in=180] (0,-.6) to[out=0,in=-90] (.8,0);
	\filldraw[WilsonRed,font=\small] (.8,.0) circle (1.2pt);
    \draw[very thick] (1.5,0) ellipse (.2 and .5);
\end{tikzpicture}
    }}\,.\label{eq:VTQFT annulus one-point boundary channel}
\end{align}
We first inserted a fictitious identity line between the $u$ and $v$ FZZT lines, did a fusion move, then recognized the remaining Wilson triangle as the boundary three-point function. This agrees with the result that was bootstrapped in \eqref{eq:Lcrossing annulus one-point 1}. 

To compute the correlator in the bulk channel, we instead expand $\ket{Z_\Sigma}$ in a dual basis of torus one-point blocks, which are related to the blocks on the right-hand side of \eqref{eq:VTQFT annulus one-point boundary channel} by a modular S-transformation:
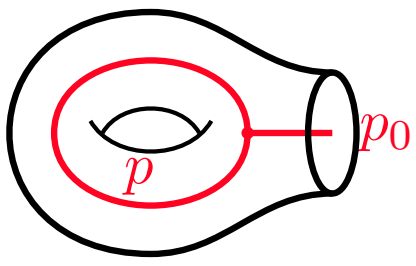
\begin{equation}\label{eq:torus 1pt modular S transformation}
    \vcenter{\hbox{
        \begin{tikzpicture}[scale=.8]
	\draw[fill=white,draw=none] (-0.4,0) to[out=60,in=120] (0.4,0) to[out=225,in=-45] (-0.4,0);
	\draw[very thick] (1.5,.5) to[out=180, in=0] (0,1) to[out=180,in=180,looseness=2] (0,-1) to[out=0,in=180] (1.5,-.5);
	\draw[thick,bend right=60] (-.5,.1) to (.5,.1);
	\draw[thick, bend left=60] (-.4,0) to (.4,0);
	\draw[very thick, WilsonRed] (.8,.0) to (1.5,0);
	\draw[very thick, WilsonRed] (.8,0) to[out=90,in=0] (0,.6) to[out=180,in=90] (-.8,0) to[out=-90,in=180] (0,-.6) to[out=0,in=-90] (.8,0);
	\filldraw[WilsonRed] (.8,.0) circle (1.2pt);
	\node[font=\small, WilsonRed] at (1.95,0) {$p_0$};
	\node[font=\small,WilsonRed] at (-.1,-.36) {$p$};
    \draw[very thick] (1.5,0) ellipse (.2 and .5);
        \end{tikzpicture}
    }}
    = \int\frac{\d p'}{2i}\,\mathbb{S}_{pp'}[p_0]
    \vcenter
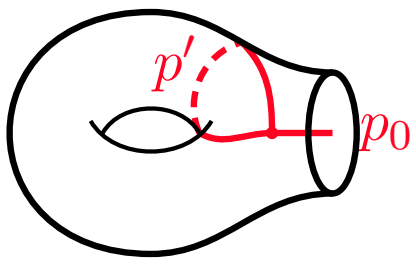
{\hbox{
         \begin{tikzpicture}[scale=.8]
	\draw[very thick, WilsonRed, densely dashed] (.4,0) to[out=40,in=240,bend left=50] (.75,.75);
	\draw[very thick, WilsonRed] (1,0) to[out=180,in=-30] (.4,0);
	\draw[very thick, WilsonRed] (.75,.75) to[out=-45,in=90] (1,0);
	\draw[very thick] (1.5,.5) to[out=180, in=0] (0,1) to[out=180,in=180,looseness=2] (0,-1) to[out=0,in=180] (1.5,-.5);
	\draw[thick,bend right=60] (-.5,.1) to (.5,.1);
	\draw[thick, bend left=60] (-.4,0) to (.4,0);
	\draw[very thick, WilsonRed] (1,.0) to (1.5,0);
	\node[font=\small, WilsonRed] at (1.95,0) {$p_0$};
	\filldraw[WilsonRed] (1,.0) circle (1.2pt);
	\node[font=\small, WilsonRed] at (.2,.575) {$p'$};
    \draw[very thick] (1.5,0) ellipse (.2 and .5);
        \end{tikzpicture}
    }}\,.
\end{equation}
In this presentation the $p'$ Wilson line wraps the cycle that is contractible in $M_\Sigma$. We can equivalently think of the Wilson line network as wrapping the non-contractible cycle of the \emph{complementary} solid torus $M'_\Sigma$ in $S^3$. In the special case of $p=p_0=\id$, we learn that we can think of the empty solid torus as being prepared by the complementary solid torus with the loop $\int \frac{\d p'}{2i}\, \rho(p')$ times the Wilson line with parameter $p'$ wrapping its core. 
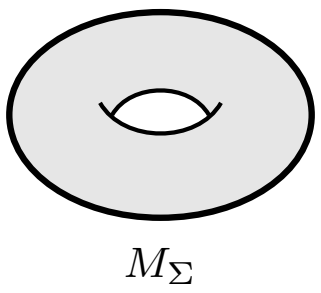
\begin{equation}\label{eq:solid torus vacuum}
    \vcenter{\hbox{
        \begin{tikzpicture}[scale=.8]
            \fill[gray!20] (0,0) ellipse (1.25 and .85);
            \fill[white] (-0.4,0) to[out=60,in=120] (0.4,0) to[out=225,in=-45] (-0.4,0);
            \draw[very thick] (0,0) ellipse (1.25 and .85);
            \draw[thick,bend right=60] (-.5,.1) to (.5,.1);
            \draw[thick, bend left=60] (-.4,0) to (.4,0);
            \node[font=\scriptsize] at (0,-1.25) {$M_\Sigma$};
        \end{tikzpicture}
    }}
    = \int\frac{\d p'}{2i}\,\rho(p')\,
    \vcenter
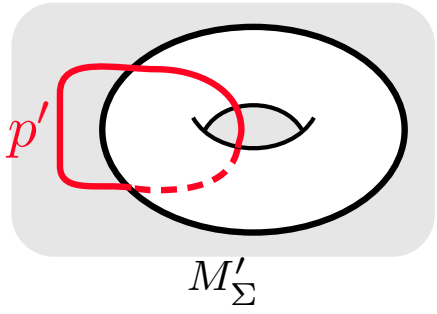
{\hbox{
        \begin{tikzpicture}[scale=.8]
            \fill[gray!20, rounded corners=8pt] (-2.0,-1.05) rectangle (1.5,1.05);
            \fill[white] (0,0) ellipse (1.25 and .85);
            \fill[gray!20] (-0.4,0) to[out=60,in=120] (0.4,0) to[out=225,in=-45] (-0.4,0);
            \draw[very thick, WilsonRed, densely dashed] (-.13,-.15) to[out=-100,in=0] (-.8,-.5) to[out=180,in=-10] (-1.01,-.48);
            \draw[very thick] (0,0) ellipse (1.25 and .85);
            \draw[thick,bend right=60] (-.5,.1) to (.5,.1);
            \draw[thick, bend left=60] (-.4,0) to (.4,0);
            \draw[very thick, WilsonRed] (-.13,-.15) to[out=80,in=-90] (-.1,0) to[out=90,in=0] (-.8,.5) to[out=180,in=90] (-1.6,.3) -- (-1.6,-.3) to[out=-90,in=170] (-1.01,-.48);
            \node[font=\small, WilsonRed] at (-1.85,0) {$p'$};
            \node[font=\scriptsize] at (-.25,-1.25) {$M'_\Sigma$};
        \end{tikzpicture}
    }}\,.
\end{equation}
We call this loop an $\Omega$ loop; it essentially projects onto the identity line. 
Here the gray region is meant to represent the bulk of the three-manifold. Similarly, the solid torus with a Wilson line network wrapping its core can be represented in terms of the complementary solid torus with an $\Omega$ loop wrapping its core, and the original Wilson line network linking the $\Omega$ loop. In the case of a single Wilson line, we have
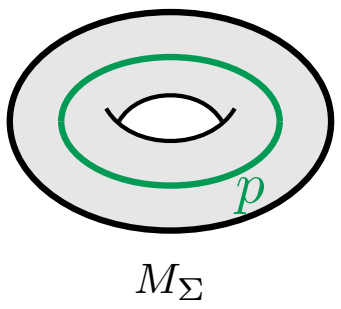
\begin{equation}\label{eq:solid torus Wilson loop}
    \vcenter{\hbox{
        \begin{tikzpicture}[scale=.85]
            \fill[gray!20] (0,0) ellipse (1.25 and .85);
            \fill[white] (-0.4,0) to[out=60,in=120] (0.4,0) to[out=225,in=-45] (-0.4,0);
            \draw[very thick] (0,0) ellipse (1.25 and .85);
            \draw[thick,bend right=60] (-.5,.1) to (.5,.1);
            \draw[thick, bend left=60] (-.4,0) to (.4,0);
            \draw[very thick, ForestGreen] (0,0) [partial ellipse=0:180:.85 and .5];
            \draw[very thick, ForestGreen] (0,0) [partial ellipse=180:360:.85 and .5];
            \node[font=\small, ForestGreen] at (.62,-.58) {$p$};
            \node[font=\scriptsize] at (0,-1.25) {$M_\Sigma$};
        \end{tikzpicture}
    }}
    = \int\!\!\frac{\d p'}{2i}\,\rho(p')
    \vcenter
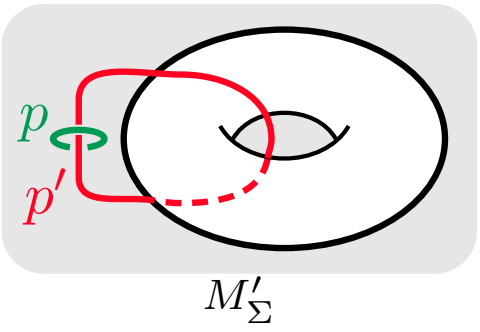
{\hbox{
        \begin{tikzpicture}[scale=.85]
            \fill[gray!20, rounded corners=8pt] (-2.2,-1.05) rectangle (1.5,1.05);
            \fill[white] (0,0) ellipse (1.25 and .85);
            \fill[gray!20] (-0.4,0) to[out=60,in=120] (0.4,0) to[out=225,in=-45] (-0.4,0);
            \draw[very thick, WilsonRed, densely dashed] (-.13,-.15) to[out=-100,in=0] (-.8,-.5) to[out=180,in=-10] (-1.01,-.48);
            \draw[very thick] (0,0) ellipse (1.25 and .85);
            \draw[thick,bend right=60] (-.5,.1) to (.5,.1);
            \draw[thick, bend left=60] (-.4,0) to (.4,0);
            \draw[very thick, WilsonRed] (-.13,-.15) to[out=80,in=-90] (-.1,0) to[out=90,in=0] (-.8,.5) to[out=180,in=90] (-1.6,.3) -- (-1.6,.11);
            \draw[very thick, WilsonRed] (-1.6,.03) -- (-1.6,-.3) to[out=-90,in=170] (-1.01,-.48);
            \draw[very thick, ForestGreen] (-1.6,0) [partial ellipse=-70:250:.2 and .07];
            \node[font=\small, WilsonRed] at (-1.85,-.45) {$p'$};
            \node[font=\small, ForestGreen] at (-1.95,.12) {$p$};
            \node[font=\scriptsize] at (-.35,-1.25) {$M'_\Sigma$};
        \end{tikzpicture}
    }}
    = \int\!\!\frac{\d p'}{2i}\,\mathbb{S}_{pp'}[\id]
    \vcenter
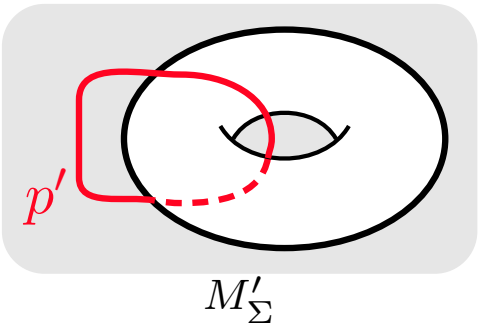
{\hbox{
        \begin{tikzpicture}[scale=.85]
            \fill[gray!20, rounded corners=8pt] (-2.2,-1.05) rectangle (1.5,1.05);
            \fill[white] (0,0) ellipse (1.25 and .85);
            \fill[gray!20] (-0.4,0) to[out=60,in=120] (0.4,0) to[out=225,in=-45] (-0.4,0);
            \draw[very thick, WilsonRed, densely dashed] (-.13,-.15) to[out=-100,in=0] (-.8,-.5) to[out=180,in=-10] (-1.01,-.48);
            \draw[very thick] (0,0) ellipse (1.25 and .85);
            \draw[thick,bend right=60] (-.5,.1) to (.5,.1);
            \draw[thick, bend left=60] (-.4,0) to (.4,0);
            \draw[very thick, WilsonRed] (-.13,-.15) to[out=80,in=-90] (-.1,0) to[out=90,in=0] (-.8,.5) to[out=180,in=90] (-1.6,.3) -- (-1.6,-.3) to[out=-90,in=170] (-1.01,-.48);
            \node[font=\small, WilsonRed] at (-1.85,-.45) {$p'$};
            \node[font=\scriptsize] at (-.35,-1.25) {$M'_\Sigma$};
        \end{tikzpicture}
    }}\,.
\end{equation}
In the second diagram the $p$ Wilson line now links the $\Omega$ loop in the complementary solid torus. Using the Verlinde loop rule \eqref{eq:Verlinde loop 2} reduces the block to the torus block in the dual channel that appears on the right-hand side of \eqref{eq:solid torus vacuum}. This is just the usual modular S-transformation relating torus characters in dual channels.

The bulk-channel expansion of the Wilson line network that prepares the annulus boundary one-point function shown in \eqref{eq:VTQFT annulus one-point boundary channel} proceeds in much the same way. As above we replace the solid torus with an $\Omega$ loop winding around the core of the complementary solid torus, with the FZZT loops linking the $\Omega$ loop. The resulting configuration can be simplified using the Verlinde loop \eqref{eq:Verlinde loop 2} and Verlinde lasso \eqref{eq:Verlinde lasso 1} rules, and we have 
\begin{align}
    \ket{Z_\Sigma} &= \int\frac{\d p}{2i}\,\rho(p)
    \vcenter
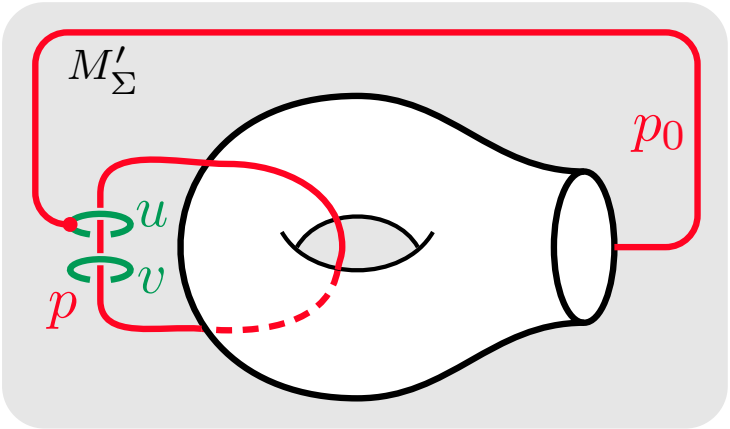
{\hbox{
        \begin{tikzpicture}
            \fill[gray!20, rounded corners=8pt] (-2.35,-1.2) rectangle (2.45,1.62);
            \fill[white] (1.5,.5) to[out=180,in=0] (0,1) to[out=180,in=180,looseness=2] (0,-1) to[out=0,in=180] (1.5,-.5) arc[start angle=-90,end angle=90,x radius=.2,y radius=.5] -- cycle;
            \fill[gray!20] (-0.4,0) to[out=60,in=120] (0.4,0) to[out=225,in=-45] (-0.4,0);
            \draw[very thick, WilsonRed, densely dashed] (-.13,-.15) to[out=-100,in=0] (-.85,-.55) to[out=180,in=-5] (-1.03,-.54);
            \draw[very thick] (1.5,.5) to[out=180, in=0] (0,1) to[out=180,in=180,looseness=2] (0,-1) to[out=0,in=180] (1.5,-.5);
            \draw[thick,bend right=60] (-.5,.1) to (.5,.1);
            \draw[thick, bend left=60] (-.4,0) to (.4,0);
            \draw[very thick] (1.5,0) ellipse (.2 and .5);
            \node[font=\scriptsize] at (-1.68,1.17) {$M'_\Sigma$};
            \node[font=\small, WilsonRed] at (-1.95,-.42) {$p$};
            \node[font=\small, WilsonRed] at (2.0,.75) {$p_0$};
            \draw[very thick, WilsonRed] (-.13,-.15) to[out=80,in=-90] (-.1,0) to[out=90,in=0] (-.85,.55) to[out=180,in=90] (-1.7,.35) -- (-1.7,.26);
            \draw[very thick, WilsonRed] (-1.7,.18) -- (-1.7,-.04);
            \draw[very thick, WilsonRed] (-1.7,-.12) -- (-1.7,-.35) to[out=-90,in=175] (-1.03,-.54);
            \draw[very thick, ForestGreen] (-1.7,.15) [partial ellipse=-70:250:.2 and .07];
            \draw[very thick, ForestGreen] (-1.7,-.15) [partial ellipse=-70:250:.2 and .07];
            \draw[very thick, WilsonRed, rounded corners=6pt] (-1.9,.15) -- (-2.13,.15) -- (-2.13,1.42) -- (2.25,1.42) -- (2.25,0) -- (1.7,0);
            \filldraw[WilsonRed] (-1.9,.15) circle (1.2pt);
            \node[font=\small, ForestGreen] at (-1.36,.22) {$u$};
            \node[font=\small, ForestGreen] at (-1.36,-.22) {$v$};
        \end{tikzpicture}
    }}\nonumber\\
    &= \int\frac{\d p}{2i}\,\rho(p)\,\frac{\mathbb{S}_{vp}[\id]}{\rho(p)}\frac{\mathbb{S}_{up}[p_0]}{\rho(p)}
    \vcenter
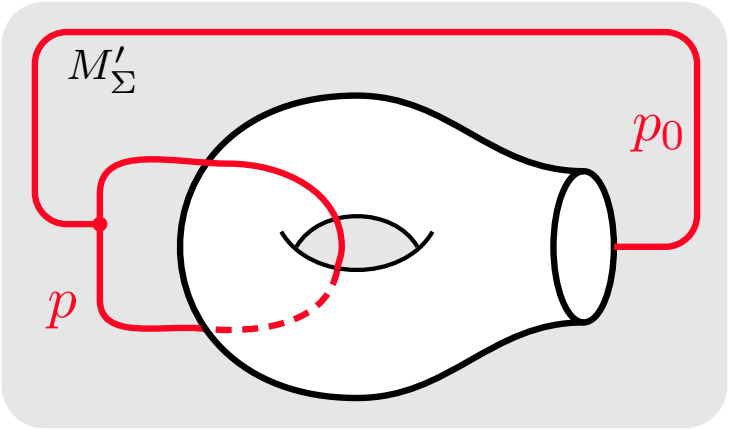
{\hbox{
        \begin{tikzpicture}
            \fill[gray!20, rounded corners=8pt] (-2.35,-1.2) rectangle (2.45,1.62);
            \fill[white] (1.5,.5) to[out=180,in=0] (0,1) to[out=180,in=180,looseness=2] (0,-1) to[out=0,in=180] (1.5,-.5) arc[start angle=-90,end angle=90,x radius=.2,y radius=.5] -- cycle;
            \fill[gray!20] (-0.4,0) to[out=60,in=120] (0.4,0) to[out=225,in=-45] (-0.4,0);
            \draw[very thick, WilsonRed, densely dashed] (-.13,-.15) to[out=-100,in=0] (-.85,-.55) to[out=180,in=-5] (-1.03,-.54);
            \draw[very thick] (1.5,.5) to[out=180, in=0] (0,1) to[out=180,in=180,looseness=2] (0,-1) to[out=0,in=180] (1.5,-.5);
            \draw[thick,bend right=60] (-.5,.1) to (.5,.1);
            \draw[thick, bend left=60] (-.4,0) to (.4,0);
            \draw[very thick] (1.5,0) ellipse (.2 and .5);
            \node[font=\scriptsize] at (-1.68,1.17) {$M'_\Sigma$};
            \node[font=\small, WilsonRed] at (-1.95,-.42) {$p$};
            \node[font=\small, WilsonRed] at (2.0,.75) {$p_0$};
            \draw[very thick, WilsonRed] (-.13,-.15) to[out=80,in=-90] (-.1,0) to[out=90,in=0] (-.85,.55) to[out=180,in=90] (-1.7,.35) -- (-1.7,-.35) to[out=-90,in=175] (-1.03,-.54);
            \draw[very thick, WilsonRed, rounded corners=6pt] (-1.7,.15) -- (-2.13,.15) -- (-2.13,1.42) -- (2.25,1.42) -- (2.25,0) -- (1.7,0);
            \filldraw[WilsonRed] (-1.7,.15) circle (1.2pt);
        \end{tikzpicture}
    }}\nonumber\\
    &= \int \frac{\d p}{2i}\, \rho(p) \psi_v(p)B^u(p;p_0)\;\vartheta_{p_0}^{\frac14}
    \vcenter
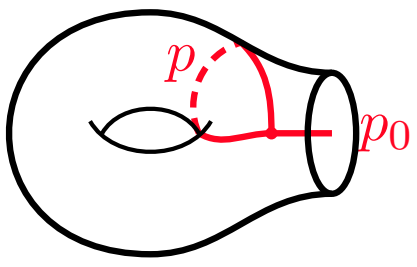
{\hbox{
        \begin{tikzpicture}[scale=.8]
	\draw[very thick, WilsonRed, densely dashed] (.4,0) to[out=40,in=240,bend left=50] (.75,.75);
	\draw[very thick, WilsonRed] (1,0) to[out=180,in=-30] (.4,0);
	\draw[very thick, WilsonRed] (.75,.75) to[out=-45,in=90] (1,0);
	\draw[very thick] (1.5,.5) to[out=180, in=0] (0,1) to[out=180,in=180,looseness=2] (0,-1) to[out=0,in=180] (1.5,-.5);
	\draw[thick,bend right=60] (-.5,.1) to (.5,.1);
	\draw[thick, bend left=60] (-.4,0) to (.4,0);
	\draw[very thick, WilsonRed] (1,.0) to (1.5,0);
	\node[font=\small, WilsonRed] at (1.95,0) {$p_0$};
	\filldraw[WilsonRed] (1,.0) circle (1.2pt);
	\node[font=\small, WilsonRed] at (.25,.575) {$p$};
    \draw[very thick] (1.5,0) ellipse (.2 and .5);
        \end{tikzpicture}
    }}\,.
    \label{eq:VTQFT annulus one-point bulk channel}
\end{align}
In the last line we moved the simplified Wilson line network back to the original doubled surface, which gives the dual-channel block on the right-hand side of \eqref{eq:torus 1pt modular S transformation}. Rewriting the crossing kernels in terms of the BCFT data, we find a result that agrees with the bulk-channel decomposition that was bootstrapped in \eqref{eq:Lcrossing annulus one-point 1}. Crossing symmetry in the sense of \eqref{eq:Lcrossing annulus one-point 1} is automatic in this construction since \eqref{eq:VTQFT annulus one-point boundary channel} and \eqref{eq:VTQFT annulus one-point bulk channel} evaluate the same underlying state by applying different sequences of local TQFT moves on the Wilson line network. That these expansions agree is guaranteed by the Moore--Seiberg relations obeyed by the crossing kernels.

\paragraph{Example: annulus with one bulk puncture.}
Another instructive example is furnished by the case that the BCFT surface is an annulus with FZZT$(u)$ and FZZT$(v)$ boundary conditions carrying a bulk puncture. In this case the doubled surface is a torus with two punctures, and the double-wormhole-quotient procedure described above leads to the following state in the Hilbert space of the doubled surface that computes the BCFT correlation function:
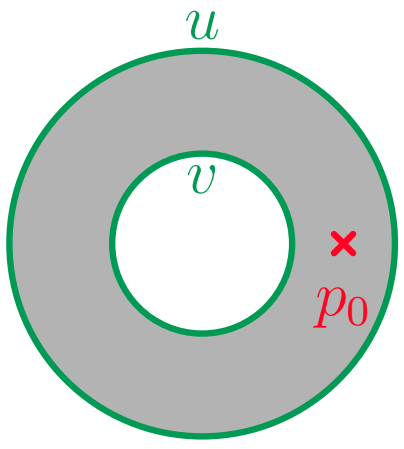
\begin{equation}\label{eq:VTQFT annulus bulk one-point}
    \vcenter{\hbox{
    \begin{tikzpicture}[x=0.85cm, y=0.85cm, line cap=round, line join=round, >=stealth]
    \useasboundingbox (-2.0, -1.95) rectangle (2.05, 1.95);
    \filldraw[bcft surface] (0, 0) circle (1.5);
    \filldraw[bcft hole] (0, 0) circle (0.7);
    \draw[very thick, ForestGreen] (0, 0) circle (1.5);
    \draw[very thick, ForestGreen] (0, 0) circle (0.7);
    \node[ForestGreen] at (0, 1.7) {$u$};
    \node[ForestGreen] at (0, 0.5) {$v$};
    \node[cross=3pt, very thick, WilsonRed] at (1.1, 0) {};
    \node[WilsonRed] at (1.1, -0.5) {$p_0$};
    \end{tikzpicture}
    }}
    \longleftrightarrow\quad
    \vcenter
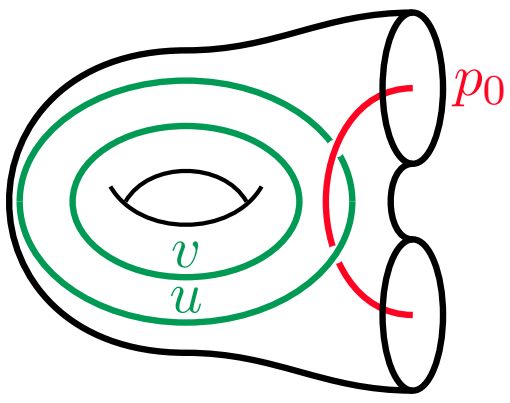
{\hbox{
        \begin{tikzpicture}
        	\draw[very thick] (1.5,.5+.75) to[out=180, in=0] (0,1) to[out=180,in=180,looseness=2] (0,-1) to[out=0,in=180] (1.5,-.5-.75);
        	\draw[very thick] (1.5,.75-.5) to [out=180,in=180] (1.5,-.75+.5);
        	\draw[thick,bend right=60] (-.5,.1) to (.5,.1);
        	\draw[thick, bend left=60] (-.4,0) to (.4,0);
        	\draw[very thick, ForestGreen] (0,0)  [partial ellipse=0:180:1.1 and .8];
        	\draw[draw=none,fill=white] ({1.1*cos(26)},{.8*sin(26)}) circle (.06);
        	\draw[very thick, ForestGreen] (0,0) ellipse (.75 and .5);
        	\draw[very thick,WilsonRed] (1.5,.75) to[out=180,in=90] (.925,0) to[out=-90,in= 180] (1.5,-.75);
        	\draw[draw=none,fill=white] ({1.1*cos(-26)},{.8*sin(-26)}) circle (.06);
        	\draw[very thick, ForestGreen] (0,0)  [partial ellipse=180:360:1.1 and .8];
        	\node[font=\small,ForestGreen] at (0,-.65) {$u$};
        	\node[font=\small,ForestGreen] at (0,-.35) {$v$};
        	\node[font=\small,WilsonRed] at (1.95,.75) {$p_0$};
            \draw[very thick] (1.5,.75) ellipse (.2 and .5);
	       \draw[very thick] (1.5,-.75) ellipse (.2 and .5);
        \end{tikzpicture}
    }}\,.
\end{equation}
We can compute the decomposition of the resulting state into conformal blocks on the doubled surface using standard VTQFT diagrammatic rules
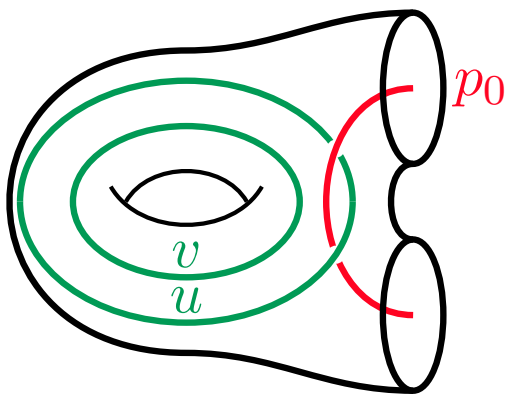
\begin{align}
    \ket{Z_\Sigma} &= \vcenter{\hbox{
        \begin{tikzpicture}
        	\draw[very thick] (1.5,.5+.75) to[out=180, in=0] (0,1) to[out=180,in=180,looseness=2] (0,-1) to[out=0,in=180] (1.5,-.5-.75);
        	\draw[very thick] (1.5,.75-.5) to [out=180,in=180] (1.5,-.75+.5);
        	\draw[thick,bend right=60] (-.5,.1) to (.5,.1);
        	\draw[thick, bend left=60] (-.4,0) to (.4,0);
        	\draw[very thick, ForestGreen] (0,0)  [partial ellipse=0:180:1.1 and .8];
        	\draw[draw=none,fill=white] ({1.1*cos(26)},{.8*sin(26)}) circle (.06);
        	\draw[very thick, ForestGreen] (0,0) ellipse (.75 and .5);
        	\draw[very thick,WilsonRed] (1.5,.75) to[out=180,in=90] (.925,0) to[out=-90,in= 180] (1.5,-.75);
        	\draw[draw=none,fill=white] ({1.1*cos(-26)},{.8*sin(-26)}) circle (.06);
        	\draw[very thick, ForestGreen] (0,0)  [partial ellipse=180:360:1.1 and .8];
        	\node[font=\small,ForestGreen] at (0,-.65) {$u$};
        	\node[font=\small,ForestGreen] at (0,-.35) {$v$};
        	\node[font=\small,WilsonRed] at (1.95,.75) {$p_0$};
            \draw[very thick] (1.5,.75) ellipse (.2 and .5);
        	\draw[very thick] (1.5,-.75) ellipse (.2 and .5);
        \end{tikzpicture}
    }} \nonumber\\
    &= \int \frac{\d p}{2i}\, \rho(p)\mathsf{C}_{uup}\int \frac{\d p'}{2i}\, \rho(p') \mathsf{C}_{uvp'}
    \vcenter
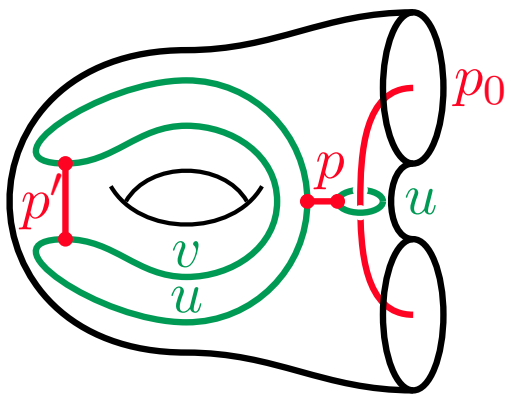
{\hbox{
        \begin{tikzpicture}
        	\draw[very thick] (1.5,.5+.75) to[out=180, in=0] (0,1) to[out=180,in=180,looseness=2] (0,-1) to[out=0,in=180] (1.5,-.5-.75);
        	\draw[very thick] (1.5,.75-.5) to [out=180,in=180] (1.5,-.75+.5);
        	\draw[thick,bend right=60] (-.5,.1) to (.5,.1);
        	\draw[thick, bend left=60] (-.4,0) to (.4,0);
        	\draw[very thick,WilsonRed] (-.8,.25) to (-.8,-.25);
        	\draw[very thick,ForestGreen] (-.8,.25) to[out=0, in=180] (0,.5) to[out=0,in=90] (.6,0) to[out=-90,in=0] (0,-.5) to[out=180,in=0] (-.8,-.25);
        	\draw[very thick,ForestGreen] (-.8,.25) to[out=180, in=180,looseness=1.5] (0,.8) to[out=0,in=90] (.8,0) to[out=-90,in=0] (0,-.8) to[out=180,in=180,looseness=1.5] (-.8,-.25);
        	\draw[very thick, ForestGreen] (1.15,0) [partial ellipse=0:180:.15 and .075];
        	\draw[draw=none,fill=white] (1.15,.075) circle (.05);
        	\draw[very thick,WilsonRed] (1.5,.75) to[out=180,in=90] (1.15,0) to[out=-90,in= 180] (1.5,-.75);
        	\draw[very thick, WilsonRed] (.8,0) to (1,0);
        	\draw[draw=none,fill=white] (1.15,-.075) circle (.05);
        	\draw[very thick, ForestGreen] (1.15,0) [partial ellipse=180:360:.15 and .075];
        	\node[font=\small,ForestGreen] at (0,-.65) {$u$};
        	\node[font=\small,ForestGreen] at (0,-.35) {$v$};
        	\node[font=\small,WilsonRed] at (1.95,.75) {$p_0$};
        	\node[font=\small,ForestGreen] at (1.55,0) {$u$};
        	\node[font=\small,WilsonRed] at (.95,.2) {$p$};
        	\node[font=\small,WilsonRed] at (-.95,0) {$p'$};
        	\filldraw[WilsonRed] (-.8,.25) circle (1.2pt);
        	\filldraw[WilsonRed] (-.8,-.25) circle (1.2pt);
        	\filldraw[WilsonRed] (.8,0) circle (1.2pt);
        	\filldraw[WilsonRed] (1,0) circle (1.2pt);
            \draw[very thick] (1.5,.75) ellipse (.2 and .5);
        	\draw[very thick] (1.5,-.75) ellipse (.2 and .5);
        \end{tikzpicture}
    }} \nonumber\\
    &= \int \frac{\d p}{2i} \, \mu_{uu}(p) B^u(p_0;p) \int\frac{\d p'}{2i}\, \mu_{uv}(p')C^{uuv}(p',p',p)\vartheta_p^{-\frac{1}{4}}
    \vcenter
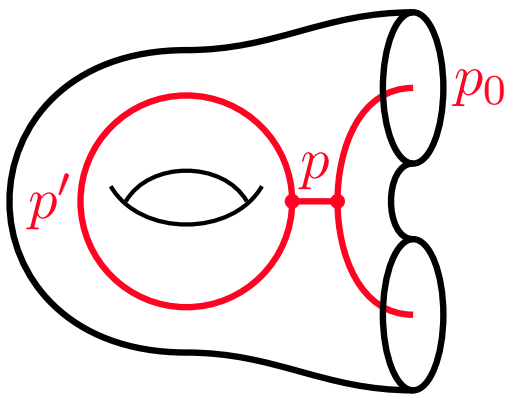
{\hbox{
        \begin{tikzpicture}
        	\draw[very thick] (1.5,.5+.75) to[out=180, in=0] (0,1) to[out=180,in=180,looseness=2] (0,-1) to[out=0,in=180] (1.5,-.5-.75);
        	\draw[very thick] (1.5,.75-.5) to [out=180,in=180] (1.5,-.75+.5);
        	\draw[thick,bend right=60] (-.5,.1) to (.5,.1);
        	\draw[thick, bend left=60] (-.4,0) to (.4,0);
        	\draw[very thick, WilsonRed] (0,0) ellipse (.7 and .7);
        	\draw[very thick, WilsonRed] (.7,0) to (1,0);
        	\draw[very thick, WilsonRed] (1.5,.75) to[out=180,in=90] (1,0) to[out=-90,in=180] (1.5,-.75);
        	\draw[very thick] (1.5,.75) ellipse (.2 and .5);
        	\draw[very thick] (1.5,-.75) ellipse (.2 and .5);
        	\node[font=\small,WilsonRed] at (1.95,.75) {$p_0$};
        	\node[font=\small,WilsonRed] at (.85,.2) {$p$};
        	\node[font=\small,WilsonRed] at (-.9,0) {$p'$};
        	\filldraw[WilsonRed] (.7,0) circle (1.2pt);
        	\filldraw[WilsonRed] (1,0) circle (1.2pt);
        \end{tikzpicture}
    }}\,.\label{eq:VTQFT annulus bulk one-point boundary channel}
\end{align}
This is the boundary-channel decomposition of the annulus bulk one-point function: the bulk-to-boundary OPE replaces the bulk operator by the insertion of a complete set of states on the FZZT$(u)$ boundary, and the resulting annulus boundary one-point function is a trace over open string states $p'$ weighted by the boundary three-point function, as in \eqref{eq:Lcrossing annulus one-point 1}. On the doubled torus the bulk puncture and its mirror image fuse into the internal line $p$, so the blocks appear in the ``OPE channel''. As in \eqref{eq:bulk boundary OPE}, the quarter-twist $\vartheta_p^{-\frac14}$ converts the block prepared by the blackboard-framed network, in which the ribbon of the boundary line $p$ lies in the page rather than in $S_\Sigma$, into the reflection-symmetric block, whose coefficients are then precisely the BCFT data.

To deduce the decomposition of this state in the dual channel, we again think of the solid torus as being prepared by an $\Omega$ loop along the core of the complementary solid torus. The FZZT loops then link the $\Omega$ loop, leading to the following configuration
\begin{equation}\label{eq:VTQFT annulus bulk one-point complement}
    \ket{Z_\Sigma} = \int\frac{\d p'}{2i}\,\rho(p')
    \vcenter
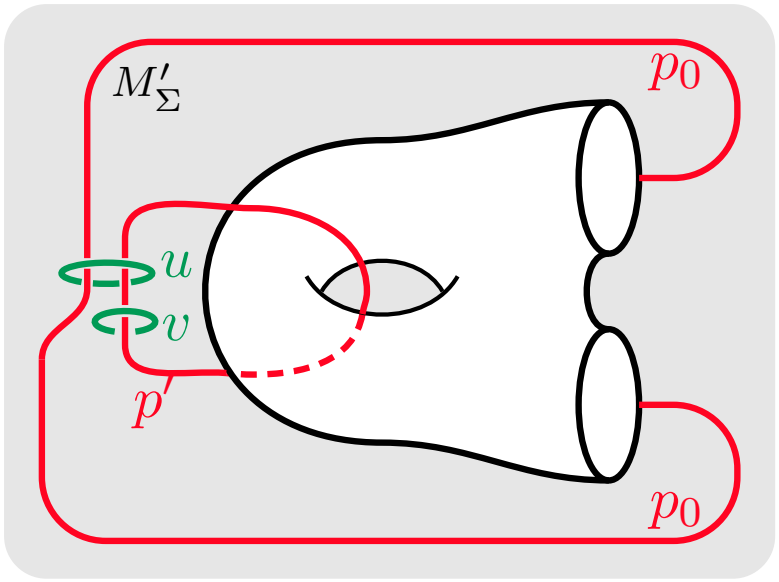
{\hbox{
        \begin{tikzpicture}
            \fill[gray!20, rounded corners=8pt] (-2.5,-1.9) rectangle (2.6,1.9);
            \fill[white] (1.5,1.25) to[out=180,in=0] (0,1) to[out=180,in=180,looseness=2] (0,-1) to[out=0,in=180] (1.5,-1.25) arc[start angle=-90,end angle=90,x radius=.2,y radius=.5] to[out=180,in=180] (1.5,.25) arc[start angle=-90,end angle=90,x radius=.2,y radius=.5] -- cycle;
            \fill[gray!20] (-0.4,0) to[out=60,in=120] (0.4,0) to[out=225,in=-45] (-0.4,0);
            \draw[very thick, WilsonRed, densely dashed] (-.13,-.15) to[out=-100,in=0] (-.85,-.55) to[out=180,in=-5] (-1.03,-.54);
            \draw[very thick] (1.5,1.25) to[out=180, in=0] (0,1) to[out=180,in=180,looseness=2] (0,-1) to[out=0,in=180] (1.5,-1.25);
            \draw[very thick] (1.5,.25) to [out=180,in=180] (1.5,-.25);
            \draw[thick,bend right=60] (-.5,.1) to (.5,.1);
            \draw[thick, bend left=60] (-.4,0) to (.4,0);
            \draw[very thick] (1.5,.75) ellipse (.2 and .5);
            \draw[very thick] (1.5,-.75) ellipse (.2 and .5);
            \draw[very thick, WilsonRed] (-.13,-.15) to[out=80,in=-90] (-.1,0) to[out=90,in=0] (-.85,.55) to[out=180,in=90] (-1.7,.35) -- (-1.7,.22);
            \draw[very thick, WilsonRed] (-1.7,.15) -- (-1.7,-.09);
            \draw[very thick, WilsonRed] (-1.7,-.17) -- (-1.7,-.35) to[out=-90,in=175] (-1.03,-.54);
            \draw[very thick, WilsonRed, rounded corners=12pt] (1.7,.75) -- (2.35,.75) -- (2.35,1.65) -- (-1.95,1.65) -- (-1.95,.22);
            \draw[very thick, WilsonRed] (-1.95,.15) -- (-1.95,.02) to[out=-90,in=90] (-2.25,-.45);
            \draw[very thick, WilsonRed, rounded corners=12pt] (-2.25,-.45) -- (-2.25,-1.65) -- (2.35,-1.65) -- (2.35,-.75) -- (1.7,-.75);
            \draw[very thick, ForestGreen] (-1.82,.12) [partial ellipse=-58:236:.3 and .07];
            \draw[very thick, ForestGreen] (-1.82,.12) [partial ellipse=252:286:.3 and .07];
            \draw[very thick, ForestGreen] (-1.7,-.2) [partial ellipse=-70:250:.2 and .07];
            \node[font=\small, ForestGreen] at (-1.36,.18) {$u$};
            \node[font=\small, ForestGreen] at (-1.36,-.24) {$v$};
            \node[font=\small, WilsonRed] at (-1.5,-.72) {$p'$};
            \node[font=\small, WilsonRed] at (1.95,1.45) {$p_0$};
            \node[font=\small, WilsonRed] at (1.95,-1.45) {$p_0$};
            \node[font=\scriptsize] at (-1.55,1.35) {$M'_\Sigma$};
        \end{tikzpicture}
    }}\,.
\end{equation}
We then simplify the resulting configuration by treating the FZZT loops as Verlinde loops \eqref{eq:Verlinde loop 2}. Locally, the Wilson line network simplifies as follows
\begin{align}
    &\quad\int\frac{\d p'}{2i}\,\rho(p')
    \vcenter
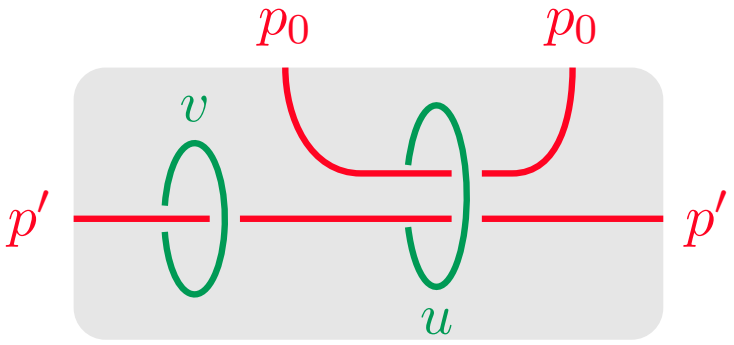
{\hbox{
        \begin{tikzpicture}
            \fill[gray!20, rounded corners=6pt] (-2.0,-.8) rectangle (1.9,1.0);
            \draw[very thick, WilsonRed] (-2.0,0) -- (-1.1,0);
            \draw[very thick, WilsonRed] (-.9,0) -- (.5,0);
            \draw[very thick, WilsonRed] (.7,0) -- (1.9,0);
            \draw[very thick, WilsonRed] (-.6,1) to[out=-90,in=180] (-.1,.3) -- (.5,.3);
            \draw[very thick, WilsonRed] (.7,.3) -- (.9,.3) to[out=0,in=-90] (1.3,1);
            \draw[very thick, ForestGreen] (-1.2,0) [partial ellipse=170:-170:.2 and .5];
            \draw[very thick, ForestGreen] (.4,.15) [partial ellipse=160:-160:.2 and .6];
            \node[left, font=\small, WilsonRed] at (-2.0,0) {$p'$};
            \node[right, font=\small, WilsonRed] at (1.9,0) {$p'$};
            \node[above, font=\small, ForestGreen] at (-1.2,.5) {$v$};
            \node[below, font=\small, ForestGreen] at (.4,-.45) {$u$};
            \node[above, font=\small, WilsonRed] at (-.6,1) {$p_0$};
            \node[above, font=\small, WilsonRed] at (1.3,1) {$p_0$};
        \end{tikzpicture}
    }}\nonumber\\
    &= \int\frac{\d p'}{2i}\,\rho(p')\int\frac{\d p}{2i}\,\rho(p)\,C(p,p',p_0)
    \vcenter
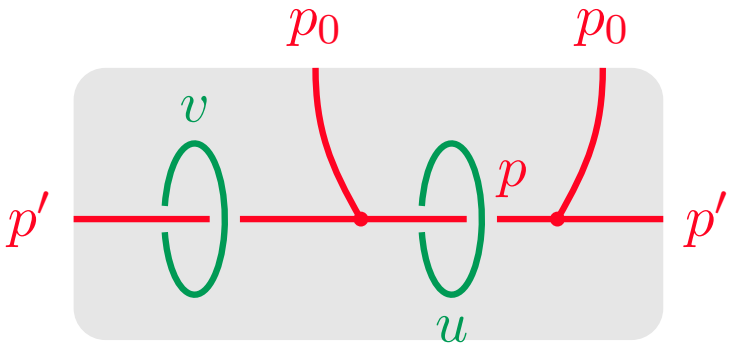
{\hbox{
        \begin{tikzpicture}
            \fill[gray!20, rounded corners=6pt] (-2.0,-.8) rectangle (1.9,1.0);
            \draw[very thick, WilsonRed] (-2.0,0) -- (-1.1,0);
            \draw[very thick, WilsonRed] (-.9,0) -- (.6,0);
            \draw[very thick, WilsonRed] (.8,0) -- (1.9,0);
            \draw[very thick, WilsonRed] (-.1,0) to[out=120,in=-90] (-.4,1);
            \draw[very thick, WilsonRed] (1.2,0) to[out=60,in=-90] (1.5,1);
            \filldraw[WilsonRed] (-.1,0) circle (1.2pt);
            \filldraw[WilsonRed] (1.2,0) circle (1.2pt);
            \draw[very thick, ForestGreen] (-1.2,0) [partial ellipse=170:-170:.2 and .5];
            \draw[very thick, ForestGreen] (.5,0) [partial ellipse=170:-170:.2 and .5];
            \node[left, font=\small, WilsonRed] at (-2.0,0) {$p'$};
            \node[right, font=\small, WilsonRed] at (1.9,0) {$p'$};
            \node[above, font=\small, WilsonRed] at (.9,0) {$p$};
            \node[above, font=\small, ForestGreen] at (-1.2,.5) {$v$};
            \node[below, font=\small, ForestGreen] at (.5,-.5) {$u$};
            \node[above, font=\small, WilsonRed] at (-.4,1) {$p_0$};
            \node[above, font=\small, WilsonRed] at (1.5,1) {$p_0$};
        \end{tikzpicture}
    }}\nonumber\\
    &= \int\frac{\d p}{2i}\int\frac{\d p'}{2i}\,\rho(p)\rho(p')\,\psi_u(p)\psi_v(p')\,C(p,p',p_0)
    \vcenter
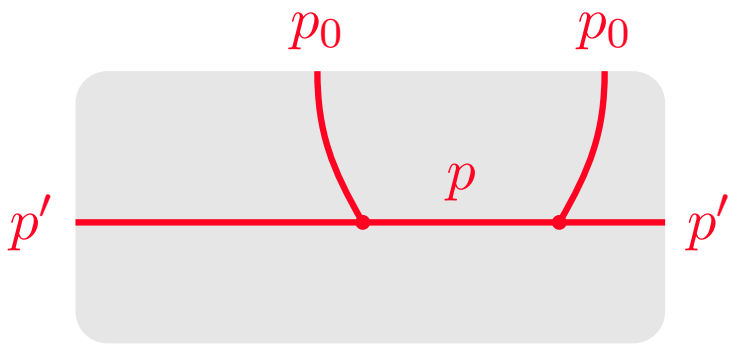
{\hbox{
        \begin{tikzpicture}
            \fill[gray!20, rounded corners=6pt] (-2.0,-.8) rectangle (1.9,1.0);
            \draw[very thick, WilsonRed] (-2.0,0) -- (1.9,0);
            \draw[very thick, WilsonRed] (-.1,0) to[out=120,in=-90] (-.4,1);
            \draw[very thick, WilsonRed] (1.2,0) to[out=60,in=-90] (1.5,1);
            \filldraw[WilsonRed] (-.1,0) circle (1.2pt);
            \filldraw[WilsonRed] (1.2,0) circle (1.2pt);
            \node[left, font=\small, WilsonRed] at (-2.0,0) {$p'$};
            \node[right, font=\small, WilsonRed] at (1.9,0) {$p'$};
            \node[above, font=\small, WilsonRed] at (.55,0) {$p$};
            \node[above, font=\small, WilsonRed] at (-.4,1) {$p_0$};
            \node[above, font=\small, WilsonRed] at (1.5,1) {$p_0$};
            \node[below] at (0,-.5) {\phantom{$u$}};
        \end{tikzpicture}
    }}\,.
    \label{eq:VTQFT annulus bulk one-point bulk channel derivation}
\end{align}
We fused the external Wilson line with the $\Omega$ loop and then applied the Verlinde loop rule \eqref{eq:Verlinde loop 2}.
Pulling the resulting Wilson line network back onto the doubled surface, we find
\begin{equation}\label{eq:VTQFT annulus bulk one-point bulk channel}
    \ket{Z_{\Sigma}} 
    = \int \frac{\d p}{2i} \int \frac{\d p'}{2i}\,\rho(p)\rho(p') \psi_u(p)\psi_v(p') C(p,p',p_0)
    \vcenter
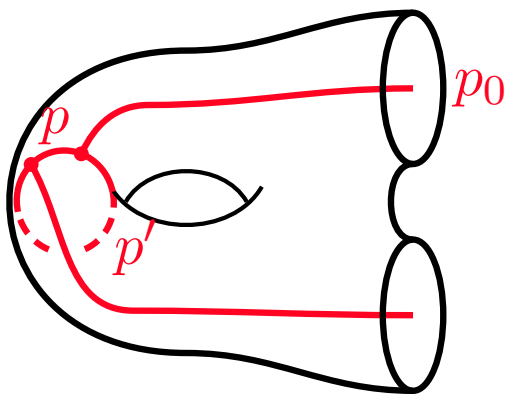
{\hbox{
        \begin{tikzpicture}
        	\coordinate (c) at (-.8,0);
        	\begin{scope}[rotate around={12:(c)}]
        		\draw[very thick, WilsonRed, densely dashed] (c) ++(.32,0) arc[start angle=0, end angle=-180, x radius=.32, y radius=.34];
        		\coordinate (vR) at ($(c)+(58:.32 and .34)$);
        		\coordinate (vL) at ($(c)+(122:.32 and .34)$);
        	\end{scope}
        	\draw[white, line width=4pt, shorten <=8pt] (vL) to[out=-60,in=180] (-.35,-.72);
        	\draw[very thick] (1.5,.5+.75) to[out=180, in=0] (0,1) to[out=180,in=180,looseness=2] (0,-1) to[out=0,in=180] (1.5,-.5-.75);
        	\draw[very thick] (1.5,.75-.5) to [out=180,in=180] (1.5,-.75+.5);
        	\draw[thick,bend right=60] (-.5,.1) to (.5,.1);
        	\draw[thick, bend left=60] (-.4,0) to (.4,0);
        	\begin{scope}[rotate around={12:(c)}]
        		\draw[very thick, WilsonRed] (c) ++(.32,0) arc[start angle=0, end angle=180, x radius=.32, y radius=.34];
        	\end{scope}
        	\draw[very thick, WilsonRed] (vR) to[out=65,in=180] (-.25,.64) to[out=0,in=180] (1.5,.75);
        	\draw[very thick, WilsonRed] (vL) to[out=-60,in=180] (-.35,-.72) to[out=0,in=180] (1.5,-.75);
        	\filldraw[WilsonRed] (vR) circle (1.2pt);
        	\filldraw[WilsonRed] (vL) circle (1.2pt);
        	\draw[very thick] (1.5,.75) ellipse (.2 and .5);
        	\draw[very thick] (1.5,-.75) ellipse (.2 and .5);
        	\node[font=\small,WilsonRed] at (1.95,.75) {$p_0$};
        	\node[font=\small,WilsonRed] at (-.87,.5) {$p$};
        	\node[font=\small,WilsonRed] at (-.33,-.3) {$p'$};
        \end{tikzpicture}
    }}\,.
\end{equation}
We recognize the expansion as the decomposition of the annulus bulk one-point function in the bulk channel: each FZZT boundary emits a closed string, with wavefunctions $\psi_u(p)$ and $\psi_v(p')$, and the two closed strings are joined at the bulk insertion by the sphere three-point function $C(p,p',p_0)$. 
The resulting conformal block on the doubled surface is a torus two-point block in the ``necklace channel'', where the necklace wraps the cycle that is contractible in $M_\Sigma$.
As in the case of the annulus with a boundary puncture, the equality of the two decompositions \eqref{eq:VTQFT annulus bulk one-point boundary channel} and \eqref{eq:VTQFT annulus bulk one-point bulk channel} follows automatically from consistency of VTQFT.

\subsection{Non-orientable generalization}\label{subsec:VTQFT nonorientable}
So far we have discussed how to compute observables in Liouville BCFT from simple configurations of Wilson lines in Virasoro TQFT. Conceptually, much of this construction generalizes to Liouville CFT on non-orientable surfaces (e.g. in the presence of crosscaps), but with one important local modification. The upshot will be that in the three-dimensional bulk, each crosscap is accounted for by performing Dehn surgery on the closed curve that in the case of a conformal boundary would host an FZZT loop. We now explain and derive this picture.

The starting point is the same as the discussion with boundaries. A non-orientable surface $\Sigma$ (possibly also with conformal boundaries) has an orientation double cover $\widehat{\Sigma}$, which is a closed oriented surface equipped with the orientation-reversing involution $\Phi$ such that $\Sigma = \widehat{\Sigma}/(z\sim\Phi(z))$. The Liouville CFT correlation function on this surface prepares a state in the VTQFT Hilbert space of the doubled surface, and as in the case with boundaries it is prepared by the VTQFT partition function on the connecting manifold \cite{Felder:1999mq,Fuchs:2003id}
\begin{equation}
    M_\Sigma = \left(\widehat{\Sigma}\times[0,1]\right)\Big/\Big((z,t)\sim(\Phi(z),1-t)\Big)\,.
\end{equation}
For orientable $\Sigma$ we found $M_\Sigma\cong\Sigma\times[0,1]$; for non-orientable $\Sigma$, however, the product $\Sigma\times[0,1]$ is itself non-orientable. Instead, $M_\Sigma$ is the \emph{twisted $I$-bundle} over $\Sigma$.\footnote{See \cite{Yin:2007at} and \cite{Collier:2024mgv} for discussions of the twisted $I$-bundle in the context of AdS$_3$ quantum gravity.} Above each interior point of $\Sigma$ there is again a segment joining its two preimages $z$ and $\Phi(z)$ (halved over $\partial\Sigma$, if $\Sigma$ has boundaries), but going once around a one-sided curve, such as the core of a crosscap, exchanges the two ends of the segment. This twist compensates for the non-orientability of $\Sigma$, so that $M_\Sigma$ is orientable, with boundary $\widehat{\Sigma}$.
Bulk (and boundary) insertions are lifted to vertical Wilson lines as in the case with boundaries. The main novelty in the non-orientable case is the local structure of $M_\Sigma$ near a crosscap, which we now discuss in detail.

\paragraph{Fixed circles vs. free circles.} In the case of a conformal boundary of $\Sigma$, the involution $\Phi$ has a fixed circle at the location of the boundary. This circle carries the additional data of the FZZT label, and the resulting three-manifold is decorated by a Wilson loop carrying the Liouville momentum associated with the FZZT label (an FZZT loop). By contrast, in the neighborhood of a crosscap, the involution $\Phi$ acts freely, and thus there is no fixed circle.

\paragraph{The crosscap filling.}
Recall that we can think of a crosscap as a M\"obius band $N$ sewn to the rest of the surface along its boundary. Its core $\gamma$ is a one-sided curve, in the sense that its two sides are exchanged upon following $\gamma$ around the crosscap. For that reason a narrow strip around the crosscap closes into a M\"obius band rather than an annulus. The boundary $\mathsf{c} = \partial N$ is an ordinary two-sided closed curve, which we refer to as the cuff.

On the doubled surface $N$ lifts to an annulus $A = S_\theta^1\times [-1,1]_v$, on which the involution $\Phi$ acts as
\begin{equation}
    \Phi:~(\theta,v) \longmapsto (\theta+\pi, -v)\,.
\end{equation}
This action is free, unlike the involution near a conformal boundary as emphasized above. The portion of the twisted $I$-bundle $M_\Sigma$ that lies over the crosscap is 
\begin{equation}
    V \equiv \frac{A\times [0,1]_t}{(\theta,v,t)\sim(\theta+\pi,-v,1-t)}\simeq \frac{S_\theta^1\times D^2}{(\theta,x)\sim (\theta+\pi, -x)} ,\quad x = (v,t-\tfrac12)\,.
\end{equation}
Thus $V$ is the mapping torus corresponding to the rotation of the disk by $\pi$. In other words, $V$ is itself a solid torus. Gluing $V$ to the rest of $M_\Sigma$ along the torus boundary $\partial V$ is known as a Dehn filling, and to characterize its topology we just need to determine which cycle of $\partial V$ becomes contractible in the bulk. 

To specify this cycle, let $\ell\subset \partial V$ be a longitude that follows the mapping torus direction once, and recall that $\mathsf{c}$ is the cuff of the embedded M\"obius band. We can take the ordered pair $([\mathsf{c}],[\ell])$ to be a basis for $H_1(\partial V,\mathbb{Z})$. Then the primitive cycle that bounds a disk in $V$ is given by 
\begin{equation}\label{eq:crosscap Dehn filling map}
    [\mu] = 2[\ell]-[\mathsf{c}]\,.
\end{equation}

\paragraph{Dehn filling.}
Let us briefly discuss Dehn fillings more generally. In a surgery presentation, one chooses a framed circle $U$ and removes its tubular neighborhood $\nu(U)$, leaving the torus boundary $\partial\nu(U)$, which is then glued to the boundary of an auxiliary solid torus. The bulk filling is determined by the primitive curve on $\partial\nu(U)$ that is identified with the meridian of the auxiliary solid torus. Let $\mu_U$ denote the meridian of the excised solid torus $\nu(U)$ and $\lambda_U$ the longitude determined by the framing of $U$. If $\mu_{\rm aux}$ denotes the meridian of the auxiliary solid torus, then the filling is specified by a pair of coprime integers $(r,s)$ such that
\begin{equation}\label{eq:filling map}
    [\mu_{\rm aux}] \mapsto r[\mu_U] + s[\lambda_U]\,.
\end{equation}
Equivalently, the boundary of the auxiliary solid torus is glued to $\partial\nu(U)$ up to the action of a modular transformation. The integers $(r,s)$ should be coprime so that the primitive curve is not a multiple of another curve. Similarly, orientation reversal of the primitive curve $(r,s) \to (-r,-s)$ leads to the same filling. Finally, we have not specified the image of the longitude of the auxiliary solid torus; different choices correspond to Dehn twists of the auxiliary torus, which extend over the entire solid torus and lead to identical fillings. So the filling map is specified by an element
\begin{equation}
    \gamma_{r,s} \in \mathop{\text{PSL}}(2,\mathbb{Z})/\mathbb{Z}\,.
\end{equation}

In Virasoro TQFT diagrams, we denote the Dehn filling with a violet loop that represents the excised tubular neighborhood. It carries the $(r,s)$ label which records the filling by the auxiliary solid torus. In the special case of the crosscap, this curve represents the crosscap core. Thus the violet loops represent topology rather than VTQFT Wilson lines in the usual sense. The corresponding Dehn-filling component can however be expanded in a basis of ordinary Wilson loops as follows \cite{Collier:2024mgv,deBoer:2025oge,Belin:2026pko}
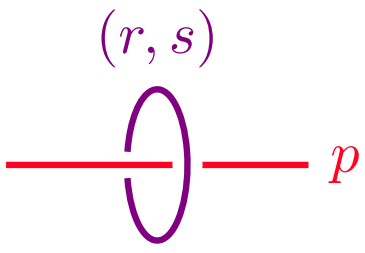
\begin{align}
    \vcenter{\hbox{
        \begin{tikzpicture}
            \draw[very thick, WilsonRed] (-1,0) to (1,0);
            \draw[draw=none,fill=white] (.2,0) circle (0.1);
            \draw[very thick, violet] (0,0) [partial ellipse=-170:170:.2 and .5];
            \node[right,WilsonRed,font=\small] at (1,0) {$p$};
            \node[above,violet,font=\small] at (0,0.5) {$(r,s)$};
            \node[below,white=font=\small]  at (0,-0.5) {$(r,s)$};
        \end{tikzpicture}
    }}
    &= \int \frac{\d p'}{2i}\, \mathbb{K}_{\id p'}^{(r,s)} 
    \vcenter
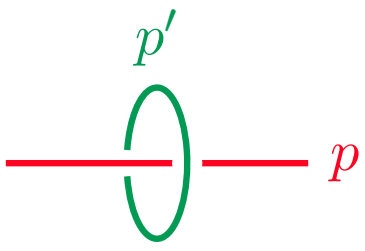
{\hbox{
        \begin{tikzpicture}
            \draw[very thick, WilsonRed] (-1,0) to (1,0);
            \draw[draw=none,fill=white] (.2,0) circle (0.1);
            \draw[very thick, ForestGreen] (0,0) [partial ellipse=-170:170:.2 and .5];
            \node[right,WilsonRed,font=\small] at (1,0) {$p$};
            \node[above,ForestGreen,font=\small] at (0,0.5) {$p'$};
            \node[below,white=font=\small]  at (0,-0.5) {$p'$};
        \end{tikzpicture}
    }}\nonumber\\
    &= \frac{\mathbb{K}^{(-s,r)}_{\id p}}{\rho(p)}
    \vcenter
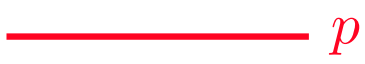
{\hbox{
        \begin{tikzpicture}
            \draw[very thick, WilsonRed] (-1,0) to (1,0);
            \node[right,WilsonRed,font=\small] at (1,0) {$p$};
        \end{tikzpicture}
    }}\,.
    \label{eq:Dehn filling Verlinde}
\end{align}
The violet loop on the left represents the Dehn filling, whereas the green loop on the right is an ordinary Wilson loop carrying Liouville momentum $p'$. In the second line we used the Verlinde loop rule \eqref{eq:Verlinde loop 2} and carried out the $p'$ integral. Here $\mathbb{K}_{\id p}^{(r,s)}$ is the modular crossing kernel that implements the modular transformation $\gamma_{r,s}$ on the Virasoro identity block \cite{Benjamin:2020mfz} 
\begin{equation}
    \mathbb{K}_{\id p}^{(r,s)} = \varepsilon(r,s) \sqrt{\frac{8}{s}}\ex^{-\frac{2\pi i}{s}(r^*\tfrac{Q^2}{4}+rp^2)}\left[\cos\left(\frac{2\pi Q p}{s}\right) - \ex^{\frac{2\pi i r^*}{s}}\cos\left(\frac{2\pi \widehat{Q}p}{s}\right)\right]\,. \label{eq:general vacuum crossing kernel}
\end{equation}
Above, $\widehat{Q} = b^{-1} - b$, $r^*$ is the multiplicative inverse of $r$ mod $s$, and $\varepsilon(r,s)$ is a $p$-independent $24^{\text{th}}$ root of unity associated with the corresponding modular transformation of the Dedekind eta function.

\paragraph{The crosscap as a $(2,1)$ filling.} Near a conformal boundary, the same construction gives the solid torus $V_\partial=(S^1_\theta\times D^2)/((\theta,x)\sim(\theta,-x))$, whose core is the FZZT loop $U$, with meridian $\mu_U$ around it and longitude $\lambda_U$ parallel to the boundary. Replacing $V_\partial$ by $V$ is a Dehn filling, specified by writing the meridian of $V$ as $[\mu]=r[\mu_U]+s[\lambda_U]$. The cuff is parallel to the boundary, $[\mathsf{c}]=[\lambda_U]$, and winds twice around the core of the M\"obius band, so it meets the meridian disk of $V$ twice; this fixes $r=2$, and hence $s$ odd. Shifting $s$ by $2$ amounts to a Dehn twist along $\mathsf{c}$, which changes the framing of the bulk Wilson line by a full twist. We take $(r,s)=(2,1)$, i.e.\ $[\ell]=[\mu_U]+[\lambda_U]$ in \eqref{eq:crosscap Dehn filling map}. We also choose $r^*=1$ in \eqref{eq:general vacuum crossing kernel}; other choices differ by overall framings.

\paragraph{Summary.} We have argued that the three-manifold $M_\Sigma$ whose VTQFT partition function computes the Liouville CFT correlators in the presence of crosscaps is given by the twisted $I$-bundle over $\Sigma$. Near a crosscap the involution $\Phi$ acts freely. In place of a fixed curve carrying a Wilson loop (as for a conformal boundary), there is instead non-trivial topology, implemented by Dehn surgery on a closed curve. The crosscap filling \eqref{eq:crosscap Dehn filling map} corresponds to $(r,s)=(2,1)$ Dehn surgery on $U$, as explained above. As in the boundary case, this leads to a state in the conformal block Hilbert space of the doubled surface that satisfies the axioms of non-orientable CFT correlators. It remains to show that the $\mathbb{RP}^2$ one-point function constructed by this procedure indeed reproduces the correct crosscap wavefunction.

\paragraph{Crosscap wavefunction.}
We now evaluate the crosscap filling in the presence of a bulk Wilson line. As described above, topologically it corresponds to the $(2,1)$ Dehn filling:
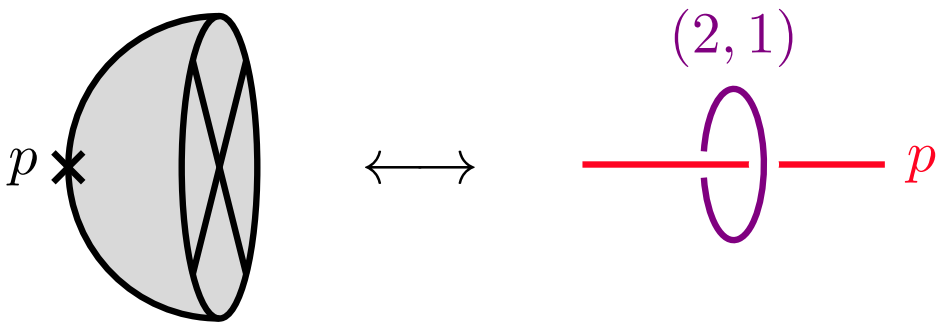
\begin{equation}
    \vcenter{\hbox{
        \begin{tikzpicture}
            \draw[draw=none,very thick, fill=gray,opacity=.3] (-1,0) to[out=90,in=180] (0,1) to[out=0,in=90,looseness=.5] (.25,0) to[out=-90,in=0,looseness=.5] (0,-1) to[out=180,in=-90] (-1,0);
            \draw[very thick] (0,0) [partial ellipse=90:270:1 and 1];
            \draw[very thick] (0,0) ellipse (.25 and 1);
            \draw[very thick] ({.25*cos(45)},{1*sin(45)}) to ({.25*cos(225)},{1*sin(225)});
            \draw[very thick] ({.25*cos(135)},{1*sin(135)}) to ({.25*cos(315)},{1*sin(315)});
            \node[cross=4pt,very thick] at (-1,0) {};
            \node[font=\small] at (-1.3,0) {$p$};
        \end{tikzpicture}
    }}
    \quad\longleftrightarrow\quad
    \vcenter{\hbox{
        \begin{tikzpicture}
            \draw[very thick, WilsonRed] (-1,0) to (1,0);
            \draw[draw=none,fill=white] (.2,0) circle (0.1);
            \draw[very thick, violet] (0,0) [partial ellipse=-170:170:.2 and .5];
            \node[right,WilsonRed,font=\small] at (1,0) {$p$};
            \node[above,violet,font=\small] at (0,0.5) {$(2,1)$};
            \node[below,white=font=\small]  at (0,-0.5) {$(2,1)$};
        \end{tikzpicture}\,.
    }}
\end{equation}
On the right-hand side the Wilson line configuration prepares a state in the one-dimensional Hilbert space of the two-punctured sphere, and is thus proportional to the state associated with the naked Wilson line. The resulting constant of proportionality is given by \eqref{eq:Dehn filling Verlinde} with $(r,s)=(2,1)$, up to a framing phase discussed below:
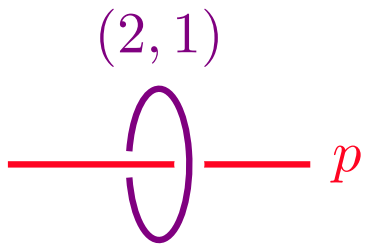
\begin{equation}
    \vcenter{\hbox{
        \begin{tikzpicture}
            \draw[very thick, WilsonRed] (-1,0) to (1,0);
            \draw[draw=none,fill=white] (.2,0) circle (0.1);
            \draw[very thick, violet] (0,0) [partial ellipse=-170:170:.2 and .5];
            \node[right,WilsonRed,font=\small] at (1,0) {$p$};
            \node[above,violet,font=\small] at (0,0.5) {$(2,1)$};
            \node[below,white=font=\small]  at (0,-0.5) {$(2,1)$};
        \end{tikzpicture}
    }}
    = \frac{\mathbb{K}^{(-1,2)}_{\id p}}{\rho(p)}
    \vcenter
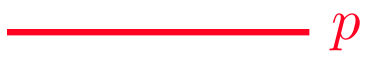
{\hbox{
        \begin{tikzpicture}
            \draw[very thick, WilsonRed] (-1,0) to (1,0);
            \node[right, font=\small, WilsonRed] at (1,0) {$p$};
        \end{tikzpicture}
    }}\,.
\end{equation}
For the $(2,1)$ filling corresponding to the crosscap, the modular crossing kernel \eqref{eq:general vacuum crossing kernel} satisfies\footnote{Here we have used $\varepsilon(-1,2)=1$, with $r^* = 1$.}
\begin{equation}\label{eq:K vs Gamma}
    \mathbb{K}^{(-1,2)}_{\id p}
    =
    \ex^{-\pi i h_p}\Gamma(p)\,.
\end{equation}
Thus the naive surgery computation produces the expected crosscap wavefunction \eqref{eq:crosscap normalization} together with a momentum-dependent phase $ \ex^{-\pi i h_p}$. The missing ingredient is associated with the framing of the Wilson line. In the canonical framing of section \ref{subsec:VTQFT general boundaries} the frame at the bulk insertion $z$ is carried along the vertical Wilson line to its image under $\d\Phi$ at $\Phi(z)$. Near a conformal boundary $\Phi$ acts as a reflection $(\theta,v)\to(\theta,-v)$, which is compatible with the blackboard framing of the Verlinde loop. This is why \eqref{eq:Verlinde loop 2} did not require any further phase. The surgery diagram above is drawn in the same way, with the FZZT loop replaced by the $(2,1)$ filling. Near a crosscap however, $\Phi$ acts as $(\theta,v)\mapsto(\theta+\pi,-v)$, as a reflection followed by a rotation by $\pi$ along the cuff. The canonical frame at $\Phi(z)$ is therefore rotated by $\pi$ relative to the blackboard frame, and the correctly framed Wilson line carries an additional half-twist $\vartheta_p^{\frac12}=\ex^{\pi i h_p}$, which cancels the phase in \eqref{eq:K vs Gamma}. We thus have
\begin{equation}
    \ket{Z_{\mathbb{RP}^2}(p)} = \frac{\Gamma(p)}{\rho(p)}
    \vcenter
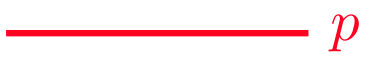
{\hbox{
        \begin{tikzpicture}
            \draw[very thick, WilsonRed] (-1,0) to (1,0);
            \node[right, font=\small, WilsonRed] at (1,0) {$p$};
        \end{tikzpicture}
    }}\,.
\end{equation}

In VTQFT Wilson line networks, internal Wilson lines are integrated weighted by the Cardy density of states $\rho(p)$. The net effect of the crosscap filling is thus to replace $\rho(p)$ by the crosscap density $\Gamma(p)$
\begin{equation}
    \rho(p)\to \Gamma(p)\,.
\end{equation}
Just as $\rho(p)$ is the vacuum component of the modular crossing kernel for the modular-$\mathbb{S}$ transform, $\Gamma(p)$ is the vacuum component of the modular crossing kernel for the M\"obius modular-$\mathbb{P}$ \cite{Bianchi:1990yu,Pradisi:1995qy,Hikida:2002bt}, see \eqref{eq:crosscap normalization}
\begin{equation}
    \Gamma(p) = \mathbb{P}_{\id p},\quad \mathbb{P} = \mathbb{T}^{\half}\mathbb{S}\mathbb{T}^2\mathbb{S}\mathbb{T}^{\half}\,.
\end{equation}

Pairing this state with the dual two-punctured-sphere ``conformal block'' closes the three-ball to $S^3$ and gives the linked surgery presentation
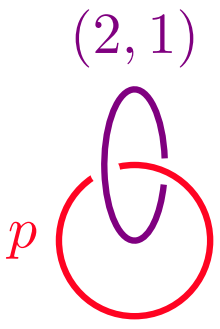
\begin{equation}
    \vcenter{\hbox{
        \begin{tikzpicture}
            \draw[very thick, WilsonRed] (0,0) circle (1/2);
            \draw[draw=none, fill=white] ({.5*cos(113)},{.5*sin(113)}) circle (0.1);
            \draw[very thick, violet] (0,1/2) [partial ellipse=5:345:.2 and .5];
            \node[above,violet,font=\small] at (0,1) {$(2,1)$};
            \node[left,WilsonRed,font=\small] at (-1/2,0) {$p$};
        \end{tikzpicture}
    }}\,.
\end{equation}
The effect of performing the filling represented by the violet surgery component is to change the background manifold from $S^3$ to the lens space $L(2,1)\simeq\mathbb{RP}^3$.
\medskip

As examples of this formalism we now work through the three basic correlators whose crossing symmetry collectively comprises the additional elementary sewing constraints for non-orientable surfaces listed in section \ref{subsec:crossing}.

\paragraph{Example: $\mathbb{RP}^2$ two-point function.}
The simplest non-trivial example beyond the crosscap wavefunction itself is given by the $\mathbb{RP}^2$ two-point function. The VTQFT construction described above leads to the following Wilson line configuration in the interior of a three-ball
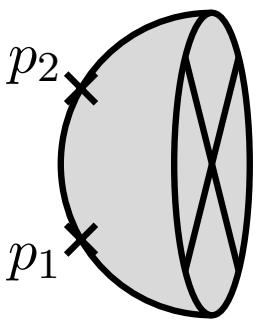
\begin{equation}
    \vcenter{\hbox{
        \begin{tikzpicture}
            \draw[draw=none,very thick, fill=gray,opacity=.3] (-1,0) to[out=90,in=180] (0,1) to[out=0,in=90,looseness=.5] (.25,0) to[out=-90,in=0,looseness=.5] (0,-1) to[out=180,in=-90] (-1,0);
            \draw[very thick] (0,0) [partial ellipse=90:270:1 and 1];
            \draw[very thick] (0,0) ellipse (.25 and 1);
            \draw[very thick] ({.25*cos(45)},{1*sin(45)}) to ({.25*cos(225)},{1*sin(225)});
            \draw[very thick] ({.25*cos(135)},{1*sin(135)}) to ({.25*cos(315)},{1*sin(315)});
            \node[cross=4pt,very thick] at ({cos(150)},{sin(150)}) {};
            \node[cross=4pt,very thick] at ({cos(210)},{sin(210)}) {};
            \node[font=\small] at ({1.35*cos(150)},{1.3*sin(150)}) {$p_2$};
            \node[font=\small] at ({1.35*cos(210)},{1.3*sin(210)}) {$p_1$};
        \end{tikzpicture}
    }}
    \quad\longleftrightarrow\quad
    \vcenter
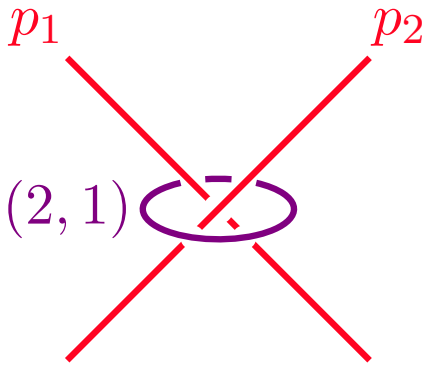
{\hbox{
        \begin{tikzpicture}
            \draw[very thick, WilsonRed] (-1,1) to (1,-1);
            \draw[draw=none,fill=white] (0,0) circle (.1);
            \draw[very thick, WilsonRed] (1,1) to (-1,-1);
            \draw[draw=none,fill=white] ({.5*cos(-70)},{.2*sin(-70)}) circle (0.08);
            \draw[draw=none,fill=white] ({.5*cos(250)},{.2*sin(250)}) circle (0.08);
            \draw[very thick, violet] (0,0) [partial ellipse = -240:60:.5 and .2];
            \draw[very thick, violet] (0,0) [partial ellipse = 80:100:.5 and .2];
            \node[font=\small,WilsonRed] at (-1.2,1.2) {$p_1$};
            \node[font=\small,WilsonRed] at (1.2,1.2) {$p_2$};
            \node[font=\small,violet] at (-1,0) {$(2,1)$};
            \node[font=\small,white] at (1.2,-1.2) {$p_1$};
            \node[font=\small,white] at (-1.2,-1.2) {$p_2$};
        \end{tikzpicture}
    }}\,.
\end{equation}
The crossing of the Wilson lines is due to the combined reflection and rotation implemented by the crosscap. In the diagram we have suppressed the crosscap framing phases discussed above associated with the Wilson lines $p_1$ and $p_2$; they will be discussed below.
This produces a state in the Hilbert space of the four-punctured sphere. Inserting a complete set of states via the bulk OPE, we find
\begin{align}
    \vcenter{\hbox{
        \begin{tikzpicture}
            \draw[very thick, WilsonRed] (-1,1) to (1,-1);
            \draw[draw=none,fill=white] (0,0) circle (.1);
            \draw[very thick, WilsonRed] (1,1) to (-1,-1);
            \draw[draw=none,fill=white] ({.5*cos(-70)},{.2*sin(-70)}) circle (0.08);
            \draw[draw=none,fill=white] ({.5*cos(250)},{.2*sin(250)}) circle (0.08);
            \draw[very thick, violet] (0,0) [partial ellipse = -240:60:.5 and .2];
            \draw[very thick, violet] (0,0) [partial ellipse = 80:100:.5 and .2];
            \node[font=\small,WilsonRed] at (-1.2,1.2) {$p_1$};
            \node[font=\small,WilsonRed] at (1.2,1.2) {$p_2$};
            \node[font=\small,violet] at (-1,0) {$(2,1)$};
            \node[font=\small,white] at (1.2,-1.2) {$p_1$};
            \node[font=\small,white] at (-1.2,-1.2) {$p_2$};
        \end{tikzpicture}
    }}
    &= \int \frac{\d p}{2i} \, \rho(p) C(p_1,p_2,p)
    \vcenter{\hbox{
        \begin{tikzpicture}
            \draw[very thick, WilsonRed] (-1,1) to (0,1/2) to (1,1);
            \draw[very thick, WilsonRed] (0,-1/2) to[out=180,in=165,looseness=2] (1,-1);
            \draw[draw=none,fill=white] (0,-.71) circle (0.1);
            \draw[very thick, WilsonRed] (0,1/2) to (0,-1/2) to[out=0,in=15,looseness=2] (-1,-1);
            \draw[very thick, violet] (0,0) [partial ellipse = -260:80:.5 and .2];
            \node[font=\small,WilsonRed] at (-1.2,1.2) {$p_1$};
            \node[font=\small,WilsonRed] at (1.2,1.2) {$p_2$};
            \node[font=\small,violet] at (-1,0) {$(2,1)$};
            \node[font=\small,WilsonRed] at (1.2,-1.2) {$p_1$};
            \node[font=\small,WilsonRed] at (-1.2,-1.2) {$p_2$};
            \node[font=\small,WilsonRed] at (1/5,0) {$p$};
        \end{tikzpicture}
    }}\nonumber\\
    &= \int \frac{\d p}{2i} \, \mathbb{K}_{\id p}^{(-1,2)} C(p_1,p_2,p)\,\ex^{\pi i (h_p-h_1-h_2)}
    \vcenter{\hbox{
        \begin{tikzpicture}
            \draw[very thick, WilsonRed] (-1,1) to (0,1/2) to (1,1);
            \draw[very thick, WilsonRed] (0,1/2) to (0,-1/2);
            \draw[very thick, WilsonRed] (-1,-1) to (0,-1/2) to (1,-1);
            \node[font=\small,WilsonRed] at (-1.2,1.2) {$p_1$};
            \node[font=\small,WilsonRed] at (1.2,1.2) {$p_2$};
            \node[font=\small,WilsonRed] at (1.2,-1.2) {$p_1$};
            \node[font=\small,WilsonRed] at (-1.2,-1.2) {$p_2$};
            \node[font=\small,WilsonRed] at (1/5,0) {$p$};
        \end{tikzpicture}
    }}\,.
\end{align}
Using \eqref{eq:K vs Gamma}, the coefficient in the second line is
\begin{equation}
    \ex^{\pi i (h_p-h_1-h_2)}\mathbb{K}_{\id p}^{(-1,2)} = \ex^{-\pi i (h_1+h_2)}\Gamma(p)\,.
\end{equation}
The remaining factor $\ex^{-\pi i(h_1+h_2)}$ again comes from the difference between the blackboard framings of the two external bulk Wilson lines and their framings inherited from the quotient. Converting to the crosscap framing provides $\ex^{\pi i(h_1+h_2)}$, which cancels the phase. The correctly framed state is therefore
\begin{equation}
    \ket{Z_{\mathbb{RP}^2}(p_1,p_2)}
    = \int \frac{\d p}{2i} \, \Gamma(p) C(p_1,p_2,p)
    \vcenter
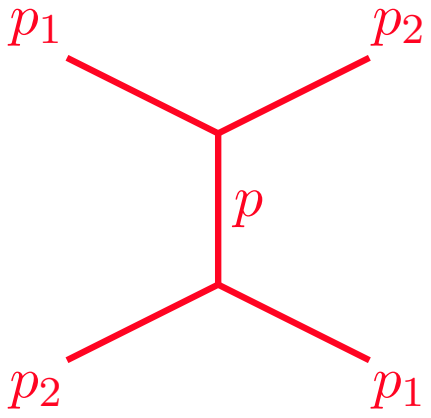
{\hbox{
        \begin{tikzpicture}
            \draw[very thick, WilsonRed] (-1,1) to (0,1/2) to (1,1);
            \draw[very thick, WilsonRed] (0,1/2) to (0,-1/2);
            \draw[very thick, WilsonRed] (-1,-1) to (0,-1/2) to (1,-1);
            \node[font=\small,WilsonRed] at (-1.2,1.2) {$p_1$};
            \node[font=\small,WilsonRed] at (1.2,1.2) {$p_2$};
            \node[font=\small,WilsonRed] at (1.2,-1.2) {$p_1$};
            \node[font=\small,WilsonRed] at (-1.2,-1.2) {$p_2$};
            \node[font=\small,WilsonRed] at (1/5,0) {$p$};
        \end{tikzpicture}
    }}\,.
\end{equation}
This is the standard real Liouville $\mathbb{RP}^2$ two-point function.

This two-point function is indeed crossing symmetric: we have
\begin{equation}
    \int \frac{\d p}{2i}\,  \Gamma(p) C(p_1,p_2,p) \!\!\vcenter
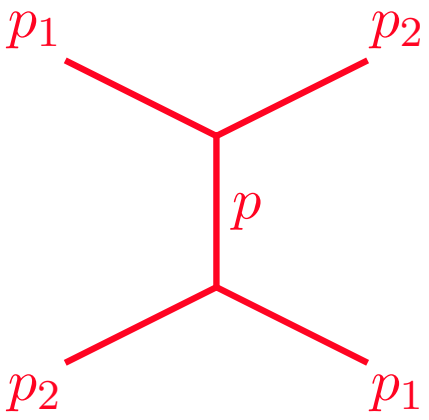
{\hbox{
        \begin{tikzpicture}
            \draw[very thick, WilsonRed] (-1,1) to (0,1/2) to (1,1);
            \draw[very thick, WilsonRed] (0,1/2) to (0,-1/2);
            \draw[very thick, WilsonRed] (-1,-1) to (0,-1/2) to (1,-1);
            \node[font=\small,WilsonRed] at (-1.2,1.2) {$p_1$};
            \node[font=\small,WilsonRed] at (1.2,1.2) {$p_2$};
            \node[font=\small,WilsonRed] at (1.2,-1.2) {$p_1$};
            \node[font=\small,WilsonRed] at (-1.2,-1.2) {$p_2$};
            \node[font=\small,WilsonRed] at (1/5,0) {$p$};
        \end{tikzpicture}
    }}\!\!
    =
    \int \frac{\d p'}{2i}\,  \Gamma(p') C(p_1,p_2,p') \!\!\vcenter
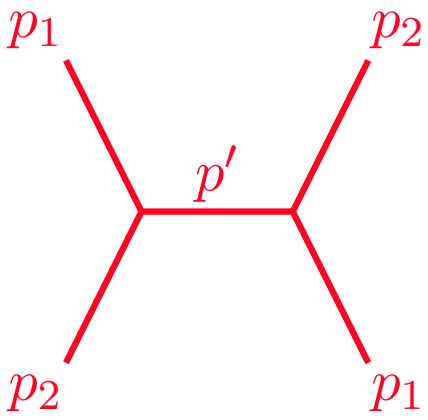
{\hbox{
        \begin{tikzpicture}
            \draw[very thick, WilsonRed] (-1,1) to (-1/2,0) to (-1,-1);
            \draw[very thick,WilsonRed] (-1/2,0) to (1/2,0) to (1,1);
            \draw[very thick, WilsonRed] (1/2,0) to (1,-1);
            \node[font=\small,WilsonRed] at (-1.2,1.2) {$p_1$};
            \node[font=\small,WilsonRed] at (1.2,1.2) {$p_2$};
            \node[font=\small,WilsonRed] at (1.2,-1.2) {$p_1$};
            \node[font=\small,WilsonRed] at (-1.2,-1.2) {$p_2$};
            \node[font=\small,WilsonRed] at (0,.25) {$p'$};
        \end{tikzpicture}
    }}\!\! .
\end{equation}
We prove the relevant identity between crossing kernels in appendix~\ref{app:crosscap crossing}. It directly follows from the Moore--Seiberg consistency conditions.

\newcommand{\MoebSst}[3]{(3*(((#1)-(#2))/(#3))^2-2*(((#1)-(#2))/(#3))^3)}
\newcommand{\MoebAx}[1]{(1-0.34*\MoebSst{#1}{245}{50})*cos(#1)}
\newcommand{\MoebAy}[1]{(0.75-0.35*\MoebSst{#1}{245}{50})*sin(#1)}
\newcommand{\MoebBx}[1]{(0.66+0.34*\MoebSst{#1}{245}{50})*cos(#1)}
\newcommand{\MoebBy}[1]{(0.4+0.35*\MoebSst{#1}{245}{50})*sin(#1)}
\newcommand{\MoebCable}{%
    \draw[very thick, ForestGreen] (0,0) [partial ellipse=295:605:1 and .75];
    \draw[very thick, ForestGreen] (0,0) [partial ellipse=295:605:.66 and .4];
    \draw[very thick, ForestGreen] plot[domain=245:262, samples=12, variable=\t] ({\MoebAx{\t}},{\MoebAy{\t}});
    \draw[very thick, ForestGreen] plot[domain=278:295, samples=12, variable=\t] ({\MoebAx{\t}},{\MoebAy{\t}});
    \draw[very thick, ForestGreen] plot[domain=245:295, samples=30, variable=\t] ({\MoebBx{\t}},{\MoebBy{\t}});}
\newcommand{\OnePtTorus}{%
    \draw[fill=white,draw=none] (-0.4,0) to[out=60,in=120] (0.4,0) to[out=225,in=-45] (-0.4,0);
    \draw[very thick] (1.5,.5) to[out=180, in=0] (0,1) to[out=180,in=180,looseness=2] (0,-1) to[out=0,in=180] (1.5,-.5);
    \draw[thick,bend right=60] (-.5,.1) to (.5,.1);
    \draw[thick, bend left=60] (-.4,0) to (.4,0);}
\newcommand{\TwoPtTorus}{%
    \draw[very thick] (1.5,.5+.75) to[out=180, in=0] (0,1) to[out=180,in=180,looseness=2] (0,-1) to[out=0,in=180] (1.5,-.5-.75);
    \draw[very thick] (1.5,.75-.5) to [out=180,in=180] (1.5,-.75+.5);
    \draw[thick,bend right=60] (-.5,.1) to (.5,.1);
    \draw[thick, bend left=60] (-.4,0) to (.4,0);}

\paragraph{Example: M\"obius strip with a boundary insertion.}
As an example with both a crosscap and a conformal boundary, we next consider the M\"obius strip with FZZT boundary conditions and a boundary insertion of momentum $p_0$. The doubled surface is the once-punctured torus. The BCFT surface sits inside $M_\Sigma$ as a (punctured) M\"obius band whose core is the core of the solid torus. Its boundary, which is an FZZT loop, thus winds twice along the core and once around it. Equivalently, since we can view the M\"obius strip as an annulus with a crosscap for one of its boundaries, we can represent $M_\Sigma$ as the solid torus that appeared in the case of the punctured annulus \eqref{eq:VTQFT annulus one-point boundary channel} by replacing one of the FZZT loops with the crosscap Dehn filling:
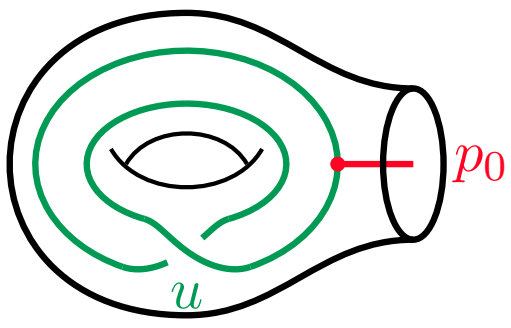
\begin{equation}\label{eq:VTQFT Moebius network}
    \ket{Z_M} = \vartheta_u\!\!\!
    \vcenter{\hbox{
        \begin{tikzpicture}
            \OnePtTorus
            \MoebCable
            \draw[very thick, WilsonRed] (1,0) to (1.5,0);
            \filldraw[WilsonRed] (1,0) circle (1.2pt);
            \node[font=\small, WilsonRed] at (1.95,0) {$p_0$};
            \node[font=\small, ForestGreen] at (0,-.87) {$u$};
            \draw[very thick] (1.5,0) ellipse (.2 and .5);
        \end{tikzpicture}
    }}
    =\!\!\!
    \vcenter
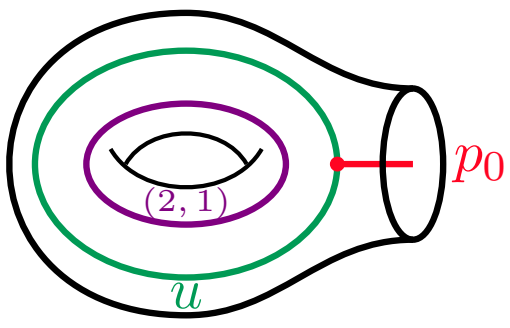
{\hbox{
        \begin{tikzpicture}
            \OnePtTorus
            \draw[very thick, WilsonRed] (1,.0) to (1.5,0);
            \draw[very thick, ForestGreen] (0,.0) ellipse (1 and .75);
            \draw[very thick, violet] (0,.0) ellipse (.66 and .4);
            \filldraw[WilsonRed] (1,.0) circle (1.2pt);
            \node[font=\small, WilsonRed] at (1.95,0) {$p_0$};
            \node[font=\small,ForestGreen] at (0,-.87) {$u$};
            \node[font=\tiny,violet] at (0,-.26) {$(2,1)$};
            \draw[very thick] (1.5,0) ellipse (.2 and .5);
        \end{tikzpicture}
    }}\,.
\end{equation}
Both diagrams are drawn with the blackboard framing. On the right this coincides with the canonical framing of the FZZT loop (as in the case of the annulus), but on the left it does not, which is the origin of the factor $\vartheta_u$. The canonical ribbon of the cable is a collar of the boundary of the M\"obius band. Away from the crossing the band lies in the plane of the page and the two framings agree. However where the two strands cross the band makes a half-twist, and the ribbon of each strand rotates by $\pi$ relative to the page. The FZZT line passes through this region twice, so its canonical framing thus differs from the blackboard framing of the diagram by a full twist, $\vartheta_u^{\frac12}\vartheta_u^{\frac12}=\vartheta_u$.

In the bulk channel, we use the presentation on the right of (\ref{eq:VTQFT Moebius network}) and proceed exactly as in \eqref{eq:VTQFT annulus one-point bulk channel}, trading the solid torus for an $\Omega$ loop along the core of the complementary solid torus. The only difference from that computation is that one of the FZZT loops is replaced with the crosscap Dehn filling. This gives
\begin{align}
    \ket{Z_M} &= \int\frac{\d p}{2i}\,\rho(p)
    \vcenter
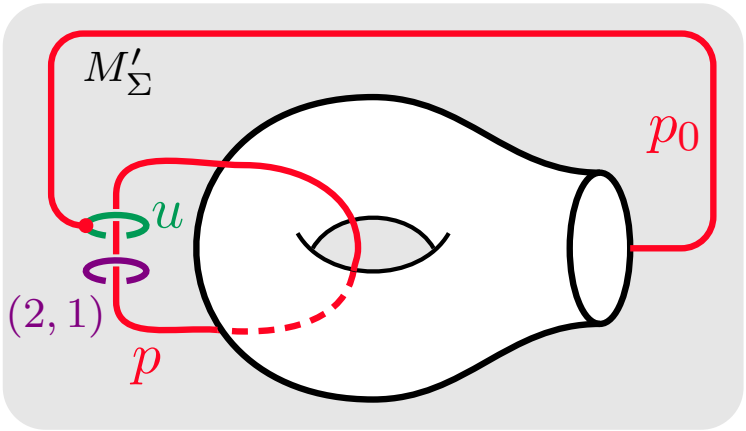
{\hbox{
        \begin{tikzpicture}
            \fill[gray!20, rounded corners=8pt] (-2.45,-1.2) rectangle (2.45,1.62);
            \fill[white] (1.5,.5) to[out=180,in=0] (0,1) to[out=180,in=180,looseness=2] (0,-1) to[out=0,in=180] (1.5,-.5) arc[start angle=-90,end angle=90,x radius=.2,y radius=.5] -- cycle;
            \fill[gray!20] (-0.4,0) to[out=60,in=120] (0.4,0) to[out=225,in=-45] (-0.4,0);
            \draw[very thick, WilsonRed, densely dashed] (-.13,-.15) to[out=-100,in=0] (-.85,-.55) to[out=180,in=-5] (-1.03,-.54);
            \draw[very thick] (1.5,.5) to[out=180, in=0] (0,1) to[out=180,in=180,looseness=2] (0,-1) to[out=0,in=180] (1.5,-.5);
            \draw[thick,bend right=60] (-.5,.1) to (.5,.1);
            \draw[thick, bend left=60] (-.4,0) to (.4,0);
            \draw[very thick] (1.5,0) ellipse (.2 and .5);
            \node[font=\scriptsize] at (-1.68,1.17) {$M'_\Sigma$};
            \node[font=\small, WilsonRed] at (-1.5,-.78) {$p$};
            \node[font=\small, WilsonRed] at (2.0,.75) {$p_0$};
            \draw[very thick, WilsonRed] (-.13,-.15) to[out=80,in=-90] (-.1,0) to[out=90,in=0] (-.85,.55) to[out=180,in=90] (-1.7,.35) -- (-1.7,.26);
            \draw[very thick, WilsonRed] (-1.7,.18) -- (-1.7,-.04);
            \draw[very thick, WilsonRed] (-1.7,-.12) -- (-1.7,-.35) to[out=-90,in=175] (-1.03,-.54);
            \draw[very thick, ForestGreen] (-1.7,.15) [partial ellipse=-70:250:.2 and .07];
            \draw[very thick, violet] (-1.7,-.15) [partial ellipse=-70:250:.2 and .07];
            \draw[very thick, WilsonRed, rounded corners=6pt] (-1.9,.15) -- (-2.13,.15) -- (-2.13,1.42) -- (2.25,1.42) -- (2.25,0) -- (1.7,0);
            \filldraw[WilsonRed] (-1.9,.15) circle (1.2pt);
            \node[font=\small, ForestGreen] at (-1.36,.22) {$u$};
            \node[font=\scriptsize, violet] at (-2.1,-.45) {$(2,1)$};
        \end{tikzpicture}
    }}\nonumber\\
    &= \int\frac{\d p}{2i}\,\rho(p)\,\frac{\vartheta_p^{\frac12}\,\mathbb{K}^{(-1,2)}_{\id p}}{\rho(p)}\,\frac{\mathbb{S}_{up}[p_0]}{\rho(p)}
    \vcenter
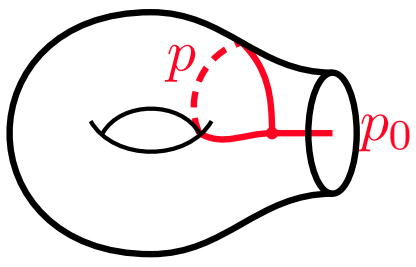
{\hbox{
        \begin{tikzpicture}[scale=.8]
            \draw[very thick, WilsonRed, densely dashed] (.4,0) to[out=40,in=240,bend left=50] (.75,.75);
            \draw[very thick, WilsonRed] (1,0) to[out=180,in=-30] (.4,0);
            \draw[very thick, WilsonRed] (.75,.75) to[out=-45,in=90] (1,0);
            \draw[very thick] (1.5,.5) to[out=180, in=0] (0,1) to[out=180,in=180,looseness=2] (0,-1) to[out=0,in=180] (1.5,-.5);
            \draw[thick,bend right=60] (-.5,.1) to (.5,.1);
            \draw[thick, bend left=60] (-.4,0) to (.4,0);
            \draw[very thick, WilsonRed] (1,.0) to (1.5,0);
            \node[font=\small, WilsonRed] at (1.95,0) {$p_0$};
            \filldraw[WilsonRed] (1,.0) circle (1.2pt);
            \node[font=\small, WilsonRed] at (.25,.575) {$p$};
            \draw[very thick] (1.5,0) ellipse (.2 and .5);
        \end{tikzpicture}
    }}\nonumber\\
    &= \int\frac{\d p}{2i}\,\Gamma(p)\,B^u(p;p_0)\;\vartheta_{p_0}^{\frac14}
    \vcenter
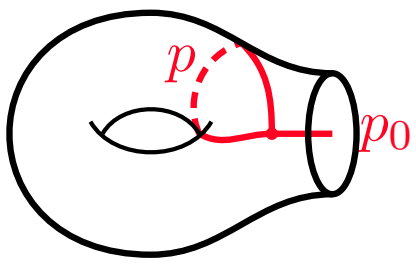
{\hbox{
        \begin{tikzpicture}[scale=.8]
            \draw[very thick, WilsonRed, densely dashed] (.4,0) to[out=40,in=240,bend left=50] (.75,.75);
            \draw[very thick, WilsonRed] (1,0) to[out=180,in=-30] (.4,0);
            \draw[very thick, WilsonRed] (.75,.75) to[out=-45,in=90] (1,0);
            \draw[very thick] (1.5,.5) to[out=180, in=0] (0,1) to[out=180,in=180,looseness=2] (0,-1) to[out=0,in=180] (1.5,-.5);
            \draw[thick,bend right=60] (-.5,.1) to (.5,.1);
            \draw[thick, bend left=60] (-.4,0) to (.4,0);
            \draw[very thick, WilsonRed] (1,.0) to (1.5,0);
            \node[font=\small, WilsonRed] at (1.95,0) {$p_0$};
            \filldraw[WilsonRed] (1,.0) circle (1.2pt);
            \node[font=\small, WilsonRed] at (.25,.575) {$p$};
            \draw[very thick] (1.5,0) ellipse (.2 and .5);
        \end{tikzpicture}
    }}\,.
    \label{eq:VTQFT Moebius closed channel}
\end{align}
The decomposition we find is exactly the expected decomposition of the punctured M\"obius strip in the bulk channel, in which the crosscap emits a closed string with wavefunction $\Gamma(p)/\rho(p)$, which is absorbed by an FZZT disk with a bulk and a boundary insertion. The quarter twist of the external Wilson line plays the same role as in \eqref{eq:VTQFT annulus one-point bulk channel}.

In the boundary channel we instead use the presentation on the left of \eqref{eq:VTQFT Moebius network}. The computation is very similar to the boundary channel decomposition of the annulus with a boundary puncture \eqref{eq:VTQFT annulus one-point boundary channel}, in that we insert a fictitious identity line between two ends of the FZZT loop. One finds
\begin{align}
    \ket{Z_M} &= \vartheta_u\int\frac{\d p'}{2i}\,\rho(p')\,\mathsf{C}_{uup'}
    \vcenter
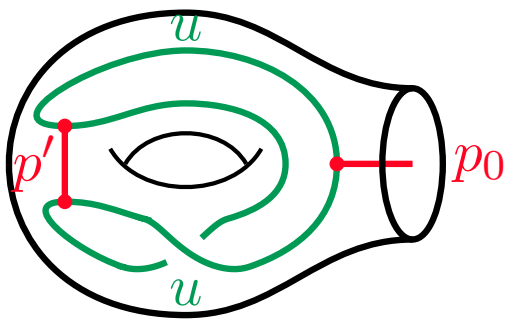
{\hbox{
        \begin{tikzpicture}
            \OnePtTorus
            \draw[very thick, ForestGreen] (-.8,-.25) to[out=180,in=161,looseness=1.5] (-.4226,-.6797)
                -- plot[domain=245:262, samples=12, variable=\t] ({\MoebAx{\t}},{\MoebAy{\t}});
            \draw[very thick, ForestGreen] plot[domain=278:295, samples=12, variable=\t] ({\MoebAx{\t}},{\MoebAy{\t}})
                to[out=16,in=-90] (.66,0) to[out=90,in=0] (0,.4) to[out=180,in=0] (-.8,.25);
            \draw[very thick, ForestGreen] (-.8,-.25) to[out=0,in=164] (-.2789,-.3625)
                -- plot[domain=245:295, samples=30, variable=\t] ({\MoebBx{\t}},{\MoebBy{\t}})
                to[out=19,in=-90] (1,0) to[out=90,in=0] (0,.75) to[out=180,in=180,looseness=1.5] (-.8,.25);
            \draw[very thick, WilsonRed] (-.8,-.25) to (-.8,.25);
            \filldraw[WilsonRed] (-.8,-.25) circle (1.2pt);
            \filldraw[WilsonRed] (-.8,.25) circle (1.2pt);
            \node[font=\small, WilsonRed] at (-1,0) {$p'$};
            \draw[very thick, WilsonRed] (1,0) to (1.5,0);
            \filldraw[WilsonRed] (1,0) circle (1.2pt);
            \node[font=\small, WilsonRed] at (1.95,0) {$p_0$};
            \node[font=\small, ForestGreen] at (0,.9) {$u$};
            \node[font=\small, ForestGreen] at (0,-.85) {$u$};
            \draw[very thick] (1.5,0) ellipse (.2 and .5);
        \end{tikzpicture}
    }}\nonumber\\
    &= \vartheta_u\int\frac{\d p'}{2i}\,\mu_{uu}(p')\,\mathbb{B}^{uu}_{p'}
    \vcenter
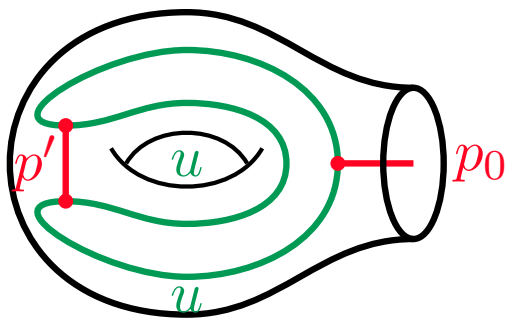
{\hbox{
        \begin{tikzpicture}
            \OnePtTorus
            \draw[very thick, WilsonRed] (1,.0) to (1.5,0);
            \node[font=\small, WilsonRed] at (1.95,0) {$p_0$};
            \node[font=\small,ForestGreen] at (0,0) {$u$};
            \node[font=\small,ForestGreen] at (0,-.9) {$u$};
            \node[font=\small,WilsonRed] at (-1,0) {$p'$};
            \draw[very thick, WilsonRed] (-.8,-.25) to (-.8,.25);
            \draw[very thick, ForestGreen] (-.8,.25) to[out=180,in=180,looseness=1.5] (0,.75) to[out=0,in=90] (1,0);
            \draw[very thick, ForestGreen] (-.8,-.25) to[out=180,in=180,looseness=1.5] (0,-.75) to[out=0,in=-90] (1,0);
            \draw[very thick, ForestGreen] (-.8,.25) to[out=0,in=180] (0,.4) to[out=0,in=90] (.66,0) to[out=-90,in=0] (0,-.4) to[out=180,in=0] (-.8,-.25);
            \filldraw[WilsonRed] (-.8,-.25) circle (1.2pt);
            \filldraw[WilsonRed] (-.8,.25) circle (1.2pt);
            \filldraw[WilsonRed] (1,.0) circle (1.2pt);
            \draw[very thick] (1.5,0) ellipse (.2 and .5);
        \end{tikzpicture}
    }}\nonumber\\
    &= \int\frac{\d p'}{2i}\,\mu_{uu}(p')\,C^{uuu}(p',p',p_0)\;\vartheta_{p'}^{\frac12}
    \vcenter{\hbox{
        \begin{tikzpicture}
            \OnePtTorus
            \draw[very thick, WilsonRed] (.8,.0) to (1.5,0);
            \node[font=\small, WilsonRed] at (1.95,0) {$p_0$};
            \node[font=\small,WilsonRed] at (-1,0) {$p'$};
            \draw[very thick, WilsonRed] (.8,0) to[out=90,in=0] (0,.6) to[out=180,in=90] (-.8,0) to[out=-90,in=180] (0,-.6) to[out=0,in=-90] (.8,0);
            \filldraw[WilsonRed] (.8,.0) circle (1.2pt);
            \draw[very thick] (1.5,0) ellipse (.2 and .5);
        \end{tikzpicture}
    }}\,.
    \label{eq:VTQFT Moebius open channel}
\end{align}
The remaining half-twist $\vartheta_{p'}^{\frac12}$ of the internal Wilson line converts the torus one-point block that it multiplies into the canonically-framed one. 

Crossing symmetry of the M\"obius strip correlator with a boundary puncture amounts to the equality of the decompositions \eqref{eq:VTQFT Moebius closed channel} and \eqref{eq:VTQFT Moebius open channel}. The crossing kernel that relates the blocks in the two channels can be read off from the geometry. In the bulk channel the doubled torus is cut along $\mathsf{c}$ (its longitude), whereas in the boundary channel it is cut along the meridian of $M_\Sigma$, which corresponds to the cycle $[\mathsf{c}]+2[\mathsf{a}]$, where $\mathsf{a}$ is the meridian of the solid torus on the right of \eqref{eq:VTQFT Moebius network}. The change of channel is thus $\mathbb{S}\mathbb{T}^2\mathbb{S}$. The half-twists of the internal lines in \eqref{eq:VTQFT Moebius closed channel} and \eqref{eq:VTQFT Moebius open channel} are implemented as half Dehn twists $\mathbb{T}^\frac12$ about the cuts. Including them gives the M\"obius analog of the torus one-point kernel
\begin{equation}
    \mathbb{P}[p_0]\equiv \mathbb{T}^\frac12\mathbb{S}[p_0]\mathbb{T}^2\mathbb{S}[p_0]\mathbb{T}^\frac12\, .
\end{equation}
For $p_0\ne \id$ an additional phase $\vartheta_{p_0}^{-\frac34}$ is needed so that the kernel implements the modular transformation of the canonically framed blocks (indeed $\vartheta_{p_0}^{-\frac34}\mathbb{P}[p_0]$ is real). We thus arrive at the crossing equation
\begin{equation}
    \vartheta_{p_0}^{-\frac34}\int\frac{\d p}{2i}\Gamma(p)B^u(p;p_0)\mathbb{P}_{pp'}[p_0] \stackrel{!}{=} \mu_{uu}(p')C^{uuu}(p',p',p_0)\, .
\end{equation}
Finally, expressing the BCFT data in terms of crossing kernels we have the identity
\begin{equation}\label{eq:Moebius crossing identity}
    \int\frac{\d p}{2i}\frac{\Gamma(p)\mathbb{S}_{up}[p_0]\mathbb{P}_{pp'}[p_0]}{\rho(p)} \stackrel{!}{=} \vartheta_{p_0}\Fkernel{u}{p'}{p'}{p_0}{u}{u}\, .
\end{equation}
One may loosely regard this as the M\"obius analog of the Virasoro Verlinde formula \eqref{eq:bdry 3pt from crossing 1}, although the analogy is not perfect. It follows from a combination of the $(g,n)=(1,2)$ Moore--Seiberg identity, the hexagon identity and the non-rational Verlinde formula \eqref{eq:bdry 3pt from crossing 1}, but we will not spell out the details here. 

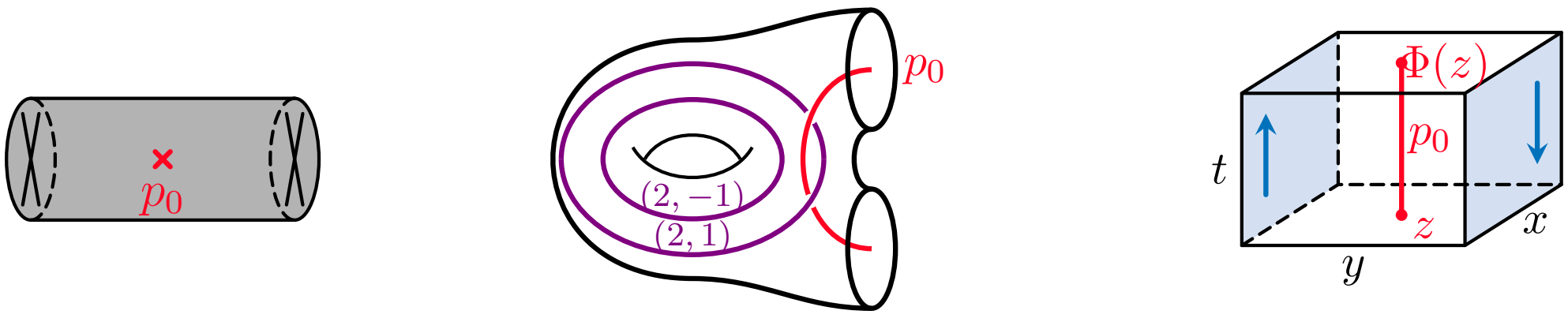
\begin{figure}[t]
\centering
\begin{subfigure}[c]{0.27\textwidth}
\centering
\begin{tikzpicture}[x=0.85cm, y=0.85cm, line cap=round, line join=round]
    \useasboundingbox (-1.6,-1.53) rectangle (1.6,1.53);
    \fill[black!30] (-1.3,.6) -- (1.3,.6) arc[start angle=90, end angle=-90, x radius=.24, y radius=.6] -- (-1.3,-.6) arc[start angle=270, end angle=90, x radius=.24, y radius=.6] -- cycle;
    \draw[thick] (-1.3,.6) -- (1.3,.6);
    \draw[thick] (-1.3,-.6) -- (1.3,-.6);
    \draw[thick] (1.3,-.6) arc[start angle=-90, end angle=90, x radius=.24, y radius=.6];
    \draw[thick, densely dashed] (1.3,.6) arc[start angle=90, end angle=270, x radius=.24, y radius=.6];
    \draw[thick] (-1.3,.6) arc[start angle=90, end angle=270, x radius=.24, y radius=.6];
    \draw[thick, densely dashed] (-1.3,-.6) arc[start angle=-90, end angle=90, x radius=.24, y radius=.6];
    \draw[thick] (1.22,-.45) -- (1.38,.45);
    \draw[thick] (1.38,-.45) -- (1.22,.45);
    \draw[thick] (-1.38,-.45) -- (-1.22,.45);
    \draw[thick] (-1.22,-.45) -- (-1.38,.45);
    \node[cross=3pt, very thick, WilsonRed] at (0,0) {};
    \node[WilsonRed] at (0,-.4) {$p_0$};
\end{tikzpicture}
\subcaption{BCFT surface $\Sigma$}
\label{fig:Klein connecting manifold:a}
\end{subfigure}\hfill%
\begin{subfigure}[c]{0.3\textwidth}
\centering
\begin{tikzpicture}
    \useasboundingbox (-1.4,-1.3) rectangle (2.2,1.3);
    \TwoPtTorus
    \draw[very thick, violet] (0,0)  [partial ellipse=0:180:1.1 and .8];
    \draw[draw=none,fill=white] ({1.1*cos(26)},{.8*sin(26)}) circle (.06);
    \draw[very thick, violet] (0,0) ellipse (.75 and .5);
    \draw[very thick,WilsonRed] (1.5,.75) to[out=180,in=90] (.925,0) to[out=-90,in= 180] (1.5,-.75);
    \draw[draw=none,fill=white] ({1.1*cos(-26)},{.8*sin(-26)}) circle (.06);
    \draw[very thick, violet] (0,0)  [partial ellipse=180:360:1.1 and .8];
    \node[font=\scriptsize,violet] at (0,-.65) {$(2,1)$};
    \node[font=\scriptsize,violet] at (0,-.32) {$(2,-1)$};
    \node[font=\small,WilsonRed] at (1.95,.75) {$p_0$};
    \draw[very thick] (1.5,.75) ellipse (.2 and .5);
    \draw[very thick] (1.5,-.75) ellipse (.2 and .5);
\end{tikzpicture}
\subcaption{$M_K$, crosscap channel}
\label{fig:Klein connecting manifold:b}
\end{subfigure}\hfill%
\begin{subfigure}[c]{0.36\textwidth}
\centering
\begin{tikzpicture}[x=0.85cm, y=0.85cm, line cap=round, line join=round]
    \useasboundingbox (-0.4,-0.68) rectangle (3.5,2.38);
    \coordinate (A) at (0,0);
    \coordinate (B) at (2.2,0);
    \coordinate (C) at (2.2,1.5);
    \coordinate (D) at (0,1.5);
    \coordinate (d) at (.95,.6);
    \fill[RoyalBlue!15] (A) -- ($(A)+(d)$) -- ($(D)+(d)$) -- (D) -- cycle;
    \fill[RoyalBlue!15] (B) -- ($(B)+(d)$) -- ($(C)+(d)$) -- (C) -- cycle;
    \draw[thick, densely dashed] (A) -- ($(A)+(d)$) -- ($(B)+(d)$);
    \draw[thick, densely dashed] ($(A)+(d)$) -- ($(D)+(d)$);
    \draw[very thick, WilsonRed] ($(1.1,0)+.5*(d)$) -- ($(1.1,1.5)+.5*(d)$);
    \filldraw[WilsonRed] ($(1.1,0)+.5*(d)$) circle (1.2pt);
    \filldraw[WilsonRed] ($(1.1,1.5)+.5*(d)$) circle (1.2pt);
    \draw[thick] (A) -- (B) -- (C) -- (D) -- cycle;
    \draw[thick] (D) -- ($(D)+(d)$) -- ($(C)+(d)$) -- (C);
    \draw[thick] (B) -- ($(B)+(d)$) -- ($(C)+(d)$);
    \draw[very thick, RoyalBlue, -stealth] ($(A)+.25*(d)+(0,.35)$) -- ($(A)+.25*(d)+(0,1.15)$);
    \draw[very thick, RoyalBlue, -stealth] ($(B)+.75*(d)+(0,1.15)$) -- ($(B)+.75*(d)+(0,.35)$);
    \node[font=\small, WilsonRed] at ($(1.1,.75)+.5*(d)+(.28,0)$) {$p_0$};
    \node[font=\small, WilsonRed] at ($(1.1,0)+.5*(d)+(.22,-.13)$) {$z$};
    \node[font=\small, WilsonRed] at ($(1.1,1.5)+.5*(d)+(.42,-.03)$) {$\Phi(z)$};
    \node[font=\small] at (1.1,-.25) {$y$};
    \node[font=\small] at (-.22,.75) {$t$};
    \node[font=\small] at ($(B)+.5*(d)+(.22,-.08)$) {$x$};
\end{tikzpicture}
\subcaption{$M_K$, loop channel}
\label{fig:Klein connecting manifold:c}
\end{subfigure}
\caption{The connecting three-manifold $M_K$ for the Klein bottle with a bulk insertion. (\subref{fig:Klein connecting manifold:a}) The BCFT surface, a cylinder with a crosscap on either end. (\subref{fig:Klein connecting manifold:b}) The presentation of $M_K$ adapted to the crosscap channel: the solid torus of the annulus with a bulk puncture, but with both FZZT loops replaced by crosscap fillings. (\subref{fig:Klein connecting manifold:c}) The presentation adapted to the loop channel: the mapping torus of the annulus $A=S^1_x\times[0,1]_t$.}
\label{fig:Klein connecting manifold}
\end{figure}

\paragraph{Example: Klein bottle with a bulk insertion.}
Finally, we consider the Klein bottle with a bulk insertion. In this case the orientation double cover is a torus with two punctures, similarly to the case of the annulus with a bulk puncture. We represent the doubled torus as $\widehat{\Sigma} = S^1_x\times S^1_y$, with $x\sim x+2\pi$, $y\sim y+2\pi$. The involution $\Phi$ exchanges the $x$-circles $y = y_1$ and $y=y_1+\pi$ as well as the $y$-circles $x=x_1$ and $x= -x_1$. The bulk insertion is lifted to the punctures $z = (x_0,y_0)$ and its image $\Phi(z)$. The state in the Hilbert space of the twice-punctured torus that corresponds to the Liouville correlator is prepared by the connecting three-manifold
\begin{equation}
    M_K = \big(S^1_x\times S^1_y\times[0,1]_t\big)\big/\big((x,y,t)\sim(-x,y+\pi,1-t)\big)\,,
\end{equation}
with the bulk Wilson line running along $\{z\}\times [0,1]$. Unlike most of the previous examples we've considered, $M_K$ is not a handlebody. We will use two different presentations of it, each of which is adapted to a particular channel. See figure~\ref{fig:Klein connecting manifold}.

There are two channels in which we can decompose the Klein bottle correlator. In either channel it is a closed string that propagates, so our usual terminology of bulk and boundary channels does not suffice to distinguish them. In the ``crosscap channel'' each crosscap emits a closed string, whereas in the ``loop channel'' the closed string instead runs in a loop with an insertion of the orientation reversal $\Omega$. 

In the crosscap channel, the Klein bottle is viewed as the cylinder $[0,\pi]_x\times S^1_y$ capped off by crosscaps at $x=0$ and $x=\pi$. Thus $M_K$ corresponds to the solid torus that appeared in the annulus bulk one-point example in section~\ref{subsec:VTQFT general boundaries}, with both FZZT loops replaced by crosscap Dehn fillings, as shown in figure~\ref{fig:Klein connecting manifold:b}.\footnote{Notice that in figure~\ref{fig:Klein connecting manifold:b} the two Dehn fillings $(2,1)$ and $(2,-1)$ have opposite orientation because the corresponding crosscaps close off opposite ends of the cylinder. It is the 3d counterpart of the fact that the crosscap states enter the Klein bottle correlator as a bra and a ket.} The conformal block decomposition then proceeds as in the bulk channel computation for the annulus \eqref{eq:VTQFT annulus bulk one-point complement}--\eqref{eq:VTQFT annulus bulk one-point bulk channel}, giving
\begin{align}
    \ket{Z_K} &= \int\frac{\d p'}{2i}\,\rho(p')
    \vcenter
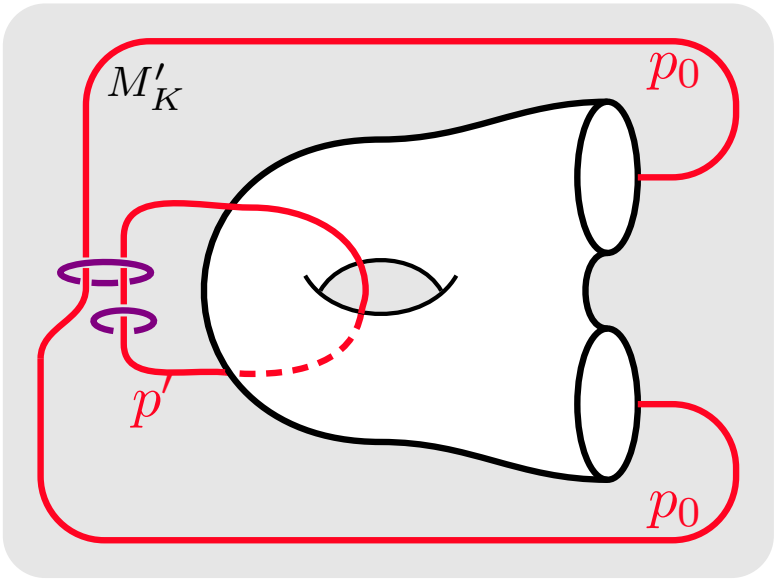
{\hbox{
        \begin{tikzpicture}
            \fill[gray!20, rounded corners=8pt] (-2.5,-1.9) rectangle (2.6,1.9);
            \fill[white] (1.5,1.25) to[out=180,in=0] (0,1) to[out=180,in=180,looseness=2] (0,-1) to[out=0,in=180] (1.5,-1.25) arc[start angle=-90,end angle=90,x radius=.2,y radius=.5] to[out=180,in=180] (1.5,.25) arc[start angle=-90,end angle=90,x radius=.2,y radius=.5] -- cycle;
            \fill[gray!20] (-0.4,0) to[out=60,in=120] (0.4,0) to[out=225,in=-45] (-0.4,0);
            \draw[very thick, WilsonRed, densely dashed] (-.13,-.15) to[out=-100,in=0] (-.85,-.55) to[out=180,in=-5] (-1.03,-.54);
            \draw[very thick] (1.5,1.25) to[out=180, in=0] (0,1) to[out=180,in=180,looseness=2] (0,-1) to[out=0,in=180] (1.5,-1.25);
            \draw[very thick] (1.5,.25) to [out=180,in=180] (1.5,-.25);
            \draw[thick,bend right=60] (-.5,.1) to (.5,.1);
            \draw[thick, bend left=60] (-.4,0) to (.4,0);
            \draw[very thick] (1.5,.75) ellipse (.2 and .5);
            \draw[very thick] (1.5,-.75) ellipse (.2 and .5);
            \draw[very thick, WilsonRed] (-.13,-.15) to[out=80,in=-90] (-.1,0) to[out=90,in=0] (-.85,.55) to[out=180,in=90] (-1.7,.35) -- (-1.7,.22);
            \draw[very thick, WilsonRed] (-1.7,.15) -- (-1.7,-.09);
            \draw[very thick, WilsonRed] (-1.7,-.17) -- (-1.7,-.35) to[out=-90,in=175] (-1.03,-.54);
            \draw[very thick, WilsonRed, rounded corners=12pt] (1.7,.75) -- (2.35,.75) -- (2.35,1.65) -- (-1.95,1.65) -- (-1.95,.22);
            \draw[very thick, WilsonRed] (-1.95,.15) -- (-1.95,.02) to[out=-90,in=90] (-2.25,-.45);
            \draw[very thick, WilsonRed, rounded corners=12pt] (-2.25,-.45) -- (-2.25,-1.65) -- (2.35,-1.65) -- (2.35,-.75) -- (1.7,-.75);
            \draw[very thick, violet] (-1.82,.12) [partial ellipse=-58:236:.3 and .07];
            \draw[very thick, violet] (-1.82,.12) [partial ellipse=252:286:.3 and .07];
            \draw[very thick, violet] (-1.7,-.2) [partial ellipse=-70:250:.2 and .07];
            \node[font=\small, WilsonRed] at (-1.5,-.72) {$p'$};
            \node[font=\small, WilsonRed] at (1.95,1.45) {$p_0$};
            \node[font=\small, WilsonRed] at (1.95,-1.45) {$p_0$};
            \node[font=\scriptsize] at (-1.55,1.35) {$M'_K$};
        \end{tikzpicture}
    }}\nonumber\\
    &= \int \frac{\d p}{2i} \int \frac{\d p'}{2i}\,\Gamma(p)\,\Gamma(p')\, C(p,p',p_0)
    \vcenter
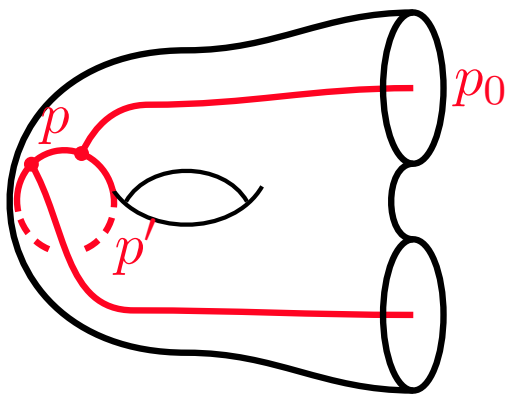
{\hbox{
        \begin{tikzpicture}
            \coordinate (c) at (-.8,0);
            \begin{scope}[rotate around={12:(c)}]
                \draw[very thick, WilsonRed, densely dashed] (c) ++(.32,0) arc[start angle=0, end angle=-180, x radius=.32, y radius=.34];
                \coordinate (vR) at ($(c)+(58:.32 and .34)$);
                \coordinate (vL) at ($(c)+(122:.32 and .34)$);
            \end{scope}
            \draw[white, line width=4pt, shorten <=8pt] (vL) to[out=-60,in=180] (-.35,-.72);
            \TwoPtTorus
            \begin{scope}[rotate around={12:(c)}]
                \draw[very thick, WilsonRed] (c) ++(.32,0) arc[start angle=0, end angle=180, x radius=.32, y radius=.34];
            \end{scope}
            \draw[very thick, WilsonRed] (vR) to[out=65,in=180] (-.25,.64) to[out=0,in=180] (1.5,.75);
            \draw[very thick, WilsonRed] (vL) to[out=-60,in=180] (-.35,-.72) to[out=0,in=180] (1.5,-.75);
            \filldraw[WilsonRed] (vR) circle (1.2pt);
            \filldraw[WilsonRed] (vL) circle (1.2pt);
            \draw[very thick] (1.5,.75) ellipse (.2 and .5);
            \draw[very thick] (1.5,-.75) ellipse (.2 and .5);
            \node[font=\small,WilsonRed] at (1.95,.75) {$p_0$};
            \node[font=\small,WilsonRed] at (-.87,.5) {$p$};
            \node[font=\small,WilsonRed] at (-.33,-.3) {$p'$};
        \end{tikzpicture}
    }}\,.
    \label{eq:VTQFT Klein crosscap channel}
\end{align}
In this channel each crosscap emits a closed string with wavefunction $\Gamma/\rho$, which meet the bulk insertion at a three-punctured sphere, contributing the DOZZ structure constant $C$.

In the loop channel the Klein bottle correlator is formulated as a trace over the closed-string Hilbert space with an insertion of the orientation reversal $\Omega$. In this channel we cut $M_K$ along the annulus that sits over the $x$-circle $\{y=0\}$. This presents it as the mapping torus of the annulus $A = S^1_x\times[0,1]_t$ shown in figure~\ref{fig:Klein connecting manifold:c}:
\begin{equation}\label{eq:Klein mapping torus}
    M_K = \big(A\times[0,\pi]\big)\big/\big((x,t,\pi)\sim(\iota(x,t),0)\big)\,,\qquad \iota(x,t)=(-x,1-t)\,.
\end{equation}

We can think of $x$ and $t$ as the longitude and latitude on a sphere, so that the annulus is a sphere with two polar caps removed. $\iota$ then corresponds to a rotation by $\pi$ about an axis that passes through the equator, which exchanges the two poles. It is the three-dimensional analog of the orientation reversal $\Omega$. The resulting mapping torus is thus $S^2 \times S^1$, and so we have
\begin{equation}
    M_K = \big(S^2\times S^1\big)\setminus \nu(\kappa)\,,
\end{equation}
where $\kappa$ is the curve swept out by the poles, and $\nu(\kappa)$ is a tubular neighborhood of that curve (swept out by the caps). $\kappa$ winds twice around the $S^1$, and its two strands are exchanged by $\iota$. The bulk Wilson line $p_0$ stretches between the two strands of $\kappa$. Thus this configuration prepares a state in the Hilbert space of the torus with two punctures.

To evaluate the corresponding state in VTQFT, we compute the inner product between this state and a necklace channel torus two-point block, where the internal momenta $q,q'$ flow through the two $x$-circles $\{y=0\}$ and $\{y=\pi\}$. In computing the inner product with the state described above, we glue in the necklace channel block. This gluing closes $M_K$ into $S^2\times S^1$, and the two internal Wilson lines with momenta $q,q'$ trace out the two strands of $\kappa$. We present $S^2\times S^1$ as $S^3$ with an $\Omega$ loop encircling the two strands $q,q'$. Their canonical framings make a half-twist when the two strands cross, so relative to the blackboard framing each carries a half twist. All together, the inner product is computed by the following Wilson line network in $S^3$:
\begin{align}
    \braket{\mathcal{F}^{\text{necklace}}_{q,q'}|Z_K} &= \vartheta_q^{\frac12}\vartheta_{q'}^{\frac12}\int\frac{\d p}{2i}\,\rho(p)\!\!\!\!
    \vcenter{\hbox{
        \begin{tikzpicture}
            \draw[very thick, WilsonRed] (0,-1) [partial ellipse=0:180:.95 and .22];
            \draw[white, line width=4pt] (-.45,-1.15) -- (-.45,-.6);
            \draw[white, line width=4pt] (.45,-1.15) -- (.45,-.6);
            \draw[very thick, WilsonRed] (-.45,1.3) to[out=90,in=90,looseness=1.1] (2.1,1.3) -- (2.1,-1.5) to[out=-90,in=-90,looseness=1.1] (-.45,-1.5);
            \draw[very thick, WilsonRed] (.45,1.3) to[out=90,in=90,looseness=1.5] (1.4,1.3) -- (1.4,-1.5) to[out=-90,in=-90,looseness=1.5] (.45,-1.5);
            \draw[very thick, WilsonRed] (-.45,-1.5) -- (-.45,.35) to[out=90,in=-90] (.45,1.3);
            \draw[very thick, WilsonRed] (.45,-1.5) -- (.45,.35);
            \draw[white, line width=5pt, shorten <=4pt, shorten >=4pt] (.45,.35) to[out=90,in=-90] (-.45,1.3);
            \draw[very thick, WilsonRed] (.45,.35) to[out=90,in=-90] (-.45,1.3);
            \draw[very thick, WilsonRed] (-.45,-.2) -- (.45,-.2);
            \filldraw[WilsonRed] (-.45,-.2) circle (1.2pt);
            \filldraw[WilsonRed] (.45,-.2) circle (1.2pt);
            \draw[white, line width=4pt] (0,-1) [partial ellipse=205:335:.95 and .22];
            \draw[very thick, WilsonRed] (0,-1) [partial ellipse=180:360:.95 and .22];
            \node[font=\small, WilsonRed] at (-.7,-.6) {$q$};
            \node[font=\small, WilsonRed] at (.72,-.6) {$q'$};
            \node[font=\small, WilsonRed] at (-.72,.15) {$q'$};
            \node[font=\small, WilsonRed] at (.7,.15) {$q$};
            \node[font=\small, WilsonRed] at (0,.03) {$p_0$};
            \node[font=\small, WilsonRed] at (-1.2,-1) {$p$};
        \end{tikzpicture}
    }}
    = \vartheta_q\,\frac{\delta(q-q')}{\rho(q)} \!\!
    \vcenter{\hbox{
        \begin{tikzpicture}
            \draw[very thick, WilsonRed] (-.45,1.3) to[out=90,in=90,looseness=1.1] (2.1,1.3) -- (2.1,-1.5) to[out=-90,in=-90,looseness=1.1] (-.45,-1.5);
            \draw[very thick, WilsonRed] (.45,1.3) to[out=90,in=90,looseness=1.5] (1.4,1.3) -- (1.4,-1.5) to[out=-90,in=-90,looseness=1.5] (.45,-1.5);
            \draw[very thick, WilsonRed] (-.45,-1.5) to[out=90,in=90,looseness=1.8] (.45,-1.5);
            \draw[very thick, WilsonRed] (-.45,-.5) to[out=-90,in=-90,looseness=1.8] (.45,-.5);
            \draw[very thick, WilsonRed] (-.45,-.5) -- (-.45,.35) to[out=90,in=-90] (.45,1.3);
            \draw[very thick, WilsonRed] (.45,-.5) -- (.45,.35);
            \draw[white, line width=5pt, shorten <=4pt, shorten >=4pt] (.45,.35) to[out=90,in=-90] (-.45,1.3);
            \draw[very thick, WilsonRed] (.45,.35) to[out=90,in=-90] (-.45,1.3);
            \draw[very thick, WilsonRed] (-.45,-.2) -- (.45,-.2);
            \filldraw[WilsonRed] (-.45,-.2) circle (1.2pt);
            \filldraw[WilsonRed] (.45,-.2) circle (1.2pt);
            \node[font=\small, WilsonRed] at (2.35,0) {$q$};
            \node[font=\small, WilsonRed] at (0,.03) {$p_0$};
        \end{tikzpicture}
    }}\!\!\!\!\nonumber\\
    &= \vartheta_q\,\mathbb{B}^{qq}_{\id}\;\frac{\delta(q-q')}{\rho(q)}
    \vcenter{\hbox{
        \begin{tikzpicture}[scale=.85]
            \draw[very thick, WilsonRed] (0,0) ellipse (.9 and .6);
            \draw[very thick, WilsonRed] (-.9,0) -- (.9,0);
            \filldraw[WilsonRed] (-.9,0) circle (1.2pt);
            \filldraw[WilsonRed] (.9,0) circle (1.2pt);
            \node[font=\small, WilsonRed] at (0,.82) {$q$};
            \node[font=\small, WilsonRed] at (0,-.82) {$q$};
            \node[font=\small, WilsonRed] at (0,.2) {$p_0$};
        \end{tikzpicture}
    }}
    = \frac{\delta(q-q')}{\rho(q)\,C(q,q,p_0)}\,.
    \label{eq:VTQFT Klein loop inner product}
\end{align}
In the first step, the $\Omega$ loop projects the pair of lines that passes through it onto the identity line, which cuts the two lines and reconnects them on either side with the coefficient $\delta(q-q')/\rho(q)$. In the second step we undid the crossing with the braiding phase $\mathbb{B}^{qq}_\id$, which cancels the framing factor.

Putting everything together, we multiply by the density $\rho(q)\rho(q')C(q,q',p_0)^2$ of the necklace channel as in \eqref{eq:ZSigma} and finally arrive at the loop-channel decomposition
\begin{equation}\label{eq:VTQFT Klein loop channel}
    \ket{Z_K} = \int\frac{\d q}{2i}\,\rho(q)\,C(q,q,p_0)
    \vcenter
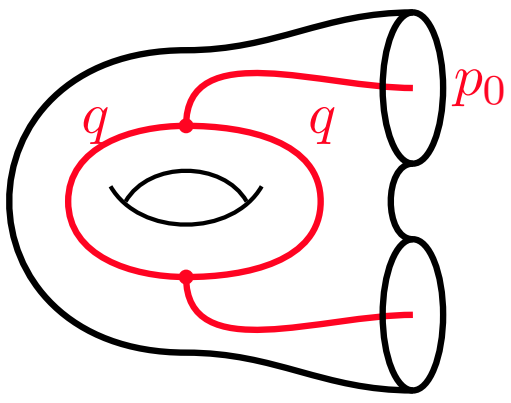
{\hbox{
        \begin{tikzpicture}
            \draw[very thick, WilsonRed] (1.5,0.75) to[out=180,in=90] (0,0.5) to[out=180,in=90] (-0.78,0) to[out=-90,in=180] (0,-0.5) to[out=0,in=-90] (.89,0) to[out=90,in=0] (0,0.5);
            \draw[very thick, WilsonRed] (0,-.5) to[out=-90,in=180] (1.5,-0.75);
            \filldraw[WilsonRed] (0,.5) circle (1.2pt);
            \filldraw[WilsonRed] (0,-.5) circle (1.2pt);
            \TwoPtTorus
            \draw[very thick] (1.5,.75) ellipse (.2 and .5);
            \draw[very thick] (1.5,-.75) ellipse (.2 and .5);
            \node[font=\small,WilsonRed] at (1.95,.75) {$p_0$};
            \node[font=\small,WilsonRed] at (-0.6,0.5) {$q$};
            \node[font=\small,WilsonRed] at (0.9,0.5) {$q$};
        \end{tikzpicture}
    }}\,.
\end{equation}
The resulting coefficient $\rho(q)C(q,q,p_0)$ is that of the bulk torus one-point function. But it is multiplying the ``diagonal'' holomorphic torus two-point block in the necklace channel, with both internal lines carrying the same weight $q$ (rather than the torus one-point blocks). This reflects the fact that the two observables differ only in how internal momenta are glued. The orientation reversal $\Omega$ exchanges the left- and right-moving descendants, which sews the holomorphic and antiholomorphic halves of the trace into a single holomorphic trace with two insertions.

The decompositions \eqref{eq:VTQFT Klein crosscap channel} and \eqref{eq:VTQFT Klein loop channel} are two evaluations of the same state in VTQFT. Their equivalence is the statement of crossing symmetry of the Klein bottle correlator in Liouville CFT. This can be rephrased as the crossing kernel identity
\begin{equation}\label{eq:Klein crossing identity}
    \Gamma(p)\,\Gamma(p')\,C(p,p',p_0)\stackrel{!}{=}\int\frac{\d q}{2i}\;\rho(q)\,C(q,q,p_0)\;\mathbb{K}^{\rm loop\to crosscap}_{qq;\,pp'}\,,
\end{equation}
where $\mathbb{K}^{\rm loop\to crosscap}$ is the crossing kernel that expresses the necklace-channel blocks of the loop channel in terms of those of the crosscap channel:
\begin{equation}
    \mathbb{K}^{\rm loop\to crosscap}_{qq';pp'} = \ex^{-\pi i(h_0+h_p-h_{p'})}\int\frac{\d r}{2i}\Fkernel{q'}{r}{p_0}{p_0}{q}{q}\mathbb{S}_{qp}[r]\Fkernel{r}{p'}{p_0}{p}{p}{p_0}\, .
\end{equation}
The crossing kernel identity (\ref{eq:Klein crossing identity}) can be shown to follow from \eqref{eq:Moebius crossing identity} and \eqref{eq:RP2 after disk identity} together with standard properties of the crossing kernels, but we omit the details.

\section*{Acknowledgments}
It is a pleasure to thank Zohar Komargodski, Diego Liska, Boris Post, Ioannis Tsiares and Diandian Wang for helpful discussions.
S.C. was supported by U.S. Department of Energy grant DE-SC0026551, and thanks the organizers of the Amsterdam String Summer Workshop for hospitality during the course of this work.
L.E. was supported by the European Research Council (ERC) under the European Union’s Horizon 2020 research and innovation programme (grant agreement No 101115511). 
VAR is supported by the University of California President’s Postdoctoral Fellowship.

\paragraph{Statement of AI use.} 
This work was started before the rise of AI tools and almost all of the computations in the main text were done by hand.
We acknowledge the use of GPT Codex models 5.5/5.6/6.0 (OpenAI)
and Claude Opus 4.8/5.0/5.5 and Fable 5.0 (Anthropic) for independent cross checks, drawing figures, assisting in finding the arguments presented in appendices~\ref{app:crossing kernel identities} and \ref{app:crosscap crossing}, as well as editing the appendices~\ref{app:additional details of FZZT bootstrap} and \ref{app:ZZ finite formulas}. All the results were independently derived and verified by the authors, who take sole responsibility for
the material presented.

\appendix

\section{Wavefunctions in Liouville BCFT}
\label{sec:wavefunctions}

Here we briefly review the bootstrap of ZZ \cite{Zamolodchikov:2001ah}, FZZT \cite{Fateev:2000ik,Teschner:2000md}, and crosscap \cite{Hikida:2002bt} wavefunctions. 
For boundaries these are disk bulk one-point functions; the crosscap coefficient $\Gamma(P)$ used below is $\rho(P)$ times the corresponding $\mathbb{RP}^2$ bulk one-point function.
These can all be obtained from the modular bootstrap of the cylinder and Möbius strip partition functions. For boundary states, we follow the conventions of \cite{Collier:2023cyw,Collier:2024mlg}.

Boundary states in Liouville, as in any BCFT, can be expanded in the basis of Ishibashi states as
\begin{align}
\ket{\mathrm{ZZ}_{\langle m,n\rangle}}&=\int_0^\infty\!\!\d P\, \rho(P) \psi_{\langle m,n\rangle}(P)\ket{V_P}\!\rangle \,, 
\\
\ket{\mathrm{FZZT}_s}&=\int_0^\infty\!\!\d P\, \rho(P) \psi_s(P)\ket{V_P}\!\rangle \,,
\end{align}
for some wavefunctions $\psi_{\langle m,n\rangle}(P)$ and $\psi_s(P)$ that can be determined from the modular bootstrap. 
Ishibashi states $\ket{V_P}\!\rangle$ are associated with every diagonal primary state in the bulk spectrum. They solve the conformal boundary conditions $(L_n-\widetilde{L}_{-n})\ket{V_P}\!\rangle = 0$, and in particular satisfy
\begin{align}
\langle\!\bra{V_P} \ex^{-\pi t(L_0+\widetilde{L}_0-\frac{c}{12})}\ket{V_{P'}}\!\rangle=\frac{\delta(P-P')+\delta(P+P')}{\rho(P)}\chi_{P}(i t) \,,
\end{align}
where the LHS describes the overlap of the Ishibashi states after Hamiltonian evolution on a cylinder with unit radius and length $\pi t$. 
Here, 
\begin{align}
\chi_P(\tau)=\frac{q^{P^2}}{\eta(\tau)} \,, \qquad q=\ex^{2\pi i \tau} \,,
\end{align}
is the non-degenerate Virasoro character of the primary state with momentum $P$. On the other hand, the degenerate Virasoro characters are given by
\begin{align}
\chi_{\langle m,n\rangle}(\tau)=\frac{q^{-\frac{1}{4}(m b + n b^{-1})^2}-q^{-\frac{1}{4}(m b - n b^{-1})^2}}{\eta(\tau)} \,, \qquad m,n\in\mathbb{Z}_{\geq 1} \,.
\end{align}

The crosscap state can similarly be expanded in terms of crosscap Ishibashi states as
\begin{align}\label{eq:crosscap state}
\ket{\mathrm{C}}=\int_0^\infty\!\!\d P\, \Gamma(P)\ket{V_P}\!\rangle_{\mathrm{C}} \,,  \qquad \ket{V_P}\!\rangle_{\mathrm{C}}=\ex^{\pi i (L_0-h_P)}\ket{V_P}\!\rangle \,.
\end{align}
The crosscap Ishibashi states $\ket{V_P}\!\rangle_{\mathrm{C}}$ satisfy the condition $(L_n-(-1)^n\widetilde{L}_{-n})\ket{V_P}\!\rangle_{\mathrm{C}} = 0$, and in particular satisfy\footnote{Our conventions for the crosscap Ishibashi states and hatted characters follow \cite{Blumenhagen:2009zz}, while the bulk state normalization includes $1/\rho(P)$ as in the rest of this paper.}
\begin{align}\label{eq:bdry-crosscap Ishibashi overlap}
\langle\!\bra{V_P} \ex^{-\pi t(L_0+\widetilde{L}_0-\frac{c}{12})}\ket{V_{P'}}\!\rangle_{\mathrm{C}}=\frac{\delta(P-P')+\delta(P+P')}{\rho(P)}\widehat{\chi}_{P}(it) \,,
\end{align}
where the hatted character is defined by
\begin{align}
\widehat{\chi}_P(\tau)=\ex^{-\pi i(h_P-\frac{c}{24})}\chi_P(\tau+\tfrac{1}{2})
=\frac{\ex^{\frac{\pi i}{24}}q^{P^2}}{\eta(\tau+\tfrac{1}{2})} \,.
\end{align}

The defining property of the $\mathrm{ZZ}_{\langle m,n\rangle}$ boundary state is that the cylinder partition function, when interpreted as a trace over the strip Hilbert space between a $\mathrm{ZZ}_{\langle1,1\rangle}$ and a $\mathrm{ZZ}_{\langle m,n\rangle}$ boundary, contains only the degenerate character $\chi_{\langle m,n\rangle}$. The cylinder modular bootstrap depicted in figure \ref{fig:cylinder modular bootstrap}, 
\begin{align}
\begin{tikzpicture}[baseline={([yshift=-.5ex]current bounding box.center)}]
    \begin{scope}[shift={(0,1.65)}]
        \filldraw[bcft surface] (-1.05,-0.44) -- (1.05,-0.44) -- (1.05,0.44) -- (-1.05,0.44) -- cycle;
        \filldraw[bcft surface] (-1.05,0) ellipse (0.28 and 0.44);
        \fill[black!30] (1.05,0) ellipse (0.28 and 0.44);
        \draw[black, thick] (1.05,0.44) arc[start angle=90,end angle=-90,x radius=0.28,y radius=0.44];
        \draw[black, thick, dashed] (1.05,0.44) arc[start angle=90,end angle=270,x radius=0.28,y radius=0.44];
        \node[bcft label] at (-1.75,0) {$\langle1,1\rangle$};
        \node[bcft label] at (1.8,0) {$\langle m,n\rangle$};
    \end{scope}
\end{tikzpicture}
\Rightarrow \int_0^\infty\!\!\d P\, & \rho(P) \psi_{\langle1,1\rangle}(P) \psi_{\langle m,n\rangle}(P)\chi_P(i t) \nonumber\\
&= \tr_{\mathcal{H}_{\langle1,1\rangle,\langle m,n\rangle}}\!\ex^{-\frac{2\pi}{t}(L_0-\frac{c}{24})} 
\overset{!}{=} \chi_{\langle m,n\rangle}(\tfrac{i}{t}) \,,
\end{align}
then leads to the wavefunction
\begin{equation}\label{eq:ZZ wavefunction}
\psi_{\langle m,n\rangle}(P)=\frac{4\sqrt{2}\sinh(2\pi m b P)\sinh(2\pi n b^{-1} P)}{\rho(P)} \,.
\end{equation}
The defining property of the FZZT boundary state is that the cylinder partition function, as a trace over the strip Hilbert space between a $\mathrm{ZZ}_{\langle1,1\rangle}$ and a $\mathrm{FZZT}_s$ boundary, contains only the non-degenerate character $\chi_s$. The same modular bootstrap
\begin{align}
\begin{tikzpicture}[baseline={([yshift=-.5ex]current bounding box.center)}]
    \begin{scope}[shift={(0,1.65)}]
        \filldraw[bcft surface] (-1.05,-0.44) -- (1.05,-0.44) -- (1.05,0.44) -- (-1.05,0.44) -- cycle;
        \filldraw[bcft surface] (-1.05,0) ellipse (0.28 and 0.44);
        \fill[black!30] (1.05,0) ellipse (0.28 and 0.44);
        \draw[black, thick] (1.05,0.44) arc[start angle=90,end angle=-90,x radius=0.28,y radius=0.44];
        \draw[black, thick, dashed] (1.05,0.44) arc[start angle=90,end angle=270,x radius=0.28,y radius=0.44];
        \node[bcft label] at (-1.75,0) {$\langle1,1\rangle$};
        \node[bcft label] at (1.5,0) {$s$};
    \end{scope}
\end{tikzpicture}
\Rightarrow \int_0^\infty\!\!\d P\, & \rho(P) \psi_{\langle1,1\rangle}(P) \psi_{s}(P)\chi_P(i t) \nonumber\\
&= \tr_{\mathcal{H}_{\langle1,1\rangle,s}}\!\ex^{-\frac{2\pi}{t}(L_0-\frac{c}{24})} 
\overset{!}{=} \chi_{s}(\tfrac{i}{t}) \,,
\end{align}
leads to the wavefunction
\begin{equation}\label{eq:FZZT wavefunction app}
\psi_s(P)=\frac{2\sqrt{2}\cos(4\pi s P)}{\rho(P)} \,.
\end{equation}

Finally, the defining property of the crosscap state is that the Möbius strip partition function, in the open channel with $\mathrm{ZZ}_{\langle1,1\rangle}$ boundary conditions, again contains only the (degenerate) identity character. This time the trace is twisted by the orientation-reversing involution, which we denote by $\Omega$, with the vacuum taken to be even. The Möbius modular bootstrap
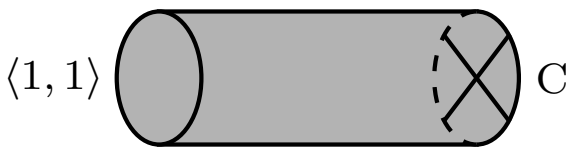
\begin{align}
\begin{tikzpicture}[baseline={([yshift=-.5ex]current bounding box.center)}]
    \begin{scope}[shift={(0,1.65)}]
        \filldraw[bcft surface] (-1.05,-0.44) -- (1.05,-0.44) -- (1.05,0.44) -- (-1.05,0.44) -- cycle;
        \filldraw[bcft surface] (-1.05,0) ellipse (0.28 and 0.44);
        \fill[black!30] (1.05,0) ellipse (0.28 and 0.44);
        \draw[black, thick] (1.05,0.44) arc[start angle=90,end angle=-90,x radius=0.28,y radius=0.44];
        \draw[black, thick, dashed] (1.05,0.44) arc[start angle=90,end angle=270,x radius=0.28,y radius=0.44];
        \draw[black, thick] (1.05-0.22,0.44-0.15) -- (1.05+0.22,-0.44+0.15);
        \draw[black, thick] (1.05+0.22,0.44-0.15) -- (1.05-0.22,-0.44+0.15);
        \node[bcft label] at (-1.75,0) {$\langle1,1\rangle$};
        \node[bcft label] at (1.55,0) {$\mathrm{C}$};
    \end{scope}
\end{tikzpicture}
\Rightarrow \int_0^\infty\!\!\d P\, & \psi_{\langle1,1\rangle}(P) \Gamma(P) \widehat{\chi}_P(it) \nonumber\\
& \overset{!}{=} \tr_{\mathcal{H}_{\langle1,1\rangle,\langle1,1\rangle}}\!\Omega \, \ex^{-\frac{2\pi}{4t}(L_0-\frac{c}{24})} \nonumber\\
& = \widehat{\chi}_{\langle1,1\rangle}(\tfrac{i}{4t}) = \ex^{\frac{\pi i}{24}}\frac{\ex^{\frac{\pi}{8t}(b+b^{-1})^2}+\ex^{\frac{\pi}{8t}(b-b^{-1})^2}}{\eta(\tfrac{i}{4t}+\tfrac{1}{2})} \,.
\end{align}
Using $\psi_{\langle1,1\rangle}(P)=1$ and $\eta(\tfrac{i}{4t}+\tfrac{1}{2}) = \sqrt{2t}\,\eta(it+\tfrac{1}{2})$, this fixes the crosscap coefficient to be
\begin{equation}\label{eq:crosscap wavefunction}
\Gamma(P)=4\cosh(\pi b P)\cosh(\pi b^{-1} P) \,.
\end{equation}

\section{Additional details of the Liouville FZZT BCFT bootstrap}
\label{app:additional details of FZZT bootstrap}

\paragraph{Useful identities.}
The main identity we need is the relation between the modular kernel and the fusion kernel,
\begin{equation}
\Skernel{P_1}{P_2}{P_0}
=\rho(P_2)\int_0^\infty\!\!\d P\,
\frac{\rho(P)C(P_1,P_2,P)}{\rho(P_0)C(P_1,P_1,P_0)}
\ex^{\pi i(2h_P-2h_1-2h_2+h_0)}
\Fkernel{P}{P_0}{P_1}{P_1}{P_2}{P_2}\,.
\label{eq:S F relation}
\end{equation}
We will also use the tetrahedral exchange identity
\begin{align}
\Fkernel{P_s}{P_t}{P_2}{P_3}{P_4}{P_1}
&=
\frac{\rho(P_t)C(P_1,P_4,P_t)C(P_2,P_3,P_t)}{\rho(P_s)C(P_1,P_2,P_s)C(P_3,P_4,P_s)}
\,
\Fkernel{P_t}{P_s}{P_4}{P_3}{P_2}{P_1}\,,
\label{eq:F edge exchange}
\end{align}
the identity channel limit
\begin{align}
\Fkernel{\id}{P}{P_1}{P_2}{P_2}{P_1}
=\rho(P)C(P_2,P_1,P) \,,
\qquad
\lim_{P\to\id}
\frac{C(P_1,P_1,P)}{C(P_2,P_2,P)}
=\frac{\rho(P_2)}{\rho(P_1)}\,,
\label{eq:identity F and C limit}
\end{align}
and the exchange symmetry of the normalized modular kernel,
\begin{align}
\Skernel{P_1}{P_2}{P_0} \frac{C(P_1,P_1,P_0)}{\rho(P_2)}
=\Skernel{P_2}{P_1}{P_0} \frac{C(P_2,P_2,P_0)}{\rho(P_1)}\,.
\label{eq:S exchange symmetry}
\end{align}

\paragraph{Derivation of \eqref{eq:RHS Lcrossing disk two-point 3}.}
We want to show
\begin{equation}
\int_0^\infty\!\!\d P'\,
C(P_1,P_2,P')\,
\Skernel{s}{P'}{\id}\,
\Fkernel{P'}{P}{P_1}{P_1}{P_2}{P_2}
=
\Skernel{s}{P_1}{P}\Skernel{s}{P_2}{P}\,
\frac{\rho(P)\ex^{-\pi i h_P}C(s,s,P)}{\rho(P_1)\rho(P_2)}\,.
\label{eq:target simplification}
\end{equation}
The natural starting point is the Moore--Seiberg relation on the two-punctured torus, since this is the basic relation that involves both $\mathbb{S}$ and $\mathbb{F}$.
In the form of \cite[eq. (2.50)]{Eberhardt:2023mrq} it reads
\begin{multline}
\Skernel{P_1}{P_2}{P_3}\int_0^\infty\!\!\d P_4\,
\Fkernel{P_3}{P_4}{P_0'}{P_2}{P_2}{P_0}
\ex^{2\pi i(h_4-h_2)}
\Fkernel{P_4}{P_5}{P_0'}{P_0}{P_2}{P_2}
\\
=
\int_0^\infty\!\!\d P_6\,
\Fkernel{P_3}{P_6}{P_0}{P_1}{P_1}{P_0'}
\Fkernel{P_1}{P_5}{P_0'}{P_0}{P_6}{P_6}
\ex^{\pi i(h_0+h_{P_0'}-h_5)}
\Skernel{P_6}{P_2}{P_5}\,.
\label{eq:g12 relation}
\end{multline}
Here we only need the special case $P_0'=P_0$; the general case is used in sections~\ref{sec:FZZT bootstrap} and \ref{sec:VTQFT}. Setting $P_0'=P_0$, we now apply \eqref{eq:F edge exchange} to all four $\mathbb{F}$-kernels.
This in particular brings the integration momenta to the first internal slot of the fusion kernel (closer to the form in \eqref{eq:target simplification}).
We next take the limit $P_5\to\id$, and use \eqref{eq:identity F and C limit} to obtain
\begin{multline}
\int_0^\infty\!\!\d P_6\,
C(P_0,P_1,P_6)\,
\Fkernel{P_6}{P_3}{P_0}{P_0}{P_1}{P_1}
\Skernel{P_6}{P_2}{\id}
=
\Skernel{P_1}{P_2}{P_3}\,
\frac{C(P_1,P_1,P_3)}
{\rho(P_2)C(P_2,P_2,P_3)} \\
\times \int_0^\infty\!\!\d P_4\,
\rho(P_4)C(P_0,P_2,P_4)\,
\Fkernel{P_4}{P_3}{P_2}{P_2}{P_0}{P_0}
\ex^{2\pi i(h_4-h_2-h_0)}\,.
\label{eq:before SF}
\end{multline}
We can now use the $\mathbb{S}$-$\mathbb{F}$ identity \eqref{eq:S F relation}, with $(P_1,P_2,P_0,P)\to(P_0,P_2,P_3,P_4)$, to simplify the integral on the RHS and obtain
\begin{align}
\int_0^\infty\!\!\d P_6\,
&C(P_0,P_1,P_6)\,
\Fkernel{P_6}{P_3}{P_0}{P_0}{P_1}{P_1}
\Skernel{P_6}{P_2}{\id}
\nonumber\\
&=
\Skernel{P_1}{P_2}{P_3}\Skernel{P_0}{P_2}{P_3}\,
\frac{\rho(P_3)\ex^{-\pi i h_3}
C(P_1,P_1,P_3)C(P_0,P_0,P_3)}
{\rho(P_2)^2C(P_2,P_2,P_3)}
\nonumber\\
&=
\Skernel{P_2}{P_1}{P_3}\Skernel{P_2}{P_0}{P_3}\,
\frac{\rho(P_3)\ex^{-\pi i h_3}C(P_2,P_2,P_3)}
{\rho(P_0)\rho(P_1)}\,,
\label{eq:intermediate}
\end{align}
where in the last step we used \eqref{eq:S exchange symmetry} to exchange the first two arguments of both modular kernels.
Relabeling $(P_0,P_1,P_2,P_3,P_6)\to(P_2,P_1,s,P,P')$ then gives \eqref{eq:target simplification}.

\paragraph{Racah–Wigner normalization.}
We use the Racah-Wigner normalization of the fusion kernel,
\begin{align}
\begin{Bmatrix}
P_1 & P_2 & P_s \\ P_3 & P_4 & P_t
\end{Bmatrix}
&=
\rho(P_t)^{-1}
\sqrt{ \frac{C(P_1,P_2,P_s)C(P_3,P_4,P_s)}{C(P_2,P_3,P_t)C(P_1,P_4,P_t)} } \,
\Fkernel{P_s}{P_t}{P_2}{P_3}{P_4}{P_1}\,.
\label{eq:RW normalization general boundary}
\end{align}
In this normalization the pentagon identity is naturally written with the Plancherel measure $\d P\,\rho(P)$.
The special case we need is
\begin{equation}
\int_0^\infty\!\!\d P\,\rho(P)
\begin{Bmatrix}
s_2 & P_1 & s_3 \\ P & s_3 & P_1
\end{Bmatrix}
\begin{Bmatrix}
s_1 & P_2 & s_3 \\ P & s_3 & P_2
\end{Bmatrix}
\begin{Bmatrix}
P_2 & P_2 & P \\ P_1 & P_1 & P_3
\end{Bmatrix}
=
\begin{Bmatrix}
P_1 & P_2 & P_3 \\ s_1 & s_2 & s_3
\end{Bmatrix}^{2}\,.
\label{eq:sixj pentagon general boundary}
\end{equation}

\paragraph{Simplification of \eqref{eq:bdry 3pt from crossing 2}.} We start from the expression
\begin{multline}
\mu_{s_2s_3}(P_1)\mu_{s_1s_3}(P_2)\mu_{s_1s_2}(P_3)
\big(\Cbdry{s_1s_2s_3}{P_1,P_2,P_3}\big)^2
\\
=
\int_0^\infty\!\!\d P\,
\mu_{s_3s_3}(P)\,
\Fkernel{s_3}{P_1}{P_1}{P}{s_3}{s_2}
\Fkernel{s_3}{P_2}{P_2}{P}{s_3}{s_1}
\Fkernel{P}{P_3}{P_2}{P_1}{P_1}{P_2}\,.
\label{eq:boundary crossing inserted special}
\end{multline}
The $\mathbb{F}$ pentagon identity cannot be applied directly to this expression because the integral contains $\mu_{s_3s_3}(P)=\rho(P)C(P,s_3,s_3)$, whereas the $\mathbb{F}$ pentagon identity is written with measure $\d P$, see \cite[eq. (2.47)]{Eberhardt:2023mrq}.
We can instead rewrite the kernels in Racah-Wigner normalization, where the pentagon identity uses $\d P\,\rho(P)$ as in \eqref{eq:sixj pentagon general boundary}.

Using \eqref{eq:RW normalization general boundary}, the three kernels in \eqref{eq:boundary crossing inserted special} become
\begin{subequations}\label{eq:three kernels to sixj}
\begin{align}
\Fkernel{s_3}{P_1}{P_1}{P}{s_3}{s_2}
&=
\rho(P_1)
\sqrt{\frac{C(P,P_1,P_1)}{C(P,s_3,s_3)}}
\begin{Bmatrix}
s_2 & P_1 & s_3 \\ P & s_3 & P_1
\end{Bmatrix}\,,
\\
\Fkernel{s_3}{P_2}{P_2}{P}{s_3}{s_1}
&=
\rho(P_2)
\sqrt{\frac{C(P,P_2,P_2)}{C(P,s_3,s_3)}}
\begin{Bmatrix}
s_1 & P_2 & s_3 \\ P & s_3 & P_2
\end{Bmatrix}\,,
\\
\Fkernel{P}{P_3}{P_2}{P_1}{P_1}{P_2}
&=
\rho(P_3)
\frac{C(P_1,P_2,P_3)}{\sqrt{C(P,P_1,P_1)C(P,P_2,P_2)}}
\begin{Bmatrix}
P_2 & P_2 & P \\ P_1 & P_1 & P_3
\end{Bmatrix}\,.
\end{align}
\end{subequations}
In terms of these, the $P$-dependent DOZZ factors in the integrand of \eqref{eq:boundary crossing inserted special} cancel:
\begin{multline}
\mu_{s_3}(P)
\Fkernel{s_3}{P_1}{P_1}{P}{s_3}{s_2}
\Fkernel{s_3}{P_2}{P_2}{P}{s_3}{s_1}
\Fkernel{P}{P_3}{P_2}{P_1}{P_1}{P_2}
\\
=
\rho(P)\rho(P_1)\rho(P_2)\rho(P_3)C(P_1,P_2,P_3)
\begin{Bmatrix}
s_2 & P_1 & s_3 \\ P & s_3 & P_1
\end{Bmatrix}
\begin{Bmatrix}
s_1 & P_2 & s_3 \\ P & s_3 & P_2
\end{Bmatrix}
\begin{Bmatrix}
P_2 & P_2 & P \\ P_1 & P_1 & P_3
\end{Bmatrix}\,.
\label{eq:full integrand to sixj}
\end{multline}
We can now apply the Racah-Wigner pentagon identity \eqref{eq:sixj pentagon general boundary} to perform the integral in \eqref{eq:boundary crossing inserted special} to obtain
\begin{align}
&\mu_{s_2s_3}(P_1)\mu_{s_1s_3}(P_2)\mu_{s_1s_2}(P_3)
\big(\Cbdry{s_1s_2s_3}{P_1,P_2,P_3}\big)^2
\nonumber\\
&\hspace{2cm}
=
\rho(P_1)\rho(P_2)\rho(P_3)C(P_1,P_2,P_3)
\begin{Bmatrix}
P_1 & P_2 & P_3 \\ s_1 & s_2 & s_3
\end{Bmatrix}^{2}\,.
\label{eq:boundary square sixj intermediate}
\end{align}
This motivates the boundary measure choice \eqref{eq:bdry measure choice 2}, $\mu_{ss'}(P)=\rho(P)C(P,s,s')$. With this choice, the measure factors $\rho(P_j)$ cancel and we obtain
\begin{equation}
\big(\Cbdry{s_1s_2s_3}{P_1,P_2,P_3}\big)^2
=
\frac{C(P_1,P_2,P_3)}
{C(P_1,s_2,s_3)C(P_2,s_1,s_3)C(P_3,s_1,s_2)}
\begin{Bmatrix}
P_1 & P_2 & P_3 \\ s_1 & s_2 & s_3
\end{Bmatrix}^{2}\,.
\label{eq:boundary square sixj}
\end{equation}
We take the branch fixed by analytic continuation from the special case \eqref{eq:FZZT bry 3pt special case}.
This gives
\begin{align}
\Cbdry{s_1s_2s_3}{P_1,P_2,P_3}
=
\sqrt{
\frac{C(P_1,P_2,P_3)}
{C(P_1,s_2,s_3)C(P_2,s_1,s_3)C(P_3,s_1,s_2)}
}
\begin{Bmatrix}
P_1 & P_2 & P_3 \\ s_1 & s_2 & s_3
\end{Bmatrix}\,.
\label{eq:boundary sixj answer}
\end{align}
Finally rewriting the $6j$ symbol back in terms of the fusion kernel, the square roots combine into
\begin{align}
\Cbdry{s_1s_2s_3}{P_1,P_2,P_3}
=
\frac{C(P_1,P_2,P_3)}
{\rho(s_3)C(P_1,s_2,s_3)C(P_2,s_1,s_3)}
\Fkernel{P_3}{s_3}{P_2}{s_1}{s_2}{P_1}\,.
\label{eq:FZZT bry 3pt general case derivation}
\end{align}

\paragraph{Check of \eqref{eq:crossing disk 2bdry 1bulk final}.}
The general boundary three-point function \eqref{eq:FZZT bry 3pt general case}, the measure \eqref{eq:bdry measure choice}, and tetrahedral symmetry \cite[eq.~(2.62)]{Eberhardt:2023mrq} give
\begin{equation}
\mu_{ss}(P)\Cbdry{s'ss}{P,P_1,P_2}
=\Fkernel{s'}{P}{P_2}{P_1}{s}{s}\,.
\label{eq:disk check measure dressed C}
\end{equation}
Substituting this and \eqref{eq:FZZT bulk-bdry two-point} into \eqref{eq:crossing disk 2bdry 1bulk final}, we perform the $P'$ integral using the hexagon identity \cite[eq.~(2.46)]{Eberhardt:2023mrq}.
Combining the braiding phases and canceling the common factor $\ex^{-\frac{\pi i}{2}h_{P'''}}/\rho(P_3)$, the required identity becomes
\begin{align}
\Fkernel{s}{P'''}{P_1}{P_2}{s'}{s'}
\Skernel{s'}{P_3}{P'''}
&=\ex^{\pi i(h_{P'''}-h_1-h_2)}
\int_0^\infty\!\d P\,
\Fkernel{s'}{P}{P_2}{P_1}{s}{s}
\Skernel{s}{P_3}{P}
\nonumber\\
&\quad\times\int_0^\infty\!\d P''\,
\Fkernel{P}{P''}{P_2}{P_3}{P_3}{P_1}
\ex^{2\pi i(h_{P''}-h_3)}
\Fkernel{P''}{P'''}{P_2}{P_1}{P_3}{P_3}\,.
\label{eq:disk check reduced MS}
\end{align}
In \eqref{eq:g12 relation}, replace $(P_0,P_0',P_1,P_2,P_3,P_4,P_5)$ by $(P_1,P_2,s,P_3,P,P'',P''')$.
Multiply by $\Fkernel{s'}{P}{P_2}{P_1}{s}{s}$ and integrate over $P$.
Fusion kernel inversion \cite[eq.~(2.45)]{Eberhardt:2023mrq} then sets the remaining integration label $P_6=s'$, giving \eqref{eq:disk check reduced MS}.

\paragraph{Check of \eqref{eq:FZZT annulus 1bdry each bdry kernel identity}.}
For real non-degenerate momenta, the fusion kernel is real and $\Skernel{A}{B}{P}^{*}=\ex^{-\pi i h_P}\Skernel{A}{B}{P}$ \eqref{eq:S reality}.
Using this reality property and the complex conjugate of \eqref{eq:S F relation}, followed by tetrahedral symmetry and the pentagon identity \cite[eqs.~(2.62), (2.47)]{Eberhardt:2023mrq}, we rewrite the inner integral as
\begin{align}
&\int_0^\infty\!\d P'''\,
\Fkernel{P''}{P'''}{P_2}{P_1}{P''}{P''}
\Skernel{P''}{P}{P'''}
\Fkernel{P'''}{P'}{P_2}{P}{P}{P_1}
\nonumber\\
&\quad=
\frac{\rho(P)\rho(P')C(P_1,P,P')}
{\rho(P_2)C(P'',P'',P_2)}
\,\ex^{2\pi i h_P}
\int_0^\infty\!\d P'''\,
\Fkernel{P_1}{P'''}{P'}{P''}{P''}{P}
\ex^{-2\pi i(h_{P'''}-h_{P''})}
\Fkernel{P'''}{P_2}{P'}{P}{P''}{P''}\,.
\label{eq:annulus FSF reduction}
\end{align}
Next, in \eqref{eq:g12 relation} replace $(P_0,P_0',P_1,P_2,P_3,P_4,P_5)$ by $(P,P',s_1,P'',P_1,P''',P_2)$ and take the complex conjugate.
Using the same reality property \eqref{eq:S reality} to remove the conjugations, multiply by $\Skernel{P''}{s_2}{P_2}$ and integrate over $P''$.
Modular kernel idempotency \cite[eq.~(2.48)]{Eberhardt:2023mrq} sets $P_6=s_2$ and contributes $\ex^{\pi i h_2}$.
Using \eqref{eq:S exchange symmetry} and then tetrahedral symmetry gives
\begin{align}
&\int_0^\infty\!\d P''\,
\frac{\Skernel{s_1}{P''}{P_1}\Skernel{s_2}{P''}{P_2}}{\rho(P'')C(P'',P'',P_2)}
\int_0^\infty\!\d P'''\,
\Fkernel{P_1}{P'''}{P'}{P''}{P''}{P}
\ex^{-2\pi i(h_{P'''}-h_{P''})}
\Fkernel{P'''}{P_2}{P'}{P}{P''}{P''}
\nonumber\\
&\quad=
\frac{\ex^{\pi i(h_1+h_2-h_P-h_{P'})}}
{\rho(s_2)C(s_2,s_2,P_2)}
\Fkernel{P_1}{s_2}{P}{s_1}{s_1}{P'}
\Fkernel{s_1}{P_2}{P'}{P}{s_2}{s_2}
\nonumber\\
&\quad=
\frac{\rho(P_2)\,
\ex^{\pi i(h_1+h_2-h_P-h_{P'})}}
{\rho(P)\rho(P')C(P_1,P,P')}
\Fkernel{s_1}{P'}{s_2}{s_1}{P_1}{P}
\Fkernel{s_2}{P}{s_1}{s_2}{P_2}{P'}\,.
\label{eq:annulus check reduced MS}
\end{align}
Combining \eqref{eq:annulus FSF reduction} and \eqref{eq:annulus check reduced MS} with the prefactor in \eqref{eq:FZZT annulus 1bdry each bdry kernel identity} cancels both the normalization factors and the phases, proving the identity.

\section{Identities between crossing kernels} \label{app:crossing kernel identities}
In this appendix, we study some identities satisfied by crossing kernels that are relevant for our analysis of the ZZ boundary conditions. 

\subsection{Continuum cancellation identity for the modular kernel}
\label{subapp:S first index identity}
We start by relating $\mathbb{S}_{p_1p_2}[p_0]$ at $p_1=\frac{mb}{2}+\frac{n}{2b}$ and $p_1=\frac{mb}{2}-\frac{n}{2b}$, which is needed for the cancellation of the continuum in the ZZ boundary condition in eq.~\eqref{eq:cancellation identity}.

\paragraph{Shift equation.} Let us start by recalling the shift equation that $\mathbb{S}_{p_1p_2}[p_0]$ satisfies in the first argument, which is
\be 
\label{eq:S shift relation first index}
2\cos(2\pi b p_2)\, \mathbb{S}_{p_1p_2}[p_0]
= c_+(p_1)\, \mathbb{S}_{p_1+\frac{b}{2},p_2}[p_0]
+ c_-(p_1)\, \mathbb{S}_{p_1-\frac{b}{2},p_2}[p_0]\,,
\ee
with
\be\label{eq:S shift coefficients first index}
c_{\pm}(p_1) = \frac{\Gamma(\pm 2bp_1)\,\Gamma(1+b^2\pm 2bp_1)}{\Gamma\big(\tfrac{1+b^2}{2}+bp_0\pm 2bp_1\big)\,\Gamma\big(\tfrac{1+b^2}{2}-bp_0\pm 2bp_1\big)}\,,
\ee
where the $\pm$ signs are correlated with the subscript of $c_\pm(p_1)$ and not the product over both possibilities.
We want to apply the shift equation \eqref{eq:S shift relation first index} for $p_1=\frac{jb}{2}+\frac{n}{2b}$ with $j \in \{-m,\dots,m\}$. We assume that $m,n \in \NN$ are positive integers. According to table~\ref{tab:FZZT BCFT poles and zeros}, the modular crossing kernel has a pole for $j \in \{1,\dots,m\}$, while it is regular for $j \in \{-m,\dots,0\}$. It is convenient to consider the combination
\be 
\mathsf{S}_{p_1p_2}[p_0]=\sqrt{C(p_1,p_1,p_0)}\, \mathbb{S}_{p_1p_2}[p_0]\,.
\ee
$C(p_1,p_1,p_0)$ has a double zero when $p_1$ is degenerate and therefore the combination is regular when $p_1=\frac{jb}{2}+\frac{n}{2b}$ for all $j$. We now prove the identity
\be 
\mathsf{S}_{\frac{m b}{2}+\frac{n}{2b},p_2}[p_0]=\mathsf{S}_{\frac{m b}{2}-\frac{n}{2b},p_2}[p_0]\,.
\ee
We do this by induction over $m$. In terms of $\mathsf{S}$, the shift equation \eqref{eq:S shift relation first index} reads
\be 
\label{eq:S mathcal shift relation first index}
2\sin(2\pi b p_1)\cos(2\pi b p_2)\, \mathsf{S}_{p_1p_2}[p_0]
= c_+'(p_1)\, \mathsf{S}_{p_1+\frac{b}{2},p_2}[p_0]
+ c_-'(p_1)\, \mathsf{S}_{p_1-\frac{b}{2},p_2}[p_0]\,,
\ee
with
\be 
c_\pm'(p_1)=\pm \sqrt{\frac{1}{2}\big(\cos(2\pi b p_0)+\cos(\pi b^2\pm 4\pi bp_1)\big)}\,.
\ee
For $p_0=0$ and $p_1$ as well as $b$ real, the branch choice is unambiguous and it is smoothly continued away from it. 
\paragraph{Initial condition.}
Let us first consider the case of $j=0$, which will be enough to prove the relation for $m=1$. For this we put $p_1=\frac{n}{2b}$ in \eqref{eq:S mathcal shift relation first index}, which makes the left-hand side disappear and $c_+'(p_1)=- c_-'(p_1)$. This demonstrates the identity for $m=1$.

\paragraph{Induction.} In the inductive step, we assume $m \ge 2$ and set $p_1=\frac{(m-1) b}{2}+\frac{n}{2b}$ and $p_1=\frac{(m-1) b}{2}-\frac{n}{2b}$ in \eqref{eq:S mathcal shift relation first index} and solve for $\mathsf{S}_{\frac{m b}{2}+\frac{n}{2b},p_2}[p_0]$ and $\mathsf{S}_{\frac{m b}{2}-\frac{n}{2b},p_2}[p_0]$, respectively. This gives
\begin{align}
    \frac{\mathsf{S}_{\frac{m b}{2}+\frac{n}{2b},p_2}[p_0]}{\mathsf{S}_{\frac{m b}{2}-\frac{n}{2b},p_2}[p_0]}=\frac{\frac{(-1)^n\sqrt{\cos(b^2\pi (3-2m))+\cos(2\pi b p_0)}}{2\sqrt{2}\cos(2\pi b p_2)\sin(\pi b^2(m-1))} \, \mathsf{S}_{\frac{b(m-2)}{2}+\frac{n}{2b},p_2}[p_0] +\mathsf{S}_{\frac{b(m-1)}{2}+\frac{n}{2b},p_2}[p_0]}{\frac{(-1)^n\sqrt{\cos(b^2\pi (3-2m))+\cos(2\pi b p_0)}}{2\sqrt{2}\cos(2\pi b p_2)\sin(\pi b^2(m-1))} \, \mathsf{S}_{\frac{b(m-2)}{2}-\frac{n}{2b},p_2}[p_0] +\mathsf{S}_{\frac{b(m-1)}{2}-\frac{n}{2b},p_2}[p_0]}=1\,,
\end{align}
where we used the inductive hypothesis in the second step. This proves the identity.

\subsection{Degenerate limits of the torus one-point block}
\label{subapp:degenerate torus block}
In this appendix, we will study a particular correlated limit of the torus one-point block. Let us denote
\be 
\mathcal{F}_{p_1}[p_0](\tau)=
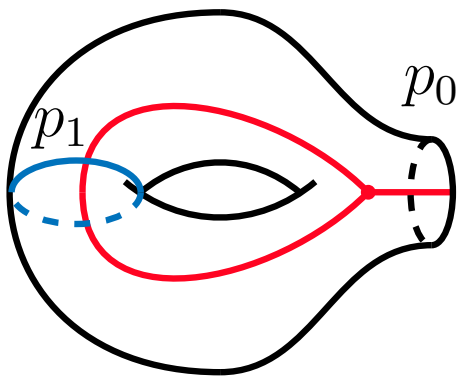
\begin{tikzpicture}[baseline={([yshift=-.5ex]current bounding box.center)}]
          \begin{scope}[xscale=.7, yscale=.7]
        			\draw[very thick, WilsonRed] (-.6,0) to (.2,0);
        			\fill[WilsonRed] (-.6,0) circle (.07);
\draw[very thick, WilsonRed, out=135, in=90, looseness=1.2] (-.6,0) to (-3.3,0);
                    \draw[very thick, WilsonRed, out=-135, in=-90, looseness=1.2] (-.6,0) to (-3.3,0);
                    \draw[very thick, out=180, in=180, looseness=2] (-2,1.7) to (-2,-1.7);
                    \draw[very thick, bend right=40] (-2.9,0.1) to (-1.1,.1);
        		    \draw[very thick, bend left=40] (-2.75,0) to (-1.25,0);
        			\begin{scope}[xscale=.4]
            			\draw[very thick] (0,-.5) arc (-90:90:.5);
            			\draw[very thick, dashed] (0,.5) arc (90:270:.5);
        			\end{scope}
                    \draw[very thick, RoyalBlue] (-2.75,0) arc (0:180:.61 and .3);
                    \draw[very thick, dashed, RoyalBlue] (-2.75,0) arc (0:-180:.61 and .3);
        			\draw[very thick, out=0, in=180] (-2,1.7) to (0,.5);
        			\draw[very thick, out=0, in=180] (-2,-1.7) to (0,-.5);
           \node at (0,1) {$p_0$};
           \node at (-3.5,.6) {$p_1$};
		\end{scope}
   \end{tikzpicture}=\frac{q^{-p_1^2}}{\eta(\tau)}\Big(1+\frac{h_0(h_0-1)}{2h_1}\, q+\dots\Big)\,, \label{eq:torus one-point block definition}
\ee
where $h_i=\frac{Q^2}{4}-p_i^2$ are as usual the conformal weights and $q=\ex^{2\pi i \tau}$. We are interested in the limit
\be 
\lim_{\delta \to 0} \mathcal{F}_{p_{\langle m,n \rangle}+\delta}[p_{\langle m',n' \rangle}+2\delta](\tau)\,, \label{eq:torus block correlated limit}
\ee
where $p_{\langle m,n \rangle}=\frac{m b}{2}+\frac{n}{2b}$ with $m,\, n \in \NN$ and $1 \le m' \le 2m-1$, $1 \le n' \le 2n-1$ both odd integers. Together with the definition of the modular crossing kernel,
\be 
\mathcal{F}_{p_1}[p_0]\big(-\tfrac{1}{\tau}\big)=(-\tau)^{h_0} \int_{i \RR} \frac{\d p_2}{2i}\, \mathbb{S}_{p_1p_2}[p_0]\, \mathcal{F}_{p_2}[p_0](\tau)\,,
\ee
this determines the corresponding limit for $\mathbb{S}_{p_1p_2}[p_0]$ that enters the ZZ boundary structure constant in \eqref{eq:ZZ bulk-boundary 2-pt function as limit}. It turns out to be much more convenient to analyze this limit at the level of the block \eqref{eq:torus one-point block definition} rather than directly trying to take it for the modular crossing kernel.

\paragraph{Main claim.} Let us first notice that the limiting case coincides with the degenerate Virasoro weights. Thus the naive object where we put $\delta=0$ is ill-defined, because there are Virasoro-null descendants in the definition of the conformal block, which should be explicitly excluded from the sum over intermediate states. For example, when $m=n=1$ (and therefore also $m'=n'=1$), we have $h_1 \to 0$ in the limit $\delta \to 0$. This makes the second term in \eqref{eq:torus one-point block definition} divergent, since for $h_1=0$, the descendant $L_{-1} \ket{h_1}$ becomes null and cannot be inverted. We however see that also $h_0 \to 0$ in this limit and thus the divergence is canceled by a corresponding zero in the numerator and the limit is finite. One can check, order-by-order in $q$ that the limit is in fact exactly the Virasoro vacuum character with the null-state correctly removed. We claim more generally,
\be 
\lim_{\delta \to 0}\mathcal{F}_{p_{\langle m,n \rangle}+\delta}[p_{\langle m',n' \rangle}+2\delta](\tau)=\mathcal{F}_{\langle m,n \rangle}[\langle m', n' \rangle](\tau)\,, \label{eq:torus one-point block limit}
\ee
where the notation on the RHS means that the null-states have been correctly omitted in the definition of the conformal block. For this, the relative speeds with which the external and internal weight approach their limit values are important.

Second, we also claim the following useful formula for the degenerate block,
\be 
\mathcal{F}_{\langle m,n \rangle}[\langle m', n' \rangle](\tau)=\mathcal{F}_{p_{\langle m,n \rangle}}[p_{\langle m', n' \rangle}](\tau)-\mathcal N_{\langle m,n \rangle}^{\langle m',n' \rangle} \mathcal{F}_{p_{\langle m,-n \rangle}}[p_{\langle m', n' \rangle}](\tau)\,, \label{eq:degenerate block combination of 2 blocks}
\ee
corresponding to the fact that the null-vector has to be subtracted in the Verma module. Here and in the following we always follow the convention that such expressions mean that we first computed the limit in $p_0$ and then in $p_1$, which is then regular. Here,
\be 
\mathcal N_{\langle m,n \rangle}^{\langle m',n' \rangle}=\mathop{\prod_{k=1-m+\frac{m'-1}{2}}^{m+\frac{m'-1}{2}}\ \prod_{l=1-n+\frac{n'-1}{2}}^{n+\frac{n'-1}{2}}}\limits_{(k,l)\neq(0,0)}\Big(kb+\tfrac{l}{b}\Big)\Bigg/\mathop{\prod_{k=1-m}^{m}\ \prod_{l=1-n}^{n}}\limits_{(k,l)\neq(0,0)}\Big(kb+\tfrac{l}{b}\Big)\,. \label{eq:N conformal block value}
\ee

\paragraph{Relation to the degenerate block.} Let us begin by demonstrating \eqref{eq:torus one-point block limit}. For this, let us recall the general definition of the conformal block as a sum over descendants,
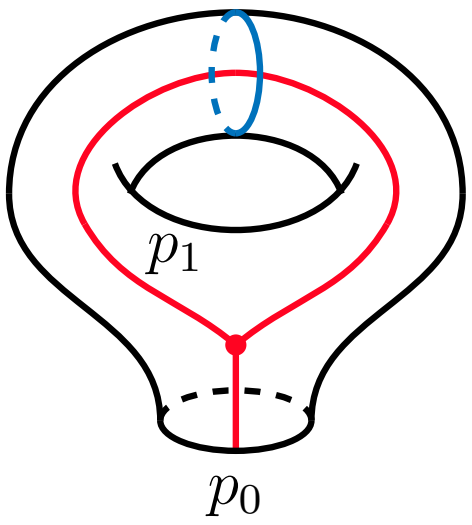
\be 
 \begin{tikzpicture}[baseline={([yshift=-.5ex]current bounding box.center)}]
        \draw[very thick, WilsonRed] (0,-.7) to (0,0);
        \fill[WilsonRed] (0,0) circle (.07);
        \draw[very thick, WilsonRed, out=140, in=-60] (0,0) to (-1,.8);
        \draw[very thick, WilsonRed, out=120, in=180] (-1,.8) to (0,1.8);
        \draw[very thick, WilsonRed, out=40, in=240] (0,0) to (1,.8);
        \draw[very thick, WilsonRed, out=60, in=0] (1,.8) to (0,1.8);
        \node at (-.4,.6) {$p_1$};
        \node at (0,-1) {$p_0$};
        \draw[very thick, out=270, in=90] (1.5,1) to (.5,-.5);
        \draw[very thick, out=270, in=90] (-1.5,1) to (-.5,-.5);
        \draw[very thick, out=90, in=180] (-1.5,1) to (0,2.2);
        \draw[very thick, out=0,in=90] (0,2.2) to (1.5,1);
        \draw[very thick, bend left=70] (-.7,1) to (.7,1);
        \draw[very thick, bend right=70] (-.8,1.2) to (.8,1.2);
        \begin{scope}[shift={(0,-.5)}, yscale=.4]
            \draw[very thick] (-.5,0) arc (-180:0:.5);
            \draw[dashed, very thick] (-.5,0) arc (180:0:.5);
        \end{scope}
        \begin{scope}[shift={(0,1.8)}, xscale=.4]
            \draw[very thick, RoyalBlue] (0,-.4) arc (-90:90:.4);
            \draw[dashed, very thick, RoyalBlue] (0,.4) arc (90:270:.4);
        \end{scope}
    \end{tikzpicture} 
    =\sum_{N \ge 0} \sum_{i,j=1}^{p(N)} (\mathbf{K}^{-1})_{i,j} \times 
    
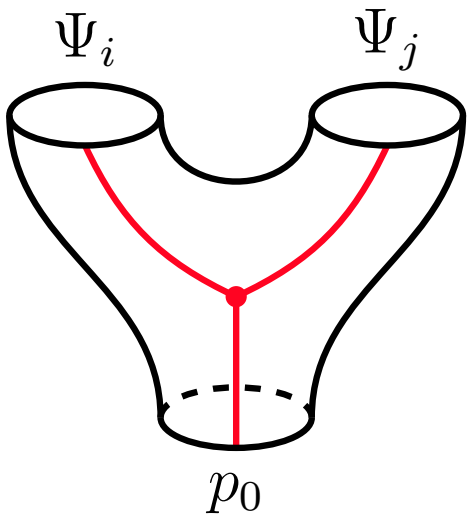
\begin{tikzpicture}[baseline={([yshift=-.5ex]current bounding box.center)}]
            \draw[very thick, WilsonRed] (0,-1.2) to (0,-.2);
            \fill[WilsonRed] (0,-.2) circle (.07);
            \draw[very thick, WilsonRed, bend left=20] (0,-.2) to (-1,.8);
            \draw[very thick, WilsonRed, bend right=20] (0,-.2) to (1,.8);
            \node at (-1,1.5) {$\Psi_i$};
            \node at (1,1.5) {$\Psi_j$};
            \node at (0,-1.5) {$p_0$};
            \draw[very thick, out=270, in=90] (1.5,1) to (.5,-1);
            \draw[very thick, out=270, in=90] (-1.5,1) to (-.5,-1);
            \draw[very thick, out=270, in=270, looseness=1.5] (-.5,1) to (.5,1);
            \draw[very thick] (-1,1) circle (.5 and .2); 
            \draw[very thick] (1,1) circle (.5 and .2);
            \begin{scope}[shift={(0,-1)}, yscale=.4]
                \draw[very thick] (-.5,0) arc (-180:0:.5);
                \draw[dashed, very thick] (-.5,0) arc (180:0:.5);
        \end{scope}
    \end{tikzpicture}\,, \label{eq:conformal block once-punctured torus abstract expansion}
\ee
where $\Psi_i$ and $\Psi_j$ enumerate a basis of level-$N$ descendants, of which there are as many as there are partitions of $N$. We denote the corresponding $p(N)$-dimensional space by $\mathcal{V}_N$. $\mathbf{K}_{i,j}=\langle \Psi_i | \Psi_j \rangle$ denotes the $p(N) \times p(N)$-dimensional Kac matrix. We normalize the primary state as $\langle p_1 \, | \, p_1 \rangle=1$. 

For the degenerate conformal block, one needs to decouple the null-vector $\ket{\chi_0}=\big(L_{-1}^{mn}+ \dots \big) \ket{p_{\langle m,n \rangle}}$ from the sum over internal states. For this, we split the basis in \eqref{eq:conformal block once-punctured torus abstract expansion} as $\mathcal{V}_N=\mathcal{R}_N \oplus \mathcal{W}_N$ with $\mathcal{R}_N$ the $p(N-mn)$-dimensional space of descendants of the singular vector $\ket{\chi_0}$ and $\mathcal{W}_N$ an arbitrary vector-space complement. The degenerate conformal block is then obtained by restricting the sum over $\Psi_i$ and $\Psi_j$ to $\mathcal W_N$. The result is independent of the choice of the complement $\mathcal{W}_N$.

Now consider the primary state with conformal weight labeled by momentum $p_1=p_{\langle m,n \rangle}+\delta$ with small $\delta$, still unit normalized. 
We fix also the vector $\ket{\chi_\delta}=\big(L_{-1}^{mn}+ \dots \big) \ket{p_{\langle m,n \rangle}+\delta}$ that becomes singular as $\delta \to 0$, where we keep the expression $\big(L_{-1}^{mn}+ \dots \big)$ in the parentheses $\delta$-independent.
We keep the split $\mathcal{V}_N =\mathcal R_N \oplus \mathcal{W}_N$, where $\mathcal{R}_N$ is varied smoothly in $\delta$, such that it coincides with $\mathcal R_N$ in the $\delta \to 0$ limit as above. $\mathcal W_N$ still denotes an arbitrary vector-space complement. In the $\delta \to 0$ limit, all vectors in $\mathcal R_N$ become null and thus the Kac matrix is necessarily of the block form
\be 
\mathbf{K}\sim \begin{pmatrix}
    \mathcal{O}(\delta) & \mathcal{O}(\delta) \\ \mathcal{O}(\delta) & \mathcal{O}(1)
\end{pmatrix}
\ee
as $\delta\to 0$. The restriction $\mathbf{K}|_{\mathcal{R}_N \times \mathcal{R}_N}$ of the Kac matrix to $\mathcal{R}$ equals the Kac matrix of the module with highest weight state $\ket{\chi_0}$, except for the normalization, which is given by $\langle \chi_\delta \,|\, \chi_\delta \rangle \sim \delta \,\partial_\delta \langle \chi_\delta \,|\, \chi_\delta \rangle$, i.e.\ $\mathbf{K}|_{\mathcal{R}_N \times \mathcal{R}_N} \sim \delta \, \partial_\delta \langle \chi_\delta \,|\, \chi_\delta \rangle\, \mathbf{K}^{\mathcal{R}}$, where $\mathbf{K}^{\mathcal{R}}$ is the properly normalized Kac matrix of the submodule generated by $\mathcal R$.
The inverse Kac matrix $\mathbf{K}^{-1}$ then has the block form
\be 
\begin{pmatrix}
    \delta^{-1}\, \big(\partial_\delta \langle \chi_\delta \,|\, \chi_\delta \rangle\big)^{-1} (\mathbf{K}^\mathcal{R})^{-1} &  \mathcal{O}(1) \\ \mathcal{O}(1) & (\mathbf{K}|_{\mathcal{W}_N \times \mathcal{W}_N})^{-1} 
\end{pmatrix}\,.
\ee
The off-diagonal components remain regular as $\delta \to 0$.

Let us come back to the correlated limit \eqref{eq:torus block correlated limit}. $p_0$ only enters for the three-point function in \eqref{eq:conformal block once-punctured torus abstract expansion}. Its vanishing or non-vanishing in the limit $\delta \to 0$ is dictated by null-vector decoupling. When either $\Psi_i$ or $\Psi_j \in \mathcal{R}_N$, it constitutes a null-vector. Since the fusion rules are satisfied in the $\delta \to 0$ limit, the corresponding three-point function must therefore vanish as $\delta \to 0$. This means in particular that off-diagonal terms where either $\Psi_i \in \mathcal{R}_N$ and $\Psi_j \in \mathcal W_N$, or vice-versa, do not contribute to the limit. Consequently, we find that
\begin{multline} 
\lim_{\delta \to 0}\mathcal{F}_{p_{\langle m,n \rangle}+\delta}[p_{\langle m',n' \rangle}+2\delta](\tau)=\lim_{\delta \to 0}\sum_{N \ge 0} \bigg[\sum_{\Psi_i,\, \Psi_j \in \mathcal{W}_N} \big((\mathbf{K}|_{\mathcal W_N \times \mathcal W_N})^{-1}\big)_{i,j}\\
+\sum_{\Psi_i,\, \Psi_j \in \mathcal{R}_N} \frac{\big((\mathbf{K}^\mathcal{R})^{-1}\big)_{i,j}}{\delta \partial_\delta \langle \chi_\delta\, |\,\chi_\delta \rangle}\bigg] \times 
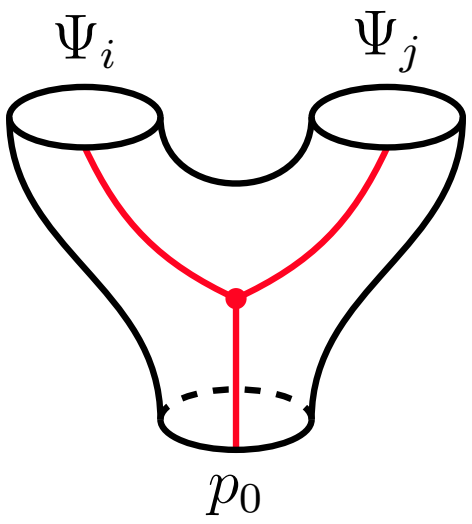
    \begin{tikzpicture}[baseline={([yshift=-.5ex]current bounding box.center)}]
            \draw[very thick, WilsonRed] (0,-1.2) to (0,-.2);
            \fill[WilsonRed] (0,-.2) circle (.07);
            \draw[very thick, WilsonRed, bend left=20] (0,-.2) to (-1,.8);
            \draw[very thick, WilsonRed, bend right=20] (0,-.2) to (1,.8);
            \node at (-1,1.5) {$\Psi_i$};
            \node at (1,1.5) {$\Psi_j$};
            \node at (0,-1.5) {$p_0$};
            \draw[very thick, out=270, in=90] (1.5,1) to (.5,-1);
            \draw[very thick, out=270, in=90] (-1.5,1) to (-.5,-1);
            \draw[very thick, out=270, in=270, looseness=1.5] (-.5,1) to (.5,1);
            \draw[very thick] (-1,1) circle (.5 and .2); 
            \draw[very thick] (1,1) circle (.5 and .2);
            \begin{scope}[shift={(0,-1)}, yscale=.4]
                \draw[very thick] (-.5,0) arc (-180:0:.5);
                \draw[dashed, very thick] (-.5,0) arc (180:0:.5);
        \end{scope}
    \end{tikzpicture}\,. \label{eq:block delta limit sum of two terms}
\end{multline}
$\mathcal W_N$ constitutes a specific choice of representatives for the quotient space $\mathcal V_N/\mathcal R_N$ that defines the irreducible Virasoro representation at the degenerate weight. 
Thus, the limit of the first term in the parenthesis is by definition the degenerate block, so it remains to show that the second term vanishes in the $\delta \to 0$ limit. It is guaranteed to be proportional to the conformal block of weight $p_1=p_{\langle m,-n \rangle}$, since $\chi_0$ is up to a normalization the highest weight state of that module. To compute the proportionality factor, it suffices to compute the three-point function $\langle \chi_{\delta_1} \, | \, \Phi_{\delta_0} \, | \chi_{\delta_2} \rangle$. Here we generalized slightly by introducing three different perturbations $\delta_0$, $\delta_1$ and $\delta_2$ of the same order of the Liouville momenta of the three states, and we write $\Phi_{\delta_0}$ for the chiral vertex operator associated with the primary state $\ket{\delta_0}$, normalized so that its matrix element between the two primaries equals one. In the end, $\delta_0=2\delta$, $\delta_1=\delta_2=\delta$.

Note that the function $F(\delta_0,\delta_1,\delta_2)=\langle \chi_{\delta_1} \, | \, \Phi_{\delta_0} \, | \chi_{\delta_2} \rangle$ is polynomial in $\delta_0$, $\delta_1$ and $\delta_2$. This follows because we can systematically remove the descendants from both $\chi_{\delta_i}$, which only produces positive powers of conformal weights.

First, notice that if $\delta_1=\delta_2=\delta_0=0$, then the fusion rules are satisfied and we have a null-vector inserted. Therefore, $F(0,0,0)=0$. We are only interested in the linear terms and can compute them by putting two of the three $\delta$'s to zero. First consider $F(\delta_0,\delta_1,0)$. In this case, the three-point function 
\be 
\langle \chi_{\delta_1} \,|\, \Phi_{\delta_0} \,|\, \chi_{0} \rangle \label{eq:three point function with one delta=0}
\ee
has a genuine null-vector inserted and thus has to vanish unless the fusion rules are satisfied. This means that this three-point function \eqref{eq:three point function with one delta=0} must contain the factor
\be 
\prod_{r\overset{2}{=} 1-m}^{m-1}\prod_{s\overset{2}{=} 1-n}^{n-1} \Big(\big(p_{\langle m',n' \rangle}+\delta_0\big)\pm \big(p_{\langle m,n \rangle}+\delta_1\big)-\frac{rb}{2}-\frac{s}{2b}\Big)\,,
\ee
where the $\pm$ means that we are taking the product over both sign choices. 
This factor already contains the zero as $\delta_0,\, \delta_1 \to 0$.\footnote{If there were a second vanishing factor, then the term would vanish to second order as $\delta \to 0$ and we would already be done.} There is exactly one choice, namely the minus sign together with $r=m'-m$, $s=n'-n$, for which the factor vanishes, and it is proportional to $\delta_0-\delta_1$. Therefore, $F(\delta_0,\delta_1,0)=C(\delta_0-\delta_1)+\mathcal{O}(\delta^2)$ for some constant $C$. By a similar reasoning $F(\delta_0,0,\delta_2)=C(\delta_0-\delta_2)+\mathcal{O}(\delta^2)$, where the constant has to be the same as follows from putting both $\delta_1=\delta_2=0$. Together, this fixes
\be 
F(\delta_0,\delta_1,\delta_2)=C(\delta_0-\delta_1-\delta_2)+\mathcal{O}(\delta^2)\,.
\ee
Upon putting $\delta_0=2\delta$, $\delta_1=\delta_2=\delta$, the linear term vanishes. Therefore, the second term in \eqref{eq:block delta limit sum of two terms} vanishes in the $\delta \to 0$ limit. Only the first term in \eqref{eq:block delta limit sum of two terms} remains, which is by definition the degenerate block. Therefore, \eqref{eq:torus one-point block limit} follows. 

\paragraph{Zamolodchikov recursion.} We exploit Zamolodchikov's recursion \cite{Zamolodchikov:1987avt,Poghossian:2009mk,Hadasz:2009db} to establish the second claim \eqref{eq:degenerate block combination of 2 blocks}. It is formulated in terms of the elliptic block $H_{p_1}[p_0](\tau)=q^{p_1^2}\, \eta(\tau) \, \mathcal{F}_{p_1}[p_0](\tau)$ and states that
\be 
H_{p_1}[p_0]=1+\sum_{r,s\geq 1}\frac{q^{rs}\,R_{r,s}(p_0)}{h_1-h_{\langle r,s \rangle}}\ H_{p_{\langle r,-s \rangle}}[p_0]\,, \label{eq:torus recursion}
\ee
with residues
\begin{subequations}
\begin{align} 
R_{r,s}(p_0)&=A_{r,s}\prod_{k\overset{2}{=}1}^{2r-1}\ \prod_{l\overset{2}{=}1}^{2s-1}\big(p_0^2-p_{\langle k,l\rangle }^2\big)\big(p_0^2-p_{\langle k,-l \rangle}^2\big)\,,\\
A_{r,s}&=\frac{1}{2}\mathop{\prod_{j=1-r}^{r}\ \prod_{k=1-s}^{s}}\limits_{(j,k)\neq(0,0),\, (r,s)}\Big(jb+\frac{k}{b}\Big)^{-1}\,.
\end{align}  \label{eq:torus residue}%
\end{subequations}
This implies that
\be 
\mathcal{F}_{p_1}[p_0]\sim \frac{R_{m,n}(p_0)}{h_1-h_{\langle m,n \rangle}}\, \mathcal{F}_{p_{\langle m,-n \rangle}}[p_0]\label{eq:block pole}
\ee
as $p_1 \to p_{\langle m,n \rangle}$.
We also remark that $R_{m,n}(p_0=p_{\langle m',n' \rangle})=0$ thanks to the definition \eqref{eq:torus residue}.

It is now relatively simple to establish \eqref{eq:degenerate block combination of 2 blocks} by combining with \eqref{eq:torus one-point block limit}. Since there are no other singularities apart from \eqref{eq:block pole} as $\delta \to 0$, the equation holds with 
\be 
\mathcal{N}_{\langle m,n \rangle}^{\langle m',n' \rangle}=-\lim_{\delta \to 0} \frac{R_{m,n}(p_{\langle m',n' \rangle}+2\delta)}{p_{\langle m,n \rangle}^2-\big(p_{\langle m,n \rangle}+\delta\big)^2} =p_{\langle m,n \rangle}^{-1} \, \partial_{p_0} R_{m,n}(p_0) \Big|_{p_0=p_{\langle m',n' \rangle}}\,,
\ee
which can easily be computed to equal \eqref{eq:N conformal block value} from \eqref{eq:torus residue}.

\subsection{Continuum cancellation identity for the fusion kernel} \label{subapp:continuum cancellation F}
We now prove the corresponding continuum cancellation identity for the fusion kernel. Let us set
\be
\Fkernelnorm{u_2}{p}{p}{p_1}{u_1}{u'}=\frac{\Gamma_b(\frac{Q}{2} \pm p-u_2 \pm u')}{\Gamma_b(\frac{Q}{2} \pm p-u_1 \pm u')} \, \Fkernel{u_2}{p}{p}{p_1}{u_1}{u'}\,.
\ee
Then we claim that
\be
\Fkernelnorm{u_2}{p}{p}{p_1}{u_1}{\frac{mb}{2}+\frac{n}{2b}}=\Fkernelnorm{u_2}{p}{p}{p_1}{u_1}{\frac{mb}{2}-\frac{n}{2b}}\,, \label{eq:mathcal F cancellation identity}
\ee
for $m,\, n \in \NN_0$. When either $m=0$ or $n=0$, this is obvious since $\mathsf{F}$ is even in $u'$.
\paragraph{Shift equation.} To establish this, we again use the shift equation that the fusion kernel satisfies, see e.g.~\cite[eq.~(2.85)]{Eberhardt:2023mrq}. Using the tetrahedral symmetry of the fusion kernel, one can translate into a shift equation for $\mathsf{F}$, which takes the form
\be
\Fkernelnorm{u_2}{p}{p}{p_1}{u_1}{u'-\frac{b}{2}}-\Fkernelnorm{u_2}{p}{p}{p_1}{u_1}{u'+\frac{b}{2}}=\sin(2\pi b u') \lambda(p_1,u_1,u_2) \Fkernelnorm{u_2+\frac{b}{2}}{p}{p}{p_1}{u_1-\frac{b}{2}}{u'}\,, \label{eq:mathcal F shift relation}
\ee
with
\be
\lambda(p_1,u_1,u_2)=-\frac{4\pi\, b^{-2b(u_1+u_2)}\, \Gamma(1+b^2+2b u_2)}{\Gamma(1-2b u_2)\Gamma(\frac{1+b^2}{2}+b(u_2-u_1 \pm p_1))}\,.
\ee
\paragraph{Initial condition.} For $u'=\frac{n}{2b}$ with $n \in \NN$, the right-hand side of \eqref{eq:mathcal F shift relation} disappears and therefore \eqref{eq:mathcal F cancellation identity} follows for $m=1$, where we also use evenness of $\mathsf{F}$ in $u'$.
\paragraph{Induction.} We can then proceed by induction as for the modular kernel. Assume that \eqref{eq:mathcal F cancellation identity} holds for $m-2$ and $m-1$ for arbitrary $(u_1,u_2)$. Then it also holds for $m$ since
\begin{align} \Fkernelnorm{u_2}{p}{p}{p_1}{u_1}{\frac{mb}{2}+\frac{n}{2b}}&=\Fkernelnorm{u_2}{p}{p}{p_1}{u_1}{\frac{(m-2)b}{2}+\frac{n}{2b}}-(-1)^n\sin(\pi b^2(m-1))\lambda(p_1,u_1,u_2)\nonumber\\
&\qquad\times\Fkernelnorm{u_2+\frac{b}{2}}{p}{p}{p_1}{u_1-\frac{b}{2}}{\frac{(m-1)b}{2}+\frac{n}{2b}} \nonumber\\
&=\Fkernelnorm{u_2}{p}{p}{p_1}{u_1}{\frac{(m-2)b}{2}-\frac{n}{2b}}-(-1)^n\sin(\pi b^2(m-1))\lambda(p_1,u_1,u_2)\nonumber\\
&\qquad\times\Fkernelnorm{u_2+\frac{b}{2}}{p}{p}{p_1}{u_1-\frac{b}{2}}{\frac{(m-1)b}{2}-\frac{n}{2b}} \nonumber\\
&=\Fkernelnorm{u_2}{p}{p}{p_1}{u_1}{\frac{mb}{2}-\frac{n}{2b}}\,.
\end{align}

\section{Finite formulas for the ZZ structure constants}
\label{app:ZZ finite formulas}
In this appendix, we give explicit expressions for the ZZ BCFT data of section~\ref{sec:ZZ from FZZT BCFT} in terms of finite sums and products of ordinary Gamma and trigonometric functions.

\subsection{The degenerate structure constant and the boundary measure}
\label{subapp:ZZ finite C}
We will make repeated use of the shift identities of $\Gamma_b(z)$. Denote the shift factors, expressed in terms of ordinary Gamma functions, by $g_\pm(z)$:
\begin{equation} \label{eq:ZZ finite Gamma shift}
\Gamma_b(z+b^{\pm1})=g_\pm(z)\Gamma_b(z) \, , \quad \mathrm{with } \quad g_\pm(z)=\frac{\sqrt{2\pi}\,b^{\pm(b^{\pm1} z-1/2)}}{\Gamma(b^{\pm1} z)} \,.
\end{equation}
Starting from $\Gamma_b(Q)$ and $\Res_{z=0}\Gamma_b(z)=\Gamma_b(Q)/(2\pi)$, we can iterate the shift equation \eqref{eq:ZZ finite Gamma shift} to obtain the following finite products
\begin{subequations}\label{eq:ZZ finite Gamma products}
\begin{align}
G_{r,s}
&\equiv \frac{\Gamma_b(rb+sb^{-1})}{\Gamma_b(Q)}
=\prod_{j=1}^{r-1}g_+(jb+b^{-1})
\prod_{k=1}^{s-1}g_-(rb+kb^{-1}) \,,
\\
R_{r,s}
&\equiv \frac{\Res_{z=-rb-sb^{-1}}\Gamma_b(z)}{\Gamma_b(Q)}
=\frac{1}{2\pi}
\prod_{j=1}^{r}\frac{1}{g_+(-jb-sb^{-1})}
\prod_{k=1}^{s}\frac{1}{g_-(-kb^{-1})} \,,
\end{align}
\end{subequations}
where $G_{r,s}$ is defined for $r,s\geq1$, $R_{r,s}$ for $r,s\geq0$. The residue formulas hold at generic $b$, where the lattice poles are simple. The cases of coincident poles are understood by analytic continuation of the full coefficients.

Consider an admissible triple $\langle m_i,n_i\rangle$, $i=1,2,3$. The fusion rules require
\be
|m_1-m_2|+1\leq m_3\leq m_1+m_2-1\ ,\qquad
m_1+m_2+m_3\in2\ZZ+1\,,
\label{eq:ZZ finite fusion support}
\ee
and the same conditions with $m_i$ replaced by $n_i$. These ensure that the following
\begin{subequations}\label{eq:ZZ finite C indices}
\begin{align}
M_0&=\frac{m_1+m_2+m_3+1}{2}\ ,& M_i&=M_0-m_i\,,\\
N_0&=\frac{n_1+n_2+n_3+1}{2}\ ,& N_i&=N_0-n_i\ ,\qquad i=1,2,3 \,,
\end{align}
\end{subequations}
are positive integers.
The degenerate structure constant \eqref{eq:degenerate structure constant}  evaluates to
\be
C(\langle m_1,n_1\rangle,\langle m_2,n_2\rangle,\langle m_3,n_3\rangle)
=\frac{2\pi G_{2,2}}{\sqrt{2}}\,
\frac{\displaystyle\prod_{i=0}^{3}G_{M_i,N_i}R_{M_i-1,N_i-1}}
     {\displaystyle\prod_{i=1}^{3}G_{m_i+1,n_i+1}R_{m_i-1,n_i-1}}\,.
\label{eq:ZZ finite degenerate C}
\ee
Equation~\eqref{eq:ZZ finite degenerate C} applies to triples satisfying the degenerate fusion rules. We set the coefficient to zero otherwise.

To obtain \eqref{eq:ZZ finite degenerate C}, we first displace the first two momenta, $p_1=p_{\langle m_1,n_1\rangle}+\delta_1$ and $p_2=p_{\langle m_2,n_2\rangle}+\delta_2$, and then take the residue at $p_3=p_{\langle m_3,n_3\rangle}+\delta_1+\delta_2$,
\begin{align}
\Cbulk{\langle m_1,n_1\rangle,\langle m_2,n_2\rangle,\langle m_3,n_3\rangle}
= 2\pi\lim_{\delta_1,\delta_2\to0}
\underset{p_3=p_{\langle m_3,n_3\rangle}+\delta_1+\delta_2}{\Res}
\Cbulk{p_1,p_2,p_3} \,.
\end{align}
The numerator factor that gives this residue is
\begin{align}
\underset{p_3=p_{\langle m_3,n_3\rangle}+\delta_1+\delta_2}{\Res}
\Gamma_b(\tfrac{Q}{2}-p_1-p_2+p_3)
=\Gamma_b(Q)R_{M_3-1,N_3-1}\,.
\end{align}
After taking the residue, the other three numerator factors that become singular have arguments
\begin{align}
\tfrac{Q}{2}-p_1-p_2-p_3
&=-(M_0-1)b-(N_0-1)b^{-1}-2(\delta_1+\delta_2)\,,\\
\tfrac{Q}{2}+p_1-p_2-p_3
&=-(M_1-1)b-(N_1-1)b^{-1}-2\delta_2\,,\\
\tfrac{Q}{2}-p_1+p_2-p_3
&=-(M_2-1)b-(N_2-1)b^{-1}-2\delta_1\,.
\end{align}
These infinitesimal shifts match those of the denominator factors $\Gamma_b(Q-2p_j)$, and so their singular dependence on the shifts cancels. For example,
\begin{align}
&\frac{
\Gamma_b\!\left(-(M_2-1)b-(N_2-1)b^{-1}-2\delta_1\right)}
{\Gamma_b\!\left(-(m_1-1)b-(n_1-1)b^{-1}-2\delta_1\right)}
\sim
\frac{\Gamma_b(Q)R_{M_2-1,N_2-1}/(-2\delta_1)}
{\Gamma_b(Q)R_{m_1-1,n_1-1}/(-2\delta_1)} \,.
\end{align}
The remaining regular factors in the numerator and denominator are evaluated at the degenerate momenta as $\Gamma_b(M_i b+N_i b^{-1})=\Gamma_b(Q)G_{M_i,N_i}$ with $i=0,1,2,3$ and $\Gamma_b(Q+2p_j)=\Gamma_b(Q)G_{m_j+1,n_j+1}$ with $j=1,2,3$, respectively. 
Putting everything together, and using $\Gamma_b(2Q)/\Gamma_b(Q)=G_{2,2}$, we arrive at the expression \eqref{eq:ZZ finite degenerate C} for the degenerate structure constant.

In particular, the boundary measure and the identity normalization are
\be
\mu_{\mathfrak u,\mathfrak u'}(\mathfrak p)
=\rho(\mathfrak p)C(\mathfrak u,\mathfrak u',\mathfrak p)\ ,\qquad
C(\langle1,1\rangle,\mathfrak p,\mathfrak p)=\frac{1}{\rho(\mathfrak p)}\,.
\label{eq:ZZ finite measure and identity}
\ee
The second identity follows from Gamma reflection and fixes the normalization of the finite products.

\subsection{The bulk-to-boundary two-point function}
\label{subapp:ZZ finite bulk boundary}
We next evaluate \eqref{eq:ZZ bulk boundary ansatz}. Let us write an allowed boundary representation as
\be
\langle m',n'\rangle=\langle2a+1,2d+1\rangle\, ,\qquad
0\leq a\leq m-1\, ,\quad 0\leq d\leq n-1\,,
\label{eq:ZZ finite B support}
\ee
and so $p_{\langle m',n'\rangle}=Q/2+ab+db^{-1}$. Also denote
\be
u_\pm=\frac{mb\pm nb^{-1}}{2}\,.
\label{eq:ZZ finite B parameters}
\ee
Recall the definition of the double sine function, $S_b(z)=\Gamma_b(z)/\Gamma_b(Q-z)$. 
Similar to \eqref{eq:ZZ finite Gamma products}, we can iterate the $\Gamma_b$ shift equations to obtain the finite sine product
\be
D_{r,s}(z)
\equiv \frac{S_b(z+rb+sb^{-1})}{S_b(z)} 
=\prod_{j=0}^{r-1}2\sin\!\big(\pi b(z+jb)\big)
\prod_{\ell=0}^{s-1}2\sin\!\big(\pi b^{-1}(z+rb+\ell b^{-1})\big)\,,
\label{eq:ZZ finite sine product}
\ee
and the finite sine residue
\be
\Res_{z=-rb-sb^{-1}}S_b(z)=\frac{1}{2\pi D_{r,s}(-rb-sb^{-1})} \,,
\label{eq:ZZ finite double sine residue}
\ee
for $r,s\geq0$. Define the Gamma function prefactor
\begin{align}
A_{a,d}(u,p)
=\prod_{j=0}^{a-1}
\frac{\Gamma\!\big(b(Q\pm2u)+jb^2\big)}
{\Gamma\!\big(b(Q\pm2p)+jb^2\big)}
\prod_{\ell=0}^{d-1}
\frac{\Gamma\!\big((Q\pm2u)/b+a+\ell b^{-2}\big)}
{\Gamma\!\big((Q\pm2p)/b+a+\ell b^{-2}\big)}\,,
\label{eq:ZZ finite B prefactor}
\end{align}
(where $\pm$ means product over both signs) and the finite sum
\begin{align}
J_{a,d}(u,p)
&=\sum_{k=0}^{a}\sum_{\ell=0}^{d}
\frac{D_{a,d}(-ab-db^{-1})}{D_{k,\ell}(-kb-\ell b^{-1})\, D_{a-k,d-\ell}(-(a-k)b-(d-\ell)b^{-1})} 
\nonumber\\
&\qquad\times\sum_{\sigma=\pm1}
\frac{\ex^{4\pi iu(\sigma p+(k-a/2)b+(\ell-d/2)b^{-1})}}{D_{a+1,d+1}(2\sigma p+(k-a)b+(\ell-d)b^{-1})}\,.
\label{eq:ZZ finite B sum}
\end{align}
In terms of these, we claim that the bulk-to-boundary structure constant is
\begin{align}
\Bbulkbdy{\langle m,n\rangle}{p}{\langle m',n'\rangle}
=A_{a,d}(u_+,p)J_{a,d}(u_+,p)
-\mathcal N_{\langle m,n\rangle}^{\langle m',n'\rangle} A_{a,d}(u_-,p)J_{a,d}(u_-,p)\,,
\label{eq:ZZ finite bulk boundary}
\end{align}
where $\mathcal N_{\langle m,n\rangle}^{\langle m',n'\rangle}$ is the finite product in \eqref{eq:N conformal block value}. Each $J_{a,d}$ has $2(a+1)(d+1)$ terms. In particular, no $\Gamma_b$'s appear in this formula.

\paragraph{Derivation.}
We use the Fourier representation of the modular kernel \cite{Eberhardt:2023mrq},
\begin{multline}
\Skernel{u}{p}{p_0}
=\ex^{\frac{\pi i}{2}h_0}\rho(p)
\frac{\Gamma_b(Q\pm2u)\Gamma_b(Q-\beta\pm2p)}{\Gamma_b(Q\pm2p)\Gamma_b(Q-\beta\pm2u)}\,
\frac{1}{S_b(\beta)}
\int_{\mathcal C}\frac{\d q}{i}\,
\ex^{4\pi iuq}S_b(\beta/2\pm p\pm q)\,,
\label{eq:ZZ finite S Fourier}
\end{multline}
with $\beta=Q/2+p_0$. 
The contour is oriented vertically, running between the poles of the factors containing $+q$ from those containing $-q$. Since $\mathbb{S}_{up}[p_0]$ is symmetric under $p_0\to-p_0$, we can take the limit $p_0\to-p_{\langle m',n'\rangle}$, equivalently $\beta\to-ab-db^{-1}$, while keeping $u$ generic. 
In this limit, the factor $S_b(\beta)^{-1}$ has a zero and thus the only surviving contributions come from the pinching poles
\be
q=\sigma p+\big(k-\tfrac a2\big)b+\big(\ell-\tfrac d2\big)b^{-1}\ ,\qquad
\sigma=\pm1\ ,\quad 0\leq k\leq a\ ,\quad 0\leq\ell\leq d\,.
\label{eq:ZZ finite S pinches}
\ee
Using \eqref{eq:ZZ finite double sine residue} to evaluate the residues gives the first ratio of $D$'s in \eqref{eq:ZZ finite B sum}. 
The two remaining double sines simplify as
\begin{align}
S_b&\big(2\sigma p+(k-a)b + (\ell-d)b^{-1}\big)
S_b\big(-2\sigma p-kb-\ell b^{-1}\big)
\nonumber\\
&=\frac{S_b\!\left(2\sigma p+(k-a)b+(\ell-d)b^{-1}\right)}{S_b\!\left(Q+2\sigma p+kb+\ell b^{-1}\right)}
=\frac{1}{D_{a+1,d+1}\!\left(2\sigma p+(k-a)b+(\ell-d)b^{-1}\right)}\,,
\label{eq:ZZ finite S remaining factors}
\end{align}
where we used $S_b(x)S_b(Q-x)=1$ and \eqref{eq:ZZ finite sine product}. Together with the residue factors and the exponential evaluated at the pole, this gives \eqref{eq:ZZ finite B sum}.
The remaining contour contribution vanishes due to the zero of $S_b(\beta)^{-1}$.\footnote{The integrand in \eqref{eq:ZZ finite S Fourier} behaves as (with $q=it$)
\begin{equation}
\left|\ex^{4\pi iuq}S_b(\beta/2\pm p\pm q)\right|
\lesssim \ex^{-2\pi(Q-\Re\beta-2|\Re u|)|t|} \,,
\end{equation}
and so the integral remains finite for $2|\Re u|<Q+ab+db^{-1}$, giving a vanishing contribution after multiplying by $S_b(\beta)^{-1}$. We then continue the finite sum formula \eqref{eq:ZZ finite B sum} to $u=u_\pm$.}
The $\Gamma_b$ prefactor in \eqref{eq:ZZ finite S Fourier} at $\beta=-ab-db^{-1}$ reduces to $A_{a,d}(u,p)$ by using the shift equation \eqref{eq:ZZ finite Gamma shift}. Thus we obtain
\be
\lim_{p_0\to p_{\langle m',n'\rangle}}\Skernel{u}{p}{p_0}
=\rho(p)\ex^{\frac{\pi i}{2}h_{\langle m',n'\rangle}}
A_{a,d}(u,p)J_{a,d}(u,p)\,.
\label{eq:ZZ finite S external limit}
\ee

Lastly, note that we can apply a modular transformation to both sides of the formula \eqref{eq:degenerate block combination of 2 blocks} for the degenerate torus one-point block in order to deduce that
\begin{align}
\mathbb{S}_{\langle m,n\rangle,p}[\langle m',n'\rangle]
=\mathbb{S}_{u_+p}[p_{\langle m',n'\rangle}] 
-\mathcal N_{\langle m,n\rangle}^{\langle m',n'\rangle} \mathbb{S}_{u_-p}[p_{\langle m',n'\rangle}]\,.
\label{eq:ZZ finite S subtraction}
\end{align}
In both kernels on the right, the external momentum is taken to its degenerate value before taking $u\to u_\pm$. 
Using \eqref{eq:ZZ finite S external limit} in this identity, and substituting into \eqref{eq:ZZ bulk boundary ansatz} (canceling the phase and the $\rho$ measure factors), finally gives \eqref{eq:ZZ finite bulk boundary}.

As a check, a boundary identity insertion, corresponding to $a=d=0$, gives $A_{0,0}=1$ and $\mathcal N=1$. 
Using $D_{1,1}(z)=-4\sin(\pi bz)\sin(\pi z/b)$, we obtain
\be
\Bbulkbdy{\langle m,n\rangle}{p}{\langle1,1\rangle}
=\frac{\sin(2\pi mbp)\sin(2\pi np/b)}
       {\sin(2\pi bp)\sin(2\pi p/b)}
=\psidisk{\langle m,n\rangle}{p}\,,
\label{eq:ZZ finite B identity}
\ee
as expected (see \eqref{eq:ZZ wavefunction as FZZT difference}).

\subsection{The boundary three-point function}
\label{subapp:ZZ finite boundary three point}
The structure constant \eqref{eq:ZZ boundary three-point coefficient} is supported on the four admissible triples
\be
(\mathfrak p_1,\mathfrak p_2,\mathfrak p_3)\ ,\quad
(\mathfrak p_1,\mathfrak u_2,\mathfrak u_3)\ ,\quad
(\mathfrak p_2,\mathfrak u_1,\mathfrak u_3)\ ,\quad
(\mathfrak p_3,\mathfrak u_1,\mathfrak u_2)\,.
\label{eq:ZZ finite boundary vertices}
\ee
The first is just the allowed fusion, whereas the last three specify the allowed ``boundary changing'' operators (i.e. boundary operators allowed in the strip Hilbert space with boundaries $\mathfrak u_L$ and $\mathfrak u_R$). The structure constant vanishes otherwise. On the support, its three degenerate $C$ factors are given by \eqref{eq:ZZ finite degenerate C}. It remains to evaluate the degenerate fusion kernel. 

\paragraph{An efficient implementation.}
The degenerate fusion kernel can be computed recursively using the pentagon identity with a $\langle2,1\rangle$ insertion \cite[eq.~(3.15)]{Eberhardt:2023mrq}. For $p_4=p_{\langle m,n\rangle}=(mb+n/b)/2$ with $m>1$, the resulting shift relation reads
\begin{multline}
\Fkernel{p_s}{p_t}{p_2}{p_3}{p_4}{p_1}
=
\sum_{\eta=\pm1}
\frac{\Gamma(-b^2+2b\eta p_t)\Gamma(1+2b\eta p_t)}{\Gamma(\frac{1-b^2}{2}\pm bp_2-\zeta bp_3+b\eta p_t)}
\\
\times
\frac{\Gamma(\frac{1-b^2}{2}\pm bp_s-\zeta bp_3+bp_4)}{\Gamma(\frac{1-b^2}{2}\pm bp_1+bp_4+b\eta p_t)}
\,
\Fkernel{p_s}{p_t-\frac{\eta b}{2}}{p_2}{p_3+\frac{\zeta b}{2}}{p_4-\frac b2}{p_1}
\,.
\label{eq:ZZ fusion finite recursion}
\end{multline}
The fusion kernel on the right has to again satisfy the degenerate fusion rules. That is, the three-point fusions in the s-channel and t-channel must be allowed. The fusion $(p_1,p_2,p_s)$ is allowed automatically by assumption.
We fix $\zeta=\pm1$ so that $(p_3+\zeta b/2,p_4-b/2,p_s)$ obeys the degenerate fusion rules (either may be used when both signs are allowed). 
In the sum over $\eta=\pm1$ in \eqref{eq:ZZ fusion finite recursion}, we retain only those signs for which both triples $(p_2,p_3+\frac{\zeta b}{2},p_t-\frac{\eta b}{2})$ and $(p_1,p_4-\frac b2,p_t-\frac{\eta b}{2})$ obey the degenerate fusion rules. 
The recursion lowers $m$ by one, while the dual relation obtained by $b\to b^{-1}$ lowers $n$ by one.

After $m+n-2$ steps, the given external representation ($p_4$ in the example above) becomes $\langle1,1\rangle$, for which the fusion kernel equals one \cite[eq.~(2.52)]{Eberhardt:2023mrq}. 
This iteration procedure hence allows us to write the degenerate kernel as a finite sum over allowed sequences of shifts down to $\langle1,1\rangle$, weighted by the Gamma function ratios in \eqref{eq:ZZ fusion finite recursion}.
Thus, this gives an efficient evaluation of the boundary three-point coefficient at generic central charge.

\section{Crossing symmetry of the \texorpdfstring{$\mathbb{RP}^2$}{RP2} two-point function}
\label{app:crosscap crossing}
In this appendix we prove the crossing kernel identity
\begin{equation}\label{eq:crosscap crossing identity}
	\int_0^\infty\!\!\d P'\, \Gamma(P')\,C(P_1,P_2,P')\,
	\Fkernel{P'}{P}{P_2}{P_1}{P_2}{P_1}\stackrel{!}{=}\Gamma(P)\,C(P_1,P_2,P)\,,
\end{equation}
which is the statement that the $\mathbb{RP}^2$ two-point function constructed in
the main text is crossing symmetric. This identity was discussed at the RCFT level in \cite{Fioravanti:1993hf}, and in \cite{Tsiares:2020ewp} for the Virasoro-fusion kernel to constrain the asymptotics of the crosscap normalization in a generic CFT. In Liouville theory, its analogue with a degenerate external operator was used in \cite{Hikida:2002bt} to constrain the crosscap one-point function. As far as we are aware, a direct proof of its validity in the Virasoro case is so far missing.  The proof that we will give follows from combining the Moore--Seiberg consistency conditions appropriately \cite{Moore:1988qv, Teschner:2013tqy, Eberhardt:2023mrq}. We follow the conventions of \cite{Eberhardt:2023mrq} for the Moore--Seiberg relations and abbreviate $h_i=h_{P_i}$, $h=h_P$ and $h'=h_{P'}$. 

We start from the left-hand side of \eqref{eq:crosscap crossing identity}. The fusion kernel appearing there can be traded for the fusion kernel appearing in \eqref{eq:target simplification} and its inverse by means of the hexagon identity \cite[eq.~(2.46)]{Eberhardt:2023mrq}. Replacing the labels $(P_1,P_2,P_3,P_4,P_{21},P_{32},P_{31})$ by $(P_2,P_1,P_1,P_2,P',P_3,P)$ in that identity gives
\be
\Fkernel{P'}{P}{P_2}{P_1}{P_2}{P_1}
=\ex^{\pi i(2h_1+2h_2-h'-h)}\int_0^\infty\!\!\d P_3\;
\ex^{-\pi i h_3}\,
\Fkernel{P'}{P_3}{P_1}{P_1}{P_2}{P_2}
\Fkernel{P_3}{P}{P_1}{P_2}{P_2}{P_1}\,.
\label{eq:RP2 hexagon}
\ee
Inserting \eqref{eq:RP2 hexagon} into the left-hand side of \eqref{eq:crosscap crossing identity} and exchanging the order of integration yields
\begin{multline}
\int_0^\infty\!\!\d P'\,\Gamma(P')\,C(P_1,P_2,P')\,\Fkernel{P'}{P}{P_2}{P_1}{P_2}{P_1}
\stackrel{!}{=}\ex^{\pi i(2h_1+2h_2-h)}\int_0^\infty\!\!\d P_3\;\ex^{-\pi i h_3}\,\Fkernel{P_3}{P}{P_1}{P_2}{P_2}{P_1}
\\
\times\int_0^\infty\!\!\d P'\,\Gamma(P')\,\ex^{-\pi i h'}\,C(P_1,P_2,P')\,\Fkernel{P'}{P_3}{P_1}{P_1}{P_2}{P_2}\,.
\label{eq:RP2 LHS after hexagon}
\end{multline}
The remaining part of the proof will establish the following identity
\begin{align}
&\int_0^\infty\!\!\d P'\,\Gamma(P')\,\ex^{-\pi i h'}\,C(P_1,P_2,P')\,\Fkernel{P'}{P_3}{P_1}{P_1}{P_2}{P_2}
\nonumber\\
&\hspace{2cm}=\ex^{\pi i (h_3-2h_1-2h_2)}\int_0^\infty\!\!\d P'\,\Gamma(P')\,\ex^{\pi i h'}\,C(P_1,P_2,P')\,\Fkernel{P'}{P_3}{P_1}{P_1}{P_2}{P_2}\,.
\label{eq:RP2 phase flip}
\end{align}
Indeed, assume that \eqref{eq:RP2 phase flip} holds and insert it into \eqref{eq:RP2 LHS after hexagon}. Then most of the phases cancel and the left-hand side of \eqref{eq:crosscap crossing identity} becomes after exchanging the $P'$ and $P_3$ integrals
\begin{align} 
&\int_0^\infty\!\!\d P'\,\Gamma(P')\,C(P_1,P_2,P')\,\Fkernel{P'}{P}{P_2}{P_1}{P_2}{P_1} \nonumber\\
&\quad= \int_0^\infty\!\!\d P'\,\Gamma(P')\,C(P_1,P_2,P')\,\ex^{\pi i (h'-h)} \int_0^\infty\!\!\d P_3
\,\Fkernel{P'}{P_3}{P_1}{P_1}{P_2}{P_2}\,\Fkernel{P_3}{P}{P_1}{P_2}{P_2}{P_1}\nonumber\\
&\quad=\int_0^\infty\!\!\d P'\,\Gamma(P')\,\ex^{\pi i (h'-h)}\,C(P_1,P_2,P')\,\delta(P'-P)\nonumber\\
&\quad=\Gamma(P)\,C(P_1,P_2,P)\,,
\end{align}
where we used the idempotency of the fusion kernel \cite[eq.~(2.45)]{Eberhardt:2023mrq} with the same replacement of labels as in \eqref{eq:RP2 hexagon}. This is \eqref{eq:crosscap crossing identity}.

Thus, it remains to show \eqref{eq:RP2 phase flip}. For that, we write out the definition \eqref{eq:crosscap normalization}, $\Gamma(P')=(\mathbb{T}^{\frac{1}{2}}\mathbb{S}\mathbb{T}^2\mathbb{S}\mathbb{T}^{\frac{1}{2}})_{\id P'}$ with $\mathbb{T}_P=\ex^{2\pi i(h_P-\frac{c}{24})}$ and $\Skernel{\id}{P}{\id}=\rho(P)$. 
We get
\be
\Gamma(P')\,\ex^{\mp\pi i h'}=\ex^{\mp\frac{\pi i c}{4}}\int_0^\infty\!\!\d P_4\;\rho(P_4)\,\ex^{\pm 4\pi i h_4}\,\Skernel{P_4}{P'}{\id}\,.
\label{eq:RP2 Gamma}
\ee
Both sign choices are valid; they are related by complex conjugation, since $\Gamma(P')$, $\rho(P_4)$ and $\Skernel{P_4}{P'}{\id}=2\sqrt{2}\cos(4\pi P_4P')$ are real.

We can insert \eqref{eq:RP2 Gamma} with the appropriate sign choice into both sides of \eqref{eq:RP2 phase flip}.
The integral over $P'$ is then precisely of the form \eqref{eq:target simplification} with $s=P_4$ and $P=P_3$. Using in addition the exchange symmetry \eqref{eq:S exchange symmetry} in the form $\rho(P_4)C(P_4,P_4,P_3)\Skernel{P_4}{P_2}{P_3}=\rho(P_2)C(P_2,P_2,P_3)\Skernel{P_2}{P_4}{P_3}$, we find
\begin{align}
&\int_0^\infty\!\!\d P'\,\Gamma(P')\,\ex^{\mp\pi i h'}\,C(P_1,P_2,P')\,\Fkernel{P'}{P_3}{P_1}{P_1}{P_2}{P_2}\nonumber\\
&\quad=\ex^{\mp\frac{\pi i c}{4}} \int_0^\infty \!\! \d P_4\; \rho(P_4) \,\ex^{\pm 4\pi i h_4} \int_0^\infty \!\!\d P'\; C(P_1,P_2,P')\Skernel{P_4}{P'}{\id}\Fkernel{P'}{P_3}{P_1}{P_1}{P_2}{P_2}\nonumber\\
&\quad=\ex^{\mp\frac{\pi i c}{4}-\pi i h_3}
\int_0^\infty\!\!\d P_4\;\frac{\rho(P_3)\rho(P_4)\, C(P_3,P_4,P_4)}{\rho(P_1)\rho(P_2)}\,\Skernel{P_4}{P_2}{P_3}\,\ex^{\pm 4\pi i h_4}\,\Skernel{P_4}{P_1}{P_3}\nonumber\\
&\quad=\ex^{\mp\frac{\pi i c}{4}-\pi i h_3}\,\frac{\rho(P_3)\,C(P_2,P_2,P_3)}{\rho(P_1)}
\int_0^\infty\!\!\d P_4\;\Skernel{P_2}{P_4}{P_3}\,\ex^{\pm 4\pi i h_4}\,\Skernel{P_4}{P_1}{P_3}\,.
\label{eq:RP2 after disk identity}
\end{align}
The prefactor is the same for both signs, up to the phase $\ex^{\mp\frac{\pi i c}{4}}$. The remaining integral is a matrix element of $\mathbb{S}\mathbb{T}^{\pm 2}\mathbb{S}$ on the once-punctured torus with external momentum $P_3$. Thus \eqref{eq:RP2 phase flip} is equivalent to
\begin{multline}
\int_0^\infty\!\!\d P_4\;\Skernel{P_2}{P_4}{P_3}\,\ex^{4\pi i h_4}\,\Skernel{P_4}{P_1}{P_3}
\stackrel{!}{=}\ex^{\frac{\pi i c}{2}}\,\ex^{\pi i(h_3-2h_1-2h_2)}
\\
\times\int_0^\infty\!\!\d P_4\;\Skernel{P_2}{P_4}{P_3}\,\ex^{-4\pi i h_4}\,\Skernel{P_4}{P_1}{P_3}\,,
\label{eq:RP2 torus identity}
\end{multline}
which we can write in operator form as
\be 
\mathbb{T}\mathbb{S}[P_3]\mathbb{T}^2\mathbb{S}[P_3]\mathbb{T}
\stackrel{!}{=}\ex^{\pi ih_3}
\mathbb{S}[P_3]\mathbb{T}^{-2}\mathbb{S}[P_3]\,.
\label{eq:RP2 torus identity operator form}
\ee
This is a consequence of the two Moore--Seiberg relations on the once-punctured torus \cite[eqs.~(2.48) and (2.49)]{Eberhardt:2023mrq}, which in operator form can be written as
\be
\mathbb{S}[P_3]^2=\ex^{\pi i h_3}\,,\qquad
\mathbb{T}^{-1}\mathbb{S}[P_3]\mathbb{T}^{-1}\mathbb{S}[P_3]\mathbb{T}^{-1}=\mathbb{S}[P_3]\,.
\ee
Indeed, multiply the second identity from the right by $\mathbb{T}\mathbb{S}[P_3]^{-1}$, then square the identity and use the first identity to get
\be 
\mathbb{T}^{-1} \mathbb{S}[P_3] \mathbb{T}^{-2}\mathbb{S}[P_3]\mathbb{T}^{-1}=\mathbb{S}[P_3] \mathbb{T}^2 \mathbb{S}[P_3]^{-1}=\ex^{-\pi i h_3} \mathbb{S}[P_3] \mathbb{T}^2 \mathbb{S}[P_3]\,.
\ee
Rearranging gives \eqref{eq:RP2 torus identity operator form}. This proves \eqref{eq:RP2 phase flip} and hence \eqref{eq:crosscap crossing identity}.

\bibliographystyle{JHEP}
\bibliography{bib}

\end{document}